\documentclass[11pt]{article}
\usepackage{graphicx} 
\usepackage[utf8]{inputenc}
\usepackage[letterpaper, portrait, margin=1in]{geometry}

\usepackage[ruled,vlined]{algorithm2e}
\usepackage{fullpage}
\usepackage{float}
\usepackage{bbm}
\usepackage{graphicx}
\usepackage{upref}
\usepackage{enumerate}
\usepackage{latexsym}
\usepackage{color,graphics}
\usepackage{comment} 
\usepackage{relsize}
\usepackage{url} 
\usepackage{bm} 
\usepackage{marvosym}
\usepackage{booktabs}
\usepackage{tabularx}
\usepackage{quantikz}
\usepackage{csquotes}
\usepackage[backend=bibtex,style=alphabetic,backref=true,maxbibnames=99,giveninits=true,maxalphanames=99]{biblatex}
\usepackage{hyperref}
\usepackage{amsmath,amsthm,amssymb,epsfig}
\usepackage{thmtools}
\usepackage{tikz}
\usepackage{xcolor}
\usepackage{authblk}
\usetikzlibrary{arrows.meta,positioning}
\definecolor{qoptdone}{RGB}{38,116,178}

\usepackage{caption}      

\usetikzlibrary{decorations.pathreplacing}
\usepackage{amsfonts}
\usepackage{varioref}

\newcommand{\R}{\mathbb{R}}
\newcommand{\Z}{\mathbb{Z}}
\newcommand{\C}{\mathbb{C}}
\newcommand{\N}{\mathbb{N}}

\newcommand{\remarkref}[1]{\hyperref[#1]{{Remark~\ref*{#1}}}}
\newcommand{\propref}[1]{\hyperref[#1]{{Proposition~\ref*{#1}}}}

\newcommand{\prt}[2]{\frac{\partial #1}{\partial #2}}

\newcommand{\al}[1]{\begin{align} #1\end{align}}

\newcount\Comments
\newcommand{\kibitz}[2]{\ifnum\Comments=1\textcolor{#1}{#2}\fi}

\newcommand{\thmref}[1]{\hyperref[#1]{{Theorem~\ref*{#1}}}}
\newcommand{\lemref}[1]{\hyperref[#1]{{Lemma ~\ref*{#1}}}}
\newcommand{\remref}[1]{\hyperref[#1]{{Remark~\ref*{#1}}}}
\newcommand{\corref}[1]{\hyperref[#1]{{Corollary~\ref*{#1}}}}
\newcommand{\eqnref}[1]{\hyperref[#1]{{Equation~(\ref*{#1})}}}
\newcommand{\claimref}[1]{\hyperref[#1]{{Claim~\ref*{#1}}}}
\newcommand{\factref}[1]{\hyperref[#1]{{Fact~\ref*{#1}}}}
\newcommand{\defref}[1]{\hyperref[#1]{{Definition~\ref*{#1}}}}
\newcommand{\exampleref}[1]{\hyperref[#1]{{Example~\ref*{#1}}}}
\newcommand{\hypref}[1]{\hyperref[#1]{{Hypothesis~\ref*{#1}}}}
\newcommand{\secref}[1]{\hyperref[#1]{{Section~\ref*{#1}}}}
\newcommand{\chapref}[1]{\hyperref[#1]{{Chapter~\ref*{#1}}}}
\newcommand{\apref}[1]{\hyperref[#1]{{Appendix~\ref*{#1}}}}
\newcommand{\tabref}[1]{\hyperref[#1]{{Table~\ref*{#1}}}}

\newtheorem{theorem}{Theorem}[section]
\newtheorem{proposition}[theorem]{Proposition}
\newtheorem{corollary}[theorem]{Corollary}
\theoremstyle{definition}
\newtheorem{definition}[theorem]{Definition}
\newtheorem{remark}[theorem]{Remark}
\theoremstyle{plain}
\numberwithin{equation}{section}
\newcommand{\Fock}{\mathscr F}

\newcommand{\eps}{\epsilon}
\newcommand{\KS}{\pi_{\mathrm{KS}}}

\newtheorem{lemma}[theorem]{Lemma}
\newtheorem{question}[theorem]{Question}

\title{An efficient quantum Fourier transform over $SU(2)$}
\author{Anupam Prakash \thanks{\texttt{anupam.prakash@jpmchase.com}}}
\author{Shreehari Sureshbabu}
\author{Alexander Buts}
\author{Shouvanik Chakrabarti}
\affil{Global Technology Applied Research, JPMorganChase, New York, NY 10001, USA}
\date{}

\begin{document}

\maketitle
{\renewcommand{\thefootnote}{}%
 \footnotetext{\copyright~2026 JPMorgan Chase \& Co. All rights reserved.}}

\begin{abstract}
We give a quantum Fourier transform over $SU(2)$ whose gate count is polylogarithmic in the degree cutoff and in the inverse error. The input is a function on $SU(2)\cong S^3$ of degree at most $D$, sampled on a grid, and the output is the state $\sum_{j,m,n}c^j_{mn}|2j,2m,2n\rangle$ of its coefficients in the normalized Wigner $D$-functions. For error $\eps$, the circuit uses $\operatorname{poly}(\log(D),\log(1/\eps))$ quantum gates. As applications of this construction, we obtain circuits with polylogarithmic gate counts for the quantum Jacobi and Hahn transforms with integer parameters, for evolution under the trigonometric P\"oschl--Teller Hamiltonians, for the Clebsch--Gordan transform and Schur transforms with polylogarithmic depth, and for spherical harmonic transforms on spheres of every dimension. These results substantially further the study of quantum algorithms for orthogonal polynomial transforms, and resolve open questions posed by Low (2007) and by Prakash, Sureshbabu, Herman, and Chakrabarti (2026). The main novel technique is the use of the hydrogen atom as an intermediate system, to map normalized Wigner $D$-function to a single number state of four harmonic oscillators, with occupation numbers $j\pm m$ and $j\pm n$, which are then read out using quantum Hermite transform. 
\end{abstract}

\section{Introduction}\label{sec:intro}
\subsection{Motivation}\label{sec:motivation}

The quantum Fourier transform over a finite abelian group has a gate count polylogarithmic in the order of the group. It is a subroutine of phase estimation and algorithms for the abelian hidden subgroup problem~\cite{CvD10}. Such gate counts are also possible for several finite nonabelian groups. Beals gave a transform over the symmetric groups~\cite{Bea97}, and Moore, Rockmore, and Russell gave transforms over many other finite nonabelian groups~\cite{MRR06}.

We consider the Fourier transform over $SU(2)$, the group of single-qubit unitaries with determinant one. Fourier analysis on a compact group expands functions in the matrix entries of its irreducible representations. For $SU(2)$, these representations are labeled by a spin $j\in\{0,\frac12,1,\dots\}$, and their matrix entries are the Wigner $D$-functions $D^j_{mn}$, with indices $m,n\in\{-j,-j+1,\dots,j\}$. By the Peter--Weyl theorem, the normalized functions $\Phi^j_{mn}=\sqrt{2j+1}\,D^j_{mn}$ form an orthonormal basis of $L^2(SU(2))$ for the Haar measure.

Under the identification $SU(2)\cong S^3\subset\R^4$, the functions $\Phi^j_{mn}$ of fixed spin $j$ span the spherical harmonics of degree $2j$, which are the restrictions to $S^3$ of homogeneous harmonic polynomials on $\R^4$ (Section~\ref{sec:pw}). Since a quantum circuit acts on a finite-dimensional space, we restrict to degrees at most $D$, which we call the degree cutoff; the resulting space has dimension $\Theta(D^3)$. The quantum Fourier transform over $SU(2)$ with degree cutoff $D$ is the isometry
\begin{equation*}
\mathcal F_D:\ \sum_{2j\le D}\ \sum_{m,n=-j}^{j}c^j_{mn}\,\Phi^j_{mn}\ \longmapsto\ \sum_{2j\le D}\ \sum_{m,n=-j}^{j}c^j_{mn}\,|2j,2m,2n\rangle
\end{equation*}
from these functions to three registers of $O(\log(D+1))$ qubits (Definition~\ref{def:qft}).

A circuit for $\mathcal F_D$ with a gate count polylogarithmic in $D$ extends efficient quantum Fourier transforms to a continuous nonabelian group. The transform $\mathcal F_D$ is closely related to the Jacobi transform with integer parameters, in both directions: the classical algorithms reduce the Fourier transform over $SU(2)$ to Jacobi transforms, as described below, and a circuit for $\mathcal F_D$ gives a quantum Jacobi transform. The quantum Jacobi transform was introduced in~\cite{PSHC26} as one of the quantum orthogonal polynomial transforms. For parameters $\alpha,\beta$, it maps a label $|l\rangle$ to the state that encodes the normalized Jacobi function of degree $l$, which is the Jacobi polynomial $P_l^{(\alpha,\beta)}$ multiplied by the square root of its weight, and its inverse computes the coefficients of a function in these functions. To see the connection, write $S^3$ in coordinates given by three angles. For fixed $m$ and $n$, every $\Phi^j_{mn}$ with $j\ge\max(|m|,|n|)$ has the same phase dependence on two angles. The remaining factor is a function of the third angle $\theta$: a Jacobi polynomial in $\cos2\theta$ multiplied by powers of $\sin\theta$ and $\cos\theta$. Its parameters are nonnegative integers determined by $m$ and $n$ (Lemma~\ref{lem:jacobi}). We therefore obtain the Jacobi transform by restricting $\mathcal F_D$ to these indices.

Jacobi and Hahn transforms complement the known quantum transforms for orthogonal polynomials with polylogarithmic gate counts. Jain et al. gave a quantum Hermite transform with a polylogarithmic gate count~\cite{JIS25}. Such circuits are also known for the Krawtchouk polynomials~\cite{GK26,PSHC26}, the Charlier polynomials with a fixed parameter, and the Meixner polynomials with integer $\beta$~\cite{PSHC26}. For the Laguerre polynomials, the same work covers integer order on Cartesian grids and any fixed order on logarithmic grids. Jacobi and Hahn transforms with polylogarithmic gate counts were left open~\cite[Sections~1 and~4.2]{PSHC26}. Solving these problems for integer parameters adds two more families of the Askey scheme to the list of quantum polynomial transforms with polylogarithmic gate counts, but it does not cover the Racah or Wilson polynomials. 

The Hahn transform also connects orthogonal polynomials with spin coupling. For spins $j_1$ and $j_2$, the Clebsch--Gordan transform changes the product basis to a basis labeled by the total spin. Its coefficients are values of Hahn polynomials~\cite{Vil68,KLS10}. A Hahn transform with parameters held in registers and a polylogarithmic gate count therefore couples two large spins at the same asymptotic cost. This coupling is a subroutine of the qubit Schur transform, which changes the computational basis of $n$ qubits to a basis adapted to the total spin~\cite{BCH06}. Coupling large blocks of qubits in parallel requires efficient Clebsch--Gordan transforms of large spins. A polylogarithmic implementation of $\mathcal F_D$ provides these polynomial and spin transforms through the reductions in Section~\ref{sec:transforms}.

We study the following question.

\begin{question}\label{q:main}
Is there a quantum Fourier transform over $SU(2)$ whose gate count is polylogarithmic in the degree cutoff and in the inverse error?
\end{question}

The difficulty is to compute the degree $2j$ coherently. The other two labels, $2m$ and $2n$, are Fourier frequencies: left and right multiplication by $\operatorname{diag}(e^{i\phi},e^{-i\phi})$ multiply $\Phi^j_{mn}$ by $e^{2im\phi}$ and $e^{2in\phi}$, respectively. In suitable angular coordinates these actions translate two angles, so two circle quantum Fourier transforms compute the frequencies. The degree, in contrast, is not determined by the frequencies; it determines the eigenvalue $-2j(2j+2)$ of the Laplacian $\Delta_{S^3}$. Once a circuit for $\mathcal F_D$ is available, the degree can be computed coherently by applying $\mathcal F_D$, copying the register that holds $2j$, and applying $\mathcal F_D^{-1}$. This sends each component $f_\ell$ of degree $\ell$ to $f_\ell\otimes|\ell\rangle$, which separates harmonics of different degrees without measuring the state.

Separation of variables leaves the degree computation unresolved. Classical fast Fourier transforms on the rotation group first apply Fourier transforms in two angles~\cite{KR08,PPV09,KV12,DU26}. For fixed $m$ and $n$, they then expand the remaining function of $\theta$ in the Wigner $d$-functions $d^j_{mn}(\theta)$, $j\ge\max(|m|,|n|)$, which are the factors of $D^j_{mn}$ that depend on $\theta$, and they convert between values and coefficients in this expansion with three-term Jacobi recurrences. A quantum version of this step requires a unitary Jacobi transform.

In 2007, Low proposed adapting these classical algorithms to construct an efficient quantum Fourier transform over $SU(2)$ for bandlimited functions~\cite{Low07}. He identified three requirements: accurate sampling, a unitary implementation of the classical algorithms, and efficient computation of the coefficients. The coefficient computation plays the role of the controlled phases in the abelian quantum Fourier transform. In the separated coordinates, it requires the Jacobi transform to compute the degree $l$ of a function of one variable. Thus the same degree problem remains in one dimension.

Phase estimation with standard Hamiltonian simulation algorithms also has a cost polynomial in $D$. Since the eigenvalues of $\Delta_{S^3}$ are integers, phase estimation distinguishes them with $e^{-it\Delta_{S^3}}$ for times $t$ of order one. On the functions of degree at most $D$, however, the Laplacian has norm $D(D+2)$, and the costs of standard simulation algorithms grow linearly with the product of this norm and the evolution time. These methods therefore do not give a polylogarithmic gate count for degree readout.

Oscillator occupation numbers can be computed without a degree recurrence. A number state is an oscillator eigenstate labeled by the numbers of quanta in its modes. The quantum Hermite transform maps these labels, stored in binary, to Hermite functions sampled on a grid with a polylogarithmic gate count~\cite{JIS25}. Its inverse therefore reads the occupations of several oscillators, one coordinate at a time. The polynomial transforms of~\cite{PSHC26} use this property: mode mixing, displacement, squeezing, and planar polar coordinates relate number states through Krawtchouk, Charlier, Meixner, and Laguerre polynomials.

A direct transfer from $S^3$ to a four-dimensional oscillator still requires the unknown degree. If $h$ is a homogeneous harmonic polynomial of degree $\ell$ on $\R^4$, then $h(X)e^{-|X|^2}$ is an oscillator eigenstate with $\ell$ quanta, and in polar coordinates $X=r\omega$ it equals $r^\ell e^{-r^2}h(\omega)$, whose radial factor depends on $\ell$. The other oscillator eigenstates with the same angular factor have radial factors $r^\ell e^{-r^2}L^{(\ell+1)}_q(2r^2)$, $q\ge0$ (Lemma~\ref{lem:ladder}), and each of them is a nonzero multiple of $r^\ell$ near the origin. Hence a fixed radial function $\rho$ can make the map $f\mapsto\rho(|X|)\,f(X/|X|)$ send harmonics to oscillator eigenstates for at most one degree, and preparing the radial factor does not avoid the degree computation.

The Laguerre--Jacobi construction of~\cite{PSHC26} has the same radial dependence. In that construction, Hahn polynomials relate a product of two Laguerre functions to the product of a radial Laguerre function and an angular Jacobi function. Since the order of the radial function depends on the Jacobi degree, the degree must be computed before the radial factor can be removed. This is the obstacle identified for the Jacobi transform in~\cite{PSHC26}, and the Hahn transform, which~\cite{PSHC26} leaves open, and the Clebsch--Gordan construction built on it meet the same obstacle. All these constructions therefore require coherent degree readout, which a circuit for $\mathcal F_D$ supplies.

Question~\ref{q:main} is not answered by existing classical algorithms, which handle the $\Theta(D^3)$ coefficients as a list. Kostelec and Rockmore~\cite{KR08} and Potts, Prestin, and Vollrath~\cite{PPV09} gave fast Fourier transforms on $SO(3)$, and Keiner and Vollrath later gave one with a cost quasi-linear in the number of coefficients and evaluation points~\cite{KV12}. Their algorithm applies to the functions on $SU(2)$ with integer spins: given the coefficients, it evaluates such a function at $Q$ points with $O(D^3\log D\log(1/\eps)+Q\log^3(1/\eps))$ operations for error $\eps$. Delgado and Uma\~na give a fast Fourier transform on $SU(2)$ with $O(D^4)$ operations~\cite[Theorem~6.3]{DU26}. All these costs grow polynomially with $D$.

Existing quantum circuits address a different task or couple only one spin $\frac12$ at a time. Zalka~\cite{Zal04} and Iyer et al.~\cite{IJJS26} gave circuits that apply a group element in a high-dimensional representation of $SU(2)$ or $SU(n)$. They take a group element and a vector in the representation space as input, rather than a function on the group. They therefore apply a representation instead of computing Fourier coefficients. Bacon, Chuang, and Harrow implement the qubit Schur transform by a sequence of $n$ Clebsch--Gordan transforms~\cite{BCH06}. Each couples a spin with a spin $\frac12$, so their construction does not give the required polylogarithmic circuit for two large spins.

\subsection{Our results}\label{sec:results}
We answer Question~\ref{q:main} positively. A circuit with $\operatorname{poly}(\log(D+1),\log(1/\eps))$ gates implements the quantum Fourier transform over $SU(2)$ with degree cutoff $D$ and error $\eps$. From the same construction we obtain Jacobi and Hahn transforms with integer parameters and a Clebsch--Gordan transform of two large spins, with the same gate-count dependence. We also obtain a qubit Schur transform with polylogarithmic depth.

\paragraph{Input and output model.} We encode a function $f$ on $S^3$ by its samples on a grid fixed in advance: the amplitudes are the samples multiplied by the square roots of quadrature weights \eqref{eq:fgrid}, followed by a fixed invertible correction that makes the encoding an isometry on the functions of degree at most $D$ (Lemma~\ref{lem:polar}). The output registers hold $2j,2m,2n$ in binary. We measure the error of a circuit in operator norm on this input space: a circuit has error $\eps$ if every normalized input produces a state within distance $\eps$ of the exact output, with the workspace returned to zero \eqref{eq:implements}. Functions of other variables, such as the Jacobi variable (Section~\ref{sec:finitetransforms}) and the recursive coordinates of $S^r$ (Section~\ref{sec:spheres}), use the same encoding on grids in those variables.

Gate counts are for Clifford and $T$ gates and exclude input-state preparation. The grids and rotation angles depend only on $D$ and $\eps$ and are computed classically in advance.

\begin{theorem}[Quantum Fourier transform over $SU(2)$; informal version of Theorem~\ref{thm:su2}]\label{thm:informal-su2}
Let $0<\eps<1/2$ and $D\ge0$. A circuit with $\operatorname{poly}(\log(D+1),\log(1/\eps))$ Clifford and $T$ gates implements, with error $\eps$, the map that sends the state that encodes $f=\sum_{j\le D/2}\sum_{m,n}c^j_{mn}\Phi^j_{mn}$ to $\sum_{j,m,n}c^j_{mn}|2j,2m,2n\rangle$.
\end{theorem}

\begin{figure}[t]
\centering
\begin{tikzpicture}[box/.style={draw,rounded corners,align=center,text width=3.7cm,minimum height=2.2cm,font=\small},arr/.style={-Stealth,thick},lab/.style={font=\footnotesize,align=center}]
\node[box] (s3) {Functions on $SU(2)\cong S^3$\\[3pt] degree $\ell=2j$\\[3pt] $-\Delta_{S^3}=\ell(\ell+2)$};
\node[box,right=1.7cm of s3] (h) {Rescaled hydrogen, energy fixed at $-\frac12$\\[3pt] charge $Z=\ell+1$\\[3pt] decay like $e^{-|z|}$};
\node[box,right=1.7cm of h] (osc) {Four oscillators\\[3pt] eigenvalue $\ell+1$ of $K$\\[3pt] $2\ell$ quanta};
\node[box,below=1.1cm of osc,minimum height=1.1cm] (reg) {$|2j,2m,2n\rangle$};
\node[box,below=1.1cm of s3,minimum height=1.1cm] (phi) {$\Phi^j_{mn}$};
\draw[arr] (s3) -- node[lab,above]{inverse\\Fock map $T$} (h);
\draw[arr] (h) -- node[lab,above]{KS lift $P$} (osc);
\draw[arr] (osc) -- node[lab,right]{Hermite transforms,\\arithmetic} (reg);
\draw[arr,dashed] (phi) -- node[lab,above]{$\sqrt{2j+1}\,PT\,\Phi^j_{mn}=\Phi_{(j+m,\,j-m,\,j+n,\,j-n)}$} (reg);
\end{tikzpicture}
\caption{The construction of the quantum Fourier transform over $SU(2)$. The maps $T$ and $P$ do not depend on the degree $\ell$. To apply the inverse Fock map $T$, multiply by a fixed weight in stereographic coordinates and apply the inverse Fourier transform. To apply the KS lift $P$, compose with a quadratic map from $\R^4$ to $\R^3$. For a bound state of the hydrogen atom with principal quantum number $\ell+1$, the energy is $-\frac1{2(\ell+1)^2}$. We rescale lengths by $\ell+1$ to obtain the rescaled hydrogen states of the middle box, with energy $-\frac12$ and charge $\ell+1$. After the KS lift, the wavefunction is an eigenfunction of $K=-\frac18\Delta_{\R^4}+\frac12|X|^2$ with eigenvalue equal to this charge. Each normalized Wigner $D$-function maps to a multiple of one number state, whose occupations determine the Fourier labels (Theorem~\ref{thm:wigner}). The factor $K^{1/2}$ in $B=K^{1/2}PT$ multiplies this image by $\sqrt{2j+1}$, correcting its norm (Proposition~\ref{prop:B}).}
\label{fig:chain}
\end{figure}
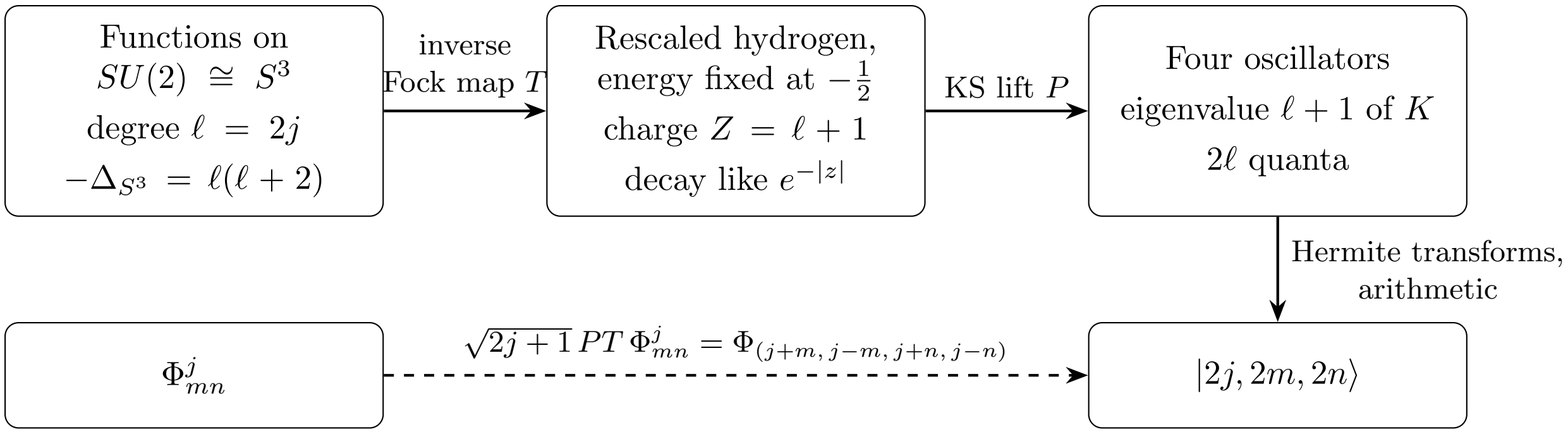

No quantum algorithm for this task with a gate count polylogarithmic in $D$ was known, and the classical algorithms discussed in Section~\ref{sec:motivation} represent the $\Theta(D^3)$ coefficients explicitly as a list. Our circuit maps the input function to a state of four harmonic oscillators (Figure~\ref{fig:chain}). With the normalization described below, the composition of the Fock and Kustaanheimo--Stiefel maps sends each harmonic of degree $\ell$ to a state with $2\ell$ quanta, and quantum Hermite transforms then read the occupations, from which the circuit computes $2j,2m,2n$. Copying the register that holds $2j$ and reversing the circuit gives a coherent measurement of the degree (Corollary~\ref{cor:degree}). The construction is explained in Section~\ref{sec:overview}.

The other results are quantum orthogonal polynomial transforms in the sense of~\cite{PSHC26}. For an orthonormal family $\psi_l$, its transform maps $|l\rangle$ to the state encoding $\psi_l$; the inverse computes the coefficients. For Jacobi polynomials, $\psi_l$ is the Jacobi function $\chi_l^{(\alpha,\beta)}(t)$, the product of $P_l^{(\alpha,\beta)}(1-2t)$ and $t^{\alpha/2}(1-t)^{\beta/2}$, normalized in $L^2([0,1],dt)$. With $t=\sin^2\theta$, a unitary change of variable maps these functions to the Jacobi functions of~\cite{PSHC26} in the variable $\theta$ (Section~\ref{sec:jacobi}). For Hahn polynomials, $Q_l(x;\alpha,\beta,N)$ is orthogonal on $\{0,\dots,N\}$ with weight $\binom{\alpha+x}{x}\binom{\beta+N-x}{N-x}$. Multiplying by the square root of this weight and normalizing gives $\psi_l$.

The next theorem collects these transforms, and Table~\ref{tab:results} compares them with earlier results. Here $D$ bounds the degrees and parameters on which the circuits act, and all labels and parameters are stored in binary registers.

\begin{theorem}[Other transforms; informal versions of Theorems~\ref{thm:jacobi}, \ref{thm:hahn}, \ref{thm:cg}, \ref{thm:schur}, and~\ref{thm:spheres}]\label{thm:informal-other}
Let $0<\eps<1/2$ and $D\ge0$. Circuits with $\operatorname{poly}(\log(D+1),\log(1/\eps))$ gates implement, with error $\eps$,
\begin{enumerate}[(a)]
\item the Jacobi transform with integer parameters $\alpha,\beta\ge0$ held in registers, on the Jacobi functions of degree $l$ with $2l+\alpha+\beta\le D$;
\item the Hahn transform with integer parameters $\alpha,\beta,N\ge0$ held in registers, with $\alpha+\beta+N\le D$;
\item the Clebsch--Gordan transform of two spins $j_1,j_2$ held in registers, with $2j_1+2j_2\le D$.
\end{enumerate}
Moreover, for $n\ge1$, a circuit with $n\operatorname{poly}(\log(n+1),\log(1/\eps))$ gates and depth $\operatorname{poly}(\log(n+1),\log(1/\eps))$ implements the qubit Schur transform on $n$ qubits with error $\eps$. For $r\ge1$, a circuit with $r\operatorname{poly}(\log(D+r+1),\log(1/\eps))$ gates implements the spherical harmonic transform on $S^r$, on the functions of degree at most $D$, with error $\eps$.
\end{theorem}

The circuit in part (a) uses $\alpha$ and $\beta$ only as register controls, so they may be in superposition. This is required for the spherical harmonic transform on $S^r$, where each Jacobi transform uses parameters computed from earlier degree labels.

The Jacobi transform also diagonalizes the trigonometric P\"oschl--Teller Hamiltonian $H_{\alpha,\beta}=-\frac{d^2}{d\theta^2}+\frac{\alpha^2-1/4}{\sin^2\theta}+\frac{\beta^2-1/4}{\cos^2\theta}$ on $(0,\frac\pi2)$. Its eigenvalues are $(2l+\alpha+\beta+1)^2$. To implement the evolution, apply the Jacobi transform, a phase computed from the labels, and the inverse transform. For integer parameters and the degree range of part (a), the gate count is independent of the evolution time (Section~\ref{sec:jacobi}). The restriction to integer parameters in parts (a) and (b) is discussed in Section~\ref{sec:discussion}.

The circuit construction also requires nonlinear changes of coordinates on sampled functions. A diffeomorphism $g$ between open subsets of $\R^d$ acts by the unitary $U_gf=|\det Dg\circ g^{-1}|^{-1/2}\,f\circ g^{-1}$. We prove that the resampling method of Kitaev and Webb~\cite{KW08} implements this unitary with a gate count polylogarithmic in the derivative bounds and inverse error.

\begin{theorem}[Resampling theorem; informal version of Theorem~\ref{thm:resampling}]\label{thm:informal-resampling}
Let $d\ge1$ be fixed, let $0<\delta<1/2$, and let $g$ be a $C^2$ diffeomorphism between open subsets of $\R^d$. Let $V$ be a finite-dimensional space of $C^1$ functions, and let $G\ge2$ bound the first two derivatives of $g$, the inverse Lipschitz constant of $g$, the volumes of the target domain and of the grid boxes, the values and gradients of the functions in $V$ relative to their norms, and the inverse distances from their supports to the boundary of the source domain and from the images of the supports to the boundary of the target domain (Definition~\ref{def:instance}). On grids whose spacing is polynomially small in $\delta/G$, a circuit with $O(\log(G/\delta))$ qubits per coordinate, $\operatorname{poly}(\log G,\log(1/\delta))$ gates, and a constant number of evaluations of $g$, $g^{-1}$, and $Dg$ implements $U_g$ on the sampled functions of $V$ with error $\delta$.
\end{theorem}

\begin{table}[ht]
\centering
\small
\setlength{\tabcolsep}{4pt}
\begin{tabular}{llllc}
\toprule
Transform & Size & Previous gate count & This work & Section \\
\midrule
Fourier over $SU(2)$ & degree $\le D$ & -- & \textcolor{blue}{$\operatorname{polylog}(D,1/\eps)$} & \ref{sec:qft} \\
Jacobi, integer $\alpha,\beta$ & $2l+\alpha+\beta\le D$ & -- & \textcolor{blue}{$\operatorname{polylog}(D,1/\eps)$} & \ref{sec:jacobi} \\
Hahn, integer $\alpha,\beta$ & $\alpha+\beta+N\le D$ & $N\operatorname{polylog}(D,1/\eps)$ & \textcolor{blue}{$\operatorname{polylog}(D,1/\eps)$} & \ref{sec:hahn} \\
 & & \cite[Theorem~1.3]{PSHC26} & & \\
Clebsch--Gordan & $2j_1+2j_2\le D$ & $\min(j_1,j_2)\operatorname{polylog}(D,1/\eps)$ & $\operatorname{polylog}(D,1/\eps)$ & \ref{sec:cg} \\
 & & \cite[Section~3.2]{PSHC26} & & \\
Qubit Schur, gates & $n$ qubits & $n\operatorname{polylog}(n,1/\eps)$ & $n\operatorname{polylog}(n,1/\eps)$ & \ref{sec:schur} \\
 & & \cite{BCH06} & & \\
Qubit Schur, depth & $n$ qubits & $n\operatorname{polylog}(n,1/\eps)$ & $\operatorname{polylog}(n,1/\eps)$ & \ref{sec:schur} \\
 & & \cite{BCH06} & & \\
Spherical harmonics on $S^r$ & degree $\le D$ & -- & $r\operatorname{polylog}(D+r,1/\eps)$ & \ref{sec:spheres} \\
\bottomrule
\end{tabular}
\caption{Gate counts of quantum transforms. Here $\operatorname{polylog}(x,1/\eps)$ means $\operatorname{poly}(\log(x+1),\log(1/\eps))$. All parameters and labels are stored in binary registers. Blue table entries are new. A dash in the column of previous gate counts means that no earlier quantum circuit has a gate count polynomial in $\log(D+1)$ and $\log(1/\eps)$. The prior Hahn and Clebsch--Gordan circuits are from~\cite{PSHC26}; their gate counts grow linearly with $N$ and $\min(j_1,j_2)$, respectively. Bacon, Chuang, and Harrow implement the case $j_2=\frac12$~\cite{BCH06}. The classical comparison uses functions on $SO(3)$, or equivalently integer-spin functions on $SU(2)$. Keiner and Vollrath evaluate a function from its $\Theta(D^3)$ Fourier coefficients at $Q$ points with $O(D^3\log D\log(1/\eps)+Q\log^3(1/\eps))$ arithmetic operations for error $\eps$~\cite{KV12}. For fixed $\eps$, this is quasi-linear in $D^3+Q$; see also~\cite{KR08,PPV09,DU26}.}
\label{tab:results}
\end{table}

\subsection{Proof overview}\label{sec:overview}

We prove Theorem~\ref{thm:informal-su2} by computing the degree through oscillator occupations. The inverse Fock map and the Kustaanheimo--Stiefel (KS) lift send each normalized Wigner $D$-function to a multiple of one circular number state. We apply these maps without choosing a degree-dependent radial factor for the input harmonics, avoiding the obstruction in Section~\ref{sec:motivation}. The composition still rescales different degrees by different amounts, so it is not unitary. We correct these weights using a preserved energy norm: the circuit keeps the inverse Fock image together with its gradient. After the KS lift, a rotation controlled by the position turns these four components into states in which one oscillator occupation is increased or decreased by one. Quantum Hermite transforms read the occupations, then arithmetic undoes the shifts and controlled rotations clear the auxiliary register. The resulting circuit preserves the Fourier coefficients without requiring the degree as an input.

We use the degree label output by the Fourier transform in the other constructions. By fixing two Fourier indices, we obtain the Jacobi transform. For the Hahn transform, we first read the Jacobi degree of the angular factor of an oscillator state, then remove the radial factor using that degree. This order resolves the obstacle described in Section~\ref{sec:motivation}. The Clebsch--Gordan, Schur, and spherical harmonic transforms follow from these polynomial transforms (Theorem~\ref{thm:informal-other}). Finally, we justify the exact maps on finite grids. The nonlinear coordinate changes require more than the Fourier and Hermite circuits, so we prove a resampling theorem and bound the cutoff and sampling errors. With these bounds, the resulting circuit satisfies Theorem~\ref{thm:finitefk}.

\paragraph{From harmonics on $S^3$ to oscillator states.} Fock expressed the momentum wavefunctions of the bound states of the hydrogen atom in terms of spherical harmonics on $S^3$, using the stereographic projection to identify momentum space with the sphere minus a point~\cite{Fock35}. We use this correspondence with a fixed energy and a variable Coulomb charge. For principal quantum number $n$, the energy is $-\frac1{2n^2}$ and the wavefunction $\psi(w)$ decays like $e^{-|w|/n}$. After the rescaling $u(z)=\psi(nz)$, the function $u$ solves the Coulomb problem with charge $n$ at energy $-\frac12$, and it decays like $e^{-|z|}$ for every $n$. These rescaled functions are the Coulomb Sturmian functions, which solve the Coulomb equation at a fixed energy with a charge that depends on the degree. In these units the same stereographic map $\mathcal P:\R^3\to S^3$ serves for all degrees, whereas without the rescaling its momentum argument would depend on the unknown degree. The inverse Fock map $T$ multiplies $f\circ\mathcal P$ by a fixed weight and applies the inverse Fourier transform \eqref{eq:T}, and it sends a harmonic of degree $\ell$ to a solution of the Coulomb equation with charge $\ell+1$ at energy $-\frac12$ (Theorem~\ref{thm:fock} and \eqref{eq:rescaled}).

The KS lift turns the Coulomb equation into an oscillator equation. Kustaanheimo and Stiefel introduced the quadratic map $\KS:\R^4\to\R^3$ from an unnormalized qubit state $|\xi\rangle\langle\xi|$ to its Bloch vector~\cite{KS65}. For $X\in\R^4\cong\C^2$, it satisfies $|\KS(X)|=|X|^2$. Under the substitution $z=\KS(X)$, the operator $|z|\Delta_{\R^3}$ becomes one quarter of $\Delta_{\R^4}$ (Lemma~\ref{lem:KSlaplacian}). Multiplying the Coulomb equation by $|z|$ therefore produces an oscillator: the kinetic term becomes a Laplacian, the energy term a quadratic potential, and the Coulomb term the constant charge. With $Pu=\frac{2}{\sqrt\pi}\,u\circ\KS$, a degree-$\ell$ harmonic $f$ satisfies
\begin{equation}\label{eq:route}
\Big(-\frac12\Delta-\frac{\ell+1}{|z|}\Big)Tf=-\frac12\,Tf
\qquad\Longrightarrow\qquad
\Big(-\frac18\Delta_{\R^4}+\frac12|X|^2\Big)PTf=(\ell+1)\,PTf
\end{equation}
by Theorems~\ref{thm:fock} and~\ref{thm:ks}. Thus the Coulomb charge and the oscillator eigenvalue are both $\ell+1$, although neither map uses $\ell$. Since the oscillator $K=-\frac18\Delta_{\R^4}+\frac12|X|^2$ has eigenvalue one plus half its number of quanta, the image has $2\ell$ quanta (Figure~\ref{fig:chain}). For the constant function, $Tf$ is a multiple of $e^{-|z|}$ and $PTf$ is a multiple of $e^{-|X|^2}$. In general, every rescaled wavefunction $Tf$ is the exponential factor $e^{-|z|}$ multiplied by a polynomial factor; under the KS substitution the exponential becomes the oscillator Gaussian and the other factor becomes a polynomial in $X$, and their product is the oscillator state with $2\ell$ quanta. We therefore do not need the radial extension of Section~\ref{sec:motivation}: the input sphere represents momentum coordinates for the hydrogen atom, not a fixed oscillator radius.

\paragraph{Each Wigner $D$-function goes to a single number state.} The Fock and KS correspondences determine the oscillator eigenspace, but not the image of each basis function. Degree-$\ell$ harmonics map to states with $2\ell$ quanta that are invariant under $\xi\mapsto e^{i\phi}\xi$. We identify the image of each normalized Wigner $D$-function:
\begin{equation}\label{eq:main-intro}
\sqrt{2j+1}\;PT\,\Phi^j_{mn}=\Phi_{(j+m,\,j-m,\,j+n,\,j-n)},
\end{equation}
where $\Phi_{\mathbf k}$ is the number state of the circular modes $b_1,b_2,c_1,c_2$ with occupations $\mathbf k$ (Theorem~\ref{thm:wigner}). In Dirac notation, the right side is the number state $|j+m,\,j-m,\,j+n,\,j-n\rangle$ of these four modes, and the quantum Hermite transforms output it in binary. The occupations of the $b$ modes determine the row index $m$, and those of the $c$ modes determine the column index $n$. On each pair of modes, the number states with $2j$ quanta form a spin-$j$ representation, as in the Schwinger oscillator realization~\cite{Schw52}. For example, the four functions $\Phi^{1/2}_{mn}$ are linear in the coordinates of $S^3$. Their images have one quantum in a $b$ mode and one in a $c$ mode.

We prove the identity by computing the coefficients of $PTf$ in the number-state basis. The inverse Fourier transform expresses $Tf$ as a superposition of plane waves, and under $z=\KS(X)$ each plane wave $e^{ip\cdot z}$ becomes $e^{i\xi^\dagger(p\cdot\sigma)\xi}$, with $p\cdot\sigma=p_1\sigma_1+p_2\sigma_2+p_3\sigma_3$, which is the exponential of a quadratic form in $\xi$. The Bargmann transform is the generating function of the number-state coefficients~\cite{Bar61}, and since the exponent is quadratic, it can be evaluated as a Gaussian integral. After the weight of $T$ and the stereographic Jacobian are included, the Bargmann transform of $PTf$ is $\int_{SU(2)}f(g)\,e^{\beta^t\overline g\gamma}\,dg$, with $\beta,\gamma\in\C^2$ and $g$ corresponding to $\mathcal P(p)$. The function $e^{\beta^t\overline g\gamma}$ also generates the matrix entries of all spin representations~\cite{Bar62}, so a comparison of Taylor coefficients gives the occupations and the degree-dependent factor in \eqref{eq:main-intro} (Section~\ref{sec:wigner}).

\paragraph{Undoing the weighting by the Newton kernel.} The composite map is not yet unitary because it weights different degrees unequally. For $f=\sum_\ell f_\ell$, with $f_\ell$ of degree $\ell$,
\begin{equation*}
\|PTf\|^2=\sum_{\ell\ge0}\frac{\|f_\ell\|^2}{\ell+1}=\int_{S^3}\!\int_{S^3}\frac{\overline{f(x)}\,f(y)}{|x-y|^2}\,dx\,dy
\end{equation*}
by Propositions~\ref{prop:newton} and~\ref{prop:PT}. In this expression, $\|f_\ell\|^2$ is weighted by $1/(\ell+1)$, the corresponding eigenvalue of the Newton kernel $|x-y|^{-2}$, which arises from the momentum-space Coulomb kernel $|p-q|^{-2}$ under stereographic projection. Normalizing $PTf$ would change the relative amplitudes of degrees in a superposition. We instead implement $B=K^{1/2}PT$, which maps $\Phi^j_{mn}$ to $\Phi_{(j+m,\,j-m,\,j+n,\,j-n)}$ without changing norms (Proposition~\ref{prop:B}). The following energy identity makes this normalization possible without a prior measurement of the degree:
\begin{equation*}
\frac12\int_{\R^3}\big(|Tf|^2+|\nabla Tf|^2\big)\,dz=\|f\|^2=\langle PTf,K\,PTf\rangle
\end{equation*}
(Lemmas~\ref{lem:Tnorms} and~\ref{lem:KSenergy}). The circuit keeps $Tf$ and its three derivatives with a factor $2^{-1/2}$, so that their joint norm is $\|f\|$, and it produces the derivatives by multiplication by $ip$ in momentum space. The modes $b_i$ and $b_i^\dagger$ are first-order differential operators, so by the chain rule their action on a KS lift $u\circ\KS$ at a point $X$ is a linear combination of $u$ and $\nabla u$ at $\KS(X)$, with coefficients that are linear in $\xi$ and $\bar\xi$. The KS lift multiplies functions by $|X|$, so these coefficients can be divided by $\sqrt2|X|$, and the resulting $4\times4$ matrix $V(X)$ is unitary: after a fixed change of basis of the auxiliary register, it acts on two pairs of components by single-qubit unitaries built from the unit vector $\xi/|X|\in\C^2$ and the orthogonal unit vector $(\bar\xi_2,-\bar\xi_1)/|X|$ (Appendix~\ref{app:rotation}). Hence, after the KS lift, the rotation $V(X)$, controlled by the position, converts the four components into $2^{-1/2}b_iPTf$ and $2^{-1/2}b_i^\dagger PTf$, $i=1,2$ (Lemma~\ref{lem:V}). Their total squared norm is $\langle PTf,KPTf\rangle=\|f\|^2$, and each of them shifts one occupation by one. After the occupations are read, arithmetic undoes the shifts, and rotations controlled by the occupations return the auxiliary register to a fixed state (Algorithm~\ref{alg:fockks}). These rotations must be controlled by the occupations, because the state of the auxiliary register after the shifts are undone depends on the occupations $\mathbf k$. This is the only step that uses the degree, through the integer $k_{b,1}+k_{b,2}=2j$. This supplies the unitary coefficient computation sought in~\cite{Low07}, without a recurrence in the degree.

\paragraph{A physical explanation.} A supplementary note, included with this paper as an ancillary file, explains the composite map $PT$ without the hydrogen atom, using standard facts about coherent states and Weyl symbols of quantum optics~\cite{Per86}. By the Schwinger realization~\cite{Schw52}, $SU(2)$ acts on two optical modes by beam splitters, and every spin occurs once, so the Fourier transform of $f$ is a superposition of beam splitters weighted by $f$, and $PTf$ is the four-mode state of this operator. The four-mode state of a single beam splitter is a plane wave in the KS variable whose wave vector is the stereographic coordinate of the group element, and superposing these plane waves is the inverse Fourier transform on $\R^3$ followed by the KS lift.

\paragraph{Readout.} Occupation readout requires a final change of modes, because the quantum Hermite transform reads Cartesian occupations, whereas \eqref{eq:main-intro} uses circular modes. In each plane, the circuit first rotates the phase of one coordinate, which is diagonal in the occupation basis and can therefore be applied between two Hermite transforms, and then applies the orthogonal change $(x,y)\mapsto\big(\frac{x+y}{\sqrt2},\frac{x-y}{\sqrt2}\big)$. Together, the two operations turn circular number states into Cartesian number states without a phase. Four inverse Hermite transforms then compute $(j+m,j-m,j+n,j-n)$, and arithmetic gives $2j,2m,2n$ (Section~\ref{sec:algorithm}).

\paragraph{The other transforms.} We construct the polynomial transforms from two bases of the same oscillator space. Fix integers $\alpha,\beta,N\ge0$, and consider the states with $N$ quanta in the modes $b_1,b_2$ and angular momenta $\alpha,\beta$ in the two planes of $\R^4=\C^2$. The number states $\Phi_{\mathbf k(x)}$, $0\le x\le N$, separate in the polar coordinates of the two planes: each is a product of two radial Laguerre functions and two angular phases. The spherical basis $F_l$, $0\le l\le N$, instead separates the total radius from the sphere: its angular factor is a normalized Wigner $D$-function of spin $l+\frac{\alpha+\beta}2$, and its radial factor is a Laguerre function whose order depends on $l$. The change of basis is the normalized Hahn matrix:
\begin{equation*}
\Phi_{\mathbf k(x)}=(-1)^N\sum_{l=0}^N\mathcal Q_l(x)\,F_l
\end{equation*}
(Proposition~\ref{prop:hahn}). The identity follows by expressing the same oscillator operator in the two bases. In the number-state basis it is the Hahn difference operator in $x$; in spherical coordinates it is the Jacobi operator, up to the same additive constant. Their normalized eigenvectors therefore give the Hahn coefficients.

The Jacobi transform supplies the angular degree $l$ needed to use this expansion. By Lemma~\ref{lem:jacobi}, an angular factor with integer angular momenta $\alpha,\beta$ is a normalized Wigner $D$-function with fixed indices, up to phases in two angles. Restricting the Fourier transform to those indices computes the Jacobi degree $l=j-\frac{\alpha+\beta}2$ from $2j$. To implement the Hahn transform, load $|x\rangle$ as $\Phi_{\mathbf k(x)}$ and change to spherical coordinates. Apply the Jacobi transform to read the angular degree, then remove the radial Laguerre function with a transform controlled by that degree. This order avoids the coupling between the radial and angular variables described in Section~\ref{sec:motivation}.

We implement the Clebsch--Gordan transform with the same Hahn matrix. At fixed $m_1+m_2$, the Clebsch--Gordan coefficients are Hahn entries up to signs (Proposition~\ref{prop:cghahn}), so two large spins can be coupled with a polylogarithmic gate count. For the qubit Schur transform, the circuit couples the qubits along a balanced binary tree of depth $O(\log n)$ and then changes the coupling order in $O(\log n)$ rounds. For the spherical harmonic transform on $S^r$, it separates one circle or interval at each step and applies a Jacobi transform with parameters computed from the earlier labels. The same Hahn matrix is also the change of basis between the spherical and parabolic bound states of the hydrogen atom (Corollary~\ref{cor:sphpar}).

\paragraph{Changes of coordinates on grids.} The exact coordinate maps must be implemented on weighted samples. Fourier and Hermite transforms act on Cartesian grids, and the oscillator operations used in~\cite{PSHC26}, such as displacement, squeezing, and mode mixing, act affinely on position and momentum. The stereographic projection and the KS map, however, are nonlinear and move grid points off the grid. We therefore use the resampling method of Kitaev and Webb~\cite{KW08}. Controlled by a source point $x$, the circuit prepares a Gaussian packet of width $\sigma$ centered at $g(x)$ in the target register. For a narrow packet, $g$ can be linearized around $g^{-1}(y)$, and the joint state then approximates the transformed function at $y$ times a source packet centered at $g^{-1}(y)$. The shape of this source packet depends only on $y$, so its controlled preparation can be reversed to clear the source register, and the normalization of the source packet produces the Jacobian factor in $U_g$. We prove the error bound
\begin{equation*}
\operatorname{poly}(G)\,\big(\sigma+h\,\sigma^{-d/2-1}\big)
\end{equation*}
for mesh $h$ in dimension $d$ (Theorem~\ref{thm:resampling}). The first term comes from the linearization and the second from sampling the packets. One therefore chooses $\sigma$ small enough to control the first error and then $h$ small enough to resolve the packets; in fixed dimension both can be polynomially small in $\delta/G$, which gives error $\delta$ with $O(\log(G/\delta))$ qubits per coordinate. The circuit uses only evaluations of $g$, $g^{-1}$, and $Dg$. The number of qubits is logarithmic in $G/\delta$, but the number of grid points is polynomial.

The required bounds hold uniformly on the function spaces used by the circuit, which consist of harmonics of degree at most $D$ on $S^3$ and oscillator states with $O(D)$ quanta. Their normalized functions have values and derivatives bounded by polynomials in $D$ (Lemma~\ref{lem:dimbounds}), and the same estimates control the norm near the singular sets of the coordinate maps, so small neighborhoods of these sets can be removed with little error. On the retained regions, $G$ is polynomial in $D/\eps$, and the errors of the steps add to the claimed total (Lemma~\ref{lem:standard} and Theorem~\ref{thm:finitefk}). The finite circuit therefore meets the requirement of accurate sampling in the proposal of~\cite{Low07}.

\subsection{Related work}\label{sec:related}
The present paper continues the study of quantum orthogonal polynomial transforms in~\cite{PSHC26} and uses its definitions and notation, except that our Jacobi variable is $t=\sin^2\theta$ (Section~\ref{sec:jacobi}). Jacobi and Hahn transforms with polylogarithmic gate counts were left open in~\cite{PSHC26}, and we construct these transforms for integer parameters in Theorems~\ref{thm:jacobi} and~\ref{thm:hahn}.

Sethi and Bao give, in concurrent work, a quantum Hahn transform for parameters $\alpha,\beta>-\frac12$ in a fixed bounded set~\cite{SB26}. They start from $\alpha=\beta=\frac12$, where the transform follows from the quantum Krawtchouk transform of Guan and Katiyar~\cite{GK26}, and reach other parameters by simulating the evolution under the generator $i(\partial_\theta H)H^T$ of the transform matrix $H$, which has a block encoding with normalization $O(\log N)$. Their gate count is polylogarithmic in $N$ and $1/\eps$ for parameters fixed in advance, and the cost of the simulation grows with $|\alpha-\frac12|+|\beta-\frac12|$. Our Hahn transform reads the label of the Hahn polynomial instead of simulating a change of parameters, so its gate count is $\operatorname{poly}(\log(D+1),\log(1/\eps))$ for all integer parameters with $\alpha+\beta+N\le D$, and the parameters may be held in registers in superposition. The Clebsch--Gordan transform of two spins uses both properties, because its Hahn parameters grow with the spins and are computed from the registers that hold them (Section~\ref{sec:cg}).

Our finite circuits use earlier tools for wavefunctions on grids. The quantum Hermite transform converts between occupation labels and sampled Hermite functions~\cite{JIS25}, and Kitaev and Webb prepared Gaussian wavefunctions on grids and used them for resampling~\cite{KW08}. The error bound needed for nonlinear changes of coordinates is proved in Theorem~\ref{thm:resampling}.

The geometric correspondences are classical. Fock expressed the momentum wavefunctions of the bound states of the hydrogen atom using harmonics on $S^3$~\cite{Fock35}, and Bander and Itzykson later described this correspondence in terms of the symmetry group of the hydrogen atom~\cite{BI66}. Kustaanheimo and Stiefel introduced their map to regularize Kepler motion~\cite{KS65}. We use these correspondences to construct normalized unitary circuits with stated error bounds.

The polynomial interpretation of spin coupling is also classical: Clebsch--Gordan and Racah coefficients are values of Hahn and Racah polynomials~\cite{Vil68,KLS10}. Related Wilson transforms and Racah algebras were studied by Groenevelt~\cite{Gro06} and by Genest, Vinet, and Zhedanov~\cite{GVZ13}.

Bacon, Chuang, and Harrow gave Schur-transform circuits based on sequential spin-$\frac12$ couplings, with a gate count linear in the number of qubits up to polylogarithmic factors~\cite{BCH06}. Visnevskyi et al.\ proposed a balanced coupling tree to reduce the depth~\cite{VOBG24}, and coupling-tree bases and the changes between them also appear in work of Jordan~\cite{Jor10} and of Wills and Strelchuk~\cite{WS23}. Our Clebsch--Gordan circuit couples two large spins at polylogarithmic cost (Theorem~\ref{thm:cg}), so the balanced tree can be implemented with polylogarithmic depth (Theorem~\ref{thm:schur}).

\subsection{Organization}\label{sec:organization}
We begin with the Peter--Weyl theorem, the definition of the Fourier transform over $SU(2)$, and circular oscillator modes in Section~\ref{sec:prelim}. In Section~\ref{sec:hydrogen}, we combine the Fock and KS correspondences with their norm identities and identify the image of each normalized Wigner $D$-function (Theorem~\ref{thm:wigner}). We then construct the normalized map $B$ in Algorithm~\ref{alg:fockks} and prove its continuum guarantee in Section~\ref{sec:algorithm}. In Section~\ref{sec:finite} we give its finite implementation and state the resampling theorem, which is proved in Appendix~\ref{app:resampling}. In Section~\ref{sec:su2}, we give the Fourier circuit and identify the parabolic bound states of the hydrogen atom that correspond to the Wigner $D$-functions. The other transforms are derived in Section~\ref{sec:transforms}, followed by their limitations in Section~\ref{sec:discussion}. The appendices give the gates of Algorithm~\ref{alg:fockks}, the proof of the resampling theorem, and the uniform finite-register estimates.

\section{Preliminaries}\label{sec:prelim}
This section sets up the two ends of the main identity: the input space of the quantum Fourier transform over $SU(2)$ and its output basis. Section~\ref{sec:pw} identifies $SU(2)$ with $S^3$, computes the dimension of the spaces of spherical harmonics on $S^3$, proves the Peter--Weyl theorem in the form that the Wigner $D$-functions of spin $j$ span the spherical harmonics of degree $2j$, and defines the transform $\mathcal F_D$ with degree cutoff $D$ (Definition~\ref{def:qft}). Section~\ref{sec:modes} defines the circular modes of the four-dimensional oscillator and their number states, which form the output basis of the algorithm, and proves a ladder lemma that gives the number states in polar coordinates. The tools of the individual constructions are introduced where they are used: the Newton kernel and the stereographic projection in Section~\ref{sec:newton}, and the sampled states and the resampling theorem in Section~\ref{sec:finite}.

\subsection{The Peter--Weyl theorem and the quantum Fourier transform over $SU(2)$}\label{sec:pw}
This subsection identifies $SU(2)$ with $S^3$, proves that the normalized Wigner $D$-functions of spin $j$ form an orthonormal basis of the spherical harmonics of degree $2j$ (Lemma~\ref{lem:pw} and Corollary~\ref{cor:pw}), and defines the quantum Fourier transform over $SU(2)$ with degree cutoff $D$ (Definition~\ref{def:qft}).

\paragraph{The group $SU(2)$ as the sphere $S^3$.} For $x=(x_0,x_1,x_2,x_3)\in\C^4$ let
\begin{equation}\label{eq:Q}
Q(x)=\begin{pmatrix}x_0-ix_3&x_2-ix_1\\-x_2-ix_1&x_0+ix_3\end{pmatrix}.
\end{equation}
The map $Q$ is complex linear with $\det Q(x)=x_0^2+x_1^2+x_2^2+x_3^2$, and for real $x$ the matrix $Q(x)$ has the form $\left(\begin{smallmatrix}a&b\\-\bar b&\bar a\end{smallmatrix}\right)$ with $|a|^2+|b|^2=|x|^2$. Since every element of $SU(2)$ has this form with $|a|^2+|b|^2=1$, the map $Q$ sends $S^3$ bijectively onto $SU(2)$, and we use it to identify functions on $SU(2)$ with functions on $S^3$. For $g,h\in SU(2)$, the map $x\mapsto Q^{-1}(g\,Q(x)\,h^{-1})$ is a real linear map of $\R^4$ that preserves $\det Q(x)=|x|^2$, so it is orthogonal and preserves the normalized measure $dx$. Hence the image of $dx$ under $Q$ is a probability measure on $SU(2)$ that is invariant under left and right translations, namely the Haar measure $dg$, and $\int_{SU(2)}F(g)\,dg=\int_{S^3}F(Q(x))\,dx$ for every integrable $F$.

\paragraph{Spherical harmonics on $S^3$.} For $\ell\ge0$, let $\mathbb P_\ell$ be the space of homogeneous polynomials of degree $\ell$ on $\R^4$ with complex coefficients, and let $\mathbb H_\ell\subset\mathbb P_\ell$ be the subspace of harmonic polynomials. The space $\mathcal H_\ell$ of spherical harmonics of degree $\ell$ consists of the restrictions of the polynomials in $\mathbb H_\ell$ to $S^3$. A homogeneous polynomial is determined by its values on $S^3$, so $\dim\mathcal H_\ell=\dim\mathbb H_\ell$. For $p,q\in\mathbb P_\ell$, let $\langle p,q\rangle_{\mathbb P}=\bar p(\partial)q$, where $\bar p(\partial)$ is the differential operator obtained from $p$ by conjugating its coefficients and replacing each $x_a$ by $\partial_a$. The monomials are orthogonal for this inner product, with $\langle x^a,x^a\rangle_{\mathbb P}=a!$ for every multi-index $a$. Since $\langle|x|^2r,q\rangle_{\mathbb P}=\langle r,\Delta q\rangle_{\mathbb P}$ for $r\in\mathbb P_{\ell-2}$, the space $\mathbb H_\ell$ is the orthogonal complement of $|x|^2\,\mathbb P_{\ell-2}$ in $\mathbb P_\ell$. Multiplication by $|x|^2$ is injective, so
\begin{equation*}
\dim\mathcal H_\ell=\dim\mathbb P_\ell-\dim\mathbb P_{\ell-2}=\binom{\ell+3}{3}-\binom{\ell+1}{3}=(\ell+1)^2 .
\end{equation*}
Applying the decomposition $\mathbb P_\ell=\mathbb H_\ell\oplus|x|^2\,\mathbb P_{\ell-2}$ repeatedly, and using $|x|^2=1$ on $S^3$, shows that the restriction of every polynomial to $S^3$ is a finite sum of spherical harmonics. The spaces $\mathcal H_\ell$ are eigenspaces of $\Delta_{S^3}$ with the distinct eigenvalues $-\ell(\ell+2)$, so they are orthogonal, and polynomials are dense in $L^2(S^3)$ by the Stone--Weierstrass theorem. Hence $L^2(S^3)$ is the orthogonal direct sum of the spaces $\mathcal H_\ell$, $\ell\ge0$.

\paragraph{Spin representations and Wigner $D$-functions.} Let $j\in\{0,\frac12,1,\frac32,\dots\}$, and let $\mathcal P_j$ be the space of homogeneous polynomials of degree $2j$ in $w=(w_1,w_2)\in\C^2$. We give $\mathcal P_j$ the inner product in which the monomials are orthogonal and $\|w_1^aw_2^b\|^2=a!\,b!$. This is the inner product of the Bargmann space restricted to $\mathcal P_j$, and it is invariant under $p(w)\mapsto p(Uw)$ for every unitary $U$~\cite{Bar61}. The vectors
\begin{equation*}
e^j_m(w)=\frac{w_1^{j+m}w_2^{j-m}}{\sqrt{(j+m)!\,(j-m)!}},\qquad m=-j,-j+1,\dots,j,
\end{equation*}
form an orthonormal basis of $\mathcal P_j$, so $\dim\mathcal P_j=2j+1$. For a complex $2\times2$ matrix $G$, define the operator $\pi_j(G)$ on $\mathcal P_j$ by $(\pi_j(G)p)(w)=p(G^tw)$. Then $\pi_j(GH)=\pi_j(G)\pi_j(H)$, and the restriction of $\pi_j$ to $SU(2)$ is the irreducible unitary representation of $SU(2)$ of dimension $2j+1$~\cite{Vil68}. The Wigner $D$-functions are the matrix entries $D^j_{mn}(G)=\langle e^j_m,\pi_j(G)e^j_n\rangle$. Equivalently,
\begin{equation}\label{eq:Ddef}
\frac{(G^tw)_1^{\,j+n}\,(G^tw)_2^{\,j-n}}{\sqrt{(j+n)!\,(j-n)!}}=\sum_{m=-j}^jD^j_{mn}(G)\,e^j_m(w)\qquad\text{for all }w\in\C^2 .
\end{equation}
Each $D^j_{mn}$ is a homogeneous polynomial of degree $2j$ in the four entries of $G$, with real coefficients, because both $e^j_m$ and the left side of \eqref{eq:Ddef} have real coefficients. For $G\in SU(2)$, the matrix $(D^j_{mn}(G))_{m,n}$ is the Wigner $D$-matrix of $G$ in the spin-$j$ representation, with phases fixed by the basis $e^j_m$.

The next lemma shows that, under the identification $Q$, the Wigner $D$-functions of spin $j$ span the spherical harmonics of degree $2j$ on $S^3$. Since $2j$ ranges over all nonnegative integers, every space $\mathcal H_\ell$ arises in this way.

\begin{lemma}\label{lem:pw}
For all $j$ and $-j\le m,n\le j$, the function $x\mapsto D^j_{mn}(Q(x))$ is a harmonic polynomial on $\R^4$, homogeneous of degree $2j$. The normalized Wigner $D$-functions
\begin{equation}\label{eq:Phij}
\Phi^j_{mn}(x)=\sqrt{2j+1}\,D^j_{mn}(Q(x)),\qquad -j\le m,n\le j,
\end{equation}
restricted to $S^3$, form an orthonormal basis of $\mathcal H_{2j}$.
\end{lemma}

\begin{proof}
\emph{Proof of harmonicity.} Write $\partial_{ik}$ for the derivative of a polynomial in the entries $G_{11},G_{12},G_{21},G_{22}$ of $G$ with respect to $G_{ik}$. On polynomials in the entries of $Q(x)$, \eqref{eq:Q} gives $\partial_{x_0}=\partial_{11}+\partial_{22}$, $\partial_{x_3}=-i\partial_{11}+i\partial_{22}$, $\partial_{x_2}=\partial_{12}-\partial_{21}$, and $\partial_{x_1}=-i\partial_{12}-i\partial_{21}$. Hence
\begin{equation*}
\Delta_{\R^4}=4\,(\partial_{11}\partial_{22}-\partial_{12}\partial_{21}).
\end{equation*}
Put $A=(G^tw)_1=G_{11}w_1+G_{21}w_2$ and $C=(G^tw)_2=G_{12}w_1+G_{22}w_2$. For integers $p,q\ge0$,
\begin{equation*}
\partial_{11}\partial_{22}\big(A^pC^q\big)=pq\,A^{p-1}C^{q-1}w_1w_2=\partial_{12}\partial_{21}\big(A^pC^q\big).
\end{equation*}
With $p=j+n$ and $q=j-n$, the left side of \eqref{eq:Ddef} is therefore annihilated by $\partial_{11}\partial_{22}-\partial_{12}\partial_{21}$ for every $w$, and so is each coefficient $D^j_{mn}$. Homogeneity of degree $2j$ follows from \eqref{eq:Ddef}.

\emph{Proof that the functions form an orthonormal basis.} The Schur orthogonality relations for the irreducible unitary representations $\pi_j$ state that $\int_{SU(2)}D^j_{mn}(g)\,\overline{D^{j'}_{m'n'}(g)}\,dg=\delta_{jj'}\delta_{mm'}\delta_{nn'}/(2j+1)$~\cite{Vil68}. Since $\int_{SU(2)}F\,dg=\int_{S^3}F\circ Q\,dx$, the functions $\Phi^j_{mn}$ are orthonormal in $L^2(S^3)$. By the first part, they lie in $\mathcal H_{2j}$, which has dimension $(2j+1)^2$ by the dimension count above. Hence the $(2j+1)^2$ functions $\Phi^j_{mn}$ form a basis of $\mathcal H_{2j}$.
\end{proof}

Since $L^2(S^3)$ is the orthogonal direct sum of the spaces $\mathcal H_\ell$ and every $\ell$ equals $2j$ for exactly one $j$, Lemma~\ref{lem:pw} gives the Peter--Weyl theorem for $SU(2)$~\cite{PW27}, together with the action of the operator $A=(-\Delta_{S^3}+1)^{1/2}$, which is used in the Fock construction (Section~\ref{sec:newton}).

\begin{corollary}[Peter--Weyl theorem for $SU(2)$]\label{cor:pw}
The functions $\sqrt{2j+1}\,D^j_{mn}$, for $j\in\{0,\frac12,1,\dots\}$ and $-j\le m,n\le j$, form an orthonormal basis of $L^2(SU(2),dg)$. Under the identification $Q$, the span of the functions $D^j_{mn}$ for fixed $j$ is $\mathcal H_{2j}$, on which $A=\sqrt{-\Delta_{S^3}+1}$ acts by multiplication by $2j+1$.
\end{corollary}

\paragraph{The quantum Fourier transform over $SU(2)$.} For $f\in L^2(SU(2),dg)$ and each $j$, the Fourier coefficient of $f$ is the matrix $\hat f(j)=\int_{SU(2)}f(g)\,\pi_j(g)^\dagger\,dg$ of size $2j+1$. Since $D^j_{mn}(g)=\pi_j(g)_{mn}$, the coefficients of $f$ in the basis of Corollary~\ref{cor:pw} are
\begin{equation*}
c^j_{mn}=\langle\Phi^j_{mn},f\rangle=\sqrt{2j+1}\,\hat f(j)_{nm},
\end{equation*}
and Corollary~\ref{cor:pw} gives the Plancherel identity $\|f\|^2=\sum_j(2j+1)\|\hat f(j)\|_F^2$, where $\|\cdot\|_F$ is the Frobenius norm. A quantum transform acts on a finite-dimensional space, and we use the space of functions of degree at most $D$,
\begin{equation*}
L^2_D=\bigoplus_{\ell=0}^D\mathcal H_\ell ,
\end{equation*}
which has dimension $\sum_{\ell\le D}(\ell+1)^2=\Theta(D^3)$ and is spanned by the functions $\Phi^j_{mn}$ with $2j\le D$. Each $\mathcal H_\ell$ is invariant under left and right translations, because the maps $x\mapsto Q^{-1}(g\,Q(x)\,h^{-1})$ are orthogonal, and the spaces $\mathcal H_\ell$ are the eigenspaces of the Laplacian of $S^3$. Hence $L^2_D$ is the analogue for $SU(2)$ of a space of bandlimited functions.

\begin{definition}[Quantum Fourier transform over $SU(2)$]\label{def:qft}
Let $D\ge0$ be an integer and $b=\lceil\log_2(D+1)\rceil+1$. The quantum Fourier transform over $SU(2)$ with degree cutoff $D$ is the linear isometry
\begin{equation*}
\mathcal F_D:L^2_D\to(\C^{2^b})^{\otimes3},\qquad \mathcal F_D\Phi^j_{mn}=|2j,2m,2n\rangle\quad\text{for }2j\le D\text{ and }-j\le m,n\le j,
\end{equation*}
where the three labels are written in binary, with $2m$ and $2n$ in two's complement. Equivalently, $\mathcal F_Df=\sum_{2j\le D}\sum_{m,n=-j}^j\sqrt{2j+1}\,\hat f(j)_{nm}\,|2j,2m,2n\rangle$.
\end{definition}

The labels are doubled so that they are integers, and $b$ bits suffice for each of them because $0\le2j\le D$ and $|2m|,|2n|\le D$. For a finite group $G$, the quantum Fourier transform maps $|g\rangle$ to $\sum_\rho\sqrt{d_\rho/|G|}\sum_{m,n}\rho(g)_{mn}|\rho,m,n\rangle$, where $\rho$ runs over the irreducible representations of $G$ and $d_\rho$ is the dimension of $\rho$. Applied to a state $\sum_gf(g)|g\rangle$, it outputs the entries of the Fourier coefficients of $f$, each weighted by the square root of the dimension, and $\mathcal F_D$ does the same for $SU(2)$. The two transforms differ in two ways. First, $SU(2)$ has infinitely many irreducible representations, so a degree cutoff is required. Second, $\hat f(j)$ is defined with $\pi_j(g)^\dagger$, so the entries of $\mathcal F_D$ are the complex conjugates of the entries in the convention for finite groups. A circuit that implements $\mathcal F_D$ with $\operatorname{poly}(\log(D+1),\log(1/\eps))$ gates is given in Section~\ref{sec:qft} (Theorem~\ref{thm:su2}).

\subsection{Circular oscillator modes}\label{sec:modes}
The four-dimensional isotropic oscillator $K=-\frac18\Delta_{\R^4}+\frac12|X|^2$ is used in the KS construction (Section~\ref{sec:ks}) and in the algorithm (Section~\ref{sec:algorithm}), both times in the basis of circular modes. The scaling is chosen so that $K$ has eigenvalue $n$ on the KS lifts of the hydrogen states with principal quantum number $n$ (Section~\ref{sec:ks}), and this subsection defines the circular modes and their number states. Write $X=(X_1,X_2,X_3,X_4)=(x_1,y_1,x_2,y_2)\in\R^4$ for the real coordinates of $\xi=(\xi_1,\xi_2)\in\C^2$, with $\xi_j=x_j+iy_j$, and let $a_k=X_k+\frac12\partial_k$ for $k=1,\dots,4$. Then $[a_k,a_l^\dagger]=\delta_{kl}$ and
\begin{equation*}
K=\frac12\,(N+2),\qquad N=\sum_{k=1}^4a_k^\dagger a_k .
\end{equation*}
In each complex coordinate $\xi_j$, $j=1,2$, define the circular modes
\begin{equation*}
b_j=\frac{a_{2j-1}+i\,a_{2j}}{\sqrt2},\qquad c_j=\frac{a_{2j-1}-i\,a_{2j}}{\sqrt2}.
\end{equation*}
The four modes $b_1,b_2,c_1,c_2$ satisfy the canonical commutation relations, and $N=N_b+N_c$ with $N_b=b_1^\dagger b_1+b_2^\dagger b_2$ and $N_c=c_1^\dagger c_1+c_2^\dagger c_2$. The angular momentum $-i(x_j\partial_{y_j}-y_j\partial_{x_j})$ in the plane of $\xi_j$ equals $c_j^\dagger c_j-b_j^\dagger b_j$. For $\mathbf k=(k_{b,1},k_{b,2},k_{c,1},k_{c,2})\in\N^4$, let
\begin{equation*}
\Phi_{\mathbf k}=\frac{(b_1^\dagger)^{k_{b,1}}(b_2^\dagger)^{k_{b,2}}(c_1^\dagger)^{k_{c,1}}(c_2^\dagger)^{k_{c,2}}}{\sqrt{k_{b,1}!\,k_{b,2}!\,k_{c,1}!\,k_{c,2}!}}\,\Phi_{\mathbf 0},\qquad \Phi_{\mathbf 0}(X)=\frac{2}{\pi}\,e^{-|X|^2}.
\end{equation*}
The functions $\Phi_{\mathbf k}$ form an orthonormal basis of $L^2(\R^4)$, and $b_j\Phi_{\mathbf k}=\sqrt{k_{b,j}}\,\Phi_{\mathbf k-\mathbf e_j}$ and $b_j^\dagger\Phi_{\mathbf k}=\sqrt{k_{b,j}+1}\,\Phi_{\mathbf k+\mathbf e_j}$, where $\mathbf e_j$ is the unit vector of the entry $k_{b,j}$. In Dirac notation, $\Phi_{\mathbf k}$ is the number state $|\mathbf k\rangle=|k_{b,1},k_{b,2},k_{c,1},k_{c,2}\rangle$ of the modes $b_1,b_2,c_1,c_2$. We write $\Phi_{\mathbf k}$ when the state is encoded as a wavefunction on $\R^4$, which the algorithm samples on a grid, and $|\mathbf k\rangle$ when it is encoded in the number basis, with the occupations in binary. The quantum Hermite transforms, after a change from circular to Cartesian modes, map the first encoding to the second, $\Phi_{\mathbf k}\mapsto|\mathbf k\rangle$ (Step~2 of Algorithm~\ref{alg:fockks}). The subscript of $\Phi_{\mathbf k}$ is a vector of four occupations, whereas the normalized Wigner $D$-functions $\Phi^j_{mn}$ of \eqref{eq:Phij} carry a spin and two indices and are functions on $S^3$. The phase rotation $\xi\mapsto e^{i\theta}\xi$ rotates both planes by the angle $\theta$, so it is generated by the total angular momentum $N_c-N_b$ and multiplies $\Phi_{\mathbf k}$ by a phase $e^{\pm i(k_{c,1}+k_{c,2}-k_{b,1}-k_{b,2})\theta}$. Hence $\Phi_{\mathbf k}$ is phase invariant if and only if $k_{b,1}+k_{b,2}=k_{c,1}+k_{c,2}$, and then
\begin{equation}\label{eq:hk}
K\Phi_{\mathbf k}=h_{\mathbf k}\Phi_{\mathbf k},\qquad h_{\mathbf k}=k_{b,1}+k_{b,2}+1 .
\end{equation}
For $n\ge1$, let $\mathcal V_n$ be the span of the phase-invariant states $\Phi_{\mathbf k}$ with $h_{\mathbf k}=n$. Each of $k_{b,1}+k_{b,2}=n-1$ and $k_{c,1}+k_{c,2}=n-1$ has $n$ solutions, so $\dim\mathcal V_n=n^2$, which is also the dimension of the space $\mathcal H_{n-1}$ of spherical harmonics of degree $n-1$ on $S^3$.

\paragraph{Number states in polar coordinates.} Sections~\ref{sec:bases} and~\ref{sec:transforms} use closed forms of the number states in polar coordinates. They follow from the next lemma, which applies in any even dimension $d$, with the modes $a_k=X_k+\frac12\partial_k$ on $L^2(\R^d)$, the ground state $\Phi_{\mathbf 0}(X)=(2/\pi)^{d/4}e^{-|X|^2}$, and the circular modes $b_j,c_j$ of the planes $\xi_j=X_{2j-1}+iX_{2j}$, $j=1,\dots,d/2$. The operator
\begin{equation*}
K_+=\frac12\sum_{k=1}^d(a_k^\dagger)^2=\sum_{j=1}^{d/2}b_j^\dagger c_j^\dagger,
\end{equation*}
where the second form follows from $(a_{2j-1}^\dagger)^2+(a_{2j}^\dagger)^2=2b_j^\dagger c_j^\dagger$, adds one quantum to $b_j$ and one to $c_j$ in some plane, so it preserves the angular momentum of each plane. Let $K_-=K_+^\dagger=\frac12\sum_ka_k^2$. For a polynomial $h$ on $\R^d$, write $h(a^\dagger)$ for the operator obtained by replacing each $X_k$ by $a_k^\dagger$; in the planes, this replaces $\xi_j$ by $\sqrt2\,c_j^\dagger$ and $\bar\xi_j$ by $\sqrt2\,b_j^\dagger$. For integers $r,a\ge0$, the generalized Laguerre polynomial and the Laguerre functions are
\begin{equation*}
L_r^{(a)}(u)=\sum_{k=0}^r(-1)^k\binom{r+a}{r-k}\frac{u^k}{k!},\qquad \varphi_r^a(u)=\sqrt{\frac{r!}{(r+a)!}}\,u^{a/2}e^{-u/2}L_r^{(a)}(u),\qquad u>0 ;
\end{equation*}
for each $a$, the functions $\varphi_r^a$, $r\ge0$, form an orthonormal basis of $L^2((0,\infty),du)$~\cite{KLS10}.

\begin{lemma}[Ladder lemma]\label{lem:ladder}
Let $h$ be a harmonic polynomial on $\R^d$, homogeneous of degree $L$, and let $q\ge0$. Then $K_-\,h(a^\dagger)\Phi_{\mathbf 0}=0$ and
\begin{equation*}
K_+^q\,h(a^\dagger)\Phi_{\mathbf 0}=(-1)^q\,q!\,2^L\,L_q^{(L+d/2-1)}(2|X|^2)\,h(X)\,\Phi_{\mathbf 0}(X).
\end{equation*}
\end{lemma}

\begin{proof}
For a polynomial $p$, $a_k^\dagger(p\Phi_{\mathbf 0})=\big((2X_k-\frac12\partial_k)p\big)\Phi_{\mathbf 0}$, because $\partial_k\Phi_{\mathbf 0}=-2X_k\Phi_{\mathbf 0}$. Since $[\Delta,X_k]=2\partial_k$, we have $2X_k-\frac12\partial_k=e^{-\Delta/8}\,2X_k\,e^{\Delta/8}$ on polynomials. Hence $K_+^qh(a^\dagger)\Phi_{\mathbf 0}=\big(e^{-\Delta/8}(2|X|^2)^q\,2^Lh\big)\Phi_{\mathbf 0}$, where we used $e^{\Delta/8}h=h$. With $\nu=L+d/2-1$, the identity $\Delta(|X|^{2k}h)=4k(k+\nu)|X|^{2k-2}h$ gives
\begin{equation*}
e^{-\Delta/8}\big(2^q|X|^{2q}h\big)=\sum_{i=0}^q\Big(-\frac12\Big)^i\binom qi\frac{(q+\nu)!}{(q-i+\nu)!}\,2^q|X|^{2(q-i)}h=(-1)^qq!\,L_q^{(\nu)}(2|X|^2)\,h ,
\end{equation*}
by the definition of $L_q^{(\nu)}$ with $k=q-i$. Finally, $a_k\,p(a^\dagger)\Phi_{\mathbf 0}=(\partial_kp)(a^\dagger)\Phi_{\mathbf 0}$ by $[a_k,a_l^\dagger]=\delta_{kl}$, so $K_-h(a^\dagger)\Phi_{\mathbf 0}=\frac12(\Delta h)(a^\dagger)\Phi_{\mathbf 0}=0$.
\end{proof}

For $d=2$, Lemma~\ref{lem:ladder} gives the number states of one plane in polar coordinates. We write $\xi=(u/2)^{1/2}e^{i\phi}$, so that the area element is $d\xi=\frac14du\,d\phi$.

\begin{corollary}\label{lem:planar}
Let $r,a\ge0$ be integers. In the plane of $\xi=(u/2)^{1/2}e^{i\phi}$, the normalized number state of the modes $b,c$ with $r$ quanta in $b$ and $r+a$ quanta in $c$ is $(-1)^r(2/\pi)^{1/2}\varphi_r^a(u)\,e^{ia\phi}$. The state with $r+a$ quanta in $b$ and $r$ quanta in $c$ is $(-1)^r(2/\pi)^{1/2}\varphi_r^a(u)\,e^{-ia\phi}$.
\end{corollary}

\begin{proof}
Apply Lemma~\ref{lem:ladder} with $d=2$, $q=r$, and $h=(\xi/\sqrt2)^a$, so that $h(a^\dagger)=(c^\dagger)^a$ and $K_+^rh(a^\dagger)\Phi_{\mathbf 0}=(b^\dagger)^r(c^\dagger)^{r+a}\Phi_{\mathbf 0}$. Since $2|\xi|^2=u$ and $(\xi/\sqrt2)^a=2^{-a}u^{a/2}e^{ia\phi}$, the lemma gives $(b^\dagger)^r(c^\dagger)^{r+a}\Phi_{\mathbf 0}=(-1)^rr!\,(2/\pi)^{1/2}u^{a/2}e^{-u/2}L_r^{(a)}(u)\,e^{ia\phi}$, and dividing by $\sqrt{r!\,(r+a)!}$ proves the first claim. For the second, take $h=(\bar\xi/\sqrt2)^a$, so that $h(a^\dagger)=(b^\dagger)^a$.
\end{proof}

\section{The hydrogen atom and the Wigner $D$-functions}\label{sec:hydrogen}
This section connects the three spaces of the main construction: functions on $S^3$, bound states of the hydrogen atom, and phase-invariant states of four oscillators. Section~\ref{sec:newton} computes the action of the Newton kernel on spherical harmonics and recalls the stereographic projection, the two tools of the Fock construction. Section~\ref{sec:fock} gives the Fock construction, which identifies the harmonics of degree $n-1$ on $S^3$ with the hydrogen bound states with principal quantum number $n$ (Theorem~\ref{thm:fock}). Section~\ref{sec:ks} gives the Kustaanheimo--Stiefel construction, which identifies these bound states with the phase-invariant eigenfunctions of the four-dimensional oscillator with eigenvalue $n$ (Theorem~\ref{thm:ks}). Section~\ref{sec:norms} defines the inverse Fock map $T$ and the KS lift $P$, and combines the two theorems into the norm of $PT$ on superpositions of different $n$ (Proposition~\ref{prop:PT}); the algorithm of Section~\ref{sec:algorithm} uses this norm to normalize $PT$. Section~\ref{sec:wigner} identifies the image of each normalized Wigner $D$-function under $PT$ as a multiple of a single number state of the circular modes (Theorem~\ref{thm:wigner}), and the quantum Fourier transform of Section~\ref{sec:su2} uses this identification to read out the labels $2j,2m,2n$.

\subsection{The Newton kernel and the stereographic projection}\label{sec:newton}
The Fock construction in Section~\ref{sec:fock} rests on the fact that integration against the Newton kernel $|x-y|^{-(k-1)}$ on the sphere $S^k$ multiplies each spherical harmonic of degree $l$ by a constant. We compute this constant with the Dirichlet-to-Neumann maps of the unit ball. Let $B^{k+1}$ be the unit ball in $\R^{k+1}$ and let $S^{k}$ be its boundary. A function $f: S^{k} \to \R$ has a harmonic extension $g$ to $B^{k+1}$, that is, a function with $\Delta g=0$ whose restriction to the boundary is $f$. The interior Dirichlet-to-Neumann map is the radial derivative of the harmonic extension on the boundary, $\Gamma_{int} f(x) = \prt{g(x)}{r}$. The exterior Dirichlet-to-Neumann map uses instead the harmonic extension $h$ to the exterior of $B^{k+1}$ that decays at infinity, and takes its radial derivative $\Gamma_{ext} f(x) = \prt{h(x)}{r}$.

The Dirichlet-to-Neumann maps act on spherical harmonics by multiplication by constants. With $\mathcal H_l$ the space of spherical harmonics of degree $l$ on $S^k$, the harmonic extension of $Y_{l}\in\mathcal H_l$ to the interior of the ball is $r^{l} Y_{l}(x)$, and as $r\to 1_{-}$ its radial derivative tends to $lY_l$, so
\al{ 
\Gamma_{int} Y_{l} = l Y_{l}. 
}
The exterior harmonic extension that decays at infinity is $r^{-(l+k-1)} Y_{l}(x)$, and its radial derivative as $r\to 1_{+}$ gives
\al{ 
\Gamma_{ext} Y_{l} = -(l+k-1) Y_{l}. 
}
The spherical Laplacian $\Delta_{S^{k}}$ has eigenvalue $-l(l+k-1)$ on $\mathcal H_l$. 
Neither the interior nor the exterior Dirichlet-to-Neumann map is a square root of the Laplacian; however, 
$\Gamma_{int} \Gamma_{ext} = \Delta_{S^{k}}$. 
More precisely, both operators are shifts of $\pm A$, where $A=\big(-\Delta_{S^k}+(\tfrac{k-1}{2})^2\big)^{1/2}$ is the square root of a shifted Laplacian and acts on $\mathcal H_l$ by multiplication by $l+\tfrac{k-1}{2}$. 
In terms of $A$, the boundary operators can be written as $\Gamma_{int}=A-\tfrac{k-1}{2}$ and $\Gamma_{ext}=-A-\tfrac{k-1}{2}$, so that $\Gamma_{int}-\Gamma_{ext}=2A$.

The next proposition computes the action of the Newton kernel.

\begin{proposition}\label{prop:newton}
Let $k\geq 2$, let $dx$ be the normalized surface measure on $S^{k}$, and let $f\in L^2(S^k)$ have the spherical harmonic decomposition $f=\sum_{l\geq 0} f_{l}$ with $f_l\in\mathcal H_l$. Then the integral below converges absolutely for almost every $y\in S^{k}$, and the following identity holds in $L^2(S^k)$, and hence for almost every $y\in S^k$:
\al{ 
F(y) := \int_{S^{k}} \frac{ f(x)} { |x-y|^{k-1}} dx = \sum_{l \geq 0} c_l\, f_{l}(y), \qquad c_l=\frac{k-1} { 2l+ k-1}. 
}
Equivalently, $F|_{S^k}=\frac{k-1}{2}A^{-1}f$.
\end{proposition}

\begin{proof} 
We first prove the identity for a spherical harmonic $f\in\mathcal H_l$, at every point $y$, and then extend it to $L^2(S^k)$. The function $F(y)$ is a Newtonian potential and is harmonic both inside and outside the ball. Moreover, the single layer potential is continuous across the boundary, so the Dirichlet-to-Neumann maps can be applied to its boundary value $F|_{S^k}$. 

The Newtonian potential has the property that its normal derivative jumps by the density $(k-1)f$, that is $\prt{F}{r}\Big|_{r\to1_-}-\prt{F}{r}\Big|_{r\to1_+}=(k-1)f$ for the single layer potential. Indeed, this follows by integrating $\Delta F$ across a thin annular neighborhood of $S^k$ and yields,  
$$
 \quad (\Gamma_{int}-\Gamma_{ext})F=(k-1)f.
$$
Since $\Gamma_{int}-\Gamma_{ext}=2A$, this reads $2A\,F|_{S^k}=(k-1)f$, that is, $F|_{S^k}=\frac{k-1}{2}A^{-1}f$. As $A$ acts on $\mathcal H_l$ by multiplication by $l+\tfrac{k-1}{2}$, the operator $\frac{k-1}{2}A^{-1}$ multiplies $f_l$ by $c_{l}$, establishing the claim for $f\in\mathcal H_l$, which is a smooth density.

For general $f\in L^2(S^k)$, the claim for $f\equiv1\in\mathcal H_0$ gives $\int_{S^k}|x-y|^{-(k-1)}dx=c_0=1$ for every $y\in S^k$. By Tonelli's theorem, $\int_{S^k}\int_{S^k}|f(x)|\,|x-y|^{-(k-1)}dx\,dy=\int_{S^k}|f(x)|\,dx<\infty$, so the integral defining $F(y)$ converges absolutely for almost every $y$. The kernel is symmetric and nonnegative with row integrals equal to one, so by the Schur test the integral operator $f\mapsto F$ has norm at most one on $L^2(S^k)$. The operator $\frac{k-1}2A^{-1}$ also has norm at most one, because $c_l\le1$. The two operators agree on the finite sums of spherical harmonics, which are dense in $L^2(S^k)$, so they agree on $L^2(S^k)$.
\end{proof}

\paragraph{The stereographic projection.} The stereographic projection $\mathcal{P}: \R^{3} \to S^{3}$ is the map
\al{
\mathcal P(p)=\Big(\frac{1-|p|^2}{1+|p|^2},\ \frac{2p}{1+|p|^2}\Big), 
}
where points of $S^3$ are written $x=(x_0,x')$ with $x_0\in\R$ and $x'\in\R^3$; it is the inverse of the projection from the point $(-1,0)$ onto the hyperplane $x_0=0$. We write $dx$ for the normalized surface measure on $S^3$, and $\Omega(p)=\frac{2}{1+|p|^2}$ for the conformal factor of $\mathcal P$.

\begin{lemma} \label{lem:stereo}
$\mathcal P$ is a bijection from $\R^3$ onto $S^3\setminus\{(-1,0)\}$. For all $p,q\in\R^3$,
\al{
|\mathcal P(p)-\mathcal P(q)|^2=\Omega(p)\,\Omega(q)\,|p-q|^2 .
}
Consequently $\mathcal P$ is conformal with factor $\Omega$, and
$dp=|S^3|\,\Omega(p)^{-3}\,dx. $
\end{lemma}

\begin{proof}
Since $(1-|p|^2)^2+4|p|^2=(1+|p|^2)^2$, the norm of $\mathcal P(p)$ is $1$ for all $p$, so $\mathcal P$ maps $\R^{3}$ to $S^3$, with inverse $p=x'/(1+x_0)$ for $x_0\neq-1$. With $a=1+|p|^2$ and $b=1+|q|^2$, we have
\al{
|\mathcal P(p)-\mathcal P(q)|^2=2-2\,\mathcal P(p)\cdot\mathcal P(q)
=\frac{2ab-2(1-|p|^2)(1-|q|^2)-8\,p\cdot q}{ab}
=\frac{4|p-q|^2}{ab},
}
which is $\Omega(p)\Omega(q)|p-q|^2$. Letting $q\to p$ shows that the Euclidean metric of $S^3$ pulls back to $\Omega(p)^2|dp|^2$. Hence $\mathcal P$ is conformal, because it multiplies all inner products of tangent vectors at $p$ by $\Omega(p)^2$, and its volume element is $\Omega(p)^3dp$ with respect to the unnormalized measure $|S^3|\,dx$.
\end{proof}

\subsection{The Fock construction}\label{sec:fock}
A bound state of the hydrogen atom with energy $E<0$ is a nonzero
$\psi\in H^1(\R^3)$ solving the Schr\"odinger equation
\al{
\Big(-\tfrac12\Delta-\frac{1}{|w|}\Big)\psi(w)=E\,\psi(w),\qquad w\in\R^3 .
}
Energies $E\geq0$ form the continuous spectrum of scattering states, which are
not normalizable. Let $\mathcal E_E$ be the space of solutions for $E<0$, and
set $p_0=\sqrt{-2E}$. Bound states decay like $e^{-p_0|w|}$ up to a polynomial
factor, so $p_0$ is the natural momentum scale. Throughout, we measure momentum
in units of $p_0$ and position in units of $\frac{1}{p_0}$.
Eigenspaces of the $H$ atom are denoted by $\mathcal{E}_{E}$, while the space of spherical harmonics of degree $n$ on $S^3$ is denoted by $\mathcal{H}_{n}$ (Section~\ref{sec:pw}). 

The main result is the following theorem of Fock that establishes a bijection between the Hydrogen atom eigenstates and the spherical harmonics on $S^{3}$. Hydrogen eigenstates are functions on $\R^{3}$, in order to convert them to functions on $S^{3}$, the process is to first apply a Fourier transform to move to momentum space and then an inverse stereographic map to move to a function on $S^{3}$. The main result is that the Fock lift transforms the Hydrogen eigenfunctions into eigenfunctions for the operator $A= \sqrt{ - \Delta_{S^{3}} + 1}$. The hydrogen eigenfunctions with $E_n=-\frac{1}{2n^2}$ thus map to the spherical harmonic eigenspaces $\mathcal{H}_{n-1}$. 
\begin{theorem}[Fock~\cite{Fock35}]\label{thm:fock}
Let $E<0$ and $\psi\in H^1(\R^3)$. Set $p_0=\sqrt{-2E}$,
$u(z)=\psi(z/p_0)$, and let $\varphi=\widehat u$. Define $f$ on $S^3$ by
$
  f(\mathcal P(p))=\Omega(p)^{-2}\varphi(p)
$. Then $\psi\in\mathcal E_E$ if and
only if
\al{
Af=\frac{1}{p_0}\,f .
}
Consequently $\mathcal E_E\neq\{0\}$ if and only if $E=E_n=-\frac{1}{2n^2}$
for some $n\geq1$, and $\mathcal E_{E_n}$ corresponds to $\mathcal H_{n-1}$,
a space of dimension $n^2$.
\end{theorem}

\begin{proof} 
To prove the Fock correspondence, we return to the Schr\"odinger equation and measure length in units of $1/p_{0}$, so that the wave function becomes $u(z)=\psi(z/p_0)$. Multiplying the Schr\"odinger equation by $\frac{2}{p_0^2}$, and noting that $\Delta u(z)=p_0^{-2}(\Delta\psi)(z/p_0)$ and $|z/p_0|^{-1}=p_0|z|^{-1}$,
shows that
$\psi\in\mathcal E_E$ if and only if
\al{
(1-\Delta)\,u=\frac{2}{p_0}\,\frac{u}{|z|} . \label{eq:rescaled}
}
The energy now appears only as a coupling constant. Let
$\varphi(p)=(2\pi)^{-3/2}\int_{\R^3}e^{-ip\cdot z}u(z)\,dz$ be the momentum space
wave function, so that $-\Delta+1$ becomes multiplication by $|p|^2+1$. Further, the
Coulomb potential is the fundamental solution of the Laplacian,
$-\Delta\frac{1}{4\pi|z|}=\delta_0$. On the Fourier side $-\Delta$ becomes
multiplication by $|p|^2$ and $\widehat{\delta_0}=(2\pi)^{-3/2}$, so
\al{
\widehat{\Big(\frac{1}{|z|}\Big)}(p)=(2\pi)^{-3/2}\,\frac{4\pi}{|p|^2}.
}
As product in position space becomes convolution in Fourier/momentum space, the Fourier transform of $u/|z|$ can be evaluated as, 
\al{
\widehat{\Big(\frac{u}{|z|}\Big)}(p)
=\frac{4\pi}{(2\pi)^{3}}\int_{\R^3}\frac{\varphi(q)}{|p-q|^2}\,dq
=\frac{1}{|S^3|}\int_{\R^3}\frac{\varphi(q)}{|p-q|^2}\,dq ,
}
because $\frac{4\pi}{(2\pi)^3}=\frac{1}{2\pi^2}$ and $|S^3|=2\pi^2$. In momentum space, the rescaled equation \eqref{eq:rescaled} therefore becomes 
\al{
\big(|p|^2+1\big)\varphi(p)
=\frac{2}{p_0}\,\frac{1}{|S^3|}\int_{\R^3}\frac{\varphi(q)}{|p-q|^2}\,dq .
\label{eq:mom}
}

Equation~\eqref{eq:mom} is posed on $\R^{3}$, but both the multiplier $1+|p|^2$ and the kernel $|p-q|^{-2}$ come from the geometry of the stereographic projection. We therefore substitute $y=\mathcal P(p)$ and $x=\mathcal P(q)$ in \eqref{eq:mom}, put $f(x) = \frac{\varphi(q)}{\Omega(q)^2}$, and recall the identities from Lemma~\ref{lem:stereo}
\al{
\frac{1}{|p-q|^2}=\frac{\Omega(p)\,\Omega(q)}{|x-y|^2},
\qquad
dq=|S^3|\,\Omega(q)^{-3}\,dx .
}
The powers of $\Omega(q)$ cancel, and so does the factor $|S^3|$.
Since $\mathcal P$ misses only the point $(-1,0)$, a null set,
\al{
\frac{1}{|S^3|}\int_{\R^3}\frac{\varphi(q)}{|p-q|^2}\,dq
=\Omega(p)\int_{S^3}\frac{f(x)}{|x-y|^2}\,dx
=\Omega(p)\,F(y),
}
where $F$ is the Newtonian potential of $f$ from Proposition~\ref{prop:newton} with $k=3$. On
the left of \eqref{eq:mom}, $1+|p|^2=\frac{2}{\Omega(p)}$ gives
$(1+|p|^2)\varphi(p)=2\,\Omega(p)f(y)$. Hence \eqref{eq:mom} reads
\al{
2\,\Omega(p)\,f(y)=\frac{2}{p_0}\,\Omega(p)\,F(y). 
}
Since $\Omega>0$, this identity holds for a.e.\ $p\in\R^3$ if and only if $F=p_0f$ a.e.\
on $S^3$. The function $f$ lies in $L^2(S^3)$, because $\psi\in H^1(\R^3)$: by Lemma~\ref{lem:stereo}, $\int_{S^3}|f|^2\,dx=|S^3|^{-1}\int_{\R^3}\Omega(p)^{-1}|\varphi(p)|^2\,dp=(2|S^3|)^{-1}\int_{\R^3}(1+|p|^2)|\varphi(p)|^2\,dp<\infty$. Hence Proposition~\ref{prop:newton} applies to $f$, and because $F|_{S^3}=A^{-1}f$ with $A=(-\Delta_{S^3}+1)^{1/2}$ by Proposition~\ref{prop:newton}, this is equivalent to $Af=\frac{1}{p_0}f$. The spectrum of $A$ is $\{1,2,3,\dots\}$ with eigenspaces $\mathcal H_{n-1}$ of dimension $n^2$, thus $Af=\frac1{p_0}f$ has a nonzero solution if and only if $p_0=\frac1n$, that is, $E_{n}=-\frac{1}{2n^{2}}$.

\end{proof}

The Fock lift commutes with rotations in $p$ space, so it sends the hydrogen
state $|n,l,m\rangle$, where $n$ labels the energy bound state with energy $E_{n}= -\frac{1}{2n^{2}}$ to the spherical harmonic on $S^3$ with label $|n-1,l,m\rangle$. The remaining rotations of $S^3$, which do not come from rotations in $p$
space, also preserve $\mathcal H_{n-1}$ but change $l$. They are generated by
the Runge--Lenz vector, scaled by $\frac{1}{p_0}$. This hidden symmetry is why
$E_n$ does not depend on $l$. By Corollary~\ref{cor:pw}, $n=2j+1$ is the dimension of the spin-$j$ representation, and the $n^2$ states of the shell correspond to the $(2j+1)^2$ entries of the matrix $\pi_j(g)$.

\subsection{The Kustaanheimo--Stiefel Construction}\label{sec:ks}
The Kustaanheimo--Stiefel map is the Bloch-vector map of a qubit, extended to
unnormalized pure states. Let $X,Y,Z$ be the Pauli matrices, and for
$|\xi\rangle\in\C^2$ let $\rho=|\xi\rangle\langle\xi|$ be the corresponding
pure state, not necessarily normalized. Since $\rho$ does not depend on the
global phase of $|\xi\rangle$, the map is defined on pure states,
\al{
\pi(\rho)=\big(\operatorname{Tr}(X\rho),\ \operatorname{Tr}(Y\rho),\ \operatorname{Tr}(Z\rho)\big)\in\R^3 .
}
The direction of $\pi(\rho)$ is the point of the Bloch sphere representing
the normalized state. For normalized
states $\pi$ is the usual bijection onto the unit Bloch sphere, and in general
it is a bijection from pure states, including $\rho=0$, onto $\R^3$.

The norm of the KS map is the trace of the state, that is $|\pi(\rho)|=\operatorname{Tr}\rho$.  In order to prove this, observe that $\rho$ is a pure state, therefore $\rho^2=\langle\xi|\xi\rangle\,\rho$ and 
$\operatorname{Tr}\rho^2=(\operatorname{Tr}\rho)^2$. On the other hand, expanding
$\rho=\frac12\big(\operatorname{Tr}\rho+\pi(\xi)\cdot(X,Y,Z)\big)$ gives
$\operatorname{Tr}\rho^2=\frac12\big((\operatorname{Tr}\rho)^2+|\pi(\xi)|^2\big)$, establishing the norm relation. For $|\xi\rangle\in\C^2$ write $\rho_\xi=|\xi\rangle\langle\xi|$ and
$z(\xi)=\pi(\rho_\xi)$, so that $|z(\xi)|=\langle\xi|\xi\rangle$.

The KS reduction lifts the hydrogen atom from $\R^3$ to $\C^2\cong\R^4$
through the map $\pi$. The reduction rests on the fact that $\pi$ turns the operator
$|z|\Delta_{\R^3}$ into $\frac14\Delta_{\R^4}$. Multiplying the Schr\"odinger
equation by $|z|$ therefore makes the Coulomb term a constant, the kinetic
term the Laplacian on $\R^4$, and the energy term the potential
$|z|=\langle\xi|\xi\rangle$ of an isotropic oscillator. The roles of coupling and
energy are exchanged: the coupling $\frac{1}{p_0}$ becomes the eigenvalue, as in
Fock's theorem, and the hydrogen eigenfunctions become oscillator
eigenfunctions that are invariant under the global phase.

Let $\xi=(\xi_1,\xi_2)\in\C^2$, denote the norm as $\rho=\langle \xi|\xi\rangle=|\xi_1|^2+|\xi_2|^2$, 
and define the Kustaanheimo--Stiefel map $\pi: \C^{2} \to \R^{3}$, 
$$
  \pi(|\xi\rangle\langle\xi|)
  =
  \big(
    2\operatorname{Re}(\overline{\xi_1}\xi_2),
    2\operatorname{Im}(\overline{\xi_1}\xi_2),
    |\xi_1|^2-|\xi_2|^2
  \big)
 $$
The map is norm preserving $  |\pi(|\xi\rangle\langle\xi|)|=\rho$
and invariant under phase shifts $\pi(|e^{i\theta}\xi\rangle\langle e^{i\theta}\xi|)
=\pi(|\xi\rangle\langle\xi|)$. Thus every function $\Psi: \C^{2} \to \R$ obtained by composing a smooth function $u:\R^{3} \to \R$ with the KS-map, 
$$
  \Psi(\xi)=u\big(\pi(|\xi\rangle\langle\xi|)\big)
$$
is also invariant under the circle action $\xi\mapsto e^{i\theta}\xi$.

\begin{lemma}[KS Laplacian identity]\label{lem:KSlaplacian}
Let $u:\R^{3}\to\R$ be smooth, and set $\rho:=\langle\xi|\xi\rangle$ and
$\Psi(\xi):=u\big(\pi(|\xi\rangle\langle\xi|)\big)$. Then
$$
  \Delta_{\R^4}\Psi = 4\rho\,(\Delta_{\R^3}u)\circ\pi,
  \qquad\text{equivalently}\qquad
  -\tfrac18\Delta_{\R^4}\Psi + \tfrac12\rho\,\Psi
  = \tfrac{\rho}{2}\,\big((1-\Delta_{\R^3})u\big)\circ\pi .
$$
\end{lemma}

\begin{proof}
Write $\xi_1=x_1+iy_1$, $\xi_2=x_2+iy_2$ and $X=(x_1,y_1,x_2,y_2)$, so
$\rho=|X|^2$ and $z=\pi(|\xi\rangle\langle\xi|)$ is given by
$$
  z_1 = 2(x_1x_2+y_1y_2),\quad
  z_2 = 2(x_1y_2-y_1x_2),\quad
  z_3 = x_1^2+y_1^2-x_2^2-y_2^2 .
$$
Their gradients in $X$ are
$$
  \nabla z_1 = 2(x_2,y_2,x_1,y_1),\quad
  \nabla z_2 = 2(y_2,-x_2,-y_1,x_1),\quad
  \nabla z_3 = 2(x_1,y_1,-x_2,-y_2),
$$
from which one reads off directly that
$$
  \nabla z_i\cdot\nabla z_j = 4\rho\,\delta_{ij},
  \qquad
  \Delta_{\R^4} z_i = 0 .
$$
By the chain rule,
$$
  \Delta_{\R^4}\Psi
  = \sum_{i,j}(\partial_i\partial_j u)(z)\,\nabla z_i\cdot\nabla z_j
  + \sum_i(\partial_i u)(z)\,\Delta_{\R^4} z_i
  = 4\rho\,(\Delta_{\R^3}u)(z).
$$
Using the first identity and $\Psi=u(z)$,
$$
  -\frac18\Delta_{\R^4}\Psi+\frac12\rho\,\Psi
  =
  -\frac{\rho}{2}(\Delta_{\R^3}u)(z)+\frac{\rho}{2}u(z)
  =
  \frac{\rho}{2}\big((1-\Delta_{\R^3})u\big)(z),
$$
which is the second form. Since the $z_i$ are polynomials, this holds on all of $\R^4$.
\end{proof}

Kustaanheimo and Stiefel used Lemma~\ref{lem:KSlaplacian} to turn the Coulomb problem in $\R^3$ into an isotropic oscillator in $\R^4$~\cite{KS65}. The next theorem states this correspondence between the bound states of the hydrogen atom and the phase-invariant eigenfunctions of the oscillator $K=-\frac18\Delta_{\R^4}+\frac12\rho$ of Section~\ref{sec:modes}.

\begin{theorem}[Kustaanheimo--Stiefel~\cite{KS65}]\label{thm:ks}
Let $E<0$ and $\psi\in H^1(\R^3)$, with $p_0=\sqrt{-2E}$ and $u(z)=\psi(z/p_0)$ as in Section~\ref{sec:fock}, and let $\Psi(\xi)=u\big(\pi(|\xi\rangle\langle\xi|)\big)$. Then $\psi\in\mathcal E_E$ if and only if $\Psi$ lies in the domain of $K$ and
$$
  K\Psi=\frac{\Psi}{p_0}.
$$
Consequently the energy eigenvalues are $E_n=-\frac1{2n^2}$, $n=1,2,\dots$, with eigenspace $\mathcal E_{E_n}\cong\mathcal V_n$, the space of phase-invariant eigenfunctions of $K$ with eigenvalue $n$, of dimension $n^2$.
\end{theorem}

\begin{proof}
Let $z=\pi(|\xi\rangle\langle\xi|)$, so that $|z|=\rho$. By Lemma~\ref{lem:KSlaplacian},
$$
  K\Psi=\frac{\rho}{2}\big((1-\Delta_z)u\big)(z).
$$
For $u\in H^1(\R^3)$, this identity holds in the weak sense on $\R^4\setminus\{0\}$: it holds for smooth $u$, smooth functions are dense in $H^1(\R^3)$, and the change of variables of Lemma~\ref{lem:KSmeasure} below and the chain rule make $u\mapsto u\circ\pi$ continuous from $H^1(\R^3)$ into $H^1_{\mathrm{loc}}(\R^4\setminus\{0\})$.
By the proof of Theorem~\ref{thm:fock}, $\psi\in\mathcal E_E$ if and only if $u$ solves the rescaled equation \eqref{eq:rescaled} in the weak sense on $\R^3$. If it does, the factor $\rho=|z|$ cancels the Coulomb singularity, and $K\Psi=\Psi/p_0$ holds in the weak sense on $\R^4\setminus\{0\}$.

To show that $\Psi$ is an eigenfunction of the self-adjoint operator $K$, we check that $\Psi$ lies in the form domain of $K$, which consists of the functions $\Phi\in H^1(\R^4)$ with $\int\rho|\Phi|^2dX<\infty$, and that the weak equation extends to all test functions in this domain. By Hardy's inequality $\int_{\R^3}|u|^2|z|^{-2}dz\le4\|\nabla u\|^2$ and the Cauchy--Schwarz inequality, $\int_{\R^3}|u|^2|z|^{-1}dz\le2\|u\|\,\|\nabla u\|$. Hence $\Psi\in L^2(\R^4)$ by Lemma~\ref{lem:KSmeasure} below, and $\int|\nabla\Psi|^2dX$ and $\int\rho|\Psi|^2dX$ are finite by Lemma~\ref{lem:KSenergy} below. Since the gradient of $\Psi$ on $\R^4\setminus\{0\}$ is square integrable and a point has zero capacity in $\R^4$, we have $\Psi\in H^1(\R^4)$. The cutoffs $\chi_r(X)=\min(1,\max(0,\log(|X|/r^2)/\log(1/r)))$ vanish near $0$, tend to $1$ pointwise as $r\to0$, and satisfy $\|\nabla\chi_r\|_{L^4(\R^4)}\to0$. By the Sobolev embedding $H^1(\R^4)\subset L^4(\R^4)$ and H\"older's inequality, $\chi_r\Phi\to\Phi$ in the form norm for every $\Phi$ in the form domain. The test functions that vanish near $0$ are therefore dense in the form domain, and the weak equation holds for every test function in the form domain. By the representation theorem for closed quadratic forms, $\Psi$ lies in the domain of $K$ and $K\Psi=\Psi/p_0$.

Conversely, if $K\Psi=\Psi/p_0$, dividing by $\rho/2$ gives \eqref{eq:rescaled} on $\R^3\setminus\{0\}$. Since a point has zero capacity in $\R^3$, the equation holds in the weak sense on all of $\R^3$, and hence $\psi\in\mathcal E_E$.

It remains to determine which eigenvalues of $K$ have phase-invariant eigenfunctions. The fibres of $\pi$ on $\C^2\setminus\{0\}$ are the circle orbits $\{e^{i\theta}\xi\}$, so the phase-invariant functions on $\R^4$ are exactly the functions of the form $u\circ\pi$. The number states $\Phi_{\mathbf k}$ of Section~\ref{sec:modes} form an orthonormal eigenbasis of $K$, and the phase rotation multiplies each of them by a phase, so the phase-invariant eigenfunctions of $K$ are spanned by the phase-invariant states $\Phi_{\mathbf k}$. By \eqref{eq:hk}, their eigenvalues are $n=1,2,\dots$, with eigenspaces $\mathcal V_n$ of dimension $n^2$.

Each element of $\mathcal V_n$ is a finite combination of number states. It is therefore smooth and rapidly decreasing, and it equals $u\circ\pi$ for a function $u$ that is smooth on $\R^3\setminus\{0\}$. Lemmas~\ref{lem:KSmeasure} and~\ref{lem:KSenergy}, applied on annuli, give $\|u\|^2=\frac4\pi\int\rho|u\circ\pi|^2dX$ and $\|\nabla u\|^2=\frac1\pi\int|\nabla(u\circ\pi)|^2dX$, which are finite. Since a point has zero capacity in $\R^3$, we have $u\in H^1(\R^3)$, and hence $\psi(z)=u(p_0z)$ lies in $H^1(\R^3)$. Nonzero solutions therefore occur exactly when $p_0^{-1}=n$, that is, $E=-\frac{p_0^2}2=-\frac1{2n^2}$, and then $\psi\mapsto\Psi$ is an isomorphism $\mathcal E_{E_n}\cong\mathcal V_n$.
\end{proof}

The factor $\rho$ in Lemma~\ref{lem:KSlaplacian} plays the role of the weight $\Omega^{-2}$ in the Fock map. In both constructions it cancels the Coulomb singularity, which turns the hydrogen equation into a spectral problem with eigenvalues $n=1,2,\dots$ and eigenspaces of dimension $n^2$.

\subsection{Norms preserved by the Fock and KS maps}\label{sec:norms}
The quantum algorithm of Section~\ref{sec:algorithm} applies the Fock and KS maps to superpositions of states with different principal labels $n$. It therefore requires the norms of the two maps on all of $L^2(S^3)$, and not only their action on each eigenspace. This subsection shows that the inverse Fock map $T$ preserves the energy norm $\frac12\int_{\R^3}(|u|^2+|\nabla u|^2)\,dz$ (Lemma~\ref{lem:Tnorms}), that the KS lift $P$ is an isometry from $L^2(\R^3,|z|^{-1}dz)$ into $L^2(\R^4)$ (Lemma~\ref{lem:KSmeasure}), and that $P$ maps the energy norm to the quadratic form of the oscillator $K$ (Lemma~\ref{lem:KSenergy}). Together with Theorems~\ref{thm:fock} and~\ref{thm:ks}, these lemmas show that $PT$ multiplies the norm of the component with principal label $n$ by $1/\sqrt n$ (Proposition~\ref{prop:PT}). The reduction of the quantum Coulomb problem to a four-dimensional oscillator by the KS map is standard~\cite{KS65,FMW09}; the lemmas below fix the constants for the conventions of Section~\ref{sec:ks}. To distinguish the KS map from the number $\pi$, we write $\KS$ for the map $\pi$ of Section~\ref{sec:ks}, and $\KS(X)$ for $\KS(|\xi\rangle\langle\xi|)$, where $X=(x_1,y_1,x_2,y_2)\in\R^4$ are the real coordinates of $\xi\in\C^2$. Thus $|\KS(X)|=\rho=|X|^2$.

\paragraph{The inverse Fock map.} For a finite sum $f$ of spherical harmonics on $S^3$, let $Tf$ be the function on $\R^3$ whose Fourier transform, in the convention of the proof of Theorem~\ref{thm:fock}, is
\begin{equation}\label{eq:T}
\widehat{Tf}(p)=|S^3|^{-1/2}\,\Omega(p)^2\,f(\mathcal P(p)),\qquad p\in\R^3 .
\end{equation}
Up to the constant $|S^3|^{-1/2}$, the map $T$ inverts the Fock lift of Theorem~\ref{thm:fock}, so if $f\in\mathcal H_{n-1}$, then $u=Tf$ solves the rescaled equation \eqref{eq:rescaled} with $p_0=1/n$. The constant $|S^3|^{-1/2}$ only normalizes $T$, so that \eqref{eq:energyT} below holds without a constant factor. Since $(1+|p|^2)\,\Omega(p)^4=2\,\Omega(p)^3$ and $\int_{\R^3}\Omega(p)^3\,dp=|S^3|$ by Lemma~\ref{lem:stereo}, the function $Tf$ lies in $H^1(\R^3)$. The next lemma computes two norms of $Tf$.

\begin{lemma}\label{lem:Tnorms}
For every finite sum $f$ of spherical harmonics on $S^3$,
\begin{align}
\int_{\R^3}|Tf(z)|^2\,dz&=\int_{S^3}(1+x_0)\,|f(x)|^2\,dx, \label{eq:L2T}\\
\frac12\int_{\R^3}\big(|Tf(z)|^2+|\nabla Tf(z)|^2\big)\,dz&=\int_{S^3}|f(x)|^2\,dx. \label{eq:energyT}
\end{align}
In particular, the restriction of $T$ to $\mathcal H_l$ is an isometry into $L^2(\R^3)$ for every $l\ge0$.
\end{lemma}

\begin{proof}
By the Plancherel theorem, the left side of \eqref{eq:L2T} is $\int|\widehat{Tf}(p)|^2\,dp$, and the left side of \eqref{eq:energyT} is $\frac12\int(1+|p|^2)|\widehat{Tf}(p)|^2\,dp$. Change variables to $x=\mathcal P(p)$. By Lemma~\ref{lem:stereo}, $dp=|S^3|\,\Omega(p)^{-3}dx$, and the point that $\mathcal P$ misses is a null set. The first coordinate of $\mathcal P(p)$ is $x_0=\frac{1-|p|^2}{1+|p|^2}$, so $\Omega(p)=1+x_0$ and $1+|p|^2=2/\Omega(p)$. Therefore
\begin{align*}
\int|\widehat{Tf}(p)|^2\,dp&=\frac{1}{|S^3|}\int\Omega(p)^4\,|f(\mathcal P(p))|^2\,dp=\int_{S^3}(1+x_0)\,|f(x)|^2\,dx,\\
\frac12\int(1+|p|^2)\,|\widehat{Tf}(p)|^2\,dp&=\frac{1}{|S^3|}\int\Omega(p)^3\,|f(\mathcal P(p))|^2\,dp=\int_{S^3}|f(x)|^2\,dx .
\end{align*}
If $f\in\mathcal H_l$, then $f(-x)=(-1)^lf(x)$, so $|f|^2$ is even and $x_0|f|^2$ is odd under $x\mapsto-x$. The integral of $x_0|f|^2$ over $S^3$ therefore vanishes, and \eqref{eq:L2T} gives $\|Tf\|=\|f\|$.
\end{proof}

For a sum of spherical harmonics of different degrees, the cross terms of \eqref{eq:L2T} need not vanish, so $T$ does not preserve the norm of $L^2(\R^3)$ on such sums. The energy identity \eqref{eq:energyT} holds for all finite sums.

\paragraph{The KS lift.} The next lemma computes the image of the Lebesgue measure of $\R^4$ under $\KS$.

\begin{lemma}\label{lem:KSmeasure}
For every measurable function $G:\R^3\to[0,\infty]$,
\begin{equation*}
\int_{\R^4}G(\KS(X))\,dX=\frac{\pi}{4}\int_{\R^3}G(z)\,\frac{dz}{|z|}.
\end{equation*}
\end{lemma}

\begin{proof}
Write $X=r\omega$ with $r=|X|>0$ and $\omega\in S^3$, so that $dX=r^3\,dr\,d\sigma_3(\omega)$, where $\sigma_3$ is the surface measure of $S^3$, of total mass $|S^3|=2\pi^2$. Since $\KS$ is quadratic, $\KS(r\omega)=r^2\KS(\omega)$, and $|\KS(\omega)|=1$. For $g\in SU(2)$, the Bloch vector of $g|\xi\rangle\langle\xi|g^\dagger$ is the Bloch vector of $|\xi\rangle\langle\xi|$ rotated by an element $R_g\in SO(3)$, and every element of $SO(3)$ arises in this way. The map $\xi\mapsto g\xi$ preserves $\sigma_3$, so the image of $\sigma_3$ under $\omega\mapsto\KS(\omega)$ is a finite measure on $S^2$ that is invariant under $SO(3)$. It is therefore a multiple $c\,\sigma_2$ of the surface measure $\sigma_2$ of $S^2$, and comparing total masses gives $c=|S^3|/|S^2|=2\pi^2/(4\pi)=\pi/2$. Hence
\begin{equation*}
\int_{\R^4}G(\KS(X))\,dX=\frac{\pi}{2}\int_0^\infty r^3\int_{S^2}G(r^2\nu)\,d\sigma_2(\nu)\,dr=\frac{\pi}{4}\int_0^\infty s\int_{S^2}G(s\nu)\,d\sigma_2(\nu)\,ds,
\end{equation*}
where we substituted $s=r^2$, so that $r^3\,dr=\frac{s}{2}\,ds$. Since $dz=s^2\,ds\,d\sigma_2(\nu)$ for $z=s\nu$, the right side equals $\frac{\pi}{4}\int_{\R^3}G(z)\,|z|^{-1}dz$.
\end{proof}

Define the KS lift $P$ by
\begin{equation}\label{eq:P}
(Pu)(X)=\frac{2}{\sqrt\pi}\,u(\KS(X)),\qquad X\in\R^4 .
\end{equation}
By Lemma~\ref{lem:KSmeasure}, $P$ is an isometry from $L^2(\R^3,|z|^{-1}dz)$ into $L^2(\R^4)$. Its image is the closed subspace $L^2_{\mathrm{inv}}(\R^4)$ of phase-invariant functions, because the phase-invariant functions are exactly the functions of the form $u\circ\KS$ (Section~\ref{sec:ks}). The phase rotation $\xi\mapsto e^{i\theta}\xi$ multiplies each number state $\Phi_{\mathbf k}$ by a phase (Section~\ref{sec:modes}), so $L^2_{\mathrm{inv}}(\R^4)$ is also the closed span of the phase-invariant states $\Phi_{\mathbf k}$. The next lemma shows that $P$ maps the energy norm on $\R^3$ to the quadratic form of the oscillator $K$ of Theorem~\ref{thm:ks}.

\begin{lemma}\label{lem:KSenergy}
For every $u\in H^1(\R^3)$,
\begin{equation*}
\frac18\int_{\R^4}|\nabla(Pu)|^2\,dX+\frac12\int_{\R^4}\rho\,|Pu|^2\,dX=\frac12\int_{\R^3}\big(|\nabla u|^2+|u|^2\big)\,dz .
\end{equation*}
The left side is the quadratic form $\langle Pu,KPu\rangle$ of $K=-\frac18\Delta_{\R^4}+\frac12\rho$.
\end{lemma}

\begin{proof}
Let $D\KS(X)$ be the $3\times4$ derivative of $\KS$ at $X$. Its rows are the gradients $\nabla z_i$ in the proof of Lemma~\ref{lem:KSlaplacian}, so $D\KS(X)\,D\KS(X)^t=4\rho\,I_3$. The chain rule gives $\nabla(u\circ\KS)=D\KS^t\,(\nabla u)\circ\KS$ almost everywhere; for $u\in H^1(\R^3)$ it applies because $\KS$ is smooth and its derivative has rank $3$ at every $X\neq0$. Hence $|\nabla(u\circ\KS)(X)|^2=4\rho\,|\nabla u(\KS(X))|^2=4\,|\KS(X)|\,|\nabla u(\KS(X))|^2$. Lemma~\ref{lem:KSmeasure}, applied to $G(z)=4|z|\,|\nabla u(z)|^2$ and to $G(z)=|z|\,|u(z)|^2$, gives
\begin{equation*}
\int_{\R^4}|\nabla(Pu)|^2\,dX=\frac{4}{\pi}\cdot\frac{\pi}{4}\int_{\R^3}4\,|\nabla u|^2\,dz,\qquad\int_{\R^4}\rho\,|Pu|^2\,dX=\frac{4}{\pi}\cdot\frac{\pi}{4}\int_{\R^3}|u|^2\,dz .
\end{equation*}
Multiplying the first identity by $\frac18$, the second by $\frac12$, and adding proves the lemma.
\end{proof}

The next proposition combines Theorems~\ref{thm:fock} and~\ref{thm:ks} with Lemmas~\ref{lem:Tnorms} and~\ref{lem:KSmeasure}. Here $A=\sqrt{-\Delta_{S^3}+1}$ acts on $\mathcal H_{n-1}$ by multiplication by $n$ (Corollary~\ref{cor:pw}).

\begin{proposition}\label{prop:PT}
Let $f$ be a finite sum of spherical harmonics on $S^3$. Then $PTf$ is phase invariant, $KPTf=PTAf$, and
\begin{equation*}
\|PTf\|^2=\langle f,A^{-1}f\rangle .
\end{equation*}
In particular, $\|PTf\|^2=\|f\|^2/n$ if $f\in\mathcal H_{n-1}$.
\end{proposition}

\begin{proof}
The first two claims are linear in $f$, so it suffices to prove them for $f\in\mathcal H_{n-1}$. Put $u=Tf$. By Theorem~\ref{thm:fock}, $u$ solves the rescaled equation \eqref{eq:rescaled} with $p_0=1/n$. By Theorem~\ref{thm:ks}, $Pu$ is phase invariant and $KPu=nPu$; since $Af=nf$, this is $KPTf=PTAf$. Testing the weak form of \eqref{eq:rescaled} against $u$ gives
\begin{equation*}
\int_{\R^3}\big(|\nabla u|^2+|u|^2\big)\,dz=2n\int_{\R^3}|u|^2\,\frac{dz}{|z|}.
\end{equation*}
By \eqref{eq:energyT}, the left side is $2\|f\|^2$, and by Lemma~\ref{lem:KSmeasure}, the right side is $2n\|Pu\|^2$. Hence $\|PTf\|^2=\|f\|^2/n$. For a general finite sum $f=\sum_nf_n$ with $f_n\in\mathcal H_{n-1}$, the functions $PTf_n$ are eigenfunctions of the self-adjoint operator $K$ with distinct eigenvalues $n$, so they are orthogonal, and $\|PTf\|^2=\sum_n\|f_n\|^2/n=\langle f,A^{-1}f\rangle$.
\end{proof}

Proposition~\ref{prop:PT} gives the norm of $PTf$ but not its coefficients in the number states. The next subsection computes these coefficients.

\subsection{Wigner $D$-functions are circular number states}\label{sec:wigner}
Theorems~\ref{thm:fock} and~\ref{thm:ks} identify the spaces $\mathcal H_{n-1}$, $\mathcal E_{E_n}$, and $\mathcal V_n$, but they do not determine which vector of $\mathcal V_n$ is the image of a given harmonic. The quantum Fourier transform reads the labels $2j,2m,2n$ from the occupation numbers, so it requires the image of each normalized Wigner $D$-function, including its phase. Symmetry determines these images only in part. The functions $\Phi^j_{mn}$ are the joint eigenfunctions of the rotations in the planes of $\zeta_1=x_0-ix_3$ and $\zeta_2=x_2-ix_1$ (Lemma~\ref{lem:jacobi}). The rotation in the plane of $\zeta_2$ is generated by $L_3$, which the KS map turns into phase rotations of $\xi_1$ and $\xi_2$, but the rotation in the plane of $\zeta_1$ is generated by the Runge--Lenz component $M_3$, the hidden symmetry of the hydrogen atom~\cite{BI66}, and even both symmetries would fix the images only up to phases. We therefore compute the images directly. The inverse Fock map sends the point mass at $\mathcal P(p)$ to a multiple of the plane wave $e^{ip\cdot z}$, and because the KS map is quadratic, the KS lift of a plane wave is a Gaussian on $\R^4$, whose coefficients in the number states have a closed-form generating function.

The result is the identity on which the whole paper rests: the inverse Fock map followed by the KS lift sends each $\Phi^j_{mn}$ to a multiple of a single number state of the four circular modes of Section~\ref{sec:modes}. For $j\in\{0,\frac12,1,\dots\}$ and $-j\le m,n\le j$ with $j-m,\,j-n\in\Z$, put
\begin{equation}\label{eq:kjmn}
\mathbf k(j,m,n)=(j+m,\ j-m,\ j+n,\ j-n)\in\N^4 .
\end{equation}
By \eqref{eq:hk}, $\Phi_{\mathbf k(j,m,n)}$ is phase invariant and $h_{\mathbf k(j,m,n)}=2j+1$. Conversely, every phase-invariant occupation $\mathbf k$ equals $\mathbf k(j,m,n)$ for exactly one triple, namely $j=\frac12(k_{b,1}+k_{b,2})$, $m=\frac12(k_{b,1}-k_{b,2})$, and $n=\frac12(k_{c,1}-k_{c,2})$. The correspondence between hydrogen states and states of four oscillators under the KS map is classical~\cite{KS65,KRN86,FMW09}, and Theorem~\ref{thm:wigner} below makes it explicit for the normalized Wigner $D$-functions. The formula \eqref{eq:T} defines $Tf$ for every bounded measurable function $f$ on $S^3$, and the proof of Theorem~\ref{thm:wigner} shows that $PTf\in L^2(\R^4)$ for such $f$.

\begin{theorem}\label{thm:wigner}
Let $f$ be a bounded measurable function on $S^3$, and let $c^j_{mn}=\langle\Phi^j_{mn},f\rangle$. Then
\begin{equation*}
PTf=\sum_{j\in\frac12\N}\ \sum_{m,n=-j}^j\frac{c^j_{mn}}{\sqrt{2j+1}}\,\Phi_{\mathbf k(j,m,n)}\qquad\text{in }L^2(\R^4).
\end{equation*}
In particular, $\sqrt{2j+1}\,PT\Phi^j_{mn}=\Phi_{\mathbf k(j,m,n)}$ for all $j$ and $-j\le m,n\le j$.
\end{theorem}

Theorem~\ref{thm:wigner} sends the row index $m$ of the $D$-function to the modes $b_1,b_2$ and the column index $n$ to the modes $c_1,c_2$. The number states of $b_1,b_2$ with $2j$ quanta are
\begin{equation*}
\frac{(b_1^\dagger)^{j+m}(b_2^\dagger)^{j-m}}{\sqrt{(j+m)!\,(j-m)!}}\,\Phi_{\mathbf 0}=e^j_m(b_1^\dagger,b_2^\dagger)\,\Phi_{\mathbf 0},
\end{equation*}
that is, the basis vectors $e^j_m$ with $w$ replaced by $(b_1^\dagger,b_2^\dagger)$, applied to $\Phi_{\mathbf 0}$. This is the Schwinger oscillator realization of the spin-$j$ representation~\cite{Schw52}, and the same holds for $c_1,c_2$. The factor $(2j+1)^{-1/2}$ is the factor $1/\sqrt n$ of Proposition~\ref{prop:PT}, with $n=2j+1$. The oscillator $K$ acts on $\Phi_{\mathbf k(j,m,n)}$ by multiplication by $2j+1$, by \eqref{eq:hk}, so $K^{1/2}$ removes this factor: the normalized map $B=K^{1/2}PT$ of Section~\ref{sec:normalized} sends $\Phi^j_{mn}$ to $\Phi_{\mathbf k(j,m,n)}$ (Proposition~\ref{prop:B}).

\begin{proof}[Proof of Theorem~\ref{thm:wigner}]
The proof compares two classical generating functions. For $u,v\in\C^2$ write $u\cdot v=u_1v_1+u_2v_2$, without complex conjugation, and for $\mathbf k\in\N^4$ write $\mathbf k!=k_{b,1}!\,k_{b,2}!\,k_{c,1}!\,k_{c,2}!$ and $\beta^{\mathbf k_b}\gamma^{\mathbf k_c}=\beta_1^{k_{b,1}}\beta_2^{k_{b,2}}\gamma_1^{k_{c,1}}\gamma_2^{k_{c,2}}$.

\emph{Coherent states.} For $\beta,\gamma\in\C^2$, the Gaussian $E_{\beta,\gamma}(X)=\frac2\pi\exp\big(-|\xi|^2+\sqrt2\,(\beta\cdot\bar\xi+\gamma\cdot\xi)-\beta\cdot\gamma\big)$ satisfies $b_jE_{\beta,\gamma}=\beta_jE_{\beta,\gamma}$, $c_jE_{\beta,\gamma}=\gamma_jE_{\beta,\gamma}$, and $\langle\Phi_{\mathbf 0},E_{\beta,\gamma}\rangle=1$, so $E_{\beta,\gamma}=\sum_{\mathbf k}(\mathbf k!)^{-1/2}\beta^{\mathbf k_b}\gamma^{\mathbf k_c}\,\Phi_{\mathbf k}$~\cite{Bar61}. Hence, for $\psi\in L^2(\R^4)$, the Bargmann transform
\begin{equation*}
\mathfrak B\psi(\beta,\gamma)=\langle E_{\bar\beta,\bar\gamma},\psi\rangle=\frac2\pi\int_{\R^4}e^{-|\xi|^2+\sqrt2(\beta\cdot\xi+\gamma\cdot\bar\xi)-\beta\cdot\gamma}\,\psi(X)\,dX=\sum_{\mathbf k}\frac{\langle\Phi_{\mathbf k},\psi\rangle}{\sqrt{\mathbf k!}}\,\beta^{\mathbf k_b}\gamma^{\mathbf k_c}
\end{equation*}
is an entire function whose Taylor coefficients are the coefficients of $\psi$ in the number states.

\emph{The $D$-functions.} By the binomial theorem and \eqref{eq:Ddef}, $(\beta^tG\gamma)^{2j}/(2j)!=\sum_{m,n}D^j_{mn}(G)\,e^j_m(\beta)\,e^j_n(\gamma)$ for every complex $2\times2$ matrix $G$~\cite{Bar62}, and $e^j_m(\beta)\,e^j_n(\gamma)=(\mathbf k!)^{-1/2}\beta^{\mathbf k_b}\gamma^{\mathbf k_c}$ with $\mathbf k=\mathbf k(j,m,n)$ by \eqref{eq:kjmn}. Since $D^j_{mn}$ has real coefficients, $D^j_{mn}(\overline{Q(x)})=(2j+1)^{-1/2}\,\overline{\Phi^j_{mn}(x)}$ by \eqref{eq:Phij}. For $x\in S^3$ the matrix $Q(x)$ is unitary, so $|\beta^t\overline{Q(x)}\gamma|\le|\beta||\gamma|$, and the series over $j$ converges uniformly on $S^3$. Integrating term by term gives
\begin{equation*}
\int_{S^3}f(x)\,e^{\beta^t\overline{Q(x)}\gamma}\,dx=\sum_{j,m,n}\frac{c^j_{mn}}{\sqrt{2j+1}}\,\frac{\beta^{\mathbf k_b}\gamma^{\mathbf k_c}}{\sqrt{\mathbf k!}},\qquad\mathbf k=\mathbf k(j,m,n).
\end{equation*}
Different triples give different $\mathbf k$. Comparing Taylor coefficients, the theorem follows once we show that $PTf\in L^2(\R^4)$ and that $\mathfrak B(PTf)(\beta,\gamma)$ equals the left side.

\emph{The KS lift of a plane wave.} By \eqref{eq:T}, $|\widehat{Tf}|\le|S^3|^{-1/2}\sup|f|\,\Omega^2$, and $\Omega^2=4(1+|p|^2)^{-2}$ is integrable and square integrable on $\R^3$. Hence $Tf(z)=(2\pi)^{-3/2}\int e^{ip\cdot z}\,\widehat{Tf}(p)\,dp$ is bounded and lies in $L^2(\R^3,|z|^{-1}dz)$, and $PTf\in L^2(\R^4)$ by Lemma~\ref{lem:KSmeasure}. Since $\KS(X)$ is the Bloch vector $(\xi^\dagger\sigma_1\xi,\xi^\dagger\sigma_2\xi,\xi^\dagger\sigma_3\xi)$ of $|\xi\rangle\langle\xi|$, the KS lift of the plane wave $e^{ip\cdot z}$ is the Gaussian $e^{i\xi^\dagger(p\cdot\sigma)\xi}$, where $p\cdot\sigma=p_1\sigma_1+p_2\sigma_2+p_3\sigma_3$. The matrix $G=I-ip\cdot\sigma$ is normal with eigenvalues $1\mp i|p|$, so the Gaussian integral $\int_{\R^4}e^{-\xi^\dagger G\xi+u\cdot\xi+v\cdot\bar\xi}\,dX=\pi^2(\det G)^{-1}e^{u^tG^{-1}v}$ applies with $u=\sqrt2\beta$ and $v=\sqrt2\gamma$. By Fubini's theorem, which applies because the kernel of $\mathfrak B$ is integrable in $X$ and $\widehat{Tf}$ is integrable in $p$,
\begin{equation*}
\mathfrak B(PTf)(\beta,\gamma)=\frac{2}{\sqrt\pi}\,(2\pi)^{-3/2}\int_{\R^3}\widehat{Tf}(p)\,\frac{2\pi}{\det G}\,e^{\beta^t(2G^{-1}-I)\gamma}\,dp .
\end{equation*}
Since $(p\cdot\sigma)^2=|p|^2I$, we have $\det G=1+|p|^2=2/\Omega(p)$ and $2G^{-1}-I=\big((1-|p|^2)I+2i\,p\cdot\sigma\big)/(1+|p|^2)$, which is $\overline{Q(\mathcal P(p))}$ by \eqref{eq:Q} and the definition of $\mathcal P$; in other words, the stereographic projection is a Cayley transform. Inserting \eqref{eq:T} and changing variables by $dp=|S^3|\,\Omega^{-3}dx$ (Lemma~\ref{lem:stereo}), the powers of $\Omega$ cancel, and the constant $\frac{2}{\sqrt\pi}(2\pi)^{-3/2}\pi|S^3|^{1/2}$ equals $1$ because $|S^3|=2\pi^2$. Hence $\mathfrak B(PTf)(\beta,\gamma)=\int_{S^3}f(x)\,e^{\beta^t\overline{Q(x)}\gamma}\,dx$, which proves the expansion. For $f=\Phi^j_{mn}$, the Schur orthogonality relations give $c^{j'}_{m'n'}=\delta_{jj'}\delta_{mm'}\delta_{nn'}$, which proves the last claim.
\end{proof}

\section{A quantum algorithm for the Fock and KS correspondence}\label{sec:algorithm}
This section gives a quantum algorithm that maps a function $f$ on $S^3$ to the state whose amplitude on $|\mathbf k(j,m,n)\rangle$ is the coefficient of $f$ on the normalized Wigner $D$-function $\Phi^j_{mn}$, where $\mathbf k(j,m,n)$ of \eqref{eq:kjmn} lists occupation numbers of the four circular modes of Section~\ref{sec:modes}. The input may be a superposition of spherical harmonics of many degrees; the harmonics of degree $n-1$ correspond to the hydrogen states with principal label $n$. The algorithm is unitary and does not use the degrees of the components of $f$. The main result is Theorem~\ref{thm:exact}, which states that Algorithm~\ref{alg:fockks} is exact when the registers that hold functions are described in the continuum; finite registers are treated in Section~\ref{sec:finite}.

The algorithm has three steps. Step~1 applies the Fock and KS maps. By Proposition~\ref{prop:PT}, the composition $PT$ of these maps multiplies the norm of each component of degree $n-1$ by $1/\sqrt n$, so Step~1 also keeps the gradient of the intermediate function $Tf$, which carries the missing norm (Section~\ref{sec:normalized}). After the KS lift, a rotation of a two-qubit auxiliary register, controlled by the position, turns the function and its gradient into four ladder-shifted states (Section~\ref{sec:rotation}). Step~2 writes the occupation numbers of these states in binary with quantum Hermite transforms. Step~3 undoes the ladder shifts by integer arithmetic and returns the auxiliary register to $|0\rangle$ by a rotation controlled by the occupation numbers. Section~\ref{sec:alg} states the algorithm, with a circuit diagram in Figure~\ref{fig:fockks} and the state after each operation in Table~\ref{tab:fockks}. Theorem~\ref{thm:exact} is proved in Section~\ref{sec:correctness}, and the algorithm is applied to three inputs in Section~\ref{sec:examples}.

\subsection{The norm defect and its resolution}\label{sec:normalized}
By Proposition~\ref{prop:PT}, the map $PT$ multiplies the norm of the component of $f$ in $\mathcal H_{n-1}$ by $1/\sqrt n$. A circuit therefore cannot implement $PT$, and normalizing its output distorts the relative weights of different shells: if $f_1\in\mathcal H_0$ and $f_2\in\mathcal H_1$ are unit vectors, then $PT(f_1+f_2)/\|PT(f_1+f_2)\|$ has weights $2/3$ and $1/3$ on the two shells. The algorithm instead implements the normalized map
\begin{equation}\label{eq:B}
Bf=K^{1/2}PTf,
\end{equation}
defined first on finite sums of spherical harmonics. By Proposition~\ref{prop:PT}, $B=PTA^{1/2}$, so $Bf=\sqrt n\,PTf$ for $f\in\mathcal H_{n-1}$. The next proposition states that $B$ is unitary and maps each normalized Wigner $D$-function to a single number state.

\begin{proposition}\label{prop:B}
The map $B$ extends to a unitary from $L^2(S^3)$ onto $L^2_{\mathrm{inv}}(\R^4)$, and $B$ maps $\mathcal H_{n-1}$ onto $\mathcal V_n$ for every $n\ge1$. Moreover, $B\Phi^j_{mn}=\Phi_{\mathbf k(j,m,n)}$ for all $j$ and $-j\le m,n\le j$.
\end{proposition}

\begin{proof}
\emph{Proof of unitarity.} Let $f\in\mathcal H_{n-1}$. By Proposition~\ref{prop:PT}, $PTf$ is a phase-invariant eigenfunction of $K$ with eigenvalue $n$, so $Bf=\sqrt n\,PTf\in\mathcal V_n$ and $\|Bf\|^2=n\|PTf\|^2=\|f\|^2$. The images of different spaces $\mathcal H_{n-1}$ lie in different eigenspaces of $K$ and are orthogonal, so $B$ preserves the norm of finite sums and extends to an isometry on $L^2(S^3)$. Since $\dim\mathcal H_{n-1}=n^2=\dim\mathcal V_n$ by Theorem~\ref{thm:ks}, $B$ maps $\mathcal H_{n-1}$ onto $\mathcal V_n$. Finally, $L^2_{\mathrm{inv}}(\R^4)$ is the closed span of the phase-invariant states $\Phi_{\mathbf k}$, which by \eqref{eq:hk} is the closed span of the spaces $\mathcal V_n$, so $B$ is onto.

\emph{Proof of the image of $\Phi^j_{mn}$.} By Theorem~\ref{thm:wigner} and \eqref{eq:hk}, $B\Phi^j_{mn}=K^{1/2}(2j+1)^{-1/2}\Phi_{\mathbf k(j,m,n)}=\Phi_{\mathbf k(j,m,n)}$.
\end{proof}

The norm identities of Section~\ref{sec:norms} show where the missing norm is. By Lemma~\ref{lem:KSenergy} and \eqref{eq:energyT},
\begin{equation}\label{eq:defect}
\|Bf\|^2=\langle PTf,KPTf\rangle=\frac12\int_{\R^3}\big(|Tf|^2+|\nabla Tf|^2\big)\,dz=\|f\|^2 .
\end{equation}
The KS lift of $Tf$ alone has the smaller norm $\|PTf\|$, so the norm that $PT$ loses is carried by the gradient of $Tf$, which the Fock map keeps and the scalar KS lift $P$ discards. The algorithm therefore keeps the four functions $2^{-1/2}(Tf,\partial_1Tf,\partial_2Tf,\partial_3Tf)$, whose total squared norm is $\|f\|^2$ by \eqref{eq:defect}, on a two-qubit auxiliary register. These functions can be prepared by a unitary. In momentum space they are $2^{-1/2}(1,ip_1,ip_2,ip_3)\,\widehat{Tf}(p)$, which by \eqref{eq:T} equals the unit vector $(1+|p|^2)^{-1/2}(1,ip_1,ip_2,ip_3)$ of $\C^4$ times the function $|S^3|^{-1/2}\Omega(p)^{3/2}f(\mathcal P(p))$, and this function has norm $\|f\|$ by Lemma~\ref{lem:stereo}. After the KS lift, the rotation of Section~\ref{sec:rotation} turns the four functions into the four ladder-shifted states $\Lambda PTf$, where
\begin{equation}\label{eq:D}
\Lambda\varphi=\frac{1}{\sqrt2}\Big(b_1\varphi\otimes|0\rangle+b_2\varphi\otimes|1\rangle+b_1^\dagger\varphi\otimes|2\rangle+b_2^\dagger\varphi\otimes|3\rangle\Big)
\end{equation}
for $\varphi$ in the span of the number states $\Phi_{\mathbf k}$, and $|0\rangle,\dots,|3\rangle$ is the basis of the auxiliary register. Since $\Lambda^\dagger\Lambda=\frac12\sum_{j=1}^2(b_j^\dagger b_j+b_jb_j^\dagger)=N_b+1$, which equals $K$ on phase-invariant functions by \eqref{eq:hk}, the total squared norm of the four states is $\langle PTf,KPTf\rangle=\|f\|^2$.

In the basis of number states, the state $b_jPTf$ has the occupations of $PTf$ with $k_{b,j}$ lowered by one, multiplied by $\sqrt{k_{b,j}}$, and $b_j^\dagger PTf$ has $k_{b,j}$ raised by one, multiplied by $\sqrt{k_{b,j}+1}$. Once the occupation numbers are written in binary, integer arithmetic therefore undoes the shifts. Afterwards, the four branches that come from $\Phi_{\mathbf k}$ all hold $|\mathbf k\rangle$, and their squared norms sum to $\frac12\big(k_{b,1}+k_{b,2}+(k_{b,1}+1)+(k_{b,2}+1)\big)=h_{\mathbf k}$ times the squared coefficient of $PTf$ on $\Phi_{\mathbf k}$. Hence the component on $|\mathbf k\rangle$ is $\gamma_{\mathbf k}|A_{\mathbf k}\rangle$. Here $\gamma_{\mathbf k}$ is $\sqrt{h_{\mathbf k}}$ times that coefficient, which is the coefficient of $Bf$ on $\Phi_{\mathbf k}$ by \eqref{eq:B}, and $|A_{\mathbf k}\rangle$ is a unit vector of the auxiliary register that depends on $\mathbf k$, given in \eqref{eq:Ak} below. A rotation controlled by $\mathbf k$ maps $|A_{\mathbf k}\rangle$ to $|0\rangle$, and the output is $Bf$ in the occupation basis.

Every step of this construction is unitary, so the algorithm succeeds with probability one. Applying $K^{1/2}$ to $PTf$ directly would instead require postselection. One would prepare $PTf$, whose norm is smaller than $\|f\|$, in a flagged branch, and then apply $K^{1/2}$ by a block encoding of $(K/\alpha)^{1/2}$, for example by quantum singular value transformation~\cite{GSLW19}. On inputs of degree at most $D$, the operator $K$ has eigenvalues up to $D+1$, so $\alpha\ge D+1$. The successful branch then holds $\alpha^{-1/2}Bf$, of squared norm $\|f\|^2/\alpha$. Amplitude amplification therefore requires $\Omega(\sqrt D)$ repetitions of the whole circuit, and the gate count becomes polynomial in $D$.

\subsection{The position-controlled rotation}\label{sec:rotation}
The rotation that produces the ladder-shifted states \eqref{eq:D} comes from the chain rule. The modes $b_j$ and $b_j^\dagger$ are first-order differential operators, so they act on a KS lift $u\circ\KS$ through the first derivatives of $u$ and of $\KS$. In the complex coordinates $\xi_j=x_j+iy_j$ of Section~\ref{sec:modes}, with $\partial_{\xi_j}=\frac12(\partial_{x_j}-i\partial_{y_j})$ and $\partial_{\bar\xi_j}=\frac12(\partial_{x_j}+i\partial_{y_j})$, the definitions of the circular modes give
\begin{equation*}
b_j=\frac{1}{\sqrt2}\big(\xi_j+\partial_{\bar\xi_j}\big),\qquad b_j^\dagger=\frac{1}{\sqrt2}\big(\bar\xi_j-\partial_{\xi_j}\big).
\end{equation*}
The KS map of Section~\ref{sec:ks} satisfies $z_1+iz_2=2\bar\xi_1\xi_2$, $z_1-iz_2=2\xi_1\bar\xi_2$, and $z_3=\xi_1\bar\xi_1-\xi_2\bar\xi_2$, so
\begin{align*}
\partial_{\bar\xi_1}(z_1,z_2,z_3)&=(\xi_2,-i\xi_2,\xi_1),&\partial_{\bar\xi_2}(z_1,z_2,z_3)&=(\xi_1,i\xi_1,-\xi_2),\\
\partial_{\xi_1}(z_1,z_2,z_3)&=(\bar\xi_2,i\bar\xi_2,\bar\xi_1),&\partial_{\xi_2}(z_1,z_2,z_3)&=(\bar\xi_1,-i\bar\xi_1,-\bar\xi_2).
\end{align*}
The coefficients of the chain rule form the rows of the matrix
\begin{equation}\label{eq:V}
V(X)=\frac{1}{\sqrt2\,|X|}\begin{pmatrix}\xi_1&\xi_2&-i\xi_2&\xi_1\\ \xi_2&\xi_1&i\xi_1&-\xi_2\\ \bar\xi_1&-\bar\xi_2&-i\bar\xi_2&-\bar\xi_1\\ \bar\xi_2&-\bar\xi_1&i\bar\xi_1&\bar\xi_2\end{pmatrix}\quad(X\neq0),\qquad V(0)=I .
\end{equation}
Its columns act on the auxiliary states $|0\rangle,\dots,|3\rangle$, which hold a function and its three derivatives before the rotation, and its rows give the states $|0\rangle,\dots,|3\rangle$ of \eqref{eq:D}, which hold the branches $b_1,b_2,b_1^\dagger,b_2^\dagger$ after it. The factor $1/(\sqrt2|X|)$ makes the rows unit vectors. The value at $X=0$ does not affect the algorithm, because $\{0\}$ is a null set. The next lemma states that $V(X)$ is unitary and that it maps the lifted function and its gradient to the four ladder-shifted states.

\begin{lemma}\label{lem:V}
For every $X\in\R^4$, the matrix $V(X)$ is unitary. Let $\psi$ be smooth on $\R^3\setminus\{0\}$. For every $X\neq0$,
\begin{equation*}
V(X)\,\sqrt{\tfrac{2}{\pi}}\,|X|\,\big(\psi,\partial_1\psi,\partial_2\psi,\partial_3\psi\big)^t(\KS(X))=(\Lambda P\psi)(X),
\end{equation*}
where $(\Lambda P\psi)(X)\in\C^4$ lists the values at $X$ of the four components $2^{-1/2}b_1P\psi$, $2^{-1/2}b_2P\psi$, $2^{-1/2}b_1^\dagger P\psi$, $2^{-1/2}b_2^\dagger P\psi$ of \eqref{eq:D}.
\end{lemma}

\begin{proof}
\emph{Proof of unitarity.} For $X\neq0$, each row of $V(X)$ has squared norm $2(|\xi_1|^2+|\xi_2|^2)/(2|X|^2)=1$. The inner products of distinct rows vanish by direct computation; for example, the inner product of the first two rows is $\xi_1\bar\xi_2+\xi_2\bar\xi_1+(-i\xi_2)\overline{(i\xi_1)}-\xi_1\bar\xi_2=0$, and that of the first and third rows is $\xi_1^2-\xi_2^2+(-i\xi_2)(i\xi_2)-\xi_1^2=0$.

\emph{Proof of the output.} By the chain rule $\partial(u\circ\KS)=\sum_a(\partial_au)\circ\KS\;\partial z_a$ and the derivatives of $z$ above, for every $u$ smooth on $\R^3\setminus\{0\}$ and every $X\neq0$, with $u$ and $\partial_au$ evaluated at $\KS(X)$,
\begin{align*}
b_1(u\circ\KS)&=\tfrac{1}{\sqrt2}\big(\xi_1\,u+\xi_2\,\partial_1u-i\xi_2\,\partial_2u+\xi_1\,\partial_3u\big),\\
b_2(u\circ\KS)&=\tfrac{1}{\sqrt2}\big(\xi_2\,u+\xi_1\,\partial_1u+i\xi_1\,\partial_2u-\xi_2\,\partial_3u\big),\\
b_1^\dagger(u\circ\KS)&=\tfrac{1}{\sqrt2}\big(\bar\xi_1\,u-\bar\xi_2\,\partial_1u-i\bar\xi_2\,\partial_2u-\bar\xi_1\,\partial_3u\big),\\
b_2^\dagger(u\circ\KS)&=\tfrac{1}{\sqrt2}\big(\bar\xi_2\,u-\bar\xi_1\,\partial_1u+i\bar\xi_1\,\partial_2u+\bar\xi_2\,\partial_3u\big).
\end{align*}
The rows of $V(X)$ are the coefficient vectors of these four formulas divided by $\sqrt2|X|$. Applying a row to $\sqrt{2/\pi}\,|X|\,(\psi,\nabla\psi)(\KS(X))$ therefore gives $\sqrt{2/\pi}\;b(\psi\circ\KS)(X)=2^{-1/2}\,(bP\psi)(X)$ for the corresponding operator $b$, by the definition \eqref{eq:P} of $P$.
\end{proof}

\subsection{The algorithm}\label{sec:alg}
\paragraph{Input and output.} The input is a spatial register that holds a function $f\in L^2(S^3)$ with $\|f\|=1$, encoded on a grid as in \eqref{eq:fgrid} below. Write $Bf=\sum_{\mathbf k}\gamma_{\mathbf k}\Phi_{\mathbf k}$, where the sum runs over the phase-invariant occupations, $k_{b,1}+k_{b,2}=k_{c,1}+k_{c,2}$. The output is
\begin{equation}\label{eq:target}
|0\rangle_{\mathrm{aux}}\otimes\sum_{\mathbf k}\gamma_{\mathbf k}|\mathbf k\rangle_R ,
\end{equation}
where $R$ is an occupation register that holds $\mathbf k=(k_{b,1},k_{b,2},k_{c,1},k_{c,2})\in\N^4$ in binary. By Proposition~\ref{prop:B}, the map from $f$ to \eqref{eq:target} is unitary.

\paragraph{Grid encoding.} On a finite register, the input is the sampled state
\begin{equation}\label{eq:fgrid}
|f\rangle=\sum_{x\in G_{S^3}}\sqrt{w_x}\,f(x)\,|x_1,x_2,x_3\rangle ,
\end{equation}
where $G_{S^3}$ is a finite grid of points of $S^3$, each point $x$ is stored by its three coordinates $(x_1,x_2,x_3)$ in a chart of $S^3$, and the quadrature weights $w_x>0$ satisfy $\sum_xw_x|f(x)|^2\approx\|f\|^2$ for the functions considered. The input grid is chosen in stereographic coordinates, $G_{S^3}=\mathcal P(G_p)$ for a uniform grid $G_p$ of $\R^3$, with weights for which \eqref{eq:fgrid} is the state of the samples on $G_p$ of the function $g$ of (S1) below, so (S1) does not change the register. Every later function is held as samples on a uniform grid of a box. The Fourier transform in (S3) and the Hermite transforms in Step~2 act on such grids directly. The KS lift (S4) maps functions on $\R^3$ to functions on $\R^4$; the circuit implements it by adding a register that holds the angle along the circle orbits of $\KS$ and then changing coordinates from $(z,\gamma)$ to $X$ with the resampling theorem (Lemma~\ref{lem:circle}). The grids and the error analysis are given in Section~\ref{sec:finitefk}. The rest of this section describes the algorithm in the continuum.

\paragraph{Registers.} The spatial register holds a function on $S^3$, then on $\R^3$ in momentum and in position coordinates, and then on $\R^4$; Step~2 turns it into the occupation register $R$. The auxiliary register has a sign qubit $s\in\{-,+\}$ and an index qubit $i\in\{1,2\}$, and we write $|0\rangle,|1\rangle,|2\rangle,|3\rangle$ for its basis states $|{-},1\rangle,|{-},2\rangle,|{+},1\rangle,|{+},2\rangle$. Together, the spatial and auxiliary registers hold a function with values in $\C^4$. The meaning of its four components changes once, at (S5), as listed in Table~\ref{tab:aux}: after (S5), the state $|s,i\rangle$ records that a quantum was removed from ($s={-}$) or added to ($s={+}$) the mode $b_i$. Step~3 uses $h_{\mathbf k}=k_{b,1}+k_{b,2}+1$, the unit vector $\mathbf e_j$ of the entry $k_{b,j}$, and the auxiliary state
\begin{equation}\label{eq:Ak}
|A_{\mathbf k}\rangle=\sum_{j=1}^2\left(\sqrt{\frac{k_{b,j}}{2h_{\mathbf k}}}\,|{-},j\rangle+\sqrt{\frac{k_{b,j}+1}{2h_{\mathbf k}}}\,|{+},j\rangle\right),
\end{equation}
which is a unit vector because its squared amplitudes sum to $(2k_{b,1}+2k_{b,2}+2)/(2h_{\mathbf k})=1$.

\begin{table}[ht]
\centering
\renewcommand{\arraystretch}{1.15}
\begin{tabular}{@{}lcccc@{}}
\toprule
Basis state of the auxiliary register & $|0\rangle=|{-},1\rangle$ & $|1\rangle=|{-},2\rangle$ & $|2\rangle=|{+},1\rangle$ & $|3\rangle=|{+},2\rangle$ \\
\midrule
Component before (S5) & $\psi$ & $\partial_1\psi$ & $\partial_2\psi$ & $\partial_3\psi$ \\
Branch after (S5) & $b_1$ & $b_2$ & $b_1^\dagger$ & $b_2^\dagger$ \\
\bottomrule
\end{tabular}
\caption{Meaning of the auxiliary register in Algorithm~\ref{alg:fockks}, with $\psi=Tf$ in Step~1. Before (S5), the four components hold, up to a common factor, a function on $\R^3$ and its partial derivatives, in momentum or in position coordinates. After (S5), they hold the four ladder-shifted states of \eqref{eq:D}, and only then do the labels $|s,i\rangle$ describe the branches.}
\label{tab:aux}
\end{table}

\paragraph{Tools.} Step 2 uses two tools. The first is the quantum Hermite transform of Lemma~\ref{lem:QHT} below. In the coordinates $X'=\sqrt2X$, each $a_k=(X'_k+\partial_{X'_k})/\sqrt2$ is the annihilation operator of a standard oscillator, with Hermite functions $\psi_s$ as eigenfunctions; we fix their phases by $a\psi_s=\sqrt s\,\psi_{s-1}$. We write $L_H$ for the number of points of the grid, to distinguish it from the degree bound $L$ of Section~\ref{sec:finite}. On the grid with $x_j=j\sqrt{2\pi/L_H}$, let $|\psi_s^{(L_H)}\rangle=(2\pi/L_H)^{1/4}\sum_{j=-L_H/2}^{L_H/2-1}\psi_s(x_j)|j\rangle$.

\begin{lemma}[Quantum Hermite transform~{\cite[Theorem~19]{JIS25}}]\label{lem:QHT}
Let $0<\varepsilon<1$, and let $N$ be an integer with $N>\log_2(1/\varepsilon)$. There is an absolute constant $c$ such that the following holds for every power of two $L_H\ge cN^{9/4}\varepsilon^{-13/4}$ with $L_H=\operatorname{poly}(N,1/\varepsilon)$: a quantum circuit with $O\big((\log L_H)^3\log(1/\varepsilon)\big)$ one- and two-qubit gates maps $\sum_{s<N}\alpha_s|s\rangle$ to $\sum_{s<N}\alpha_s(-1)^s|\psi_s^{(L_H)}\rangle$ with error $\varepsilon$, for all normalized coefficients $\alpha_s$.
\end{lemma}

The sign $(-1)^s$ comes from the phase convention of~\cite{JIS25}, whose Hermite functions differ from ours by the factor $(-1)^s$. It is removed exactly by a $Z$ gate on the lowest bit of the register that holds $s$, applied before the circuit, and we include this gate in the quantum Hermite transform below. The gate count of Lemma~\ref{lem:QHT} counts arbitrary one- and two-qubit gates. Each of them is a product of a constant number of CNOT gates and single-qubit rotations, and synthesizing each rotation from the Clifford and $T$ gates with error $\varepsilon/(\text{number of rotations})$~\cite{RS16} gives a circuit with $\operatorname{poly}(\log L_H,\log(1/\varepsilon))$ Clifford and $T$ gates and error $2\varepsilon$.

The second tool is a change from circular to Cartesian modes, which is needed because the quantum Hermite transform reads the occupation numbers of the Cartesian modes $a_k$, whereas Theorem~\ref{thm:wigner} uses the circular modes $b_j,c_j$. In each plane $j=1,2$, let $U_{\mathrm{C2R}}$ be the unitary on the states of the two modes $a_{2j-1},a_{2j}$ with
\begin{equation*}
U_{\mathrm{C2R}}\,a_{2j-1}^\dagger\,U_{\mathrm{C2R}}^\dagger=c_j^\dagger,\qquad U_{\mathrm{C2R}}\,a_{2j}^\dagger\,U_{\mathrm{C2R}}^\dagger=b_j^\dagger,\qquad U_{\mathrm{C2R}}\Phi_{\mathbf 0}=\Phi_{\mathbf 0}.
\end{equation*}
By the definition of $b_j$ and $c_j$, $U_{\mathrm{C2R}}=\Theta_jO_j$, where $\Theta_j=e^{i\frac\pi2a_{2j}^\dagger a_{2j}}$ is the phase rotation $a_{2j}^\dagger\mapsto ia_{2j}^\dagger$, and $O_j$ is the beam splitter with $O_ja_{2j-1}^\dagger O_j^\dagger=(a_{2j-1}^\dagger+a_{2j}^\dagger)/\sqrt2$ and $O_ja_{2j}^\dagger O_j^\dagger=(a_{2j-1}^\dagger-a_{2j}^\dagger)/\sqrt2$; both fix $\Phi_{\mathbf 0}$. The algorithm applies $U_{\mathrm{C2R}}^\dagger=O_j^\dagger\Theta_j^\dagger$ with the tools of this paper. The phase rotation $\Theta_j^\dagger$ multiplies the Hermite function $\psi_s$ of the coordinate $X'_{2j}$ by $(-i)^s$, so it is a diagonal phase between an inverse quantum Hermite transform in that coordinate and a quantum Hermite transform. The beam splitter is a change of coordinates: the operators $X_k$ and $\partial_k$, hence $a_k$ and $a_k^\dagger$, transform as vectors under orthogonal changes of coordinates, so $(O_j^\dagger\varphi)(X)=\varphi(MX)$ for functions $\varphi$ of $X=(X_{2j-1},X_{2j})$, where $M=\frac1{\sqrt2}\left(\begin{smallmatrix}1&1\\1&-1\end{smallmatrix}\right)$ is orthogonal and symmetric. On grids, this change of coordinates is implemented by the resampling theorem of Section~\ref{sec:finite}. The next lemma states the result of the change of modes on every number state, including the states that are not phase invariant.

\begin{lemma}[Change of modes]\label{lem:modes}
For every $\mathbf k\in\N^4$, the unitary $U_{\mathrm{C2R}}^\dagger$, applied in both planes, maps $\Phi_{\mathbf k}$ to the Cartesian number state with occupations $(k_{c,1},k_{b,1},k_{c,2},k_{b,2})$ in the coordinates $X_1,\dots,X_4$, with no phase.
\end{lemma}

\begin{proof}
Consider one plane, with modes $a_1,a_2$, and the state $(u!\,v!)^{-1/2}(c^\dagger)^u(b^\dagger)^v\Phi_{\mathbf 0}$ with $u$ quanta in $c$ and $v$ quanta in $b$, where $c^\dagger=\frac1{\sqrt2}(a_1^\dagger+ia_2^\dagger)$ and $b^\dagger=\frac1{\sqrt2}(a_1^\dagger-ia_2^\dagger)$. Since $\Theta^\dagger a_2^\dagger\Theta=-ia_2^\dagger$ and $\Theta^\dagger\Phi_{\mathbf 0}=\Phi_{\mathbf 0}$, the phase rotation $\Theta^\dagger$ replaces $c^\dagger$ by $\frac1{\sqrt2}(a_1^\dagger+a_2^\dagger)$ and $b^\dagger$ by $\frac1{\sqrt2}(a_1^\dagger-a_2^\dagger)$. The beam splitter satisfies $O^\dagger\frac1{\sqrt2}(a_1^\dagger\pm a_2^\dagger)O=a_{1,2}^\dagger$, with the sign $+$ for $a_1^\dagger$, and fixes $\Phi_{\mathbf 0}$, so it maps the state to $(u!\,v!)^{-1/2}(a_1^\dagger)^u(a_2^\dagger)^v\Phi_{\mathbf 0}$, which has $u$ quanta in the first coordinate and $v$ quanta in the second. Both planes are treated in the same way.
\end{proof}

The next theorem states that Algorithm~\ref{alg:fockks} below maps $f$ to the output \eqref{eq:target} exactly.

\begin{theorem}[Normalized Fock--KS transform]\label{thm:exact}
For every $f\in L^2(S^3)$ with $\|f\|=1$, Algorithm~\ref{alg:fockks}, with the registers that hold functions described in the continuum, maps $f\otimes|0\rangle_{\mathrm{aux}}$ to \eqref{eq:target}. No step uses the degrees of the components of $f$.
\end{theorem}

\begin{algorithm}[ht]
\caption{Normalized Fock--KS transform}\label{alg:fockks}
\KwIn{The spatial register in the state $|f\rangle$ of \eqref{eq:fgrid}, for $f\in L^2(S^3)$ with $\|f\|=1$; auxiliary register in $|0\rangle$.}
\KwOut{$|0\rangle_{\mathrm{aux}}\otimes\sum_{\mathbf k}\gamma_{\mathbf k}|\mathbf k\rangle_R$, where $Bf=\sum_{\mathbf k}\gamma_{\mathbf k}\Phi_{\mathbf k}$.}
\BlankLine
\textbf{Step 1: Fock and KS maps.}\\
(S1) Change to stereographic coordinates: replace the samples of $f$ on $G_{S^3}=\mathcal P(G_p)$ by the samples on $G_p$ of $g(p)=|S^3|^{-1/2}\,\Omega(p)^{3/2}f(\mathcal P(p))$\;
(S2) Controlled by $p$, apply to the auxiliary register a unitary $\Upsilon(p)$ with $\Upsilon(p)|0\rangle=(1+|p|^2)^{-1/2}\big(|0\rangle+ip_1|1\rangle+ip_2|2\rangle+ip_3|3\rangle\big)$\;
(S3) Apply the inverse Fourier transform to the spatial register\;
(S4) Lift to $\R^4$: replace the samples on $G_z$ of each function $G$ by the samples on a grid $G_X$ of $\R^4$ of the KS lift $(UG)(X)=\frac{2}{\sqrt\pi}\,|X|\,G(\KS(X))$\;
(S5) Controlled by $X\neq0$, apply $V(X)$ of \eqref{eq:V} to the auxiliary register\;
\BlankLine
\textbf{Step 2: occupation readout.}\\
(H1) In each plane $j=1,2$, apply the inverse quantum Hermite transform to the coordinate $X'_{2j}=\sqrt2X_{2j}$, the phase $(-i)^s$ to the register that holds its occupation number $s$, and the quantum Hermite transform to that register; this applies $\Theta_j^\dagger$\;
(H2) In each plane, change the coordinates $(X_{2j-1},X_{2j})$ to $M(X_{2j-1},X_{2j})$; this applies $O_j^\dagger$\;
(H3) Apply the inverse quantum Hermite transform to each coordinate $X'_k=\sqrt2X_k$, $k=1,\dots,4$, and reorder the integers as $\mathbf k=(k_{b,1},k_{b,2},k_{c,1},k_{c,2})$\;
\BlankLine
\textbf{Step 3: clearing the auxiliary register.}\\
(C1) Controlled by the auxiliary register, apply $|{-},j\rangle|\mathbf m\rangle\mapsto|{-},j\rangle|\mathbf m+\mathbf e_j\rangle$ and $|{+},j\rangle|\mathbf m\rangle\mapsto|{+},j\rangle|\mathbf m-\mathbf e_j\rangle$ for all $\mathbf m\in\Z^4$\;
(C2) Controlled by $\mathbf k$, apply $F_{\mathbf k}^\dagger$, where $F_{\mathbf k}|0\rangle=|A_{\mathbf k}\rangle$: rotate the sign qubit to amplitudes $\sqrt{(h_{\mathbf k}\mp1)/(2h_{\mathbf k})}$ for $s={\mp}$, then, controlled by $s$, rotate the index qubit to amplitudes $\sqrt{k_{b,j}/(h_{\mathbf k}-1)}$ if $s={-}$ and $\sqrt{(k_{b,j}+1)/(h_{\mathbf k}+1)}$ if $s={+}$, using the identity for $s={-}$ when $h_{\mathbf k}=1$; compute and uncompute the angles from $\mathbf k$\;
\end{algorithm}

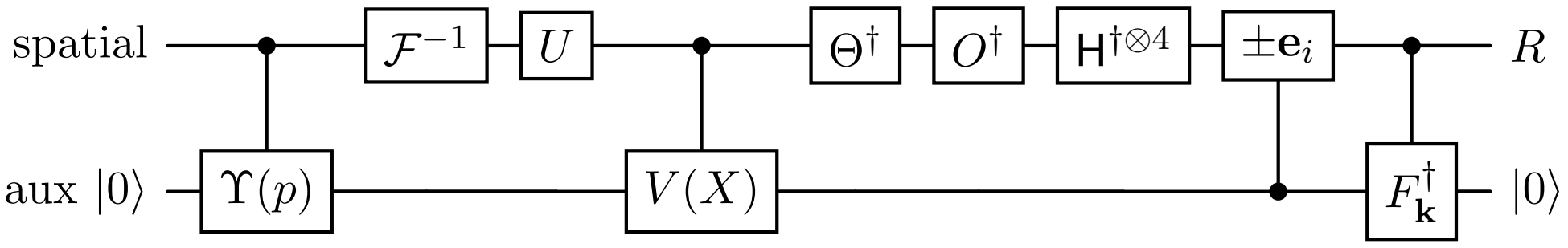
\begin{figure}[ht]
\centering
\begin{quantikz}[column sep=0.28cm,row sep=0.5cm]
\lstick{spatial} & \ctrl{1} & \gate{\mathcal F^{-1}} & \gate{U} & \ctrl{1} & \gate{\Theta^\dagger} & \gate{O^\dagger} & \gate{\mathsf H^{\dagger\otimes4}} & \gate{\pm\mathbf e_i} & \ctrl{1} & \qw\rstick{$R$} \\
\lstick{aux $|0\rangle$} & \gate{\Upsilon(p)} & \qw & \qw & \gate{V(X)} & \qw & \qw & \qw & \ctrl{-1} & \gate{F_{\mathbf k}^\dagger} & \qw\rstick{$|0\rangle$}
\end{quantikz}
\caption{Algorithm~\ref{alg:fockks} as a circuit on the spatial register, which becomes the occupation register $R$ after (H3), and the two-qubit auxiliary register. A dot means that the gate is controlled by the value that the register holds: the momentum $p$ in (S2), the position $X$ in (S5), the auxiliary state $|s,i\rangle$ in (C1), and the occupations $\mathbf k$ in (C2). From left to right: (S2) the rotation $\Upsilon(p)$; (S3) the inverse Fourier transform; (S4) the KS lift $U$; (S5) the rotation $V(X)$; (H1) the phase rotation $\Theta^\dagger=\Theta_1^\dagger\Theta_2^\dagger$, applied as an inverse quantum Hermite transform, a phase, and a quantum Hermite transform; (H2) the change of coordinates $O^\dagger=O_1^\dagger O_2^\dagger$; (H3) four inverse quantum Hermite transforms $\mathsf H^\dagger$; (C1) the shifts by $\pm\mathbf e_i$; (C2) the rotation $F_{\mathbf k}^\dagger$. The change of coordinates (S1) does not act on the register.}
\label{fig:fockks}
\end{figure}

Figure~\ref{fig:fockks} shows Algorithm~\ref{alg:fockks} as a circuit, and Table~\ref{tab:fockks} lists the state after each operation. Only three operations act on the auxiliary register: the rotations $\Upsilon(p)$ and $V(X)$, which are controlled by the momentum and by the position, and the rotation $F_{\mathbf k}^\dagger$, which is controlled by the occupation numbers. The degree of a component of $f$ enters only through $F_{\mathbf k}^\dagger$, as the integer $h_{\mathbf k}-1=k_{b,1}+k_{b,2}$ that the circuit computes from the register $R$. The three rotations are given as products of single-qubit rotations and fixed two-qubit gates in Appendix~\ref{app:rotation}.

\begin{table}[ht]
\centering
\renewcommand{\arraystretch}{1.25}
\small
\begin{tabularx}{\textwidth}{@{}l X@{}}
\toprule
After & State of the spatial and auxiliary registers \\
\midrule
input & $f$ on $S^3$; auxiliary register in $|0\rangle$ \\
(S1) & $g$ on $\R^3$, in momentum coordinates \\
(S2) & $2^{-1/2}\big(\widehat\psi,\ ip_1\widehat\psi,\ ip_2\widehat\psi,\ ip_3\widehat\psi\big)$ \\
(S3) & $2^{-1/2}\big(\psi,\ \partial_1\psi,\ \partial_2\psi,\ \partial_3\psi\big)$ on $\R^3$, in position coordinates \\
(S4) & $\sqrt{2/\pi}\,|X|\,\big(\psi,\ \partial_1\psi,\ \partial_2\psi,\ \partial_3\psi\big)(\KS(X))$ on $\R^4$ \\
(S5) & $\Lambda PTf=2^{-1/2}\big(b_1PTf,\ b_2PTf,\ b_1^\dagger PTf,\ b_2^\dagger PTf\big)$ \\
(H1), (H2) & each number state $\Phi_{\mathbf k'}$ in the four components replaced by the Cartesian number state with occupations $(k'_{c,1},k'_{b,1},k'_{c,2},k'_{b,2})$ \\
(H3) & the state \eqref{eq:shifted}: the occupations of $PTf$ in binary, with $k_{b,j}$ lowered by one on the branch $|{-},j\rangle$ and raised by one on the branch $|{+},j\rangle$ \\
(C1) & $\sum_{\mathbf k}\gamma_{\mathbf k}\,|A_{\mathbf k}\rangle|\mathbf k\rangle$ \\
(C2) & $\sum_{\mathbf k}\gamma_{\mathbf k}\,|0\rangle|\mathbf k\rangle$, the output \eqref{eq:target} \\
\bottomrule
\end{tabularx}
\caption{State after each operation of Algorithm~\ref{alg:fockks}, for a finite sum $f$ of spherical harmonics, with $\psi=Tf$ and $Bf=\sum_{\mathbf k}\gamma_{\mathbf k}\Phi_{\mathbf k}$. A list of four functions gives the components on the auxiliary states $|0\rangle,\dots,|3\rangle$ (Table~\ref{tab:aux}). The states are proved in Section~\ref{sec:correctness}.}
\label{tab:fockks}
\end{table}

\subsection{Proof of Theorem~\ref{thm:exact}}\label{sec:correctness}
Every operation of Algorithm~\ref{alg:fockks} is a linear isometry: (S1), (S3), and (S4) by Lemma~\ref{lem:stereo}, the Plancherel theorem, and Lemma~\ref{lem:KSmeasure}; (S2), (S5), and (C2) because they are unitaries controlled by a value; Step~2 because it consists of unitary transforms; and (C1) because, in the continuum description, the register $R$ holds a vector of $\Z^4$ and (C1) permutes its basis states. It therefore suffices to prove the theorem for finite sums $f$ of spherical harmonics, which are dense in $L^2(S^3)$.

\paragraph{Step 1 outputs $\Lambda PTf$.} Since $(1+|p|^2)^{-1/2}=(\Omega(p)/2)^{1/2}$, after (S2) the component on $|0\rangle$ is $2^{-1/2}\widehat{Tf}(p)$ by \eqref{eq:T}, and the component on $|a\rangle$ is $2^{-1/2}ip_a\widehat{Tf}(p)$. After (S3) the four components are $2^{-1/2}(\psi,\partial_1\psi,\partial_2\psi,\partial_3\psi)$ with $\psi=Tf$, and after (S4) they are $\sqrt{2/\pi}\,|X|\,(\psi,\nabla\psi)(\KS(X))$. Lemma~\ref{lem:V} shows that (S5) maps this vector to $\Lambda P\psi$. Its norm is $\|f\|$ by the argument after \eqref{eq:D}, since $\Lambda^\dagger\Lambda=N_b+1$.

\paragraph{Step 2 outputs the occupation numbers.} By Lemma~\ref{lem:modes}, (H1) and (H2) map $\Phi_{\mathbf k}$ to the Cartesian number state with occupations $(k_{c,1},k_{b,1},k_{c,2},k_{b,2})$ in the coordinates $X_1,\dots,X_4$, and (H3) maps this state to $|\mathbf k\rangle$, for every $\mathbf k\in\N^4$. This includes the shifted states $b_j\Phi_{\mathbf k}$ and $b_j^\dagger\Phi_{\mathbf k}$, which are not phase invariant. Since $PTf=\sum_{\mathbf k}\gamma_{\mathbf k}h_{\mathbf k}^{-1/2}\Phi_{\mathbf k}$ by \eqref{eq:B} and \eqref{eq:hk}, the state after Step 2 is
\begin{equation}\label{eq:shifted}
\sum_{\mathbf k}\gamma_{\mathbf k}\sum_{j=1}^2\left(\sqrt{\frac{k_{b,j}}{2h_{\mathbf k}}}\,|{-},j\rangle|\mathbf k-\mathbf e_j\rangle+\sqrt{\frac{k_{b,j}+1}{2h_{\mathbf k}}}\,|{+},j\rangle|\mathbf k+\mathbf e_j\rangle\right).
\end{equation}

\paragraph{Step 3 clears the auxiliary register.} Operation (C1) restores the occupation numbers on each branch and maps \eqref{eq:shifted} to $\sum_{\mathbf k}\gamma_{\mathbf k}|A_{\mathbf k}\rangle|\mathbf k\rangle$, with $|A_{\mathbf k}\rangle$ as in \eqref{eq:Ak}. The two rotations of (C2) give $|{-},j\rangle$ the amplitude $\sqrt{(h_{\mathbf k}-1)/(2h_{\mathbf k})}\sqrt{k_{b,j}/(h_{\mathbf k}-1)}=\sqrt{k_{b,j}/(2h_{\mathbf k})}$ and $|{+},j\rangle$ the amplitude $\sqrt{(h_{\mathbf k}+1)/(2h_{\mathbf k})}\sqrt{(k_{b,j}+1)/(h_{\mathbf k}+1)}=\sqrt{(k_{b,j}+1)/(2h_{\mathbf k})}$; if $h_{\mathbf k}=1$, both sides of the first identity are zero. Hence $F_{\mathbf k}|0\rangle=|A_{\mathbf k}\rangle$, and (C2) outputs \eqref{eq:target}. The rotations must be controlled by $\mathbf k$: the states $|A_{\mathbf k}\rangle$ for different $\mathbf k$ differ, so no unitary on the auxiliary register alone maps all of them to $|0\rangle$.

The next remark states that the rotations $V(X)$ and $F_{\mathbf k}$ apply the same isometry, in position coordinates and in the basis of number states.

\begin{remark}\label{rem:VF}
Let $W=\Lambda K^{-1/2}$, with $\Lambda$ as in \eqref{eq:D}. Since $\Lambda^\dagger\Lambda=N_b+1$, which equals $K$ on phase-invariant functions by \eqref{eq:hk}, $W$ is an isometry on $L^2_{\mathrm{inv}}(\R^4)$, and $\Lambda PTf=W\,Bf$. Step~1 therefore applies $W$ to $Bf$ in position coordinates, where $b_j$ and $b_j^\dagger$ act through the chain rule and the rotation $V(X)$. In the basis of number states, $W$ is given by the matrix elements of the ladder operators: for every phase-invariant $\mathbf k$,
\begin{equation*}
W\Phi_{\mathbf k}=\sum_{j=1}^2\left(\sqrt{\frac{k_{b,j}}{2h_{\mathbf k}}}\,|{-},j\rangle\,\Phi_{\mathbf k-\mathbf e_j}+\sqrt{\frac{k_{b,j}+1}{2h_{\mathbf k}}}\,|{+},j\rangle\,\Phi_{\mathbf k+\mathbf e_j}\right).
\end{equation*}
Let $Q$ be the map of Step~2, which sends $\Phi_{\mathbf k'}$ to $|\mathbf k'\rangle$ for every $\mathbf k'\in\N^4$, and let $S$ be the map (C1). Then $SQW\Phi_{\mathbf k}=F_{\mathbf k}|0\rangle\otimes|\mathbf k\rangle$ by \eqref{eq:Ak}, so with $\mathcal F=\sum_{\mathbf k}F_{\mathbf k}\otimes|\mathbf k\rangle\langle\mathbf k|$,
\begin{equation*}
Q\,\Lambda PTf=S^\dagger\,\mathcal F\,\big(|0\rangle\otimes Q\,Bf\big)\qquad\text{for every finite sum $f$ of spherical harmonics.}
\end{equation*}
The left side is the output of Step~1, computed with $V(X)$, after Step~2. The right side is the same state computed with $F_{\mathbf k}$ in the basis of number states. Applying $\mathcal F^\dagger S$ to both sides gives Theorem~\ref{thm:exact}.
\end{remark}

\subsection{Examples}\label{sec:examples}
The following three inputs show how the four branches recover the norm that $PT$ loses, and why the final rotation must be controlled by the occupation numbers. We list the state after (S5), after (H3), and after (C1); the other states follow from Table~\ref{tab:fockks}.

\paragraph{The constant function.} For $f=\Phi^0_{00}$, Theorem~\ref{thm:wigner} gives $PTf=\Phi_{\mathbf 0}$, the ground state, and $h_{\mathbf 0}=1$, so no norm is missing. After (S5), the branches $b_j\Phi_{\mathbf 0}$ vanish, and the branches $b_j^\dagger\Phi_{\mathbf 0}=\Phi_{\mathbf e_j}$ remain with amplitude $2^{-1/2}$. After (H3), the state is $2^{-1/2}\big(|{+},1\rangle|1,0,0,0\rangle+|{+},2\rangle|0,1,0,0\rangle\big)$, and (C1) maps it to $2^{-1/2}\big(|{+},1\rangle+|{+},2\rangle\big)|\mathbf 0\rangle=|A_{\mathbf 0}\rangle|\mathbf 0\rangle$. Then (C2) returns the auxiliary register to $|0\rangle$.

\paragraph{A function of degree one.} For $f=\Phi^{1/2}_{1/2\,1/2}$, the occupation vector is $\mathbf k=\mathbf k(\frac12,\frac12,\frac12)=(1,0,1,0)$, with $h_{\mathbf k}=2$, and $PTf=2^{-1/2}\Phi_{\mathbf k}$ has squared norm $\frac12$. After (S5), the four branches are $\frac12\Phi_{(0,0,1,0)}$, $0$, $\frac{\sqrt2}{2}\Phi_{(2,0,1,0)}$, and $\frac12\Phi_{(1,1,1,0)}$, of total squared norm $\frac14+\frac12+\frac14=1$, although $PTf$ has squared norm $\frac12$. After (H3), the state is
\begin{equation*}
\tfrac12\,|{-},1\rangle|0,0,1,0\rangle+\tfrac{\sqrt2}{2}\,|{+},1\rangle|2,0,1,0\rangle+\tfrac12\,|{+},2\rangle|1,1,1,0\rangle .
\end{equation*}
Operation (C1) adds one to $k_{b,1}$ on $|{-},1\rangle$, subtracts one from $k_{b,1}$ on $|{+},1\rangle$, and subtracts one from $k_{b,2}$ on $|{+},2\rangle$, which gives $\frac12\big(|{-},1\rangle+\sqrt2\,|{+},1\rangle+|{+},2\rangle\big)|1,0,1,0\rangle=|A_{\mathbf k}\rangle|\mathbf k\rangle$. Then (C2) outputs $|0\rangle|1,0,1,0\rangle$, which holds the labels $(j,m,n)=(\frac12,\frac12,\frac12)$.

\paragraph{A superposition of two degrees.} For $f=2^{-1/2}\big(\Phi^0_{00}+\Phi^{1/2}_{1/2\,1/2}\big)$, Theorem~\ref{thm:wigner} gives $PTf=2^{-1/2}\Phi_{\mathbf 0}+\frac12\Phi_{(1,0,1,0)}$, whose amplitudes differ from the coefficients $2^{-1/2},2^{-1/2}$ of $f$. By linearity and the two examples above, the state after (C1) is $2^{-1/2}\big(|A_{\mathbf 0}\rangle|\mathbf 0\rangle+|A_{(1,0,1,0)}\rangle|1,0,1,0\rangle\big)$. The amplitude $2^{-1/2}$ of the second term is $\sqrt{h_{\mathbf k}}=\sqrt2$ times the amplitude $\frac12$ of $\Phi_{(1,0,1,0)}$ in $PTf$, so it again equals the coefficient of $f$. The two auxiliary states differ, and (C2) rotates each of them to $|0\rangle$ because it is controlled by $R$; the output is $2^{-1/2}\big(|0,0,0,0\rangle+|1,0,1,0\rangle\big)$. A rotation that did not depend on $R$ could not map both auxiliary states to $|0\rangle$, and normalizing $PTf$ instead would give the amplitudes $\sqrt{2/3}$ and $\sqrt{1/3}$.

\section{Finite registers and the resampling theorem}\label{sec:finite}
Section~\ref{sec:algorithm} describes the algorithm on functions in the continuum. A circuit holds each function as samples on a finite grid. The main result of this section is the resampling theorem, Theorem~\ref{thm:resampling}: a change of coordinates by a $C^2$ diffeomorphism $g$ of open sets of $\R^d$, with the square root of the Jacobian as a factor, is implemented on sampled states with error $O\big(G^{d/2+5}(\sigma+h\sigma^{-d/2-1})\big)$, where $G$ bounds the derivatives of $g$ and of the functions, $\sigma$ is the width of a Gaussian packet, and $h$ is the grid spacing. The gate count is polynomial in $\log G$ and $\log(1/\delta)$, where $\delta$ is the error.

Section~\ref{sec:sampled} defines sampled states and states the standard argument that turns a change of basis between function spaces into a circuit on finite grids. Section~\ref{sec:resampling} states the resampling theorem; its proof is given in Appendix~\ref{app:resampling}. Section~\ref{sec:finiteops} reduces the operations of the algorithms to the resampling theorem by cutoffs and fixes the parameters. Section~\ref{sec:finitefk} states and proves the finite version of Algorithm~\ref{alg:fockks}. Section~\ref{sec:finitetransforms} lists the steps of the later algorithms and the results that bound their errors. The finite versions of the transforms are stated with the transforms, as part (ii) of each theorem of Sections~\ref{sec:su2} and~\ref{sec:transforms}. The estimates that these results use are proved in Appendix~\ref{app:finite}.

\subsection{Sampled states and the standard argument}\label{sec:sampled}
\paragraph{Grids.} A grid box in $\R^d$ is a box $B=\prod_{i=1}^d[c_i,c_i+n_ih_i)$ with $n_i=2^{q_i}$. Its grid is the set $X$ of points $x=c+\sum_ik_ih_ie_i$ with $0\le k_i<n_i$, and a register of $q_1+\dots+q_d$ qubits holds $x$ through the integers $k_i$. The cell of $x$ is $x+\prod_i[0,h_i)$; the cells partition $B$, and each has volume $\Delta_X=\prod_ih_i$. The mesh is $h_X=\max_ih_i$. The sample map of $X$ is
\begin{equation*}
S_Xu=\sqrt{\Delta_X}\sum_{x\in X}u(x)\,|x\rangle ,
\end{equation*}
defined for continuous functions $u$ on $\R^d$. All norms of functions are $L^2$ norms with respect to the Lebesgue measure, unless stated otherwise.

The next lemma compares the norm of the samples with the norm of the function.

\begin{lemma}[Cell estimate]\label{lem:cell}
Let $X$ be a grid on a box $B$, and let $u\in L^2(\R^d)$ be continuous on $B$, with modulus of continuity $\omega(r)=\sup\{|u(x)-u(y)|:x,y\in B,\ |x-y|\le r\}$. Then
\begin{equation*}
\big|\|S_Xu\|-\|u\|\big|\le\operatorname{vol}(B)^{1/2}\,\omega(\sqrt d\,h_X)+\|u\|_{L^2(\R^d\setminus B)} .
\end{equation*}
In particular, if $u$ is $C^1$ on $B$, the first term is at most $\sqrt d\,h_X\operatorname{vol}(B)^{1/2}\sup_B|\nabla u|$.
\end{lemma}
\begin{proof}
Let $\bar u$ be the function equal to $u(x)$ on the cell of $x$, for each $x\in X$, and to $0$ outside $B$. Then $\|\bar u\|=\|S_Xu\|$. Every point of the cell of $x$ lies in $B$ at distance at most $\sqrt d\,h_X$ from $x$, so $|\bar u-u|\le\omega(\sqrt dh_X)$ on $B$. Integrating over $B$ and adding the norm of $u$ outside $B$ bounds $\|\bar u-u\|$ by the right side, and $|\|\bar u\|-\|u\||\le\|\bar u-u\|$. For $u\in C^1$, the mean value theorem gives $\omega(r)\le r\sup_B|\nabla u|$.
\end{proof}

The modulus of continuity is needed for functions such as the Jacobi functions $\chi_l^{(\alpha,\beta)}(t)$ of Section~\ref{sec:jacobi} and the Laguerre functions $\varphi_r^a(u)$, which behave like $t^{1/2}$ or $u^{1/2}$ near an endpoint for odd parameters and are therefore not $C^1$ there.

\paragraph{Encodings.} The sample map is not exactly isometric on a space of functions. The next lemma replaces it by a nearby isometry, which is the encoding of functions used throughout. For a finite-dimensional space $V$ of continuous functions in $L^2(\R^d)$, we write $S_X^*$ for the adjoint of the restriction of $S_X$ to $V$, with respect to the $L^2$ inner product on $V$. If the functions have values in $\C^A$, the sample map acts on each component, the register holds $\C^X\otimes\C^A$, and Lemma~\ref{lem:cell} holds with the Euclidean norm of $\C^A$ in place of the absolute value.

\begin{lemma}[Polar encoding]\label{lem:polar}
Let $V$ be a finite-dimensional space of continuous functions in $L^2(\R^d)$, and suppose that $\big|\|S_Xf\|-\|f\|\big|\le\beta\|f\|$ for all $f\in V$, where $\beta<1$.
\begin{enumerate}[(i)]
\item The map $E_X=S_X(S_X^*S_X)^{-1/2}$ is an isometry from $V$ into $\C^X$, and $\|E_X-S_X\|\le\beta$ on $V$.
\item Let $M(x)$ be unitary matrices that depend continuously on $x$ in an open set $W$ containing the supports of the functions in $V$, with $M(x)=I$ outside $W$. Then the polar encoding of $MV$ is $\widehat ME_XM^{-1}$, where $\widehat M=\sum_{x\in X}|x\rangle\langle x|\otimes M(x)$.
\item For every subspace $V_0\subset V$, the polar encoding $E_{V_0}$ of $V_0$ satisfies $\|E_{V_0}-E_X\|\le2\beta$ on $V_0$.
\end{enumerate}
\end{lemma}
\begin{proof}
(i) Let $s$ be a singular value of $S_X|_V$ with unit singular vector $f$. Then $s=\|S_Xf\|\in[1-\beta,1+\beta]$, so $S_X|_V$ is injective and $E_X$ is defined. The map $E_X$ has the same singular vectors with singular values $1$, and $E_X-S_X$ has singular values $|1-s|\le\beta$. (ii) Each function $Mh$ with $h\in V$ is continuous, because $h$ vanishes on a neighbourhood of every point outside $W$. Multiplication by $M$ is a unitary from $V$ onto $MV$, and $S_X(Mh)=\widehat MS_Xh$. Hence the sample map of $MV$ is $\widehat MS_XM^{-1}$, its Gram operator $S_X^*S_X$ on $MV$ is $M(S_X^*S_X)M^{-1}$, and its polar encoding is $\widehat MS_XM^{-1}\,M(S_X^*S_X)^{-1/2}M^{-1}=\widehat ME_XM^{-1}$. (iii) The hypothesis restricts to $V_0$, and by part (i) both $E_{V_0}$ and the restriction of $E_X$ to $V_0$ are within $\beta$ of $S_X$ on $V_0$.
\end{proof}

We call $E_X$ the polar encoding of $V$ on $X$. Since $E_Xf=S_Xf'$ with $f'=(S_X^*S_X)^{-1/2}f\in V$, every vector $E_Xf$ is supported on the grid points where some function in $V$ is nonzero. By part (ii), an operation that multiplies a function with values in $\C^A$ by a unitary matrix $M(x)$ that depends continuously on the point, such as (S2), (S5), and the phases of Sections~\ref{sec:su2} and~\ref{sec:transforms}, is exact on polar encodings. The only error is the synthesis of the controlled rotations $M(x)$ from a finite gate set, which costs $O(\log(1/\delta))$ gates per rotation for error $\delta$~\cite{RS16}, together with the reversible arithmetic that computes the angles from $x$.

\paragraph{The standard argument.} Each transform of this paper is a composition of linear isometries $U_i:V_{i-1}\to V_i$ between finite-dimensional function spaces, or between a function space and a space of coefficients, together with comparisons of encodings (Lemma~\ref{lem:cutoff}), which are linear maps close to the identity. A coefficient space $\C^N$ is encoded by the identity map. Let $E$ and $E'$ be encodings of $V$ and $W$ on registers $\mathsf X$ and $\mathsf Y$, and let $U:V\to W$ be a linear map. A circuit $C$ that acts on $\mathsf X$, $\mathsf Y$, and a workspace implements $U$ with error $\delta$ if
\begin{equation}\label{eq:implements}
\big\|C\big(Ef\otimes|0\rangle_{\mathsf Y}|0\rangle_{\mathrm{work}}\big)-|0\rangle_{\mathsf X}\otimes E'Uf\otimes|0\rangle_{\mathrm{work}}\big\|\le\delta\qquad\text{for all }f\in V\text{ with }\|f\|=1 .
\end{equation}
When $\mathsf X=\mathsf Y$, the factor $|0\rangle_{\mathsf X}$ is omitted. The left side of \eqref{eq:implements} is the norm of a linear map applied to $f$, so \eqref{eq:implements} is a bound on an operator norm. The next lemma states the standard argument, which each later section cites.

\begin{lemma}[Standard argument]\label{lem:standard}
\begin{enumerate}[(i)]
\item If $C_1$ implements $U_1:V_0\to V_1$ with error $\delta_1$ and $C_2$ implements $U_2:V_1\to V_2$ with error $\delta_2$, for the same encoding of $V_1$, then $C_2C_1$ implements $U_2U_1$ with error $\delta_1+\|U_1\|\delta_2$.
\item If $C$ implements $U$ with error $\delta$, then $C\otimes I_A$ implements $U\otimes I_A$ with error $\delta$, for the encodings tensored with $I_A$.
\item If $C$ implements a unitary $U$ with error $\delta$, then $C^\dagger$ implements $U^{-1}$ with error $\delta$.
\end{enumerate}
\end{lemma}
\begin{proof}
(i) Write $C_2C_1(E_0f|0\rangle)-|0\rangle E_2U_2U_1f$ as $C_2\big(C_1(E_0f|0\rangle)-|0\rangle E_1U_1f\big)+\big(C_2(|0\rangle E_1U_1f)-|0\rangle E_2U_2U_1f\big)$. Since $C_2$ is unitary and $\|U_1f\|\le\|U_1\|\|f\|$, the two terms have norms at most $\delta_1\|f\|$ and $\|U_1\|\delta_2\|f\|$. (ii) The error map of $C\otimes I_A$ is the tensor product of the error map of $C$ with $I_A$, and the operator norm is unchanged by this tensor product. (iii) For $g=Uf$ with $\|g\|=1$, $C^\dagger(|0\rangle E'g)-E f|0\rangle=-C^\dagger\big(C(Ef|0\rangle)-|0\rangle E'Uf\big)$, whose norm is at most $\delta$.
\end{proof}

In particular, the error in part (i) is $\delta_1+\delta_2$ when $\|U_1\|\le1$.

\paragraph{Products.} Several steps act on functions of several variables whose factors are encoded separately, and the space of each factor may depend on the labels of the factors before it. Let $W$ be a finite-dimensional space of continuous functions on $\R^{d'}$ with an orthonormal basis $(w_\lambda)_\lambda$, and let $E'$ be an isometry on $W$ with $\|S_Y-E'\|\le\beta_2$ for a grid $Y$. For each $\lambda$, let $V_\lambda$ be a finite-dimensional space of continuous functions on $\R^d$, with polar encoding $E_\lambda$ on a grid $X$ for the constant $\beta_1$ of Lemma~\ref{lem:polar}. Let $V$ be the span of the functions $g\otimes w_\lambda$ with $g\in V_\lambda$, and let $E_\otimes$ be the linear map with $E_\otimes(g\otimes w_\lambda)=E_\lambda g\otimes E'w_\lambda$. The next lemma states that the polar encoding of $V$ is close to $E_\otimes$.

\begin{lemma}[Product encodings]\label{lem:product}
The map $E_\otimes$ is an isometry, and $\|S_{X\times Y}-E_\otimes\|\le\eta$ on $V$ with $\eta=(1+\beta_1)(1+\beta_2)-1$. If $\eta<1$, the polar encoding $E$ of $V$ on $X\times Y$ satisfies $\|E-E_\otimes\|\le2\eta$.
\end{lemma}
\begin{proof}
The images $E'w_\lambda$ are orthonormal and each $E_\lambda$ is an isometry, so $E_\otimes$ is an isometry. The sample map of $X\times Y$ maps $g\otimes w_\lambda$ to $S_Xg\otimes S_Yw_\lambda$. For $f=\sum_\lambda g_\lambda\otimes w_\lambda$, we have $\|f\|^2=\sum_\lambda\|g_\lambda\|^2$ and
\begin{equation*}
S_{X\times Y}f-E_\otimes f=(I\otimes S_Y)\sum_\lambda(S_X-E_\lambda)g_\lambda\otimes w_\lambda+(I\otimes(S_Y-E'))\sum_\lambda E_\lambda g_\lambda\otimes w_\lambda .
\end{equation*}
The first term has norm at most $(1+\beta_2)\beta_1\|f\|$, and the second at most $\beta_2\|f\|$, so $\|S_{X\times Y}-E_\otimes\|\le\eta$. Since $E_\otimes$ is an isometry, every singular value of $S_{X\times Y}$ on $V$ lies in $[1-\eta,1+\eta]$, so Lemma~\ref{lem:polar} gives $\|E-S_{X\times Y}\|\le\eta$, and $\|E-E_\otimes\|\le2\eta$.
\end{proof}

Applied $q-1$ times, Lemma~\ref{lem:product} gives the bound $2\big(\prod_{i=1}^q(1+\beta_i)-1\big)$ for $q$ factors, also when the space of each factor depends on the labels of an orthonormal basis of the factors before it. This is the case for the four coordinates in operations (H1) and (H3), for the planes in Lemma~\ref{lem:laguerre}, for the coordinates $(s,t,\phi_1,\phi_2)$ in Algorithm~\ref{alg:hahn}, and for the recursive coordinates of $S^r$ in Theorem~\ref{thm:spheres}.

By Lemma~\ref{lem:standard}, the error of a transform is at most the sum of the errors of its steps, provided that every partial composition of its steps has norm at most one. Each later section therefore lists its steps, gives the error of each step, and splits the total error among them.

\subsection{The resampling theorem}\label{sec:resampling}
\paragraph{The resampling unitary.} Let $\Omega,\Omega'\subset\R^d$ be open, and let $g:\Omega\to\Omega'$ be a $C^2$ diffeomorphism. The change of coordinates by $g$ is the unitary $U_g:L^2(\Omega)\to L^2(\Omega')$,
\begin{equation}\label{eq:Ug}
(U_gf)(y)=|\det Dg(g^{-1}(y))|^{-1/2}\,f(g^{-1}(y)) .
\end{equation}
Every change of coordinates in the algorithms of this paper has this form, possibly after a change of the variable that is evaluated in reversible arithmetic.

\paragraph{The construction.} The circuit for $U_g$ is the resampling method of Kitaev and Webb~\cite{KW08}. It uses Gaussian packets $\gamma_\sigma(v)=(\pi\sigma^2)^{-d/4}e^{-|v|^2/(2\sigma^2)}$, which have norm one in $L^2(\R^d)$. Controlled by the source point $x$, the circuit first prepares in an empty target register the samples of the packet $\gamma_\sigma(y-g(x))$ centered at $g(x)$. The joint state then holds the samples of $F(x,y)=f(x)\gamma_\sigma(y-g(x))$. For small $\sigma$, a first-order Taylor expansion of $g$ around $x_0=g^{-1}(y)$ shows that $F$ is close to
\begin{equation*}
R(x,y)=f(x_0)\,\gamma_\sigma(J(x-x_0))=(U_gf)(y)\,\sqrt{|\det J|}\,\gamma_\sigma(J(x-x_0)),\qquad J=Dg(x_0),
\end{equation*}
which is $U_gf$ in the target register times a packet of norm one in the source register, centered at $g^{-1}(y)$ with shape $J$. Controlled by $y$, the circuit then applies the inverse of the preparation of that packet, which returns the source register to $|0\rangle$. The factor $|\det J|^{-1/2}$ of \eqref{eq:Ug} is the normalization of the packet $\gamma_\sigma(J\,\cdot)$.

The width $\sigma$ controls a trade-off. The Taylor error is proportional to $\sigma$, while the grid must resolve packets of width $\sigma$, whose gradients have size $\sigma^{-d/2-1}$. The theorem below makes this precise.

\paragraph{Hypotheses.} The constant $G$ in the next definition bounds the derivatives of $g$ and $g^{-1}$, the derivatives of the functions relative to their norms, the inverse distance of their supports to the boundaries, and the volumes of the boxes.

\begin{definition}\label{def:instance}
Let $G\ge2$. A resampling instance with bound $G$ consists of the following data.
\begin{enumerate}[(R1)]
\item Open sets $\Omega,\Omega'\subset\R^d$ with $\operatorname{vol}(\Omega')\le G$, and a $C^2$ diffeomorphism $g:\Omega\to\Omega'$ with $\|Dg\|\le G$ and $\|D^2g\|\le G$ on $\Omega$ and $|g(x)-g(x')|\ge|x-x'|/G$ for $x,x'\in\Omega$.
\item A compact set $K\subset\Omega$ such that the distance from $K$ to $\R^d\setminus\Omega$ and the distance from $g(K)$ to $\R^d\setminus\Omega'$ are at least $1/G$.
\item A finite-dimensional space $V$ of $C^1$ functions with values in $\C^A$, for some $A\ge1$, supported in $K$, with $\sup|f|+\sup|\nabla f|\le G\|f\|$ for all $f\in V$, where $|\cdot|$ is the Euclidean norm of the values.
\item Grids $X$ and $Y$ with mesh at most $h$ on boxes $B_X$ and $B_Y$ of volume at most $G$ that contain the points at distance at most $1/G$ from $K$ and from $g(K)$, respectively.
\end{enumerate}
\end{definition}

Under (R1) and (R3), the functions $U_gf$ with $f\in V$ are $C^1$ and supported in $g(K)$, and the lower bound in (R1) gives $\|Dg^{-1}\|\le G$ on $\Omega'$. Shrinking $\Omega$ to the points at distance less than $1/G$ from $K$ keeps all hypotheses with $G^{d+1}$ in place of $G$, so the condition $\operatorname{vol}(\Omega')\le G$ is not restrictive. Indeed, the new image has volume at most $G^d$ times the volume of $B_X$. Moreover, the ball of radius $1/G$ about each point of $g(K)$ lies in $\Omega'$ and $\|Dg^{-1}\|\le G$ by (R1), so every point at distance less than $1/G^2$ from $g(K)$ is the image of a point at distance less than $1/G$ from $K$. The cost of the circuit depends on the cost of evaluating $g$. Let $c_g(b)$ be the number of gates of reversible circuits that, with workspace returned to $|0\rangle$, compute a bit that indicates whether $x\in\Omega$ and, if so, $g(x)$ to $b$ bits for $x\in X$, and compute a bit that indicates whether $y\in\Omega'$ and, if so, $g^{-1}(y)$ and $Dg(g^{-1}(y))$ to $b$ bits for $y\in Y$. We write $c_g^{-1}(b)$ for the cost of the inverse circuits, and $n$ for the number of qubits that hold $X$ and $Y$.

The next theorem states that the Kitaev--Webb construction implements $U_g$ with an error that is polynomial in $G$ and linear in $\sigma$ and $h\sigma^{-d/2-1}$.

\begin{theorem}[Resampling theorem]\label{thm:resampling}
For every integer $d\ge1$ there is a constant $C_d\ge1$ such that the following hold for every instance with bound $G$ (Definition~\ref{def:instance}), every $\sigma>0$, and every $0<\eta<1$.
\begin{enumerate}[(i)]
\item If
\begin{equation*}
\varepsilon_0=C_dG^{d/2+5}\big(\sigma+h\sigma^{-d/2-1}\big)\le\tfrac12 ,
\end{equation*}
then the polar encodings $E_X$ of $V$ and $E_Y$ of $U_gV$ exist, and a circuit $\mathcal R_g$ implements $U_g:V\to U_gV$ with error $\varepsilon_0+\eta$. It uses two applications of the circuits for $g$ and for $(g^{-1},Dg\circ g^{-1})$ and their inverses, with $b=\lceil C_d\log_2(nG/(\sigma\eta))\rceil$ bits, and $\operatorname{poly}(n,\log(1/\eta),\log(G/\sigma))$ further Clifford and $T$ gates.
\item For $0<\delta<1$, put $\sigma=\delta/(4C_dG^{d/2+5})$, $\eta=\delta/2$, and $h_*=\delta\sigma^{d/2+1}/(4C_dG^{d/2+5})$. If every spacing of $X$ and $Y$ is at most $h_*$, then $\mathcal R_g$ implements $U_g$ with error $\delta$, with $\operatorname{poly}(n,\log G,\log(1/\delta))+2c_g(b)+2c_g^{-1}(b)$ gates, where $b=O_d(\log(nG/\delta))$. If every spacing lies in $(h_*/2,h_*]$, then each coordinate is held in $O_d(\log(G/\delta))$ qubits, so $n=O_d(\log(G/\delta))$.
\end{enumerate}
\end{theorem}

Grids as in part (ii) exist on every box with sides at least $h_*$: in a coordinate in which the box has side $s$, take $2^q$ points with $q=\lceil\log_2(s/h_*)\rceil$ and spacing $s2^{-q}$.

The term $C_dG^{d/2+5}\sigma$ comes from the Taylor expansion of $g$ and $f$ over the width of the packets and is small when $\sigma\ll G^{-d/2-5}$, while the term $C_dG^{d/2+5}h\sigma^{-d/2-1}$ comes from sampling the packets on the grids and is small when the grid resolves the packets, $h\ll G^{-d/2-5}\sigma^{d/2+1}$. The term $\eta$ comes from finite-precision arithmetic and the synthesis of rotations. The constant $C_d$ is not optimized, because only the polynomial dependence on $G$ is used. Part (ii), which fixes the parameters for a target error $\delta$, follows from part (i): each of the two terms of $\varepsilon_0$ is at most $\delta/4$, so $\varepsilon_0+\eta\le\delta$. A box of volume at most $G$ that contains a ball of radius $1/G$ has sides between $2/G$ and $G^{d}$, so a coordinate with spacing $h_i>h_*/2$ has at most $2G^d/h_*$ points and is held in $\lceil\log_2(2G^d/h_*)\rceil=O_d(\log(G/\delta))$ qubits; hence $n=O_d(\log(G/\delta))$. The lower bound $h_i>h_*/2$ is needed only for this count of qubits. Part (i) is proved in Appendix~\ref{app:resampling}.

The functions in (R3) may take values in $\C^A$, as the four components in (S4) do. The sample maps then act on each component (Section~\ref{sec:sampled}), $U_g$ acts on each component, and the circuit is $\mathcal R_g\otimes I_A$. The proof in Appendix~\ref{app:resampling} uses the functions only through their sample maps, the bounds of (R3), and the triangle inequality, so it applies to $\C^A$-valued functions without change.

\subsection{Cutoffs, circle coordinates, and the choice of parameters}\label{sec:finiteops}
The resampling theorem applies to functions supported in a compact set $K$ inside the domain of a chart. The functions of the algorithms do not have this form: they are spread over $\R^3$ or $\R^4$, and the coordinate maps are singular on sets of measure zero, such as the point $z=0$ and the seams of angle coordinates. This subsection reduces each step to the resampling theorem in three parts. First, Lemma~\ref{lem:cutoff} compares the encodings of two spaces of functions that are close, such as the functions $f$ and the cut functions $\zeta f$, and shows that a circuit for one space also serves for the other. Second, Lemma~\ref{lem:circle} adds the angle along the circle orbits of $\KS$ as a new coordinate. Third, the parameters are chosen so that the cutoff errors, the constants $\beta$ of Lemma~\ref{lem:polar}, and the bound $G$ of Definition~\ref{def:instance} are controlled by the degree; the estimates are proved in Appendix~\ref{app:finite}.

\paragraph{Comparison of encodings.} A cutoff is a smooth function $\zeta:\R^d\to[0,1]$. Multiplication by $\zeta$ removes a neighbourhood of the singular sets and of infinity. The next lemma compares the encodings of two spaces $V$ and $V'$ related by a linear map $A$ close to the identity; a cutoff is the case $A=$ multiplication by $\zeta$.

\begin{lemma}[Comparison of encodings]\label{lem:cutoff}
\begin{enumerate}[(i)]
\item Let $A:V\to V'$ be a linear map between finite-dimensional spaces of continuous functions in $L^2(\R^d)$, with $\|Af-f\|\le\kappa\|f\|$ and $\|S_X(f-Af)\|\le\kappa_X\|f\|$ for $f\in V$. If the hypothesis of Lemma~\ref{lem:polar} holds with $\beta$ on $V$ and on $V'$, then the polar encodings on $X$ satisfy $\|E_Vf-E_{V'}Af\|\le\big((2+\kappa)\beta+\kappa_X\big)\|f\|$.
\item Let $U$ be a linear isometry on $V+V'$, and suppose that the hypotheses of part (i) hold on a grid $Y$ for the map $UAU^{-1}:UV\to UV'$, with the constants $\kappa$, $\beta$, and $\kappa_Y$. Then a circuit that implements $U:V'\to UV'$ with error $\delta$ implements $U:V\to UV$ with error $(1+\kappa)\delta+2(2+\kappa)\beta+\kappa_X+\kappa_Y$.
\end{enumerate}
\end{lemma}
\begin{proof}
(i) Write $E_Vf-E_{V'}Af=(E_Vf-S_Xf)+S_X(f-Af)+(S_XAf-E_{V'}Af)$. By Lemma~\ref{lem:polar}, the first term has norm at most $\beta\|f\|$ and the third at most $\beta\|Af\|\le\beta(1+\kappa)\|f\|$, and the second has norm at most $\kappa_X\|f\|$ by hypothesis. (ii) The map $UAU^{-1}$ satisfies $\|UAU^{-1}g-g\|\le\kappa\|g\|$ for $g=Uf$, so part (i) on $Y$ gives $\|E_{UV}Uf-E_{UV'}UAf\|\le\big((2+\kappa)\beta+\kappa_Y\big)\|f\|$. The circuit maps $E_{V'}Af$ to within $\delta\|Af\|\le(1+\kappa)\delta\|f\|$ of $E_{UV'}UAf$. The triangle inequality, part (i) on $X$, and the unitarity of the circuit give the error.
\end{proof}

For a cutoff, $\|\zeta f\|\le\|f\|$, so the factor $1+\kappa$ in part (ii) can be replaced by $1$. If $\kappa\le1/4$, the error of part (ii) is at most $(1+\kappa)\delta+5\beta+\kappa_X+\kappa_Y$. Each application requires the constant $\beta$ on each of the two spaces separately, on each grid, together with a bound on the samples of the difference $f-Af$. Lemma~\ref{lem:cell} gives the constant $\beta$ from a bound on the modulus of continuity and on the norm outside the box. Applied to $u=f-Af$, it also gives the bound on the samples:
\begin{equation}\label{eq:kappaX}
\|S_Xu\|\le\|u\|+\operatorname{vol}(B)^{1/2}\omega_u(\sqrt d\,h_X)+\|u\|_{L^2(\R^d\setminus B)}\le2\|u\|+\operatorname{vol}(B)^{1/2}\big(\omega_f+\omega_{Af}\big)(\sqrt d\,h_X),
\end{equation}
where $\omega_f$, $\omega_{Af}$, and $\omega_u$ are the moduli of continuity on the box $B$ of $X$. The hypothesis of Lemma~\ref{lem:polar} on the sum $V+V'$ would be simpler, but it fails in general: if $f-Af$ lies mostly outside the box, as for a momentum cutoff applied to a constant function on $S^3$, the samples of $f-Af$ are much smaller than $\|f-Af\|$.

\paragraph{The circle coordinate of the KS map.} Operation (S4) maps functions on $\R^3$ to functions on $\R^4$, so it is not a change of coordinates. The circuit therefore first adds a register that holds an angle $\gamma\in[0,2\pi)$ on the grid $\Gamma=\{2\pi k/M:0\le k<M\}$, with $M=2^m$. The constant function $c=(2\pi)^{-1/2}$ on $[0,2\pi)$ has the samples $S_\Gamma c=M^{-1/2}\sum_k|k\rangle$, the uniform superposition, which $m$ Hadamard gates prepare, and since $\|S_\Gamma c\|=1$, the polar encoding of $V\otimes c$ on $X\times\Gamma$ is $E_X\otimes S_\Gamma c$. Adding the angle register therefore introduces no error, and the circuit then applies the resampling theorem to the map $\Psi$ below.

For $X\in\R^4$ with complex coordinates $\xi\in\C^2$, let $R_\gamma X$ have coordinates $e^{i\gamma}\xi$. Then $\KS(R_\gamma X)=\KS(X)$, and the orbits $\{R_\gamma X\}$ are the fibres of $\KS$ on $\R^4\setminus\{0\}$ (Section~\ref{sec:ks}). The restriction of $\KS$ to $S^3$ is the Hopf fibration, which has a smooth section $\sigma$ over $S^2$ minus the point $(0,0,-1)$. Let $s(z)=|z|^{1/2}\sigma(z/|z|)$ on the set $\Omega_3$ of points $z\neq0$ off the half-axis $\{z_1=z_2=0,\ z_3<0\}$; since $\KS$ is quadratic, $\KS(s(z))=z$. The map $\Psi(z,\gamma)=R_\gamma s(z)$, defined on $\Omega_3\times(0,2\pi)$, is a diffeomorphism onto its image, whose complement in $\R^4$ is a null set.

\begin{lemma}[KS lift as a change of coordinates]\label{lem:circle}
For every $G\in L^2(\R^3)$, $U_\Psi(G\otimes c)=UG$, where $U_\Psi$ is defined by \eqref{eq:Ug} and $(UG)(X)=\frac{2}{\sqrt\pi}|X|\,G(\KS(X))$ is the KS lift of (S4).
\end{lemma}
\begin{proof}
Since $\partial_\gamma R_\gamma=R_\gamma J$ for a fixed skew matrix $J$, the derivative of $\Psi$ is $D\Psi(z,\gamma)=R_\gamma\,[Ds(z),\,Js(z)]$, and $R_\gamma$ is orthogonal. Hence $|\det D\Psi(z,\gamma)|=:j(z)$ does not depend on $\gamma$. Since $\KS(\Psi(z,\gamma))=z$, we have $U_\Psi(G\otimes c)(X)=\rho(\KS(X))\,G(\KS(X))$ with $\rho=c\,j^{-1/2}$. Both $U_\Psi(\cdot\otimes c)$ and $U$ are isometries of this form, with positive factors $\rho$ and $\rho_U(z)=\frac{2}{\sqrt\pi}|z|^{1/2}$. By Lemma~\ref{lem:KSmeasure}, $\int_{\R^3}(\rho^2-\rho_U^2)\,|G|^2\,|z|^{-1}dz=0$ for every $G$, so $\rho=\rho_U$ almost everywhere.
\end{proof}

The seam $\gamma\in\{0,2\pi\}$ of the angle register is removed by a cutoff in $\gamma$, which removes the fraction $O(1/T)$ of the norm squared of $G\otimes c$, for the parameter $T$ below.

\paragraph{Choice of parameters.} Let $L\ge2$ bound the degrees of the spherical harmonics, the oscillator occupations, and the integer parameters in a step, and let $\delta$ be the error allotted to the step. Set
\begin{equation}\label{eq:Tparam}
T=C_0(L+1)^{c_0}\delta^{-4}
\end{equation}
for absolute constants $C_0,c_0$. The cutoffs remove the following sets: momenta and positions with $|p|_\infty>T$ or $|z|_\infty>T^{1/2}$; the ball $|z|<T^{-1}$ and the tube of radius $T^{-1}$ about the half-axis excluded from $\Omega_3$; squared oscillator radii outside $[T^{-1},T]$; and strips of width $T^{-1}$ about circle seams, about the endpoints $t\in\{0,1\}$ of the coordinates \eqref{eq:hopf} and \eqref{eq:polar4}, and about the endpoint of the radial variables of Corollary~\ref{lem:planar}.

Lemma~\ref{lem:bounds} in Appendix~\ref{app:finite} shows that each cutoff satisfies the hypothesis of Lemma~\ref{lem:cutoff} with $\kappa\le\delta/100$ when $C_0,c_0$ are large enough. It also shows that every resampling instance has boxes with sides at most $T^{c_2}$ and satisfies the hypotheses of Definition~\ref{def:instance} with a bound $G\le T^{c_3}$, for absolute constants $c_2,c_3$ that do not depend on the spacings of the grids. The spacings are chosen afterwards, as at most $T^{-c_1}$ for a constant $c_1$ chosen large depending on $c_2$ and $c_3$. On boxes with sides at most $T^{c_2}$ that contain the supports of the cut functions, such grids satisfy three conditions: the constants $\beta$ of Lemma~\ref{lem:polar} are at most $\delta/100$ on each of the spaces compared; the samples of the differences of the functions compared satisfy the hypothesis of Lemma~\ref{lem:cutoff} with $\kappa_X\le2\kappa+\delta/100$; and every spacing is at most the threshold $h_*$ of Theorem~\ref{thm:resampling}(ii). The only larger box is the box of the position grid after the Fourier transform in Section~\ref{sec:finitefk}, which is treated separately in Lemma~\ref{lem:bounds}(iv).

Theorem~\ref{thm:resampling}(ii) then gives grids with $O(\log((L+1)/\delta))$ qubits per coordinate and resampling circuits with $\operatorname{poly}(\log(L+1),\log(1/\delta))$ gates. The grids, the cutoffs, and all rotation angles depend only on $L$ and $\delta$. They are therefore fixed before the input is given, and their classical computation is not counted.

\subsection{The finite Fock--KS transform}\label{sec:finitefk}
This subsection states the finite version of Theorem~\ref{thm:exact}. The input is a sum of spherical harmonics of degree at most $D$, so every function in the algorithm lies in a finite-dimensional space, and every occupation number in Step 2 is at most $2D+3$: if $f$ lies in $\bigoplus_{n\le D+1}\mathcal H_{n-1}$, then $Bf$ has $N_b=N_c\le D$, and the shifts of Step 1 increase $N_b$ by at most one.

\paragraph{Grids.} Table~\ref{tab:grids} lists the grids of the circuit. They are fixed in advance as functions of $D$ and $\eps$, through the parameter $T$ of \eqref{eq:Tparam} and the constant $c_1$ of Lemma~\ref{lem:bounds}. The input grid is in stereographic coordinates: $G_{S^3}=\mathcal P(G_p)$, with weights $w_{\mathcal P(p)}=\Delta_{G_p}\Omega(p)^3/|S^3|$, which are the cell volumes of $G_p$ times the density of the measure of $S^3$ in stereographic coordinates (Lemma~\ref{lem:stereo}). Then the state \eqref{eq:fgrid} equals $S_{G_p}g$ with $g$ as in (S1). Hence (S1) acts as the identity on the register, and the input encoding is the polar encoding of the space of the functions $g$.

Before the Fourier transform, the register is padded with zeros to $M$ points in each coordinate (Lemma~\ref{lem:finitefourier}). The half-width $Mh_p/2$ of the padded momentum box exceeds $T$, which is the half-width of the input box and of the support of the momentum cutoff below. The Fourier transform outputs the position grid $X_z$, whose box has side $2\pi/h_p<4\pi T^{c_1}$ and grows with $c_1$. The mesh $T^{-4c_1}$ of $X_z$ compensates for the volume of this box in Lemma~\ref{lem:bounds}(iv). After the position cutoff, every function vanishes outside a box whose size does not depend on $c_1$, and the register is restricted to the subgrid $Y_z$. The box of $Y_z$ contains $[-T^{1/2}-1,T^{1/2}+1]^3$, has sides at most $4(T^{1/2}+1)$, and lies in the box of $X_z$ because $2(T^{1/2}+1)\le\pi/h_p$. The box of the target grid $G_X$ of (S4) contains the image under $\Psi$ of the set $\Omega$ of the proof of Lemma~\ref{lem:stepbounds}(ii), together with its neighbourhood of radius one. The Hermite grid $X_H$ and its subgrid $Y_H$ are defined in the proof of Theorem~\ref{thm:finitefk}.

\begin{table}[ht]
\centering
\renewcommand{\arraystretch}{1.2}
\small
\begin{tabularx}{\textwidth}{@{}l l X@{}}
\toprule
Grid & Used in & Box, number of points, and spacing \\
\midrule
$G_p$ (momentum) & input, (S1), (S2) & box $[-T,T)^3$; spacing $h_p\in(T^{-c_1}/2,T^{-c_1}]$ with $2T/h_p$ a power of two \\
padded $G_p$ & (S3) & $M$ points per coordinate, $M$ the least power of two with $M\ge2\pi T^{4c_1}/h_p$ \\
$X_z$ (position) & (S3) & spacing $h_x=2\pi/(Mh_p)\le T^{-4c_1}$ on the box $[-\pi/h_p,\pi/h_p)^3$ \\
$Y_z\subset X_z$ & (S4) & indices $-2^{q-1}\le j<2^{q-1}$ in each coordinate, $q$ least with $2^{q-1}h_x\ge T^{1/2}+1$ \\
$\Gamma$ (angle) & (S4) & $2\pi k/2^m$, $0\le k<2^m$, with spacing in $[T^{-c_1}/2,T^{-c_1}]$ \\
$G_X$ & (S4), (S5) & spacings in $[T^{-c_1}/2,T^{-c_1}]$; box with sides at most $8(T^{1/4}+1)$ containing $[-2T^{1/4}-1,2T^{1/4}+1]^4$ \\
$X_H$ (Hermite) & Step 2 & $L_H$ points per coordinate, spacing $h_H=(\pi/L_H)^{1/2}$ \\
$Y_H\subset X_H$ & after (S5), (H2) & indices $-2^{q-1}\le j<2^{q-1}$ in each coordinate, $q$ least with $2^{q-1}h_H\ge T+1$ \\
\bottomrule
\end{tabularx}
\caption{Grids of the finite normalized Fock--KS transform. The spatial indices are centered and stored in two's complement, and the angle index $k$ is unsigned. The number $L_H$ of points of the Hermite grid is chosen in the proof of Theorem~\ref{thm:finitefk}.}
\label{tab:grids}
\end{table}

\begin{theorem}[Finite normalized Fock--KS transform]\label{thm:finitefk}
Let $D\ge0$ and $0<\eps<1/2$. There are grids, fixed in advance as functions of $D$ and $\eps$, with $O(\log((D+1)/\eps))$ qubits per coordinate, and a circuit with $\operatorname{poly}(\log(D+1),\log(1/\eps))$ Clifford and $T$ gates, that implements the map $f\mapsto$\eqref{eq:target} from the polar encoding of $\bigoplus_{n\le D+1}\mathcal H_{n-1}$ on the input grid to the binary occupation register $R$ with error $\eps$.
\end{theorem}

The proof follows the operations of Algorithm~\ref{alg:fockks} and splits the error into twelve parts, listed in Table~\ref{tab:errors}. Besides the operations of the algorithm, the circuit restricts and embeds registers and changes grids, and the proof inserts comparisons of encodings in Parts 2, 4, 5, 9, and 11. A comparison is a step of the analysis, not of the circuit: it bounds the distance between the encodings of a function and of a cut function, which is smooth and supported away from the singular sets of the coordinates, so that Lemma~\ref{lem:finitefourier} and the resampling theorem apply to the cut function. The comparisons are needed because the functions of the algorithm do not satisfy these hypotheses. The function $\nabla Tf$ is not continuous at $z=0$: for $f\in\mathcal H_0$, $Tf$ is a multiple of $e^{-|z|}$. The proof therefore keeps a cutoff in momentum, so that every function on the position side is the inverse Fourier transform of a smooth function with compact support, and it compares the state with the exact output $\Lambda PTf$ of Step~1 only once, on $\R^4$, where $\Lambda PTf$ is a finite combination of number states.

\begin{table}[ht]
\centering
\renewcommand{\arraystretch}{1.2}
\small
\begin{tabularx}{\textwidth}{@{}c l X l@{}}
\toprule
Part & Operation & Source of error & Bound \\
\midrule
1 & (S1), (S2) & synthesis of the rotations of $\Upsilon(p)$ & $\delta$ \\
2 & -- & momentum cutoff (comparison) & $\delta$ \\
3 & (S3) & Fourier transform & $\delta$ \\
4 & restriction & position cutoff (comparison); the restriction to $Y_z$ is exact & $\delta$ \\
5 & angle register & angle cutoff (comparison); the angle register is prepared exactly & $\delta$ \\
6 & (S4) & resampling by $\Psi$ & $\delta$ \\
7 & (S5) & synthesis of the rotations of $V(X)$ & $\delta$ \\
8 & regridding & resampling from $G_X$ to $Y_H$; the embedding in $X_H$ is exact & $\delta$ \\
9 & -- & comparison with the exact output $\Lambda PTf$ & $\delta$ \\
10 & (H1) & quantum Hermite transforms and changes of encoding & $52\eps_H\le\delta$ \\
11 & (H2) & radial cutoffs (comparisons) and resampling by $M\oplus M$ & $\delta$ \\
12 & (H3), (C1), (C2) & quantum Hermite transforms; synthesis of the rotations of $F_{\mathbf k}$ & $22\eps_H+\delta/2\le\delta$ \\
\midrule
 & & total & $12\delta=\eps$ \\
\bottomrule
\end{tabularx}
\caption{Error of each part of the proof of Theorem~\ref{thm:finitefk}, with $\delta=\eps/12$ and $\eps_H=10^{-7}\delta^2$. A dash marks a part that only compares two encodings and uses no gates; the other entries of the second column name the operation of Algorithm~\ref{alg:fockks} or the step of the circuit that the part treats. The cutoffs do not increase norms, so every partial composition of the maps has norm at most one, and the errors add by Lemma~\ref{lem:standard}(i).}
\label{tab:errors}
\end{table}

\begin{proof}
\emph{Parameters.} Set $L=C(D+1)$ for an absolute constant $C$, choose $T$ by \eqref{eq:Tparam} with $\delta=\eps/12$, and allot error $\delta$ to each of the twelve parts of Table~\ref{tab:errors}. The cutoffs do not increase norms, and the composition of the maps of Parts 1 to 9 is the isometry $f\mapsto\Lambda PTf$. Hence every partial composition of the maps below has norm at most one, and the total error is at most $12\delta=\eps$ by Lemma~\ref{lem:standard}(i).

For $f$ in the input space, write $a_f=2^{-1/2}(1,ip)\widehat{Tf}$ for the four components after (S2), $\zeta_p$ for a cutoff equal to $1$ on $|p|_\infty\le T/2$ and to $0$ outside $[-T,T]^3$, and $\check a_f=\mathcal F^{-1}(\zeta_pa_f)$. Let $\zeta_z$ be a cutoff that removes the ball $|z|<T^{-1}$, the tube of radius $T^{-1}$ about the half-axis excluded from $\Omega_3$, and the region $|z|_\infty>T^{1/2}$, and let $\zeta_\gamma$ be a cutoff that removes the strips of width $T^{-1}$ about $\gamma\in\{0,2\pi\}$. By Lemma~\ref{lem:bounds}, the norms removed by $\zeta_p$, by $\zeta_z$, and by $\zeta_\gamma$ are at most $\kappa\|f\|$ with $\kappa\le\delta/100$. By the same lemma, every constant $\beta$ of Lemma~\ref{lem:polar} below is at most $\delta/100$, by its part (ii) on the grids $G_p$, $Y_z\times\Gamma$, $G_X$, and $Y_H$, whose boxes contain the supports of the cut functions, and by its part (iv) on $X_z$. Every resampling instance below has a bound $G\le T^{c_3}$ and spacings at most its threshold $h_*$. Each comparison of encodings below compares two functions at relative distance $\kappa'\le4\kappa$, and Lemma~\ref{lem:bounds} bounds the samples of their difference with $\kappa_X\le2\kappa'+\delta/100$. By Lemma~\ref{lem:cutoff}(i), each comparison therefore contributes at most $(2+\kappa')\beta+\kappa_X\le\delta$.

\emph{Hermite grid.} Parts 8 to 12 use the grid of Lemma~\ref{lem:QHT}, which has a fixed relation between its spacing and its size. Let $\eps_H=10^{-7}\delta^2$ and $N=\max(2D+4,\lceil\log_2(1/\eps_H)\rceil+1)$. In this proof and in Lemma~\ref{lem:hermitegrid}, $N$ denotes this cutoff and not the number operator of Section~\ref{sec:modes}. Let $L_H$, the size of the grid of Lemma~\ref{lem:QHT}, be the smallest power of two with
\begin{equation*}
L_H\ge\max\big(cN^{9/4}\eps_H^{-13/4},\ 4T^{2c_1},\ 8(T+1)^2\big),
\end{equation*}
where $c$ is the constant of Lemma~\ref{lem:QHT} and $c_1$ is the constant of Lemma~\ref{lem:bounds}. Let $X_H$ be the product grid of Lemma~\ref{lem:QHT} in each of the four coordinates. In the coordinates $X$, it has spacing $h_H=(\pi/L_H)^{1/2}\le T^{-c_1}$ and the box $[-R_H,R_H)^4$ with $R_H=(\pi L_H)^{1/2}/2\ge2(T+1)$. Let $Y_H\subset X_H$ be the subgrid of the points whose indices satisfy $-2^{q-1}\le j<2^{q-1}$ in each coordinate, where $q$ is the smallest integer with $2^{q-1}h_H\ge T+1$. Its box contains $[-T-1,T+1]^4$, which contains the support of every cut function on $\R^4$ below together with its neighbourhood of radius one, and its sides are at most $4(T+1)$. Since $N$, $T$, and $1/\eps_H$ are polynomial in $(D+1)/\eps$, we have $\log L_H=O(\log((D+1)/\eps))$.

\emph{Part 1: (S1) and (S2).} Operation (S1) is the identity on the register. Operation (S2) is a pointwise unitary, exact on polar encodings by Lemma~\ref{lem:polar}(ii), and its rotation synthesis contributes $\delta$. Since $a_f=(1+|p|^2)^{-1/2}(1,ip)g$, $\|a_f\|=\|g\|=\|f\|$.

\emph{Part 2: momentum cutoff.} Lemma~\ref{lem:cutoff}(i) on the momentum grid, with $A$ the multiplication by $\zeta_p$, compares the encoding of $a_f$ with that of $\zeta_pa_f$. Here $\kappa'\le\kappa$, and the samples of $(1-\zeta_p)a_f$ are bounded by \eqref{eq:kappaX} and Lemma~\ref{lem:bounds}.

\emph{Part 3: (S3).} Lemma~\ref{lem:finitefourier}(i) implements $\mathcal F^{-1}$ from the polar encoding of the space of the functions $\zeta_pa_f$, which are smooth with support in $[-T,T]^3$, on $G_p$ to the polar encoding of the space of the functions $\check a_f$ on $X_z$. Its hypotheses on the constants $\beta$ hold by Lemma~\ref{lem:bounds}(ii) on $G_p$ and by Lemma~\ref{lem:bounds}(iv) on $X_z$.

\emph{Part 4: position cutoff and restriction to $Y_z$.} Lemma~\ref{lem:cutoff}(i) on $X_z$, with $A$ the multiplication by $\zeta_z$, compares the encoding of $\check a_f$ with that of $\zeta_z\check a_f$. The cutoff removes at most $\kappa\|f\|$, and $\|\check a_f\|=\|\zeta_pa_f\|\ge(1-\kappa)\|f\|$, so $\kappa'\le2\kappa$; the constants $\beta$ and the samples of the difference are bounded by Lemma~\ref{lem:bounds}(iv). The functions $\zeta_z\check a_f$ vanish outside the box of $Y_z$, so by Lemma~\ref{lem:polar}(i) their polar encoding on $X_z$ is the polar encoding on $Y_z$, embedded in the register of $X_z$. The circuit then applies the inverse of this embedding, which is reversible arithmetic on the indices as in Part 8; it returns the qubits that index the points outside $Y_z$ to $|0\rangle$ and is exact on these encodings.

\emph{Part 5: angle register and angle cutoff.} The circuit adds the register of the angle $\gamma$ in the uniform superposition, which is exact (Section~\ref{sec:finiteops}). Then Lemma~\ref{lem:cutoff}(i) on $Y_z\times\Gamma$, with $A$ the multiplication by $1\otimes\zeta_\gamma$, compares the encoding of $\zeta_z\check a_f\otimes c$ with that of $\zeta_z\check a_f\otimes\zeta_\gamma c$. The cutoff removes at most $\kappa\|f\|$, and $\|\zeta_z\check a_f\otimes c\|\ge(1-2\kappa)\|f\|$, so $\kappa'\le2\kappa$. The box of $Y_z\times\Gamma$ has sides at most $T^{c_2}$ and contains the supports of both spaces, so the constants $\beta$ and the samples of the difference are bounded by Lemma~\ref{lem:bounds}(ii).

\emph{Part 6: (S4).} Theorem~\ref{thm:resampling}(ii) for $\Psi$, applied to the space of the $\C^4$-valued cut functions $\zeta_z\check a_f\otimes\zeta_\gamma c$ with the source grid $Y_z\times\Gamma$ and the target grid $G_X$, implements $U_\Psi$ on them with error $\delta$. By Lemma~\ref{lem:stepbounds} and Lemma~\ref{lem:bounds}(iii), (R1) to (R4) hold with $G\le T^{c_3}$, and (R3) holds for these functions relative to their norm, which is at least $(1-3\kappa)\|f\|$; by Lemma~\ref{lem:bounds}(ii), the spacings of both grids are at most $T^{-c_1}\le h_*$.

\emph{Part 7: (S5).} Pointwise unitary, exact by Lemma~\ref{lem:polar}(ii); the rotation synthesis contributes $\delta$.

\emph{Part 8: regridding.} Theorem~\ref{thm:resampling}(i) for the identity map, with $\sigma$ and $\eta$ as in part (ii), moves the encoding from the grid $G_X$ to the subgrid $Y_H$ of the Hermite grid, with error $\delta$. Its hypotheses hold because the spacing $h_H\le T^{-c_1}$ of $Y_H$ is below the threshold $h_*$ of part (ii) (Lemma~\ref{lem:bounds}), the box of $Y_H$ has volume at most $(4T+4)^4\le G$, and $Y_H$ has $O(\log L_H)$ qubits per coordinate. The register of $Y_H$ is then embedded in the register of $X_H$ by reversible arithmetic on the indices. The cut functions $w_f$ below vanish outside the box of $Y_H$, so by Lemma~\ref{lem:polar}(i) their polar encoding on $X_H$ is the embedded polar encoding on $Y_H$, and the embedding is exact.

\emph{Part 9: comparison with the exact output.} Let $w_f=V\,U_\Psi(\zeta_z\check a_f\otimes\zeta_\gamma c)$ be the cut output of Parts 6 and 7. By Lemmas~\ref{lem:V} and~\ref{lem:circle}, the exact output of Step 1 of Algorithm~\ref{alg:fockks} is $\Lambda PTf=V\,U_\Psi(\mathcal F^{-1}a_f\otimes c)$. Since $V$ is pointwise unitary and $U_\Psi$ and $\mathcal F^{-1}$ are isometries, $\|w_f-\Lambda PTf\|\le\|\zeta_z\check a_f\otimes\zeta_\gamma c-\check a_f\otimes c\|+\|(1-\zeta_p)a_f\|\le3\kappa\|f\|$. Since $\|\Lambda PTf\|=\|f\|$, the map $f\mapsto w_f$ is injective, so $A:w_f\mapsto\Lambda PTf$ is a well-defined linear map on the space of the functions $w_f$, and $\|w_f\|\ge(1-3\kappa)\|f\|$ gives $\kappa'\le3\kappa/(1-3\kappa)\le4\kappa$. Lemma~\ref{lem:cutoff}(i) on $X_H$ compares the encoding of $w_f$ with that of $\Lambda PTf$. By Lemmas~\ref{lem:bounds} and~\ref{lem:hermitegrid}, the constant $\beta$ is at most $\delta/100$ for the functions $w_f$, whose samples vanish outside $Y_H$, and at most $5\eps_H\le\delta/100$ for the functions $\Lambda PTf$, which lie in the span of products of Hermite functions $\psi_s$ with $s<N$; the samples of $w_f-\Lambda PTf$ on $X_H$ satisfy $\kappa_X\le2\kappa'+\delta/100$.

\emph{Part 10: (H1).} The circuit of Lemma~\ref{lem:QHT} with error $\eps_H$, with $N$ and $L_H$ as above, is applied, or inverted, in one coordinate at a time, and the hypothesis $N>\log_2(1/\eps_H)$ holds by the choice of $N$. The function $\Lambda PTf$ has at most $2D+1$ quanta in total, so it lies in the span $\mathcal W$ of the number states with at most $2D+1$ quanta, which is contained in $\mathcal W_N$ because $N\ge2D+4$. The maps $\Theta_j^\dagger$ and $O_j^\dagger$ preserve $\mathcal W$, because they preserve the total number of quanta in each plane. By Lemma~\ref{lem:hermitegrid}, the sample map of the one-dimensional Hermite grid satisfies the hypothesis of Lemma~\ref{lem:polar} with $\beta\le\eps_H$ on the span of the $\psi_s$ with $s<N$, so the synthesized circuit of Lemma~\ref{lem:QHT}, with the gate that removes the sign, implements the map from the coefficients to the polar encoding with error $3\eps_H$, and its inverse implements the inverse map with the same error (Lemma~\ref{lem:standard}(iii)). By Lemma~\ref{lem:product}, the polar encoding of $\mathcal W_N$ on $X_H$ differs from the product of the one-dimensional encodings by at most $2((1+\eps_H)^4-1)\le10\eps_H$.

In each plane, (H1) applies two one-coordinate transforms with error $3\eps_H$ each and an exact phase on the occupation number, and it changes between the encoding of $\mathcal W_N$ and the product of encodings twice. Hence (H1) has error at most $2(6\eps_H+20\eps_H)\le\delta$.

\emph{Part 11: (H2).} Let $\zeta_H$ be a radial cutoff equal to $1$ on $|X|\le T-1$ and to $0$ outside $|X|\le T$. The changes of coordinates by $M$ in the two planes are applied together, in three parts. First, Lemma~\ref{lem:cutoff}(i) on $X_H$ compares the encoding of the functions $F=\Theta^\dagger\Lambda PTf\in\mathcal W$, where $\Theta^\dagger=\Theta_1^\dagger\Theta_2^\dagger$, with that of $\zeta_HF$, which vanish outside the box of $Y_H$. By Lemma~\ref{lem:dimbounds}(ii) and \eqref{eq:Tparam}, $\zeta_H$ removes at most $(2D+3)^{1/2}(T-1)^{-1}\|F\|\le(\delta/100)\|F\|$. The constants $\beta$ and the samples of the difference are bounded by Lemmas~\ref{lem:bounds} and~\ref{lem:hermitegrid} as in Part 9, so the comparison contributes at most $\delta/3$.

Second, Theorem~\ref{thm:resampling}(ii) for the linear map $M\oplus M$ on $Y_H$ implements the change of coordinates on the functions $\zeta_HF$ with error $\delta/3$. The map is an isometry of $\R^4$, so (R1) and (R2) hold with the ball $|X|<T+\frac12$ as $\Omega$ and $\Omega'$. The cut functions are supported in the ball $|X|\le T$, (R3) holds with $G=\operatorname{poly}(T)$ by Lemma~\ref{lem:dimbounds}(ii) and the bounds on the derivatives of $\zeta_H$, and the spacing $h_H$ of $Y_H$ is at most $h_*$ as in Part 8. As in Part 8, the polar encodings of these functions on $X_H$ are the embedded polar encodings on $Y_H$, so the circuit acts on the register of $Y_H$ inside that of $X_H$. Since $\zeta_H$ is radial, $(\zeta_HF)\circ(M\oplus M)=\zeta_H\,(F\circ(M\oplus M))$.

Third, Lemma~\ref{lem:cutoff}(i) on $X_H$ compares the encoding of $\zeta_H\,O^\dagger F$ with that of $O^\dagger F\in\mathcal W$, where $O^\dagger=O_1^\dagger O_2^\dagger$, with the same bounds. Hence (H2) has error at most $\delta$.

\emph{Part 12: (H3), (C1), and (C2).} The inverse of the circuit of Lemma~\ref{lem:QHT} is applied to the four coordinates in turn. By the bounds of Part 10, (H3) has error at most $3\cdot4\eps_H+10\eps_H=22\eps_H\le\delta/2$. After (H3), each entry of $\mathbf k$ is held in a register of $\log_2L_H$ qubits. Operation (C1) adds or subtracts one modulo $L_H$ on the full registers that hold $k_{b,1}$ and $k_{b,2}$, so it permutes the basis states and is exact. On the ideal state \eqref{eq:shifted}, every subtraction acts on an entry $k_{b,j}+1\ge1$ and every addition on an entry $k_{b,j}-1<D$, and $L_H>D+2$, so (C1) agrees with the integer arithmetic of Algorithm~\ref{alg:fockks}. Operation (C2) computes $h_{\mathbf k}$ in a workspace of $\log_2L_H+1$ qubits, which cannot overflow, and applies the two controlled rotations of Appendix~\ref{app:rotation}, whose angles are defined for every value of the registers; their synthesis contributes $\delta/2$. Hence the error of Part 12 is at most $\delta$.

\emph{Gate count.} Each part above uses $\operatorname{poly}(\log(D+1),\log(1/\eps))$ gates: the resampling circuits by Theorem~\ref{thm:resampling}(ii), since the maps $\Psi$ and the identity and their inverses are evaluated by rational operations, square roots, and trigonometric functions with that cost; the quantum Fourier transform on $O(\log((D+1)/\eps))$ qubits per coordinate; the Hermite transforms by Lemma~\ref{lem:QHT}, on $\log_2L_H=O(\log((D+1)/\eps))$ qubits per coordinate and with the synthesis of its gates; the changes of coordinates by $M$ in Part~11 by Theorem~\ref{thm:resampling}(ii); and the rotations by~\cite{RS16}. The comparisons of Parts 2, 4, 5, 9, and 11 use no gates, and the restriction of Part 4, the embedding of Part 8, and the shifts of (C1) are reversible arithmetic on $O(\log((D+1)/\eps))$ qubits.
\end{proof}

\subsection{Finite circuits for the transforms}\label{sec:finitetransforms}
Each theorem of Sections~\ref{sec:su2} and~\ref{sec:transforms} has two parts. Part (i) states that an algorithm is exact when the registers that hold functions are described in the continuum. Part (ii) states that a circuit implements the same map with error $\eps$ in the sense of \eqref{eq:implements}, for inputs of degree at most $D$. In part (ii), the inputs and outputs that are functions are held in polar encodings on grids fixed in advance, with $O(\log((D+1)/\eps))$ qubits per coordinate, and the labels are held in binary.

Each part (ii) follows from Lemma~\ref{lem:standard} once the error of each step of the algorithm is bounded. The steps are of six kinds.

First, Algorithm~\ref{alg:fockks}, its Step 2, and their inverses are bounded by Theorem~\ref{thm:finitefk}, by Parts 10 to 12 in its proof, and by Lemma~\ref{lem:standard}(iii). Second, pointwise unitaries and the preparation of a circle register in a state $e^{ia\phi}/\sqrt{2\pi}$ with $a\in\Z$ are exact on polar encodings, by Lemma~\ref{lem:polar}(ii) and as for the angle register in Section~\ref{sec:finiteops}, except for the synthesis of rotations. Third, quantum Fourier transforms on circle registers are bounded by Lemma~\ref{lem:finitefourier}(ii). Fourth, reversible arithmetic and phases $\pm1$ are exact.

Fifth, there are four changes of coordinates: the coordinates \eqref{eq:hopf} in Algorithm~\ref{alg:jacobi}, the coordinates \eqref{eq:polar4} of $\R^4$ in Algorithm~\ref{alg:hahn}, the polar coordinates of a plane in Lemma~\ref{lem:laguerre}, and the change of variable $t=\sin^2\theta$ for the P\"oschl--Teller evolution in Section~\ref{sec:jacobi}. Algorithm~\ref{alg:spheres} changes coordinates only through Algorithm~\ref{alg:jacobi}. Each change of coordinates is implemented by Theorem~\ref{thm:resampling}(ii) after the cutoffs of Section~\ref{sec:finiteops}, which are compared with the uncut functions by Lemma~\ref{lem:cutoff}(ii). Lemmas~\ref{lem:stepbounds}(ii) and~\ref{lem:bounds} give $G\le T^{c_3}$, $\beta,\kappa\le\delta/100$, and $\kappa_X,\kappa_Y\le3\delta/100$, so a change of coordinates with error $\delta$ requires $\operatorname{poly}(\log(L+1),\log(1/\delta))$ gates.

When the source or the target of a change of coordinates is a Hermite grid $X_H$, as in (Q3) and in Lemma~\ref{lem:laguerre}, the resampling acts on the subgrid $Y_H$ of the proof of Theorem~\ref{thm:finitefk}, which holds the cut functions. The embedding of $Y_H$ into $X_H$ and its inverse are reversible arithmetic on the indices. In both directions, the encoding on $X_H$ of the uncut functions, which lie in the span $\mathcal W_N$ of Hermite products, is compared with the encoding of the cut functions, which vanish outside the box of $Y_H$, by Lemma~\ref{lem:cutoff}(i), as in Part 9 of that proof. Lemma~\ref{lem:hermitegrid} bounds $\beta$ on $\mathcal W_N$ and the samples of the difference outside $Y_H$, and Lemma~\ref{lem:bounds} bounds $\beta$ for the cut functions and the samples of the difference on $Y_H$, so each such comparison contributes at most $\delta$. When $X_H$ is the source, this comparison precedes the inverse of the embedding, so the samples outside $Y_H$ are within $\delta$ of zero when the qubits that index them are returned to $|0\rangle$.

Sixth, wherever a circuit acts on one coordinate of a function of several variables, as in operations (H1) and (H3), in Lemma~\ref{lem:laguerre}, in operations (Q4)--(Q6), and in Algorithm~\ref{alg:spheres}, the polar encoding of the space of functions of several variables is compared with the product of the encodings of the factors by Lemma~\ref{lem:product}, with $\beta\le\delta/100$ for each factor by Lemma~\ref{lem:bounds}. In every part (ii), the parameter $L$ of \eqref{eq:Tparam} is a fixed multiple of the degree bound, because the algorithms increase degrees and occupations by at most a constant factor.

Several theorems state the error bound for all parameters held in registers, which includes superpositions of parameter values. The circuits are block diagonal in the registers that hold the parameters, so the error vectors of different blocks are orthogonal, and an error bound $\eps$ on each block gives the bound $\eps$ on every superposition.

\section{The quantum Fourier transform over $SU(2)$}\label{sec:su2}

The main result of this section is that Algorithm~\ref{alg:fockks}, followed by reversible arithmetic on the occupation register, implements the quantum Fourier transform over $SU(2)$ (Theorem~\ref{thm:su2}). It follows from Proposition~\ref{prop:B}, by which the normalized Fock--KS transform $B$ maps every normalized Wigner $D$-function on $S^3$ to a single circular number state, with no phase. Section~\ref{sec:qft} gives the circuit for the transform $\mathcal F_D$ of Definition~\ref{def:qft} and the coherent measurement of the degree. Section~\ref{sec:bases} shows that the inverse Fock map sends the normalized Wigner $D$-functions to the parabolic states of the hydrogen atom, whose KS lifts are the circular number states, and relates them to the spherical states.

\subsection{The quantum Fourier transform over $SU(2)$}\label{sec:qft}
The quantum Fourier transform $\mathcal F_D$ over $SU(2)$ with degree cutoff $D$ is defined in Definition~\ref{def:qft}: it maps each normalized Wigner $D$-function $\Phi^j_{mn}$ with $2j\le D$ to the basis state $|2j,2m,2n\rangle$. By Proposition~\ref{prop:B}, the normalized Fock--KS transform maps $\Phi^j_{mn}$ to the number state $\Phi_{\mathbf k(j,m,n)}$, so $\mathcal F_D$ is implemented by Algorithm~\ref{alg:fockks} followed by the computation of $(2j,2m,2n)$ from the occupation numbers.

\begin{algorithm}[ht]
\caption{Quantum Fourier transform over $SU(2)$}\label{alg:su2}
\KwIn{The spatial register in the state that encodes $f\in L^2(S^3)$ with $\|f\|=1$, as in Algorithm~\ref{alg:fockks}; auxiliary register in $|0\rangle$.}
\KwOut{$|0\rangle_{\mathrm{aux}}\otimes\sum_{j,m,n}c^j_{mn}|2j,2m,2n\rangle$, where $f=\sum_{j,m,n}c^j_{mn}\Phi^j_{mn}$.}
\BlankLine
(F1) Apply Algorithm~\ref{alg:fockks}, which outputs $|0\rangle_{\mathrm{aux}}\otimes\sum_{\mathbf k}\gamma_{\mathbf k}|\mathbf k\rangle_R$\;
(F2) Apply the map $\mathsf R:|\mathbf k\rangle\mapsto|k_{b,1}+k_{b,2},\,k_{b,1}-k_{b,2},\,k_{c,1}-k_{c,2}\rangle$: compute $(2j,2m,2n)=(k_{b,1}+k_{b,2},\,k_{b,1}-k_{b,2},\,k_{c,1}-k_{c,2})$ into a new register, then compute $\mathbf k(j,m,n)$ of \eqref{eq:kjmn} from $(2j,2m,2n)$ and subtract it from $R$\;
\end{algorithm}

\begin{theorem}[Quantum Fourier transform over $SU(2)$]\label{thm:su2}
(i) Let $f\in L^2(S^3)$ with $\|f\|=1$, and write $f=\sum_{j,m,n}c^j_{mn}\Phi^j_{mn}$. With the registers that hold functions described in the continuum, Algorithm~\ref{alg:su2} maps $f\otimes|0\rangle_{\mathrm{aux}}$ to
\begin{equation*}
|0\rangle_{\mathrm{aux}}\otimes\sum_{j,m,n}c^j_{mn}\,|2j,2m,2n\rangle .
\end{equation*}
(ii) Let $D\ge0$ and $0<\eps<1/2$. A circuit with $\operatorname{poly}(\log(D+1),\log(1/\eps))$ Clifford and $T$ gates implements the quantum Fourier transform $\mathcal F_D$ of Definition~\ref{def:qft} with error $\eps$, from the polar encoding of $L^2_D=\bigoplus_{\ell\le D}\mathcal H_\ell$ on the input grid of Theorem~\ref{thm:finitefk}, with the auxiliary register returned to $|0\rangle$.
\end{theorem}

\begin{proof}
\emph{Proof of part (i).} By Proposition~\ref{prop:B} and linearity, $Bf=\sum_{j,m,n}c^j_{mn}\Phi_{\mathbf k(j,m,n)}$, so Theorem~\ref{thm:exact} shows that (F1) outputs $|0\rangle_{\mathrm{aux}}\otimes\sum c^j_{mn}|\mathbf k(j,m,n)\rangle$. By \eqref{eq:kjmn}, $\mathsf R$ maps $|\mathbf k(j,m,n)\rangle$ to $|2j,2m,2n\rangle$. On phase-invariant occupations $\mathsf R$ is injective, with inverse $(2j,2m,2n)\mapsto\mathbf k(j,m,n)$, so the subtraction in (F2) resets $R$ to $|0\rangle$.

\emph{Proof of part (ii).} Theorem~\ref{thm:finitefk} implements (F1) with error $\eps$ and the stated gate count. If $f$ has degree at most $D$, then $2j\le D$ for every component, so every occupation number in the output of (F1) is at most $D$, and (F2) is exact reversible arithmetic on integers of $O(\log(D+1))$ bits. By part (i) and Definition~\ref{def:qft}, the composition of (F1) and (F2) is $\mathcal F_D$ on $L^2_D$, and by Lemma~\ref{lem:standard}(i), the total error is at most $\eps$.
\end{proof}

The degree $2j$ is one of the output labels. Copying it and reversing the circuit gives a coherent measurement of the degree of a function on $S^3$.

\begin{corollary}[Coherent measurement of the degree]\label{cor:degree}
For $f\in L^2(S^3)$, let $f_\ell$ be its component in $\mathcal H_\ell$.
\begin{enumerate}[(i)]
\item Let $\|f\|=1$. With the registers that hold functions described in the continuum, Algorithm~\ref{alg:su2}, followed by a copy of the register that holds $2j$ into a new register and by the inverse of Algorithm~\ref{alg:su2}, maps $f\otimes|0\rangle$ to $\sum_\ell f_\ell\otimes|\ell\rangle$.
\item Let $D\ge0$ and $0<\eps<1/2$. The same construction with the circuit of Theorem~\ref{thm:su2}(ii) and its inverse implements the map $f\mapsto\sum_\ell f_\ell\otimes|\ell\rangle$ with error $2\eps$ on the polar encoding of $L^2_D$, with $\operatorname{poly}(\log(D+1),\log(1/\eps))$ gates.
\end{enumerate}
\end{corollary}

\begin{proof}
\emph{Proof of part (i).} After the copy, the state is $\sum_\ell\big(\sum_{2j=\ell}\sum_{m,n}c^j_{mn}|2j,2m,2n\rangle\big)\otimes|\ell\rangle$. The inverse of Algorithm~\ref{alg:su2} maps the state in parentheses to $\sum_{m,n}c^j_{mn}\Phi^j_{mn}=f_\ell$, with $2j=\ell$.

\emph{Proof of part (ii).} The map $f\mapsto\sum_\ell f_\ell\otimes|\ell\rangle$ is an isometry from $L^2_D$ to $L^2_D\otimes\C^{D+1}$. The circuit $C$ of Theorem~\ref{thm:su2}(ii) implements $\mathcal F_D$ with error $\eps$, the copy is exact, and $C^\dagger\otimes I$ implements $\mathcal F_D^{-1}\otimes I$ with error $\eps$ by Lemma~\ref{lem:standard}(ii) and~(iii). Hence the total error is at most $2\eps$ by Lemma~\ref{lem:standard}(i).
\end{proof}

\subsection{Spherical and parabolic bases}\label{sec:bases}
Each eigenspace $\mathcal E_{E_n}$, and hence each space $\mathcal H_{n-1}$, has two standard orthonormal bases of hydrogen states. This subsection recalls the two bases and the known description of their overlaps, shows that the KS lift of each parabolic state is a single circular number state, and concludes that the inverse Fock map sends each normalized Wigner $D$-function to a parabolic state. For a spherical harmonic input, Algorithm~\ref{alg:fockks} therefore outputs the overlaps of the spherical and parabolic states.

\paragraph{Two bases and their overlaps.} The spherical basis consists of the joint eigenfunctions of the squared angular momentum $\mathbf L^2$ and of $L_3$, with labels $(n,l,m)$, where $0\le l\le n-1$ and $-l\le m\le l$. By Section~\ref{sec:fock}, the Fock lift maps the spherical state with labels $(n,l,m)$ to the spherical harmonic on $S^3$ with labels $(n-1,l,m)$. Bander and Itzykson describe the action of $SO(4)$ on $\mathcal E_{E_n}$ by two commuting angular momenta $\mathbf J_\pm=\frac12(\mathbf L\pm\mathbf M)$, where $\mathbf M$ is the Runge--Lenz vector scaled by $1/p_0$, and both have spin $j=\frac{n-1}{2}$~\cite{BI66}. Thus $\mathcal E_{E_n}\cong V_j\otimes V_j$, where $V_j$ is the irreducible representation of $SU(2)$ of dimension $2j+1$, and the spherical basis is the basis adapted to the total angular momentum $\mathbf L=\mathbf J_++\mathbf J_-$.

The parabolic basis consists of the joint eigenfunctions of $L_3$ and $M_3$, or equivalently of $J_{+,3}$ and $J_{-,3}$, so it is the product basis of $V_j\otimes V_j$. Its elements separate in the parabolic coordinates $\sigma=|z|+z_3$, $\tau=|z|-z_3$, and the azimuthal angle $\phi$ of $(z_1,z_2)$, and they have labels $(n_1,n_2,m)$ with $n_1,n_2\ge0$ and $n_1+n_2+|m|+1=n$~\cite{LL77}.

A Clebsch--Gordan coefficient $\langle j_1\,\mu_1,j_2\,\mu_2\mid l\,m\rangle$ is an entry of the unitary change of basis from the product basis of $V_{j_1}\otimes V_{j_2}$ to the basis adapted to the total angular momentum. The overlaps between the spherical and parabolic bases are therefore the Clebsch--Gordan coefficients $\langle j\,\mu_+,j\,\mu_-\mid l\,m\rangle$ with $\mu_\pm=\frac12(m\pm(n_1-n_2))$, up to the sign convention for $\mathbf M$ and the phases of the two bases~\cite{KMP94}. At fixed $n$ and $m$, these coefficients are values of Hahn polynomials, the orthogonal polynomials of a discrete variable for the hypergeometric distribution~\cite{Vil68,KLS10}. Corollary~\ref{cor:sphpar} in Section~\ref{sec:cg} derives this from the expansion of number states of four oscillators in Section~\ref{sec:hahn}: at fixed $n$ and $m$, the change from the spherical basis to the parabolic basis is the Hahn transform with parameters $\alpha=\beta=|m|$ and $N=n-1-|m|$.

\paragraph{Parabolic states under the KS map.} For $m\in\Z$ write $m_+=\max(m,0)$ and $m_-=\max(-m,0)$, and let $L_q^{(\alpha)}$ denote the generalized Laguerre polynomials.

\begin{lemma}\label{lem:parabolic}
Let $n_1,n_2\ge0$ and $m\in\Z$, and put $n=n_1+n_2+|m|+1$. The function
\begin{equation*}
u(z)=(\sigma\tau)^{|m|/2}\,e^{-(\sigma+\tau)/2}\,L_{n_1}^{(|m|)}(\sigma)\,L_{n_2}^{(|m|)}(\tau)\,e^{im\phi}
\end{equation*}
solves the rescaled equation \eqref{eq:rescaled} with $p_0=1/n$, and $Pu$ is a nonzero multiple of $\Phi_{\mathbf k}$ with
\begin{equation*}
\mathbf k=(k_{b,1},k_{b,2},k_{c,1},k_{c,2})=(n_1+m_+,\ n_2+m_-,\ n_1+m_-,\ n_2+m_+).
\end{equation*}
\end{lemma}

\begin{proof}
The separation of the Coulomb problem in parabolic coordinates~\cite{LL77} shows that $\psi(w)=u(w/n)$ is a bound state with energy $E_n=-\frac{1}{2n^2}$. This is the first claim, since $u(z)=\psi(z/p_0)$ with $p_0=1/n$. For the second claim, write $\xi_j=r_je^{i\theta_j}$. By the formula for $\KS$ in Section~\ref{sec:ks}, $z_3=r_1^2-r_2^2$, $|z|=r_1^2+r_2^2$, and $z_1+iz_2=2\overline{\xi_1}\xi_2=2r_1r_2e^{i(\theta_2-\theta_1)}$. Hence $\sigma=2r_1^2$, $\tau=2r_2^2$, and $\phi=\theta_2-\theta_1$, so
\begin{equation*}
u(\KS(X))=2^{|m|}\Big(r_1^{|m|}e^{-r_1^2}L_{n_1}^{(|m|)}(2r_1^2)\,e^{-im\theta_1}\Big)\Big(r_2^{|m|}e^{-r_2^2}L_{n_2}^{(|m|)}(2r_2^2)\,e^{im\theta_2}\Big).
\end{equation*}
In the plane of $\xi_j$, put $u_j=2r_j^2$. The function $r^{|\mu|}e^{-r^2}L_q^{(|\mu|)}(2r^2)e^{i\mu\theta}$ is a multiple of $\varphi_q^{|\mu|}(u_j)\,e^{i\mu\theta_j}$, which by Corollary~\ref{lem:planar} is a multiple of the number state with $q+\mu_+$ quanta in $c_j$ and $q+\mu_-$ quanta in $b_j$. Taking $(q,\mu)=(n_1,-m)$ in the first plane and $(q,\mu)=(n_2,m)$ in the second plane gives the stated $\mathbf k$.
\end{proof}

\paragraph{Wigner $D$-functions and parabolic states.} Lemma~\ref{lem:parabolic} and Theorem~\ref{thm:wigner} identify both the parabolic states and the normalized Wigner $D$-functions with circular number states. Comparing the two occupations shows that the inverse Fock map sends each normalized Wigner $D$-function to a parabolic state.

\begin{corollary}\label{cor:parabolic}
Let $n_1,n_2\ge0$, $m\in\Z$, $n=n_1+n_2+|m|+1$, and let $u$ be the function of Lemma~\ref{lem:parabolic}. Put $j=\frac{n-1}{2}$, $\mu=\frac12(n_1-n_2+m)$, and $\mu'=\frac12(n_1-n_2-m)$. Then $T\Phi^j_{\mu\mu'}$ is a nonzero multiple of $u$.
\end{corollary}

\begin{proof}
Since $|n_1-n_2\pm m|\le n_1+n_2+|m|=2j$, the indices satisfy $|\mu|,|\mu'|\le j$, and $j-\mu=n_2+m_-$ and $j-\mu'=n_2+m_+$ are integers. A direct computation gives $\mathbf k(j,\mu,\mu')=(n_1+m_+,\,n_2+m_-,\,n_1+m_-,\,n_2+m_+)$, which is the occupation of Lemma~\ref{lem:parabolic}. Hence $Pu=c\,\Phi_{\mathbf k(j,\mu,\mu')}$ with $c\neq0$. By Theorem~\ref{thm:wigner}, $\Phi_{\mathbf k(j,\mu,\mu')}=\sqrt n\,PT\Phi^j_{\mu\mu'}$. Thus $P(\sqrt n\,T\Phi^j_{\mu\mu'}-c^{-1}u)=0$, and $P$ is injective, because it is an isometry on $L^2(\R^3,|z|^{-1}dz)$. Hence $T\Phi^j_{\mu\mu'}=u/(c\sqrt n)$.
\end{proof}

\paragraph{Spherical harmonic inputs.} Let $f\in\mathcal H_{n-1}$ be the normalized spherical harmonic with labels $(n-1,l,m)$, so that $Tf$ is the spherical hydrogen state $(n,l,m)$ in rescaled variables, up to normalization and phase. By Theorem~\ref{thm:exact} and Proposition~\ref{prop:B}, Algorithm~\ref{alg:fockks} outputs $\sum_{\mathbf k}\gamma_{\mathbf k}|\mathbf k\rangle$ with $\gamma_{\mathbf k(j,\mu,\mu')}=\langle\Phi^j_{\mu\mu'},f\rangle$. By Lemma~\ref{lem:Tnorms}, the restriction of $T$ to $\mathcal H_{n-1}$ is an isometry into $L^2(\R^3)$, so $\gamma_{\mathbf k(j,\mu,\mu')}=\langle T\Phi^j_{\mu\mu'},Tf\rangle$, and by Corollary~\ref{cor:parabolic}, $T\Phi^j_{\mu\mu'}$ is a normalized parabolic state. Hence $\gamma_{\mathbf k}$ is the overlap of a normalized spherical state with a normalized parabolic state, and Algorithm~\ref{alg:fockks} outputs the coefficients of the spherical states in the parabolic basis for all $n$ at once. By the discussion of the two bases above, these coefficients are Clebsch--Gordan coefficients with $j_1=j_2=\frac{n-1}{2}$, up to phase conventions; Corollary~\ref{cor:sphpar} gives them as Hahn polynomials with the phases fixed by the KS lift.

\section{Jacobi, Hahn, Clebsch--Gordan, Schur, and spherical harmonic transforms}\label{sec:transforms}

This section derives five further quantum transforms from the Fourier transform over $SU(2)$ of Theorem~\ref{thm:su2}. Theorems~\ref{thm:jacobi} and~\ref{thm:hahn} implement the quantum Jacobi and Hahn transforms with polylogarithmic gate counts for integer parameters.

The transforms rest on two descriptions of the states of four oscillators with fixed angular momenta. Fix integers $\alpha,\beta,N\ge0$, and consider the span $\mathcal V_{N,\alpha,\beta}$ of the number states with $N$ quanta in the $b$ modes, angular momentum $\alpha$ in the plane of $\xi_1$, and angular momentum $\beta$ in the plane of $\xi_2$. This space of dimension $N+1$ has two orthonormal bases. The first consists of the number states, which are products of Laguerre functions of $u_1=2|\xi_1|^2$ and $u_2=2|\xi_2|^2$ (Corollary~\ref{lem:planar}). The second consists of the products of a Laguerre function of $s=2|X|^2$ with a normalized Wigner $D$-function on the sphere of radius $|X|$, which in a variable $t\in[0,1]$ is a Jacobi function. The matrix of overlaps between the two bases is the Hahn matrix (Proposition~\ref{prop:hahn}), and the Hahn difference operator is the Jacobi differential operator written in the basis of number states.

Two different spheres $S^3$ therefore appear in this section. On the sphere of Section~\ref{sec:hydrogen}, which is identified with $SU(2)$ and on which $B$ acts, $B$ maps each normalized Wigner $D$-function to a single number state (Proposition~\ref{prop:B}). On the spheres $|X|=\mathrm{const}$ in the oscillator space $\R^4$, a normalized Wigner $D$-function times a Laguerre function of $s$ is a superposition of number states, with Hahn coefficients. The Jacobi transform uses the first fact, and the Hahn transform uses the second together with the Jacobi transform.

In Section~\ref{sec:jacobi} we show that the Jacobi functions with integer parameters $(\alpha,\beta)$ are the normalized Wigner $D$-functions with fixed indices $m=\frac{\alpha+\beta}2$ and $n=\frac{\beta-\alpha}2$ (Lemma~\ref{lem:jacobi}), so that the Jacobi transform is the Fourier transform over $SU(2)$ applied to these functions (Theorem~\ref{thm:jacobi}). In Section~\ref{sec:hahn} we prove the expansion of the number states in the second basis and give the Hahn transform (Theorem~\ref{thm:hahn}). Section~\ref{sec:cg} treats two special cases of the Hahn matrix: the change between the spherical and parabolic bases of the hydrogen atom (Corollary~\ref{cor:sphpar}) and the Clebsch--Gordan coefficients (Proposition~\ref{prop:cghahn}), which give the Clebsch--Gordan transform (Theorem~\ref{thm:cg}). In Section~\ref{sec:schur} we couple Clebsch--Gordan transforms along a balanced binary tree into a qubit Schur transform (Theorem~\ref{thm:schur}), and in Section~\ref{sec:spheres} we repeat the Jacobi step on every sphere $S^r$ (Theorem~\ref{thm:spheres}).

Each theorem of this section has the two parts described in Section~\ref{sec:finitetransforms}: part (i) states that the algorithm is exact in the continuum, and part (ii) states the error and the gate count of the circuit on finite registers. Each algorithm calls, directly or through Algorithm~\ref{alg:hahn}, Algorithm~\ref{alg:su2}, Step 2 of Algorithm~\ref{alg:fockks}, quantum Fourier transforms, changes of coordinates, and reversible arithmetic. The number of calls does not depend on the degree or on the parameters of the transform; it grows linearly with $r$ in Theorem~\ref{thm:spheres} and with the number of qubits in Theorem~\ref{thm:schur}.

\subsection{The Jacobi transform}\label{sec:jacobi}
\paragraph{Jacobi functions.} For integers $\alpha,\beta,l\ge0$, the Jacobi polynomial is
\begin{equation*}
P_l^{(\alpha,\beta)}(y)=\sum_{r=0}^l\binom{l+\alpha}{l-r}\binom{l+\beta}{r}\Big(\frac{y-1}{2}\Big)^r\Big(\frac{y+1}{2}\Big)^{l-r}.
\end{equation*}
It has degree $l$, satisfies $P_l^{(\alpha,\beta)}(1)=\binom{l+\alpha}{l}>0$ and $P_l^{(\alpha,\beta)}(-y)=(-1)^lP_l^{(\beta,\alpha)}(y)$, and the polynomials $P_l^{(\alpha,\beta)}$, $l\ge0$, are orthogonal on $(-1,1)$ with weight $(1-y)^\alpha(1+y)^\beta$~\cite{KLS10}. We use the variable $t=\frac{1-y}2\in[0,1]$ and the normalized Jacobi functions
\begin{equation}\label{eq:psi}
\chi_l^{(\alpha,\beta)}(t)=c_l\,t^{\alpha/2}(1-t)^{\beta/2}P_l^{(\alpha,\beta)}(1-2t),\qquad c_l=\sqrt{\frac{(2l+\alpha+\beta+1)\,l!\,(l+\alpha+\beta)!}{(l+\alpha)!\,(l+\beta)!}} .
\end{equation}
By Lemma~\ref{lem:jacobi} below, the functions $\chi_l^{(\alpha,\beta)}$, $l\ge0$, form an orthonormal basis of $L^2([0,1],dt)$; the proof computes the constant $c_l$ instead of quoting it. The Jacobi functions of~\cite[Table~5]{PSHC26} are written in the variable $\theta\in(0,\frac\pi2)$ with $t=\sin^2\theta$: they are the functions $\psi_l^{(\alpha,\beta)}(\theta)=(\sin2\theta)^{1/2}\chi_l^{(\alpha,\beta)}(\sin^2\theta)$, which are multiples of $\sin^{\alpha+\frac12}\theta\cos^{\beta+\frac12}\theta\,P_l^{(\alpha,\beta)}(\cos2\theta)$. Since $dt=\sin2\theta\,d\theta$, the map $g\mapsto(\sin2\theta)^{1/2}g(\sin^2\theta)$ is a unitary from $L^2([0,1],dt)$ onto $L^2((0,\frac\pi2),d\theta)$, and it is a change of coordinates of the form \eqref{eq:Ug}, so the results below hold in either variable. As in~\cite{PSHC26}, the quantum Jacobi transform maps $|l\rangle$ to the state that encodes $\chi_l^{(\alpha,\beta)}$, and its inverse maps the state that encodes $g=\sum_lg_l\chi_l^{(\alpha,\beta)}$ to $\sum_lg_l|l\rangle$. The algorithm below implements the inverse; reversing its circuit implements the transform with the same gate count.

\paragraph{Coordinates on $S^3$.} Write the first row of the matrix $Q(x)$ of \eqref{eq:Q} in polar form:
\begin{equation}\label{eq:hopf}
\zeta_1=x_0-ix_3=\sqrt{1-t}\,e^{i\phi_1},\qquad \zeta_2=x_2-ix_1=\sqrt t\,e^{i\phi_2},\qquad t\in[0,1],\quad\phi_1,\phi_2\in[0,2\pi).
\end{equation}
The map $x\mapsto(\zeta_1,\zeta_2)$ is an isometry from $\R^4$ onto $\C^2$. With $t=\sin^2\theta$, the volume element of the unit sphere in the coordinates $(\theta,\phi_1,\phi_2)$ is $\sin\theta\cos\theta\,d\theta\,d\phi_1\,d\phi_2=\frac12dt\,d\phi_1\,d\phi_2$, and $|S^3|=2\pi^2$, so the normalized measure is $dx=dt\,d\phi_1\,d\phi_2/(4\pi^2)$. For integers $\alpha,\beta\ge0$ and functions $g$ on $[0,1]$, let
\begin{equation*}
(E_{\alpha,\beta}g)(x)=e^{i\beta\phi_1+i\alpha\phi_2}\,g(t).
\end{equation*}
By the formula for $dx$, $E_{\alpha,\beta}$ is an isometry from $L^2([0,1],dt)$ onto the functions in $L^2(S^3)$ whose dependence on $(\phi_1,\phi_2)$ is $e^{i\beta\phi_1+i\alpha\phi_2}$. The next lemma shows that the Jacobi functions are the normalized Wigner $D$-functions with fixed indices.

\begin{lemma}\label{lem:jacobi}
Let $\alpha,\beta,l\ge0$ be integers, and put $m=\frac{\alpha+\beta}{2}$, $n=\frac{\beta-\alpha}{2}$, and $j=l+m$. Then $\Phi^j_{mn}=E_{\alpha,\beta}\chi_l^{(\alpha,\beta)}$. The functions $\chi_l^{(\alpha,\beta)}$, $l\ge0$, form an orthonormal basis of $L^2([0,1],dt)$.
\end{lemma}

\begin{proof}
The indices satisfy $|m|,|n|\le j$, $m+n=\beta$, $m-n=\alpha$, $j-m=l$, $j+m=l+\alpha+\beta$, $j+n=l+\beta$, and $j-n=l+\alpha$.

\emph{Proof of the dependence on $\phi_1,\phi_2$.} Let $t_a=\mathrm{diag}(e^{ia},e^{-ia})$ and $G_\theta=\left(\begin{smallmatrix}\cos\theta&\sin\theta\\-\sin\theta&\cos\theta\end{smallmatrix}\right)$ with $\sin^2\theta=t$. Then $Q(x)=t_aG_\theta t_b$ with $a=\frac12(\phi_1+\phi_2)$ and $b=\frac12(\phi_1-\phi_2)$. By the definition of $\pi_j$, $\pi_j(t_a)e^j_m=e^{2iam}e^j_m$, so $D^j_{mn}(Q(x))=e^{2iam+2ibn}D^j_{mn}(G_\theta)=e^{i\beta\phi_1+i\alpha\phi_2}\,D^j_{mn}(G_\theta)$.

\emph{Proof of the dependence on $t$.} Since $G_\theta^tw=(\cos\theta\,w_1-\sin\theta\,w_2,\ \sin\theta\,w_1+\cos\theta\,w_2)$, expanding the left side of \eqref{eq:Ddef} and collecting the coefficient of $w_1^{j+m}w_2^{j-m}$ gives
\begin{equation*}
D^j_{mn}(G_\theta)=\sqrt{\frac{l!\,(l+\alpha+\beta)!}{(l+\alpha)!\,(l+\beta)!}}\;\sin^\alpha\theta\cos^\beta\theta\sum_{r=0}^l(-1)^r\binom{l+\beta}{r}\binom{l+\alpha}{l-r}\sin^{2r}\theta\cos^{2(l-r)}\theta .
\end{equation*}
Here $r$ counts the factors $-\sin\theta\,w_2$ chosen from the first power, and $l-r$ counts the factors $\cos\theta\,w_2$ chosen from the second. With $y=1-2t$ we have $\frac{y-1}2=-\sin^2\theta$ and $\frac{y+1}2=\cos^2\theta$, so the sum is the defining sum of $P_l^{(\alpha,\beta)}(1-2t)$, term by term, and $\sin^\alpha\theta\cos^\beta\theta=t^{\alpha/2}(1-t)^{\beta/2}$. Multiplying by $\sqrt{2j+1}=\sqrt{2l+\alpha+\beta+1}$ gives $\Phi^j_{mn}=E_{\alpha,\beta}\chi_l^{(\alpha,\beta)}$.

\emph{Proof that the functions form an orthonormal basis.} Since $E_{\alpha,\beta}$ is an isometry, the functions $\chi_l^{(\alpha,\beta)}$ are orthonormal by Lemma~\ref{lem:pw}. If $g\perp\chi_l^{(\alpha,\beta)}$ for all $l$, then $E_{\alpha,\beta}g$ is orthogonal to every $\Phi^{j'}_{m'n'}$: to those with $(m'+n',m'-n')\ne(\beta,\alpha)$ by the integral over $(\phi_1,\phi_2)$, and to the others because they are the functions $E_{\alpha,\beta}\chi_{l'}^{(\alpha,\beta)}$. By Corollary~\ref{cor:pw}, $E_{\alpha,\beta}g=0$, so $g=0$.
\end{proof}

In Lemma~\ref{lem:jacobi}, the first Jacobi parameter is the frequency in the plane of $\zeta_2$, whose squared modulus is $t$, and the second is the frequency in the plane of $\zeta_1$. The same rule applies in Section~\ref{sec:hahn}, where it exchanges the order of the parameters.

On registers, $E_{\alpha,\beta}$ adjoins two circle registers in the states $e^{i\beta\phi_1}/\sqrt{2\pi}$ and $e^{i\alpha\phi_2}/\sqrt{2\pi}$, which the inverse quantum Fourier transform prepares from copies of $\beta$ and $\alpha$. The product of these states with $g(t)$ has norm one in $L^2(dt\,d\phi_1\,d\phi_2)$, and by the formula for $dx$ it equals $(2\pi)^{-1}E_{\alpha,\beta}g$. The register then changes the coordinates $(t,\phi_1,\phi_2)$ to the coordinates of the input grid of Algorithm~\ref{alg:fockks}, and the constant $2\pi$ is the square root of the density of $dt\,d\phi_1\,d\phi_2$ with respect to $dx$.

\begin{algorithm}[ht]
\caption{Jacobi transform}\label{alg:jacobi}
\KwIn{Registers that hold integers $\alpha,\beta\ge0$; a register that holds $g=\sum_lg_l\chi_l^{(\alpha,\beta)}$, with $\sum_l|g_l|^2=1$, as a function of $t\in(0,1)$.}
\KwOut{$|\alpha,\beta\rangle\otimes\sum_lg_l|l\rangle$.}
\BlankLine
(J1) Copy $\beta$ and $\alpha$ into two new registers, and apply the inverse quantum Fourier transform to each; the two registers then hold the functions $e^{i\beta\phi_1}/\sqrt{2\pi}$ and $e^{i\alpha\phi_2}/\sqrt{2\pi}$\;
(J2) Change the coordinates $(t,\phi_1,\phi_2)$ of \eqref{eq:hopf} to the coordinates of the input grid of Algorithm~\ref{alg:fockks}; together with (J1), this applies $E_{\alpha,\beta}$\;
(J3) Apply Algorithm~\ref{alg:su2}\;
(J4) Replace the label $2j$ by $l=\frac12(2j-\alpha-\beta)$, and subtract $\alpha+\beta$ and $\beta-\alpha$ from the registers that hold $2m$ and $2n$\;
\end{algorithm}

\begin{theorem}[Jacobi transform]\label{thm:jacobi}
(i) Let $\alpha,\beta\ge0$ be integers, held in registers, and let $g=\sum_lg_l\chi_l^{(\alpha,\beta)}$ with $\sum_l|g_l|^2=1$. With the registers that hold functions described in the continuum, Algorithm~\ref{alg:jacobi} maps $|\alpha,\beta\rangle\otimes g$ to $|\alpha,\beta\rangle\otimes\sum_lg_l|l\rangle$. Operations (J2) and (J3) do not depend on $\alpha$ and $\beta$.
(ii) Let $D\ge0$ and $0<\eps<1/2$. A circuit with $\operatorname{poly}(\log(D+1),\log(1/\eps))$ gates implements the map of part (i) with error $\eps$, for all integers $\alpha,\beta\ge0$ held in registers, on the functions $g$ in the span of the $\chi_l^{(\alpha,\beta)}$ with $2l+\alpha+\beta\le D$.
\end{theorem}

\begin{proof}
\emph{Proof of part (i).} By Lemma~\ref{lem:jacobi}, (J1) and (J2) map $g$ to $E_{\alpha,\beta}g=\sum_lg_l\Phi^{l+m}_{mn}$ with $m=\frac{\alpha+\beta}{2}$ and $n=\frac{\beta-\alpha}{2}$. By Theorem~\ref{thm:su2}(i), (J3) outputs $\sum_lg_l|2l+\alpha+\beta,\,\alpha+\beta,\,\beta-\alpha\rangle$, and (J4) maps this state to $\sum_lg_l|l,0,0\rangle$.

\emph{Proof of part (ii).} The normalized Wigner $D$-functions $\Phi^{l+m}_{mn}$ in the proof of part (i) have degree $2l+\alpha+\beta\le D$. Allot error $\eps/4$ to each of (J1), (J2), and (J3), and to the comparison of encodings between (J2) and (J3). The functions of (J1) are prepared exactly, as described in Section~\ref{sec:finitetransforms}, except for the synthesis of the rotations of the quantum Fourier transform, which contributes at most $\eps/4$. Operation (J2) is one change of coordinates, with error $\eps/4$; the cutoffs at the endpoints of $t$ and at the seams of $\phi_1,\phi_2$ are among those of Lemma~\ref{lem:bounds}, and its target grid is the input grid $G_p$ of Section~\ref{sec:finitefk}, whose spacing is at most $T^{-c_1}$ and hence at most the threshold $h_*$ of this change of coordinates, by Lemma~\ref{lem:bounds}(ii). Its output is the polar encoding of the image of the span of the $\chi_l^{(\alpha,\beta)}$ with $2l+\alpha+\beta\le D$, which is a subspace of $L^2_D$, while Theorem~\ref{thm:su2}(ii) acts on the polar encoding of $L^2_D$. By Lemma~\ref{lem:polar}(iii) and Lemma~\ref{lem:bounds}, these two encodings differ by at most $2\beta\le\eps/4$ on the subspace. Operation (J3) is Theorem~\ref{thm:su2}(ii) with error $\eps/4$, and (J4) is exact arithmetic. By Lemma~\ref{lem:standard}(i), the total error is at most $\eps$.
\end{proof}

In Algorithm~\ref{alg:jacobi}, the degree $l$ is computed from the register that holds $2j$, which Algorithm~\ref{alg:su2} outputs, so no separate measurement of $l$ is required.

\paragraph{P\"oschl--Teller evolution.} For integers $\alpha,\beta\ge0$, let $H_{\alpha,\beta}$ be the self-adjoint operator on $L^2((0,\frac\pi2),d\theta)$ with $H_{\alpha,\beta}\psi_l^{(\alpha,\beta)}=(2l+\alpha+\beta+1)^2\psi_l^{(\alpha,\beta)}$ for $l\ge0$. By Lemma~\ref{lem:jacobi} and Corollary~\ref{cor:pw}, $\psi_l^{(\alpha,\beta)}$ corresponds to a function in $\mathcal H_{2j}$ with $2j+1=2l+\alpha+\beta+1$, so $H_{\alpha,\beta}$ is the operator $A^2=-\Delta_{S^3}+1$ restricted to the range of $E_{\alpha,\beta}$ and written in the variable $\theta$. On smooth functions with compact support in $(0,\frac\pi2)$, it acts as the P\"oschl--Teller Hamiltonian
\begin{equation*}
H_{\alpha,\beta}=-\frac{d^2}{d\theta^2}+\frac{\alpha^2-\frac14}{\sin^2\theta}+\frac{\beta^2-\frac14}{\cos^2\theta},
\end{equation*}
because the Jacobi differential equation for $P_l^{(\alpha,\beta)}$ becomes this eigenvalue equation for $\psi_l^{(\alpha,\beta)}$ after the substitution $y=\cos2\theta$. Since the Jacobi transform diagonalizes $H_{\alpha,\beta}$, the evolution $e^{-i\tau H_{\alpha,\beta}}$ for a time $\tau$ is the change of variable from $\theta$ to $t$, the Jacobi transform, the phase $e^{-i\tau(2l+\alpha+\beta+1)^2}$ on $|\alpha,\beta,l\rangle$, and the inverses of the first two steps. The phase is applied by computing $k^2$ with $k=2l+\alpha+\beta+1$ and applying to each of its $O(\log(D+2))$ bits a single-qubit phase gate whose angle is fixed in advance.

On a register, a function of $\theta$ is held in its polar encoding on a grid of $[0,\frac\pi2)$ with $2^q$ points and spacing between $T^{-c_1}/2$ and $T^{-c_1}$, as in Lemma~\ref{lem:bounds}(ii). The change of variable from $\theta$ to $t$ is the change of coordinates by the map $\theta\mapsto\sin^2\theta$, whose unitary \eqref{eq:Ug} maps $\psi_l^{(\alpha,\beta)}$ to $\chi_l^{(\alpha,\beta)}$. It is implemented as in Section~\ref{sec:finitetransforms}, after a cutoff that removes the strips of width $T^{-1}$ about $t\in\{0,1\}$. Since this unitary commutes with the multiplication by a cutoff in $t$ and by its pullback to $\theta$, the cutoff removes the same norm in either variable, which is bounded by Corollary~\ref{cor:onevar}. Lemma~\ref{lem:stepbounds}(ii) gives (R1) and (R2) in both directions, and Corollary~\ref{cor:onevar} gives the moduli of continuity in both variables.

Allot error $\eps/5$ to each of the two changes of variable, to the Jacobi transform, to its inverse, and to the synthesis of the phase gates. By Theorem~\ref{thm:jacobi}(ii) and Lemma~\ref{lem:standard}, for $D\ge0$, $0<\eps<1/2$, and every fixed time $\tau$, a circuit with $\operatorname{poly}(\log(D+1),\log(1/\eps))$ gates implements $e^{-i\tau H_{\alpha,\beta}}$ with error $\eps$ on the span of the $\psi_l^{(\alpha,\beta)}$ with $2l+\alpha+\beta\le D$, from and to the polar encoding on the grid of $\theta$. The gate count does not depend on $\tau$, because $\tau$ enters only through the angles of the phase gates, which are computed classically in advance.

\subsection{Two bases of an oscillator shell and the Hahn transform}\label{sec:hahn}
\paragraph{Hahn polynomials.} We use the notation of~\cite[Definition~3.13]{PSHC26}. In Sections~\ref{sec:hahn} and~\ref{sec:cg}, $N$ denotes the parameter of the Hahn polynomials and not the number operator of Section~\ref{sec:modes}. For integers $\alpha,\beta,N\ge0$ and $l,x\in\{0,\dots,N\}$, let
\begin{equation*}
Q_l(x;\alpha,\beta,N)=\sum_{k=0}^{\min(l,x)}\frac{(-l)_k\,(l+\alpha+\beta+1)_k\,(-x)_k}{(\alpha+1)_k\,(-N)_k\,k!},\qquad \rho(x)=\binom{\alpha+x}{x}\binom{\beta+N-x}{N-x},
\end{equation*}
where $(z)_k=z(z+1)\cdots(z+k-1)$, and let $h_l=\sum_x\rho(x)Q_l(x;\alpha,\beta,N)^2$ and $\mathcal Q_l(x)=h_l^{-1/2}\rho(x)^{1/2}Q_l(x;\alpha,\beta,N)$. The Hahn transform matrix $U_H$ has entries $(U_H)_{xl}=\mathcal Q_l(x)$, and its inverse maps $\sum_xf(x)|x\rangle$ to $\sum_l\big(\sum_x\mathcal Q_l(x)f(x)\big)|l\rangle$. The matrix $U_H$ diagonalizes the real symmetric tridiagonal matrix $L_H$ below. Proposition~\ref{prop:hahn} identifies $L_H$ with the Jacobi differential operator on a shell of four oscillators, and Proposition~\ref{prop:cghahn} with the squared total angular momentum of two spins. Put
\begin{equation}\label{eq:lambdamu}
\lambda_x=(x+\alpha+1)(N-x),\qquad \mu_x=x(N+\beta+1-x),
\end{equation}
and let $L_H$ be the matrix on $\C^{N+1}$ with $(L_H)_{xx}=\lambda_x+\mu_x$ and $(L_H)_{x,x+1}=(L_H)_{x+1,x}=-\sqrt{\lambda_x\mu_{x+1}}$.

\begin{lemma}\label{lem:LH}
For $0\le l\le N$, the vector $(\mathcal Q_l(x))_{x=0}^N$ is a unit eigenvector of $L_H$ with eigenvalue $l(l+\alpha+\beta+1)$. These eigenvalues are distinct, so $U_H$ is a real orthogonal matrix. Moreover $\mathcal Q_l(0)>0$, and $\mathcal Q_l(N)$ has the sign $(-1)^l$.
\end{lemma}

\begin{proof}
The Hahn polynomials satisfy the difference equation $\lambda_x\big(Q_l(x)-Q_l(x+1)\big)+\mu_x\big(Q_l(x)-Q_l(x-1)\big)=l(l+\alpha+\beta+1)Q_l(x)$ for $0\le x\le N$~\cite[Section~9.5]{KLS10}; the terms with $Q_l(-1)$ and $Q_l(N+1)$ have the coefficients $\mu_0=0$ and $\lambda_N=0$. Since $\rho(x+1)/\rho(x)=\lambda_x/\mu_{x+1}$, conjugating the difference operator by the diagonal matrix with entries $\rho(x)^{1/2}$ gives $L_H$. Hence $\rho^{1/2}Q_l$ is an eigenvector of $L_H$ with eigenvalue $l(l+\alpha+\beta+1)$, and $\mathcal Q_l$ is its normalization. The eigenvalues increase strictly with $l$, so the eigenvectors are orthogonal. Finally $Q_l(0)=1$, and the Chu--Vandermonde identity ${}_2F_1(-l,b;c;1)=(c-b)_l/(c)_l$ gives $Q_l(N)=(-l-\beta)_l/(\alpha+1)_l=(-1)^l(\beta+1)_l/(\alpha+1)_l$.
\end{proof}

\paragraph{The shell and its two bases.} Let $\alpha,\beta,N\ge0$ be integers. For $0\le x\le N$, put
\begin{equation}\label{eq:kx}
\mathbf k(x)=(k_{b,1},k_{b,2},k_{c,1},k_{c,2})=(x,\ N-x,\ x+\alpha,\ N-x+\beta),
\end{equation}
and let $\mathcal V_{N,\alpha,\beta}$ be the span of the states $\Phi_{\mathbf k(x)}$, $0\le x\le N$. These are the number states with $N$ quanta in the $b$ modes, angular momentum $\alpha$ in the plane of $\xi_1$, and angular momentum $\beta$ in the plane of $\xi_2$, and they are eigenfunctions of $K$ with eigenvalue $N+\frac{\alpha+\beta}2+1$ by Section~\ref{sec:modes}. We use the coordinates
\begin{equation}\label{eq:polar4}
\xi_1=\sqrt{s(1-t)/2}\,e^{i\phi_1},\qquad \xi_2=\sqrt{st/2}\,e^{i\phi_2},\qquad s=2|X|^2,\quad t\in[0,1],\quad\phi_1,\phi_2\in[0,2\pi)
\end{equation}
of $\R^4$. For fixed $s$, $(t,\phi_1,\phi_2)$ are the coordinates \eqref{eq:hopf} on the sphere $|X|^2=s/2$, with $(\xi_1,\xi_2)/|X|$ in place of $(\zeta_1,\zeta_2)$. The variables of Corollary~\ref{lem:planar} in the two planes are $u_1=s(1-t)$ and $u_2=st$. Since $du_1\,du_2=s\,ds\,dt$ and $d\xi_j=\frac14du_j\,d\phi_j$, the Lebesgue measure is $dX=\frac1{16}s\,ds\,dt\,d\phi_1\,d\phi_2$. By Corollary~\ref{lem:planar}, the first basis of $\mathcal V_{N,\alpha,\beta}$ consists of the products
\begin{equation*}
\Phi_{\mathbf k(x)}=(-1)^N\frac2\pi\,\varphi_x^\alpha(u_1)\,\varphi_{N-x}^\beta(u_2)\,e^{i\alpha\phi_1+i\beta\phi_2}.
\end{equation*}
The second basis consists of the functions
\begin{equation*}
F_l=\frac2\pi\,s^{-1/2}\varphi_{N-l}^{A_l}(s)\,\chi_l^{(\beta,\alpha)}(t)\,e^{i\alpha\phi_1+i\beta\phi_2},\qquad A_l=\alpha+\beta+2l+1,\qquad 0\le l\le N .
\end{equation*}
By the formula for $dX$, the functions $F_l$ are orthonormal. By Lemma~\ref{lem:jacobi} and the rule after it, the factor $\chi_l^{(\beta,\alpha)}(t)\,e^{i\alpha\phi_1+i\beta\phi_2}$ is a normalized Wigner $D$-function of degree $2l+\alpha+\beta$ on the sphere $|X|^2=s/2$. The next proposition states that the functions $F_l$ lie in $\mathcal V_{N,\alpha,\beta}$ and that the Hahn matrix is the change between the two bases. Its second part uses the Jacobi operator $\mathcal J$ in the variable $t$, which acts by $\mathcal J\chi_l^{(\beta,\alpha)}=l(l+\alpha+\beta+1)\chi_l^{(\beta,\alpha)}$; on smooth functions on $(0,1)$ it is the differential operator $-t^{\beta/2}(1-t)^{\alpha/2}\big(t(1-t)\partial_t^2+(\beta+1-(\alpha+\beta+2)t)\partial_t\big)t^{-\beta/2}(1-t)^{-\alpha/2}$~\cite{KLS10}.

\begin{proposition}\label{prop:hahn}
Let $\alpha,\beta,N\ge0$ be integers.
\begin{enumerate}[(i)]
\item For $0\le l\le N$, $\sum_{x=0}^N\mathcal Q_l(x)\,\Phi_{\mathbf k(x)}=(-1)^NF_l$. Equivalently, $\Phi_{\mathbf k(x)}=(-1)^N\sum_{l=0}^N\mathcal Q_l(x)\,F_l$ for $0\le x\le N$.
\item The operator $\mathcal J$, acting on the variable $t$, maps $\mathcal V_{N,\alpha,\beta}$ to itself, and its matrix in the basis $\Phi_{\mathbf k(x)}$ is $L_H$.
\end{enumerate}
\end{proposition}

Part (ii) states the relation between the two transforms exactly: the Hahn difference operator is the Jacobi differential operator, written in the basis of number states of the two planes. The relation between the coupling coefficients of $\mathfrak{su}(1,1)$ and Hahn polynomials is studied in~\cite{SSS84,KVdJ98}; we give a self-contained proof, which uses the operators $K_\pm$ of Section~\ref{sec:modes}. The operator $K_+=b_1^\dagger c_1^\dagger+b_2^\dagger c_2^\dagger$ adds one quantum to $b_j$ and one to $c_j$, so it moves between the shells $\mathcal V_{N,\alpha,\beta}$ with the same $\alpha,\beta$. Together with the oscillator $K$, the operators $K_\pm$ satisfy the commutation relations of $\mathfrak{su}(1,1)$, whose Casimir operator has the matrix $L_H$ on the shell, up to a constant, and the eigenvectors of this Casimir operator are obtained from harmonic polynomials by Lemma~\ref{lem:ladder}.

\begin{proof}
\emph{Step 1: the Casimir operator.} Let $\mathcal C=K(K-1)-K_+K_-$. Since $K=\frac12(N_b+N_c)+1$ and $[b_jc_j,b_j^\dagger c_j^\dagger]=b_j^\dagger b_j+c_j^\dagger c_j+1$, we have $[K_-,K_+]=2K$ and $[K,K_+]=K_+$, and these relations give $[\mathcal C,K_+]=0$. On $\mathcal V_{N,\alpha,\beta}$, $K=N+\kappa$ with $\kappa=\frac{\alpha+\beta+2}2$. The diagonal entries of $K_+K_-=\sum_{i,j}b_i^\dagger c_i^\dagger b_jc_j$ in the basis $\Phi_{\mathbf k(x)}$ are $x(x+\alpha)+(N-x)(N-x+\beta)$, and the term $b_1^\dagger c_1^\dagger b_2c_2$ gives the entry $\sqrt{(x+1)(x+1+\alpha)(N-x)(N-x+\beta)}=\sqrt{\lambda_x\mu_{x+1}}$ between $x$ and $x+1$. Expanding shows $(N+\kappa)(N+\kappa-1)-\kappa(\kappa-1)-x(x+\alpha)-(N-x)(N-x+\beta)=\lambda_x+\mu_x$. Hence $\mathcal C=\kappa(\kappa-1)I+L_H$ on $\mathcal V_{N,\alpha,\beta}$.

\emph{Step 2: eigenvectors.} Let $L=2l+\alpha+\beta$ and
\begin{equation*}
h_l(X)=|X|^L\chi_l^{(\beta,\alpha)}(t)\,e^{i\alpha\phi_1+i\beta\phi_2}=c_l\,\xi_1^\alpha\xi_2^\beta\sum_{r=0}^l(-1)^r\binom{l+\beta}{l-r}\binom{l+\alpha}r|\xi_2|^{2r}|\xi_1|^{2(l-r)},
\end{equation*}
where $c_l$ is the constant of \eqref{eq:psi} with the parameters $(\beta,\alpha)$, and the second form follows from \eqref{eq:psi}, \eqref{eq:polar4}, and the defining sum of $P_l^{(\beta,\alpha)}$. Let $\iota$ be the real linear isometry of $\R^4$ with $(\zeta_1,\zeta_2)\circ\iota=(\xi_1,\xi_2)$. By Lemma~\ref{lem:jacobi} with $(\alpha,\beta)$ exchanged, $h_l$ is the homogeneous polynomial of degree $L$ that equals $\Phi^{j}_{m'n'}\circ\iota$ on the unit sphere, with $j=l+\frac{\alpha+\beta}2$, $m'=\frac{\alpha+\beta}2$, and $n'=\frac{\alpha-\beta}2$. By Lemma~\ref{lem:pw}, $\Phi^j_{m'n'}$ is the restriction of a harmonic polynomial, and $\iota$ is orthogonal, so $h_l$ is harmonic.

Let $v_l=K_+^{N-l}h_l(a^\dagger)\Phi_{\mathbf 0}$. Each monomial of $h_l(a^\dagger)$ has $l$ quanta in the $b$ modes, $\alpha$ more quanta in $c_1$ than in $b_1$, and $\beta$ more in $c_2$ than in $b_2$. The operator $K_+^{N-l}$ adds $N-l$ quanta to the $b$ modes and preserves these differences, so $v_l\in\mathcal V_{N,\alpha,\beta}$. By Lemma~\ref{lem:ladder}, $K_-h_l(a^\dagger)\Phi_{\mathbf 0}=0$, and $K=l+\kappa$ on $h_l(a^\dagger)\Phi_{\mathbf 0}$. Hence $\mathcal Ch_l(a^\dagger)\Phi_{\mathbf 0}=(\kappa+l)(\kappa+l-1)h_l(a^\dagger)\Phi_{\mathbf 0}$, and $\mathcal Cv_l=(\kappa+l)(\kappa+l-1)v_l$ because $[\mathcal C,K_+]=0$. By Step 1, $L_Hv_l=l(l+\alpha+\beta+1)v_l$ in the basis $\Phi_{\mathbf k(x)}$, and by Lemma~\ref{lem:LH}, $v_l/\|v_l\|=\pm\sum_x\mathcal Q_l(x)\Phi_{\mathbf k(x)}$.

\emph{Step 3: the sign.} The coefficient of $\Phi_{\mathbf k(0)}$, which has no quanta in $b_1$, comes only from the term $r=l$ of $h_l$ and from the term $(b_2^\dagger c_2^\dagger)^{N-l}$ of $K_+^{N-l}$. With $\xi_j\mapsto\sqrt2c_j^\dagger$ and $\bar\xi_j\mapsto\sqrt2b_j^\dagger$, it equals $(-1)^lc_l\binom{l+\alpha}{l}2^{L/2}\sqrt{\alpha!\,N!\,(N+\beta)!}$, which has the sign $(-1)^l$. Since $\mathcal Q_l(0)>0$, $v_l/\|v_l\|=(-1)^l\sum_x\mathcal Q_l(x)\Phi_{\mathbf k(x)}$.

\emph{Step 4: the function.} By Lemma~\ref{lem:ladder} with $d=4$ and $q=N-l$, and with $\Phi_{\mathbf 0}=\frac2\pi e^{-s/2}$, $|X|^L=(s/2)^{L/2}$, and $s^{L/2}e^{-s/2}L_q^{(L+1)}(s)=\sqrt{(q+L+1)!/q!}\,s^{-1/2}\varphi_q^{L+1}(s)$,
\begin{equation*}
v_l=(-1)^{N-l}\,2^{L/2}\sqrt{q!\,(q+L+1)!}\;F_l .
\end{equation*}
Since $L+1=A_l$ and $\|F_l\|=1$, $v_l/\|v_l\|=(-1)^{N-l}F_l$. Comparing with Step 3 proves the first form of (i), and the second follows because $U_H$ is orthogonal (Lemma~\ref{lem:LH}).

\emph{Step 5: part (ii).} The functions $F_l$, $0\le l\le N$, form an orthonormal basis of $\mathcal V_{N,\alpha,\beta}$ by part (i), and $\mathcal JF_l=l(l+\alpha+\beta+1)F_l$, because $\mathcal J$ acts only on the factor $\chi_l^{(\beta,\alpha)}(t)$. By Lemma~\ref{lem:LH}, $L_H$ has the coordinate vectors of the $F_l$ in the basis $\Phi_{\mathbf k(x)}$ as eigenvectors, with the same eigenvalues.
\end{proof}

\paragraph{The Laguerre transform of one plane.} After the Jacobi transform reads $l$, the Hahn transform below is left with the radial factor $\varphi_{N-l}^{A_l}(s)$, whose order depends on $l$. The next lemma maps it to $|N-l\rangle$ with the two circular modes of one plane, using Corollary~\ref{lem:planar} in reverse.

\begin{lemma}\label{lem:laguerre}
Let $A\ge0$ be an integer, held in a register. The following circuit maps $|A\rangle\otimes\varphi_r^A$ to $|A\rangle\otimes|r\rangle$ for every $r\ge0$, where $\varphi_r^A$ is held in a register for functions on $(0,\infty)$: adjoin a circle register in the state $e^{iA\phi}/\sqrt{2\pi}$; change the coordinates $(u,\phi)$ to $\xi=(u/2)^{1/2}e^{i\phi}\in\C$, multiplying the function by $2$; apply Step~2 of Algorithm~\ref{alg:fockks} to the two coordinates of $\xi$, which outputs the occupations of $b$ and $c$; apply the phase $(-1)^{k_b}$; subtract $k_b+A$ from the register that holds $k_c$.
\end{lemma}

\begin{proof}
Since $d\xi=\frac14du\,d\phi$, the change of coordinates is unitary. It maps $\varphi_r^A(u)e^{iA\phi}/\sqrt{2\pi}$ to $(2/\pi)^{1/2}\varphi_r^A(u)e^{iA\phi}$, which by Corollary~\ref{lem:planar} is $(-1)^r$ times the number state with $r$ quanta in $b$ and $r+A$ in $c$. Step~2 of Algorithm~\ref{alg:fockks} maps every number state to its occupations (Section~\ref{sec:correctness}), so the output is $(-1)^r|r,r+A\rangle$, and the last two operations give $|r,0\rangle$.
\end{proof}

The Hahn transform prepares the number states $\Phi_{\mathbf k(x)}$, changes to the coordinates \eqref{eq:polar4}, in which they are combinations of the functions $F_l$ by Proposition~\ref{prop:hahn}, and reads $l$ from the Jacobi factor and $N-l$ from the radial factor. Algorithm~\ref{alg:jacobi} takes a function of $t$ alone and prepares its own circle registers, so (Q4) first maps the circle factors to $|0,0\rangle$.

\begin{algorithm}[ht]
\caption{Hahn transform}\label{alg:hahn}
\KwIn{Registers that hold integers $\alpha,\beta,N\ge0$; a register in the state $\sum_{x=0}^Nf(x)|x\rangle$ with $\sum_x|f(x)|^2=1$.}
\KwOut{$|\alpha,\beta,N\rangle\otimes U_H^\dagger\sum_xf(x)|x\rangle$.}
\BlankLine
(Q1) Replace $x$ by the occupation $\mathbf k(x)$ of \eqref{eq:kx}, and apply the phase $(-1)^N$\;
(Q2) Apply the inverse of Step~2 of Algorithm~\ref{alg:fockks}, which maps $|\mathbf k\rangle$ to $\Phi_{\mathbf k}$\;
(Q3) Change the coordinates of $\R^4$ to $(s,t,\phi_1,\phi_2)$ of \eqref{eq:polar4}, multiplying the function by $\frac14s^{1/2}$\;
(Q4) Apply the quantum Fourier transform to the registers that hold $\phi_1$ and $\phi_2$, and subtract $\alpha$ and $\beta$ from them\;
(Q5) Apply Algorithm~\ref{alg:jacobi} with parameters $(\beta,\alpha)$ to the register that holds $t$, which outputs $l$\;
(Q6) Compute $A_l=\alpha+\beta+2l+1$ from $l$, apply the circuit of Lemma~\ref{lem:laguerre} with $A=A_l$ to the register that holds $s$, subtract $N-l$ from its output, and uncompute $A_l$\;
\end{algorithm}

\begin{theorem}[Hahn transform]\label{thm:hahn}
(i) Let $\alpha,\beta,N\ge0$ be integers, held in registers, and let $f:\{0,\dots,N\}\to\C$ with $\sum_x|f(x)|^2=1$. With the registers that hold functions described in the continuum, Algorithm~\ref{alg:hahn} maps $|\alpha,\beta,N\rangle\otimes\sum_xf(x)|x\rangle$ to $|\alpha,\beta,N\rangle\otimes U_H^\dagger\sum_xf(x)|x\rangle$.
(ii) Let $D\ge0$ and $0<\eps<1/2$. A circuit with $\operatorname{poly}(\log(D+1),\log(1/\eps))$ gates implements the map of part (i) with error $\eps$, for all integers $\alpha,\beta,N\ge0$ with $\alpha+\beta+N\le D$, held in registers.
\end{theorem}

\begin{proof}
\emph{Proof of part (i).} After (Q1) and (Q2), the state is $(-1)^N\sum_xf(x)\Phi_{\mathbf k(x)}$, which equals $\sum_l\big(\sum_x\mathcal Q_l(x)f(x)\big)F_l$ by Proposition~\ref{prop:hahn}(i). The factor $\frac14s^{1/2}$ in (Q3) makes the change of coordinates unitary, by the formula for $dX$, and maps $F_l$ to $\varphi_{N-l}^{A_l}(s)\,\chi_l^{(\beta,\alpha)}(t)\,(2\pi)^{-1}e^{i\alpha\phi_1+i\beta\phi_2}$. Operation (Q4) maps the two circle factors to $|0,0\rangle$. By Theorem~\ref{thm:jacobi}(i), (Q5) maps $\chi_l^{(\beta,\alpha)}$ to $|l\rangle$. Controlled by $l$, Lemma~\ref{lem:laguerre} maps $\varphi_{N-l}^{A_l}$ to $|N-l\rangle$, and the subtraction gives $|0\rangle$. The remaining state is $\sum_l(\sum_x\mathcal Q_l(x)f(x))|l\rangle=U_H^\dagger\sum_xf(x)|x\rangle$.

\emph{Proof of part (ii).} Every occupation number in Algorithm~\ref{alg:hahn} is at most $2N+\alpha+\beta+1\le2D+1$: the states $\Phi_{\mathbf k(x)}$ have $2N+\alpha+\beta$ quanta in total, and the plane in Lemma~\ref{lem:laguerre} has $2(N-l)+A_l=2N+\alpha+\beta+1$ quanta. The Jacobi transform in (Q5) acts on degrees $l\le N$, so $2l+\alpha+\beta\le2D$.

Allot error $\eps/7$ to each of the six operations and $\eps/7$ to the comparisons of encodings between them. Where the output of one operation is the polar encoding of a subspace of the space on whose polar encoding the next operation acts, as after (Q2) and before (Q5), Lemma~\ref{lem:polar}(iii) and Lemma~\ref{lem:bounds} bound the difference of the two encodings by $2\beta\le\eps/14$.

Operation (Q1) is exact arithmetic and a phase $\pm1$. Operation (Q2) is the inverse of operations (H1) to (H3) of Algorithm~\ref{alg:fockks}, for occupations at most $2D+1$, with the error bounds of Parts 10 to 12 in the proof of Theorem~\ref{thm:finitefk}. Operation (Q3) is one change of coordinates whose source is the Hermite grid, with the comparison of encodings on $X_H$ of Section~\ref{sec:finitetransforms} included in its error. Operation (Q4) consists of two quantum Fourier transforms on circle registers, bounded by Lemma~\ref{lem:finitefourier}(ii), and exact arithmetic. Operation (Q5) is Theorem~\ref{thm:jacobi}(ii) with $2D$ in place of $D$. Operation (Q6) consists of the preparation of a circle register, a change to the polar coordinates of a plane, operations (H1) to (H3) of Algorithm~\ref{alg:fockks} on two coordinates for occupations at most $2D+1$, and exact arithmetic and phases. The error bounds of the first three are those of Section~\ref{sec:finitetransforms} and of Parts 10 to 12 in the proof of Theorem~\ref{thm:finitefk}, and allotting $\eps/21$ to each of them bounds the error of (Q6) by $\eps/7$. By Section~\ref{sec:finitetransforms}, each operation requires $\operatorname{poly}(\log(D+1),\log(1/\eps))$ gates, and by Lemma~\ref{lem:standard}(i) the total error is at most $\eps$.
\end{proof}

\subsection{Special cases of the Hahn matrix}\label{sec:cg}
Two classical changes of basis are special cases of Proposition~\ref{prop:hahn}: the change between the spherical and parabolic bases of the hydrogen atom, where the two planes carry opposite angular momenta, and the Clebsch--Gordan coefficients at fixed total weight.

\paragraph{Spherical and parabolic hydrogen states.} When the angular momenta in the two planes are opposite, the number states are phase invariant, and Proposition~\ref{prop:hahn} becomes the change between the spherical and parabolic bases of the hydrogen atom, which Section~\ref{sec:bases} described through Clebsch--Gordan coefficients. Let $n\ge1$ and $m\in\Z$ with $|m|\le n-1$, and put $N=n-1-|m|$. For $0\le x\le N$, let $\mathbf k'(x)=(x+m_+,\,N-x+m_-,\,x+m_-,\,N-x+m_+)$, which is the occupation of Lemma~\ref{lem:parabolic} with $(n_1,n_2)=(x,N-x)$. For $0\le l\le N$, let
\begin{equation*}
S_l=(-1)^N\frac2\pi\,s^{-1/2}\varphi_{N-l}^{2l+2|m|+1}(s)\,\chi_l^{(|m|,|m|)}(t)\,e^{im(\phi_2-\phi_1)}
\end{equation*}
in the coordinates \eqref{eq:polar4}. The next corollary recovers the expansion of the spherical hydrogen states in the parabolic states~\cite{KMP94}, with the phases of both bases fixed by the KS lift $P$.

\begin{corollary}\label{cor:sphpar}
For $0\le l\le N$, $S_l=\sum_{x=0}^N\mathcal Q_l(x;|m|,|m|,N)\,\Phi_{\mathbf k'(x)}$. Moreover, $S_l=Pv_l$ and $\Phi_{\mathbf k'(x)}=Pu_x$, where $v_l$ and $u_x$ are multiples of norm $\sqrt n$ in $L^2(\R^3)$ of the spherical hydrogen state $(n,l+|m|,m)$ and of the parabolic hydrogen state $(x,N-x,m)$ in rescaled variables. Hence $U_H$ with $\alpha=\beta=|m|$ is the change from the spherical to the parabolic basis of these states, with the phases fixed by $P$.
\end{corollary}

\begin{proof}
\emph{Proof of the expansion.} If $m\ge0$, let $\sigma$ be the reflection $y_1\mapsto-y_1$ of $\R^4$, which maps $\xi_1$ to $\bar\xi_1$; if $m<0$, let $\sigma$ be the reflection $y_2\mapsto-y_2$. The map $F\mapsto F\circ\sigma$ is unitary, fixes $\Phi_{\mathbf 0}$, and exchanges $b_1$ and $c_1$ (or $b_2$ and $c_2$), because it changes the sign of $a_2$ (or $a_4$). With $\alpha=\beta=|m|$, it therefore maps $\Phi_{\mathbf k(x)}$ to $\Phi_{\mathbf k'(x)}$, and it maps $(-1)^NF_l$ to $S_l$, because it replaces $e^{i|m|(\phi_1+\phi_2)}$ by $e^{im(\phi_2-\phi_1)}$ and fixes $s$ and $t$. Composing Proposition~\ref{prop:hahn}(i) with $\sigma$ proves the expansion.

\emph{Proof of the identification.} By the formula for $\KS$ in Section~\ref{sec:ks} and \eqref{eq:polar4}, $|z|=|X|^2=s/2$, $z_3=|\xi_1|^2-|\xi_2|^2=|z|(1-2t)$, and the azimuthal angle of $(z_1,z_2)$ is $\phi_2-\phi_1$. Hence $t=\sin^2(\vartheta/2)$, where $\vartheta$ is the polar angle of $z$, and $S_l$ is phase invariant, so $S_l=Pv_l$ for a function $v_l$ on $\R^3$. By \eqref{eq:psi}, $\chi_l^{(|m|,|m|)}(t)$ is a multiple of $\sin^{|m|}\vartheta\,P_l^{(|m|,|m|)}(\cos\vartheta)$, which is a multiple of the associated Legendre function of degree $L=l+|m|$ and order $|m|$. Further, $s^{-1/2}\varphi_{N-l}^{2L+1}(s)$ is a multiple of $(2|z|)^Le^{-|z|}L_{n-L-1}^{(2L+1)}(2|z|)$. The product of these factors with $e^{im(\phi_2-\phi_1)}$ is the spherical hydrogen state $(n,L,m)$ in the rescaled variable $z$~\cite{LL77}. The identification of $u_x$ is Lemma~\ref{lem:parabolic}.

\emph{Proof of the norms.} Since $P$ is an isometry from $L^2(\R^3,|z|^{-1}dz)$, the orthonormality of the $S_l$ and of the $\Phi_{\mathbf k'(x)}$ gives the orthonormality of the $v_l$ and of the $u_x$ in that space. The states $\Phi_{\mathbf k'(x)}$ and $S_l$ are phase invariant with $n-1$ quanta in the $b$ modes, so they lie in $\mathcal V_n$. By Proposition~\ref{prop:B}, $S_l=Bg_l$ for orthonormal functions $g_l\in\mathcal H_{n-1}$, and $B=\sqrt n\,PT$ on $\mathcal H_{n-1}$, so $v_l=\sqrt n\,Tg_l$ because $P$ is injective. By Lemma~\ref{lem:Tnorms}, $T$ is an isometry on $\mathcal H_{n-1}$, so $\int_{\R^3}v_l\overline{v_{l'}}\,dz=n\,\delta_{ll'}$. The same argument applies to the $u_x$.
\end{proof}

\paragraph{Coupled spins.} The tensor product $\mathcal P_{j_1}\otimes\mathcal P_{j_2}$ of two spin representations is realized on the polynomials in $z=(z_1,z_2)$ and $w=(w_1,w_2)$ that are homogeneous of degree $2j_1$ in $z$ and of degree $2j_2$ in $w$, with the product basis $e^{j_1}_{m_1}(z)e^{j_2}_{m_2}(w)$. The infinitesimal generators of $\pi_j$ on $\mathcal P_j$ are $J_+=w_1\partial_{w_2}$, $J_-=w_2\partial_{w_1}$, and $J_3=\frac12(w_1\partial_{w_1}-w_2\partial_{w_2})$, so that $J_-e^j_m=\sqrt{(j+m)(j-m+1)}\,e^j_{m-1}$, and $J^2=J_+J_-+J_3^2-J_3$. The total angular momentum is the sum of the generators in $z$ and in $w$. For $J\in\{|j_1-j_2|,\dots,j_1+j_2\}$ and $|M|\le J$, let $|J,M\rangle$ be the orthonormal basis of the spin-$J$ subspace in the Condon--Shortley convention: $|J,J\rangle$ has a positive coefficient on $e^{j_1}_{j_1}e^{j_2}_{J-j_1}$, and $|J,M-1\rangle$ is a positive multiple of $J_-|J,M\rangle$. The Clebsch--Gordan coefficients are $C^{J,M}_{j_1m_1,j_2m_2}=\langle e^{j_1}_{m_1}e^{j_2}_{m_2},|J,M\rangle\rangle$, which are real~\cite{Vil68}.

\paragraph{Parameters.} Fix $j_1,j_2$ and $M=m_1+m_2$. The first index $m_1$ ranges over $u\le m_1\le v$, with $u=\max(-j_1,M-j_2)$ and $v=\min(j_1,M+j_2)$. Put
\begin{equation}\label{eq:cgparameters}
J_0=\max(|M|,|j_1-j_2|),\quad N=j_1+j_2-J_0,\quad x=m_1-u,\quad l=J-J_0,\quad \alpha=|j_1-j_2+M|,\quad \beta=|j_1-j_2-M|.
\end{equation}
The numbers $N$, $x$, $l$, $\alpha$, and $\beta$ are nonnegative integers, $J_0$ is an integer or a half-integer, stored doubled, $\alpha+\beta=2J_0$, and $v-u=N$, so $x$ and $l$ range over $\{0,\dots,N\}$. The next proposition states that the Clebsch--Gordan coefficients at fixed $M$ are the entries of the Hahn transform matrix up to signs.

\begin{proposition}\label{prop:cghahn}
With the parameters \eqref{eq:cgparameters},
\begin{equation*}
C^{J_0+l,M}_{j_1,u+x;\,j_2,M-u-x}=(-1)^{N-x+l}\,\mathcal Q_l(x;\alpha,\beta,N).
\end{equation*}
\end{proposition}

\begin{proof}
\emph{The matrix of $J^2$.} Put $a_0=j_1+u$, $c_0=j_2-M+u$, $b_0=j_1-u$, and $e_0=j_2+M-u$. The definition of $u$ gives $\{a_0,c_0\}=\{0,\alpha\}$, and the definition of $v$ gives $\{j_1-v,\,j_2+M-v\}=\{0,\beta\}$, so $\{b_0,e_0\}=\{N,N+\beta\}$. With $m_1=u+x$ and $m_2=M-u-x$, the entry of $J^2$ between $x$ and $x+1$ is
\begin{equation*}
\sqrt{(j_1-m_1)(j_1+m_1+1)(j_2+m_2)(j_2-m_2+1)}=\sqrt{(b_0-x)(a_0+x+1)(e_0-x)(c_0+x+1)}=\sqrt{\lambda_x\mu_{x+1}},
\end{equation*}
with $\lambda_x,\mu_x$ as in \eqref{eq:lambdamu}. The diagonal entry is $M^2-M+(a_0+x)(b_0-x+1)+(e_0-x)(c_0+x+1)$. Its coefficients of $x^2$ and $x$ are $-2$ and $b_0+e_0-a_0-c_0=2N+\beta-\alpha$, as for $\lambda_x+\mu_x$. Let $S$ be the diagonal matrix with entries $(-1)^x$. The matrix of $J^2$ at weight $M$, in the basis indexed by $x$, and the matrix $J_0(J_0+1)I+SL_HS$ therefore have the same off-diagonal entries, and their diagonal entries differ by a constant $c$ that does not depend on $x$. The eigenvalues of $J^2$ at weight $M$ are $J(J+1)$ for $J=J_0,\dots,J_0+N$, by the Clebsch--Gordan series~\cite{Vil68}, and by Lemma~\ref{lem:LH} the eigenvalues of $J_0(J_0+1)I+SL_HS$ are $J_0(J_0+1)+l(l+2J_0+1)=(J_0+l)(J_0+l+1)$ for $l=0,\dots,N$. Comparing the smallest eigenvalues gives $c=0$. Hence the matrix of $J^2$ at weight $M$ is $J_0(J_0+1)I+SL_HS$.

\emph{The eigenvectors.} By Lemma~\ref{lem:LH}, $SL_HS$ has the unit eigenvectors $((-1)^x\mathcal Q_l(x))_x$ with the distinct eigenvalues $l(l+2J_0+1)$, and $J_0(J_0+1)+l(l+2J_0+1)=(J_0+l)(J_0+l+1)$. Hence the coefficient vector of $|J_0+l,M\rangle$ is $\varepsilon(-1)^x\mathcal Q_l(x)$ with $\varepsilon\in\{1,-1\}$. By Lemma~\ref{lem:LH}, the entry at $x=N$, which is the largest $m_1$, has the sign $\varepsilon(-1)^{N+l}$.

\emph{The sign in the Condon--Shortley convention.} Let $J=j_1+j_2-q$. The polynomial $(z_1w_2-z_2w_1)^q\,z_1^{2j_1-q}w_1^{2j_2-q}$ is annihilated by the total $J_+$ and has total weight $J$, so it is a positive multiple of $|J,J\rangle$: its coefficient on $e^{j_1}_{j_1}e^{j_2}_{J-j_1}$ comes from the term $(z_1w_2)^q$ and is positive. The total $J_-=z_2\partial_{z_1}+w_2\partial_{w_1}$ annihilates the determinant factor and maps monomials to positive combinations of monomials. At the largest $m_1$ for the weight $M$, either $m_1=j_1$, and then no monomial contains $z_2$, or $m_2=-j_2$, and then no monomial contains $w_1$. In both cases only the term $(z_1w_2)^q$ of the determinant contributes, so the coefficient of $|J,M\rangle$ at the largest $m_1$ is positive. Hence $\varepsilon=(-1)^{N+l}$, which proves the proposition.
\end{proof}

\begin{algorithm}[ht]
\caption{Clebsch--Gordan transform}\label{alg:cg}
\KwIn{Registers that hold $j_1,j_2,m_1,m_2$, with half-integers stored doubled, in a superposition of basis states.}
\KwOut{On each basis state $|j_1,j_2,m_1,m_2\rangle$, the state $\sum_JC^{J,M}_{j_1m_1,j_2m_2}|j_1,j_2,J,M\rangle$, where $M=m_1+m_2$.}
\BlankLine
(G1) Replace $(m_1,m_2)$ by $(M,x)$, and compute $J_0,\alpha,\beta,N$ from $j_1,j_2,M$ by \eqref{eq:cgparameters}\;
(G2) Apply the phase $(-1)^{N-x}$\;
(G3) Apply Algorithm~\ref{alg:hahn} with parameters $\alpha,\beta,N$ to the register that holds $x$, which outputs $l$\;
(G4) Apply the phase $(-1)^l$, and replace $l$ by $J=J_0+l$\;
(G5) Uncompute $J_0,\alpha,\beta,N$\;
\end{algorithm}

\begin{theorem}[Clebsch--Gordan transform]\label{thm:cg}
(i) Let $j_1,j_2$ be held in registers, with half-integers stored doubled. Algorithm~\ref{alg:cg} implements the map $|j_1,j_2,m_1,m_2\rangle\mapsto\sum_JC^{J,M}_{j_1m_1,j_2m_2}|j_1,j_2,J,M\rangle$, with $M=m_1+m_2$, when the registers that hold functions in Algorithm~\ref{alg:hahn} are described in the continuum.
(ii) Let $D\ge0$ and $0<\eps<1/2$. A circuit with $\operatorname{poly}(\log(D+1),\log(1/\eps))$ gates implements the map of part (i) with error $\eps$, on the basis states with $2j_1+2j_2\le D$.
\end{theorem}

\begin{proof}
\emph{Proof of part (i).} The relabeling maps $|m_1,m_2\rangle$ to $|M,x\rangle$, and the parameters depend only on $j_1,j_2,M$, which remain in their registers. By Proposition~\ref{prop:cghahn}, (G2), (G3), and the phase in (G4) map $|x\rangle$ to $\sum_l(-1)^{N-x+l}\mathcal Q_l(x)|l\rangle=\sum_lC^{J_0+l,M}_{j_1m_1,j_2m_2}|l\rangle$.

\emph{Proof of part (ii).} By \eqref{eq:cgparameters}, $\alpha+\beta+N=j_1+j_2+J_0\le2(j_1+j_2)\le D$, so (G3) is Theorem~\ref{thm:hahn}(ii) with error $\eps$, and the other operations are exact arithmetic and phases $\pm1$ on integers of $O(\log(D+1))$ bits.
\end{proof}

In Theorem~\ref{thm:cg}, the Hahn parameters satisfy $2N+\alpha+\beta=2(j_1+j_2)$, so every occupation number in Theorem~\ref{thm:hahn} is at most $2(j_1+j_2)+1$. The Hahn transform of~\cite{PSHC26} is implemented by Clebsch--Gordan transforms; Theorem~\ref{thm:cg} uses the identification in the opposite direction.

\subsection{The parallel Schur transform}\label{sec:schur}
\paragraph{Coupling bases.} Identify each qubit with $\mathcal P_{1/2}$ by $|0\rangle=e^{1/2}_{1/2}$ and $|1\rangle=e^{1/2}_{-1/2}$. For a binary tree with $n$ leaves, the coupled basis of $(\C^2)^{\otimes n}$ is obtained by coupling the two children of each internal node with Clebsch--Gordan coefficients, from the leaves to the root. Its labels are the spins of the internal nodes and the magnetic label $m$ of the root, and it is an orthonormal basis, because each coupling step is unitary. For the sequential tree $((\cdots((1\,2)\,3)\cdots)\,n)$, the internal spins are the prefix spins $j_k$ of the first $k$ qubits, with $j_1=\frac12$, $j_k-j_{k-1}=\pm\frac12$, and $j_k\ge0$; write $j=j_n$. Encode the steps by $\tau_k=1$ if $j_k-j_{k-1}=\frac12$ and $\tau_k=2$ otherwise, with $j_0=0$. The vectors $|j,m,\tau\rangle_{\mathrm{seq}}$ form the qubit Schur basis: $j$ labels the irreducible representations of $SU(2)$ and of the symmetric group in Schur--Weyl duality, and $\tau$ labels a standard Young tableau of shape $(\frac n2+j,\frac n2-j)$~\cite{BCH06}. The qubit Schur transform maps $\sum c_{j,m,\tau}|j,m,\tau\rangle_{\mathrm{seq}}$ to $\sum c_{j,m,\tau}|2j,2m,\tau\rangle$. Bacon, Chuang, and Harrow implement it by a sequence of $n$ Clebsch--Gordan transforms along the sequential tree, so the depth of their circuit grows linearly with $n$~\cite{BCH06}.

\paragraph{Changes of coupling order.} The next lemma states that a change of the coupling order of three spins acts only on the intermediate label and does not depend on the magnetic label.

\begin{lemma}\label{lem:reassociation}
For spins $a,b,c$ and $J$, let $\iota^L_e$ and $\iota^R_f$ be the isometric embeddings of $\mathcal P_J$ into $\mathcal P_a\otimes\mathcal P_b\otimes\mathcal P_c$ given by the coupling orders $((a\,b)_e\,c)_J$ and $(a\,(b\,c)_f)_J$. Let $R^J_{fe}=\langle\iota^R_fe^J_J,\iota^L_ee^J_J\rangle$. Then $(\iota^R_f)^\dagger\iota^L_e=R^J_{fe}\,I$ on $\mathcal P_J$, and the matrix $R^J=(R^J_{fe})$ is real orthogonal.
\end{lemma}

\begin{proof}
The operator $(\iota^R_f)^\dagger\iota^L_e$ commutes with the action of $SU(2)$ on $\mathcal P_J$, because both embeddings are intertwiners. By Schur's lemma it is a scalar, which equals its diagonal entry at $e^J_J$. Both coupling bases are orthonormal bases of the spin-$J$ isotypic component, so $R^J$ is unitary, and it is real because the Clebsch--Gordan coefficients are real.
\end{proof}

The entries $R^J_{fe}$ are the recoupling coefficients of three spins, which are the Racah coefficients up to signs and normalization~\cite{Vil68}.

By Lemma~\ref{lem:reassociation}, the change $|e\rangle\mapsto\sum_fR^J_{fe}|f\rangle$ can be computed at the auxiliary magnetic label $J$, without acting on the register that holds the magnetic label of the root. With $a,b,c,J$ in registers as controls and two auxiliary registers that hold $J$ and $J$, apply four Clebsch--Gordan transforms or their inverses:
\begin{equation}\label{eq:racah}
(e,J,J)\mapsto(e,m_e,m_c)\mapsto(m_a,m_b,m_c)\mapsto(m_a,f,m_f)\mapsto(f,J,J).
\end{equation}
The first two steps uncouple $(e,c)$ from the auxiliary spin $J$ at weight $J$ and then uncouple $(a,b)$ from $e$; the last two couple $(b,c)$ to $f$ and then $(a,f)$ to a spin that equals $J$, because the state lies in the spin-$J$ subspace at weight $J$. The output is $\sum_fR^J_{fe}|f,J,J\rangle$, and subtracting $J$ from the two auxiliary registers resets them to zero.

\paragraph{Block bases.} Let $n$ be a power of two. For $\ell=1,2,4,\dots,n$, let $\mathcal B_\ell$ be the coupled basis in which the qubits are grouped into $\ell$ consecutive blocks $A_1,\dots,A_\ell$ of equal size, each block is coupled by a balanced tree, and the blocks are coupled sequentially. Its labels are the internal spins of the blocks and the prefix spins $P_k$ of the first $k$ blocks for $2\le k\le\ell$; the prefix spin $P_1$ is the root spin of $A_1$. Then $\mathcal B_1$ is the coupled basis of the balanced tree and $\mathcal B_n$ is the sequential basis. The change from $\mathcal B_\ell$ to $\mathcal B_{\ell/2}$ applies, for $t=2,\dots,\ell/2$, the change of coupling order
\begin{equation}\label{eq:blockchange}
((P_{2t-2}\,A_{2t-1})\,A_{2t})\longrightarrow(P_{2t-2}\,(A_{2t-1}\,A_{2t})),
\end{equation}
which replaces the label $P_{2t-1}$ by the root spin of the new block $(A_{2t-1}A_{2t})$, with $P_{2t-2}$, the root spins of $A_{2t-1}$ and $A_{2t}$, and $P_{2t}$ as controls. For $t=1$, the root spin of $(A_1A_2)$ is $P_2$, and no change is needed. By Lemma~\ref{lem:reassociation}, each change \eqref{eq:blockchange} is implemented by \eqref{eq:racah}.

\begin{algorithm}[ht]
\caption{Parallel qubit Schur transform}\label{alg:schur}
\KwIn{$n$ qubits in a state $\sum_{j,m,\tau}c_{j,m,\tau}|j,m,\tau\rangle_{\mathrm{seq}}$.}
\KwOut{$\sum_{j,m,\tau}c_{j,m,\tau}|2j,2m,\tau\rangle$.}
\BlankLine
(P1) Let $n'$ be the smallest power of two with $n'\ge n$. Append $n'-n$ factors of spin $0$, whose label registers hold fixed values\;
(P2) Couple neighboring qubits, then neighboring pairs, and so on up to the root, with Algorithm~\ref{alg:cg}; the transforms at each level of the tree form one layer\;
(P3) For $\ell=4,8,\dots,n'$, apply the inverse of the change from $\mathcal B_\ell$ to $\mathcal B_{\ell/2}$: apply the inverses of the changes \eqref{eq:blockchange} with even $t$ in one layer, and then those with odd $t$ in another layer\;
(P4) Compute $\tau_k$ from $j_k-j_{k-1}$ for $k\le n$. Erase $j_1,\dots,j_{n-1}$ by computing them again as prefix sums of the steps $\pm\frac12$ given by $\tau$ and subtracting, and subtract $j$ from the prefix spins of the padded factors\;
\end{algorithm}

\begin{theorem}[Parallel qubit Schur transform]\label{thm:schur}
(i) Let $n\ge1$, and let $n'$ be the smallest power of two with $n'\ge n$. Algorithm~\ref{alg:schur} implements the qubit Schur transform on $n$ qubits with fewer than $5n'$ calls to Algorithm~\ref{alg:cg} or its inverse, for spins at most $n/2$, arranged in $O(\log n)$ layers of transforms that act on disjoint registers, together with reversible arithmetic with $O(n\log^2n)$ gates and depth $O(\log^2n)$, when the registers that hold functions in Algorithm~\ref{alg:cg} are described in the continuum.
(ii) Let $0<\eps<1/2$. A circuit with $n\operatorname{poly}(\log(n+1),\log(1/\eps))$ gates and depth $\operatorname{poly}(\log(n+1),\log(1/\eps))$ implements the qubit Schur transform on $n$ qubits with error $\eps$.
\end{theorem}

\begin{proof}
\emph{Proof of part (i).} Coupling a spin to a spin-$0$ factor is the identity on labels, so after (P1) we may write $n=n'$. Operation (P2) uses $n-1$ Clebsch--Gordan transforms in $\log_2n$ layers and outputs the coefficients in $\mathcal B_1$. The change from $\mathcal B_1$ to $\mathcal B_2$ is empty, so (P3) maps $\mathcal B_2$ to $\mathcal B_n$, the sequential basis. The changes \eqref{eq:blockchange} for $t$ and $t+2$ act on disjoint registers, so for each $\ell$ the changes with even $t$ form one layer and those with odd $t$ another, and each change consists of four Clebsch--Gordan transforms by \eqref{eq:racah}. Operation (P3) uses $\sum_{\ell}(\ell/2-1)=n-\log_2n-1$ changes, hence fewer than $4n$ Clebsch--Gordan transforms, in $8(\log_2n-1)$ layers. The prefix spins of the sequential basis are $j_1,\dots,j_n$, and for the padded factors they equal $j$. In (P4), the prefix sums of $n$ numbers of $O(\log n)$ bits are computed by a reversible parallel prefix circuit with $O(n\log^2n)$ gates and depth $O(\log^2n)$. The remaining labels are $2j$, $2m$, and $\tau$.

\emph{Proof of part (ii).} All spins in Algorithm~\ref{alg:schur} are at most $n/2$, so Theorem~\ref{thm:cg}(ii) applies with $D=2n$. Each of the fewer than $5n'\le10n$ Clebsch--Gordan transforms is implemented with error $\eps/(10n)$ and requires $\operatorname{poly}(\log(n+1),\log(1/\eps))$ gates. By Lemma~\ref{lem:standard}, the total error is at most $\eps$, the gate count is $n\operatorname{poly}(\log(n+1),\log(1/\eps))$, and the depth is $O(\log n)$ layers times $\operatorname{poly}(\log(n+1),\log(1/\eps))$, plus $O(\log^2n)$ for the arithmetic.
\end{proof}
\subsection{Spherical harmonics on higher-dimensional spheres}\label{sec:spheres}
The coordinates \eqref{eq:hopf} split $S^3$ into a circle for each complex coordinate and the variable $t$, and by Lemma~\ref{lem:jacobi} the harmonics on $S^3$ separate in these coordinates, with Jacobi functions as the factors in $t$. The same separation applies on every sphere $S^r\subset\R^{r+1}$, with the normalized measure $d\sigma_r$: on an odd sphere we split off one complex coordinate, and on an even sphere one real coordinate. In both cases the Jacobi parameters are integers, so each step is a Jacobi transform of Theorem~\ref{thm:jacobi}.

\paragraph{Recursive bases.} On $S^1$, the basis is $e^{im\phi}$, $m\in\Z$, of degree $|m|$. For $r=2s-1\ge3$, write $\omega\in S^r$ as $\omega=(\cos\theta\,u,\ \sin\theta\,e^{i\phi})$ with $u\in S^{2s-3}$, $0<\theta<\frac\pi2$, and $\phi\in[0,2\pi)$; then $d\sigma_r=2(s-1)\cos^{2s-3}\theta\,\sin\theta\,d\theta\,d\sigma_{2s-3}(u)\,\frac{d\phi}{2\pi}$. For a normalized basis function $Y'$ of degree $M$ on $S^{2s-3}$, $m\in\Z$, and $d\ge0$, put
\begin{equation}\label{eq:oddharmonic}
Y(\omega)=\kappa\,\cos^M\theta\,\sin^{|m|}\theta\,P_d^{(|m|,\,M+s-2)}(\cos2\theta)\,Y'(u)\,e^{im\phi},
\end{equation}
of degree $K=M+|m|+2d$, with $\kappa>0$ chosen so that $\|Y\|=1$. For $r=2s\ge2$, write $\omega=(\sin2\theta\,u,\ \cos2\theta)$ with $u\in S^{2s-1}$ and $0<\theta<\frac\pi2$; then $d\sigma_r=c_r(\sin2\theta)^{2s-1}d\theta\,d\sigma_{2s-1}(u)$ for a constant $c_r>0$. For a normalized basis function $Y'$ of degree $M$ on $S^{2s-1}$ and $d\ge0$, put
\begin{equation}\label{eq:evenharmonic}
Y(\omega)=\kappa\,\sin^M2\theta\,P_d^{(M+s-1,\,M+s-1)}(\cos2\theta)\,Y'(u),
\end{equation}
of degree $K=M+d$, with $\kappa>0$ chosen so that $\|Y\|=1$. Starting from $S^1$, these formulas define a basis $Y_\lambda$ of $L^2(S^r)$ for each $r$, where the label $\lambda$ lists the labels $(m,d)$ or $d$ added at each step.

\begin{lemma}\label{lem:spheres}
For every $r\ge1$, the functions $Y_\lambda$ of degree $K$ form an orthonormal basis of $\mathcal H_K(S^r)$. Let $t=\sin^2\theta$. In the odd case, $d\sigma_r=(s-1)(1-t)^{s-2}dt\,d\sigma_{2s-3}(u)\,\frac{d\phi}{2\pi}$, and the function $t\mapsto Y(\omega)\,((s-1)(1-t)^{s-2})^{1/2}$, for fixed $u$ and $\phi$, is $\chi_d^{(|m|,M+s-2)}(t)$ times $Y'(u)e^{im\phi}$. In the even case, $d\sigma_r=c_r'(t(1-t))^{s-1}dt\,d\sigma_{2s-1}(u)$ with $c_r'=4^{s-1}c_r$, and $t\mapsto Y(\omega)\,(c_r'(t(1-t))^{s-1})^{1/2}$ is $\chi_d^{(M+s-1,M+s-1)}(t)$ times $Y'(u)$.
\end{lemma}

\begin{proof}
\emph{Odd spheres.} In the coordinate $y=\cos^2\theta=1-t$, the Laplacian of $S^{2s-1}$ is $4y(1-y)\partial_y^2+4(s-1-sy)\partial_y+y^{-1}\Delta_u+(1-y)^{-1}\partial_\phi^2$, where $\Delta_u$ is the Laplacian of $S^{2s-3}$~\cite{Vil68}. Insert the eigenvalues $-M(M+2s-4)$ of $\Delta_u$ and $-m^2$ of $\partial_\phi^2$. For $Y=v(y)p(y)Y'e^{im\phi}$ with $v=y^{M/2}(1-y)^{|m|/2}$, the equation $\Delta Y=-K(K+2s-2)Y$ reduces to the Jacobi equation for $p$ in the variable $1-2y=-\cos2\theta$ with parameters $(M+s-2,|m|)$ and degree $d$. Its polynomial solution is $P_d^{(M+s-2,|m|)}(1-2y)=(-1)^dP_d^{(|m|,M+s-2)}(\cos2\theta)$. The function $Y$ is the restriction of a polynomial on $\R^{2s}$: $\cos^M\theta\,Y'(u)$ is a homogeneous polynomial of degree $M$ in the first $2s-2$ coordinates, $\sin^{|m|}\theta\,e^{im\phi}$ is a power of the last complex coordinate or of its conjugate, and the Jacobi polynomial is a polynomial in $\cos^2\theta$, the squared norm of the first block. Hence $Y$ is the restriction of a polynomial. The restriction of a polynomial to $S^r$ is a finite sum of spherical harmonics, and the eigenvalues $-k(k+r-1)$ of the Laplacian on $\mathcal H_k(S^r)$ are distinct. The eigenvalue equation holds on the open dense set where the coordinates are defined, hence everywhere by continuity, so $Y\in\mathcal H_K(S^{2s-1})$.

\emph{Even spheres.} In the coordinate $y=\cos2\theta$, the Laplacian of $S^{2s}$ is $(1-y^2)\partial_y^2-2sy\,\partial_y+(1-y^2)^{-1}\Delta_u$~\cite{Vil68}. With the eigenvalue $-M(M+2s-2)$ of $\Delta_u$ and $v=(1-y^2)^{M/2}=\sin^M2\theta$, the equation $\Delta Y=-K(K+2s-1)Y$ reduces to the Jacobi equation with parameters $(M+s-1,M+s-1)$ and degree $d$. The function $\sin^M2\theta\,Y'(u)$ is a homogeneous polynomial of degree $M$ in the first $2s$ coordinates, and the Jacobi polynomial is a polynomial in the last coordinate $\cos2\theta$. Hence $Y$ is the restriction of a polynomial, and $Y\in\mathcal H_K(S^{2s})$ by the argument of the odd case.

\emph{The factors in $t$.} The formulas for $d\sigma_r$ follow from $dt=2\sin\theta\cos\theta\,d\theta$. In the odd case, $\cos^M\theta\sin^{|m|}\theta\,(1-t)^{(s-2)/2}=t^{|m|/2}(1-t)^{(M+s-2)/2}$ and $\cos2\theta=1-2t$, so the function of $t$ is a positive multiple of $\chi_d^{(|m|,M+s-2)}$ by \eqref{eq:psi}, and both have norm one in $L^2([0,1],dt)$ because $\|Y\|=1$. In the even case, $\sin^M2\theta\,(t(1-t))^{(s-1)/2}=2^Mt^{(M+s-1)/2}(1-t)^{(M+s-1)/2}$, and the same argument applies.

\emph{Orthonormality and completeness.} By induction on $r$, assume that the basis functions $Y'$ of all degrees form an orthonormal basis of $L^2$ of the lower sphere. The measure $d\sigma_r$ is a product of a measure in $t$ with the measures of the lower sphere and, in the odd case, of the circle. For each label $(Y',m)$ of the last step, the factors in $t$ are the functions $\chi_d$, $d\ge0$, with fixed parameters, which form an orthonormal basis of $L^2([0,1],dt)$ by Lemma~\ref{lem:jacobi}. With the induction hypothesis and the completeness of the functions $e^{im\phi}$, the functions $Y_\lambda$ of all degrees therefore form an orthonormal basis of $L^2(S^r)$. Let $h\in\mathcal H_K(S^r)$ be orthogonal to all $Y_\lambda$ of degree $K$. The other $Y_\lambda$ lie in the spaces $\mathcal H_{K'}(S^r)$ with $K'\neq K$, which are orthogonal to $\mathcal H_K(S^r)$, so $h$ is orthogonal to all $Y_\lambda$, and $h=0$. Hence the functions of degree $K$ form an orthonormal basis of $\mathcal H_K(S^r)$. For $r=3$ and nonnegative frequencies $m$ and $M$, the functions \eqref{eq:oddharmonic} are the functions $E_{m,M}\chi_d^{(m,M)}$ of Lemma~\ref{lem:jacobi}, in the coordinates $(t,\phi',\phi)$ with $u=e^{i\phi'}$.
\end{proof}

On registers, a function $f$ on $S^r$ is held in the coordinates of Lemma~\ref{lem:spheres}, multiplied by the square root of the density of $d\sigma_r$ given there. In the odd case, the register holds $(2\pi)^{-1/2}((s-1)(1-t)^{s-2})^{1/2}f(\omega)$ as a function of $t$, $\phi$, and $u\in S^{2s-3}$; in the even case, it holds $(c_r'(t(1-t))^{s-1})^{1/2}f(\omega)$ as a function of $t$ and $u\in S^{2s-1}$. In both cases $u$ is held in the same way at the next level, and on $S^1$ the register holds $(2\pi)^{-1/2}f(\phi)$. This encoding preserves norms, and by Lemma~\ref{lem:spheres} the factor in $t$ of each basis function $Y_\lambda$ is a Jacobi function $\chi_d$.

\begin{algorithm}[ht]
\caption{Spherical harmonic transform on $S^r$}\label{alg:spheres}
\KwIn{An integer $r\ge1$; a register that holds $f=\sum_\lambda c_\lambda Y_\lambda\in L^2(S^r)$, with $\sum_\lambda|c_\lambda|^2=1$, in the coordinates of Lemma~\ref{lem:spheres}.}
\KwOut{$\sum_\lambda c_\lambda|\lambda\rangle$.}
\BlankLine
\textbf{Case $r=1$.}\\
(Y1) Apply the quantum Fourier transform to the register that holds $\phi$, which outputs $m$, and stop\;
\BlankLine
\textbf{Case $r=2s-1\ge3$.}\\
(Y2) Apply Algorithm~\ref{alg:spheres} for $S^{2s-3}$ to the register that holds $u$, which outputs the labels of $Y'$, and compute the degree $M$ of $Y'$ from them\;
(Y3) Apply the quantum Fourier transform to the register that holds $\phi$, which outputs $m$\;
(Y4) Compute the parameters $(|m|,M+s-2)$, and apply Algorithm~\ref{alg:jacobi} with these parameters to the register that holds $t=\sin^2\theta$, which outputs $d$\;
(Y5) Uncompute the parameters and $M$\;
\BlankLine
\textbf{Case $r=2s\ge2$.}\\
(Y6) Apply Algorithm~\ref{alg:spheres} for $S^{2s-1}$ to the register that holds $u$, which outputs the labels of $Y'$, and compute the degree $M$ of $Y'$ from them\;
(Y7) Compute the parameters $(M+s-1,M+s-1)$, and apply Algorithm~\ref{alg:jacobi} with these parameters to the register that holds $t=\sin^2\theta$, which outputs $d$\;
(Y8) Uncompute the parameters and $M$\;
\end{algorithm}

\begin{theorem}[Spherical harmonic transform]\label{thm:spheres}
(i) Let $r\ge1$, and let $f=\sum_\lambda c_\lambda Y_\lambda\in L^2(S^r)$ with $\sum_\lambda|c_\lambda|^2=1$, held in the coordinates of Lemma~\ref{lem:spheres}. With the registers that hold functions described in the continuum, Algorithm~\ref{alg:spheres} maps $f$ to $\sum_\lambda c_\lambda|\lambda\rangle$. It uses at most $r$ calls to Algorithm~\ref{alg:jacobi}, at most $r$ quantum Fourier transforms on circle registers, and reversible arithmetic.
(ii) Let $r\ge1$, $D\ge0$, and $0<\eps<1/2$. A circuit with $r\operatorname{poly}(\log(D+r+1),\log(1/\eps))$ gates implements the map of part (i) with error $\eps$ on the functions of degree at most $D$.
\end{theorem}

\begin{proof}
\emph{Proof of part (i).} We use induction on $r$. On $S^1$, the quantum Fourier transform maps $e^{im\phi}/\sqrt{2\pi}$ to $|m\rangle$. For $r\ge2$, the recursive call in (Y2) or (Y6) outputs the labels of $Y'$ by the induction hypothesis, and by Lemma~\ref{lem:spheres} and Theorem~\ref{thm:jacobi}(i), the Jacobi transform outputs $d$. Each step adds at most two transforms and reduces $r$ by one or two.

\emph{Proof of part (ii).} If $f$ has degree at most $D$, every Jacobi transform in Algorithm~\ref{alg:spheres} has degree $d\le D$ and parameters at most $D+r$, so Theorem~\ref{thm:jacobi}(ii) applies with $4(D+r)$ in place of $D$. Allot error $\eps/(4r)$ to each of the at most $2r$ transforms, and take $L=C(D+r+1)$ in \eqref{eq:Tparam}. The input is the polar encoding of the space of functions of degree at most $D$ on the grid of the recursive coordinates of $S^r$, while the circuit acts on the product of the polar encodings of the one-dimensional factors. The recursive coordinates have $q=O(r)$ one-dimensional factors, and the space of each factor depends on the labels of the factors before it. By Lemma~\ref{lem:bounds}, the constant $\beta$ of each factor is at most $\eps/(8q)$ for $T$ chosen by \eqref{eq:Tparam} with $\delta=\eps/(8q)$, so by Lemma~\ref{lem:product} the two encodings differ by at most $2((1+\eps/(8q))^q-1)\le\eps/2$. The total error is at most $\eps$ by Lemma~\ref{lem:standard}(i).
\end{proof}

Copying the total degree $K(\lambda)$ and reversing the circuit gives the coherent measurement of the degree on $S^r$, by the argument of Corollary~\ref{cor:degree}.

\section{Discussion}\label{sec:discussion}
We showed that the quantum Fourier transform over $SU(2)$ can be implemented with $\operatorname{poly}(\log(D+1),\log(1/\eps))$ gates on functions of degree at most $D$. The circuit does not decompose the Wigner $D$-functions directly. Instead, it applies the maps of Fock and of Kustaanheimo and Stiefel, which send the harmonics on $S^3$ to bound states of the hydrogen atom and then to states of four harmonic oscillators, and it applies the quantum Hermite transform to each oscillator. The labels $2j,2m,2n$ are then computed from the four occupation numbers by reversible arithmetic. The Jacobi, Hahn, and Clebsch--Gordan transforms, the qubit Schur transform, and the spherical harmonic transforms follow from the same construction, because their bases are either normalized Wigner $D$-functions with some indices fixed or bases of number states of the four oscillators. The rest of this section states the limitations of these results.

\paragraph{Input encoding.} The gate counts hold for the input model of Section~\ref{sec:intro}: the function is given by its samples on a grid on $S^3$ fixed in advance, in the polar encoding of Lemma~\ref{lem:polar}, and the cost of preparing this state is not counted. For an input given in another form, such as a list of coefficients in another basis or samples on a grid in Euler angles, the same gate counts hold only if a circuit converts that form to the polar encoding with a polylogarithmic gate count. We do not construct such conversions in this paper.

\paragraph{Intermediate states.} The intermediate states of Algorithm~\ref{alg:fockks} are not hydrogen bound states at a fixed nuclear charge. The algorithm maps the components of $f$ with principal quantum number $n$ to solutions of the rescaled equation \eqref{eq:rescaled} with $p_0=1/n$, which are called Coulomb Sturmian functions. A bound state with principal quantum number $n$ is obtained from the corresponding Coulomb Sturmian function by the rescaling $z\mapsto z/p_0$, which depends on $n$. On each eigenspace this rescaling is a fixed unitary, so it preserves the inner products within each eigenspace.

\paragraph{Integer parameters.} The Jacobi functions and the Hahn polynomials are defined in~\cite{PSHC26} for real parameters $\alpha,\beta>-1$. Theorems~\ref{thm:jacobi} and~\ref{thm:hahn} cover only integer parameters $\alpha,\beta\ge0$. In Lemma~\ref{lem:jacobi}, the parameters are the frequencies $m-n$ and $m+n$ of a normalized Wigner $D$-function in the two circle coordinates, and in Proposition~\ref{prop:hahn}, they are the angular momenta of the oscillators in the two planes, so in both cases they are integers. For example, the Jacobi functions with $\alpha=\beta=-\frac12$ are $\psi_l(\theta)=\sqrt{4/\pi}\cos(2l\theta)$ for $l\ge1$, and Lemma~\ref{lem:jacobi} would give them only for a circle frequency of $-\frac12$, which is not an integer. The same restriction explains the form of the coordinates in Section~\ref{sec:spheres}: on odd spheres, the recursion splits off a complex coordinate, and the Jacobi parameters remain integers. Jacobi and Hahn transforms with non-integer parameters therefore require a construction in which the parameters are not frequencies in circle coordinates.

\section*{AI Usage Disclosure}
GPT-6.1 Sol was used interactively throughout the project, and we developed many of the results presented here in collaboration with the model. Claude Opus 5.5 was used to assemble the paper, to improve the presentation, and to write the supplementary note. We have made particular efforts to organize the ideas from the models into a coherent mathematical framework and to present them in a manner that is more easily understandable for members of the quantum algorithms community. We have manually verified all technical claims made by the LLMs and checked the authenticity and validity of all references.

\section*{Acknowledgments}
We thank Rob Otter and Ruslan Shaydulin for executive support and valuable feedback on this project.

\section*{Disclaimer}
This paper was prepared for informational purposes by the Global Technology Applied Research center of JPMorgan Chase \& Co. This paper is not a product of the Research Department of JPMorgan Chase \& Co. or its affiliates. Neither JPMorgan Chase \& Co. nor any of its affiliates makes any explicit or implied representation or warranty and none of them accept any liability in connection with this paper, including, without limitation, with respect to the completeness, accuracy, or reliability of the information contained herein and the potential legal, compliance, tax, or accounting effects thereof. This document is not intended as investment research or investment advice, or as a recommendation, offer, or solicitation for the purchase or sale of any security, financial instrument, financial product or service, or to be used in any way for evaluating the merits of participating in any transaction.

\printbibliography

\appendix
\section{Gates of the normalized Fock--KS transform}\label{app:rotation}
This appendix gives the three rotations of Algorithm~\ref{alg:fockks} that act on the auxiliary register, $\Upsilon(p)$ in (S2), $V(X)$ in (S5), and $F_{\mathbf k}$ in (C2), as products of single-qubit rotations and fixed two-qubit gates. In each of them, the angles are computed from the value that controls the gate, into a workspace register, by reversible arithmetic; the rotations are applied controlled by the bits of the angles; and the angles are uncomputed. We write $R_y(\theta)|0\rangle=\cos\frac\theta2|0\rangle+\sin\frac\theta2|1\rangle$, compute angles with $\operatorname{atan2}$ and the convention $\operatorname{atan2}(0,0)=0$, and write the sign qubit of the auxiliary register first, so that $|0\rangle,|1\rangle,|2\rangle,|3\rangle$ are $|00\rangle,|01\rangle,|10\rangle,|11\rangle$.

\paragraph{The rotation $\Upsilon(p)$.} Apply $R_y(\alpha)$ to the sign qubit with $\alpha=2\operatorname{atan2}\big((p_2^2+p_3^2)^{1/2},(1+p_1^2)^{1/2}\big)$. Controlled by the sign qubit, apply to the index qubit $R_y(\beta_0)$ with $\beta_0=2\operatorname{atan2}(|p_1|,1)$ if it is $0$, and $R_y(\beta_1)$ with $\beta_1=2\operatorname{atan2}(|p_3|,|p_2|)$ if it is $1$. This prepares $(1,|p_1|,|p_2|,|p_3|)/(1+|p|^2)^{1/2}$. Finally, multiply $|a\rangle$ by $i\operatorname{sgn}(p_a)$ for $a=1,2,3$, with $\operatorname{sgn}(0)=1$.

\paragraph{The rotation $V(X)$.} The matrix \eqref{eq:V} factors as
\begin{equation*}
V(X)=\Pi\cdot CZ\cdot\big(I\otimes\Xi(X)\big)\cdot CNOT\cdot C^\dagger,\qquad\Xi(X)=\frac1{|X|}\begin{pmatrix}\xi_1&\xi_2\\ \bar\xi_2&-\bar\xi_1\end{pmatrix},
\end{equation*}
where $CNOT$ and $CZ$ are controlled by the sign qubit; $C$ is the fixed unitary with columns $\frac1{\sqrt2}(|0\rangle+|3\rangle)$, $\frac1{\sqrt2}(|1\rangle+i|2\rangle)$, $\frac1{\sqrt2}(|0\rangle-|3\rangle)$, $\frac1{\sqrt2}(|1\rangle-i|2\rangle)$; and $\Pi=CNOT\cdot SWAP$ is the permutation $|00\rangle\mapsto|00\rangle$, $|01\rangle\mapsto|11\rangle$, $|10\rangle\mapsto|01\rangle$, $|11\rangle\mapsto|10\rangle$. To verify the factorization, observe first that $CZ\,(I\otimes\Xi)\,CNOT$ is block diagonal in the sign qubit, with blocks $\Xi$ and $\sigma_z\Xi\sigma_x$, where $\sigma_x$ and $\sigma_z$ are Pauli matrices. By \eqref{eq:V}, $V(X)$ maps the four columns of $C$ to
\begin{equation*}
\frac{\xi_1|0\rangle+\bar\xi_2|3\rangle}{|X|},\qquad\frac{\xi_2|0\rangle-\bar\xi_1|3\rangle}{|X|},\qquad\frac{\xi_2|1\rangle+\bar\xi_1|2\rangle}{|X|},\qquad\frac{\xi_1|1\rangle-\bar\xi_2|2\rangle}{|X|},
\end{equation*}
and $\Pi\cdot\mathrm{diag}(\Xi,\sigma_z\Xi\sigma_x)$ maps $|00\rangle,|01\rangle,|10\rangle,|11\rangle$ to the same four vectors. Thus $C^\dagger$ forms the combinations $\psi\pm\partial_3\psi$ and $\partial_1\psi\pm i\partial_2\psi$ of the inputs, on which $V(X)$ acts by $\Xi(X)$, with the outputs $b_1$ and $b_2^\dagger$, and by $\sigma_z\Xi(X)\sigma_x$, with the outputs $b_2$ and $b_1^\dagger$. The only gate that depends on $X$ is the single-qubit gate
\begin{equation*}
\Xi(X)=\begin{pmatrix}e^{i\alpha}&0\\0&e^{-i\beta}\end{pmatrix}R_y(\theta)\,\sigma_z\begin{pmatrix}1&0\\0&e^{i(\beta-\alpha)}\end{pmatrix},\qquad\theta=2\operatorname{atan2}(|\xi_2|,|\xi_1|),\quad\alpha=\arg\xi_1,\quad\beta=\arg\xi_2,
\end{equation*}
which holds for every $X\neq0$ because $\cos\frac\theta2=|\xi_1|/|X|$ and $\sin\frac\theta2=|\xi_2|/|X|$, including the points where $\xi_1$ or $\xi_2$ vanishes and its argument is set to $0$. For $X=0$, the circuit computes a flag and applies the identity.

\paragraph{The rotation $F_{\mathbf k}$.} Write $k_1=k_{b,1}$, $k_2=k_{b,2}$, and $h=k_1+k_2+1$. Apply $R_y(\theta_0)$ to the sign qubit with $\theta_0=2\operatorname{atan2}(\sqrt{h+1},\sqrt{h-1})$. Controlled by the sign qubit, apply to the index qubit $R_y(\theta_-)$ with $\theta_-=2\operatorname{atan2}(\sqrt{k_2},\sqrt{k_1})$ if it is $0$, and $R_y(\theta_+)$ with $\theta_+=2\operatorname{atan2}(\sqrt{k_2+1},\sqrt{k_1+1})$ if it is $1$. The amplitudes of $|00\rangle,|01\rangle,|10\rangle,|11\rangle$ are then
\begin{equation*}
\sqrt{\tfrac{h-1}{2h}}\sqrt{\tfrac{k_1}{h-1}},\quad\sqrt{\tfrac{h-1}{2h}}\sqrt{\tfrac{k_2}{h-1}},\quad\sqrt{\tfrac{h+1}{2h}}\sqrt{\tfrac{k_1+1}{h+1}},\quad\sqrt{\tfrac{h+1}{2h}}\sqrt{\tfrac{k_2+1}{h+1}},
\end{equation*}
which are the amplitudes of $|A_{\mathbf k}\rangle$ in \eqref{eq:Ak}; for $h=1$, the first two amplitudes are zero and $\theta_-=0$. The angles are defined for all nonnegative integers $k_1,k_2$, so $F_{\mathbf k}$ is a unitary for every value of the register $R$.

\section{Proof of the resampling theorem}\label{app:resampling}
This appendix proves Theorem~\ref{thm:resampling}. Section~\ref{app:packets} shows that the Kitaev--Webb recursion prepares a state close to the samples of a Gaussian packet, with an error bound that does not require the center of the packet to lie inside the grid box. Section~\ref{app:joint} compares the two joint functions $F$ and $R$ of Section~\ref{sec:resampling} in the continuum. Section~\ref{app:proof} passes to the grids and adds the errors.

Throughout, $C_d$ denotes a constant that depends only on $d$ and may change from line to line. We use the Gaussian tail bound
\begin{equation}\label{eq:tail}
\int_{|w|>\rho}\gamma_\sigma(w)^2\,dw=\pi^{-d/2}\int_{|s|>\rho/\sigma}e^{-|s|^2}ds\le2^{d/2}e^{-\rho^2/(2\sigma^2)}\le\frac{2^{d/2}\sigma^2}{\rho^2},
\end{equation}
which follows from $e^{-|s|^2}\le e^{-\rho^2/(2\sigma^2)}e^{-|s|^2/2}$ for $|s|>\rho/\sigma$ and from $ze^{-z}\le1/e$ with $z=\rho^2/(2\sigma^2)$, since $2/e<1$.

\subsection{Gaussian packets on grids}\label{app:packets}
\paragraph{One coordinate.} For $u>0$ and $a\in\R$ let $Z(u,a)=\sum_{m\in\Z}e^{-(m-a)^2/u^2}$. By the Poisson summation formula, $Z(u,a)=\sqrt\pi u\big(1+2\sum_{k\ge1}e^{-\pi^2u^2k^2}\cos(2\pi ka)\big)$, so for $u\ge\frac12$,
\begin{equation}\label{eq:Zbound}
\big|Z(u,a)/(\sqrt\pi u)-1\big|\le\varepsilon(u):=3e^{-\pi^2u^2} .
\end{equation}
The next lemma states the Kitaev--Webb recursion in the form used here. It prepares the Gaussian distribution on the integers folded onto a register of $q$ qubits.

\begin{lemma}[Kitaev and Webb~\cite{KW08}]\label{lem:kw}
Let $q\ge1$, $u>0$, and $a\in\R$, and let
\begin{equation*}
P_{u,a}(m)=\frac1{Z(u,a)}\sum_{k\in\Z}e^{-(m+2^qk-a)^2/u^2},\qquad 0\le m<2^q .
\end{equation*}
For $u,a$ given in fixed point with $b$ bits and $0<\eta<1$, a circuit with $\operatorname{poly}(q,b,\log(1/\eta))$ Clifford$+T$ gates maps $|u,a\rangle|0\rangle$ to $|u,a\rangle$ times a state within $\eta$ of $\sum_m\sqrt{P_{u,a}(m)}|m\rangle$, with workspace returned to $|0\rangle$.
\end{lemma}
\begin{proof}
The circuit prepares the bits of $m$ from the least significant one. Suppose the $t$ lowest bits hold $v$. The integers $j\equiv v\pmod{2^t}$ are $j=v+2^ts$ with $s\in\Z$, and $\sum_se^{-(v+2^ts-a)^2/u^2}=Z(u/2^t,(a-v)/2^t)$. Hence the probability that the next bit is $\beta$, conditioned on $v$, is
\begin{equation*}
p_\beta=\frac{Z\big(u/2^{t+1},(a-v-2^t\beta)/2^{t+1}\big)}{Z\big(u/2^t,(a-v)/2^t\big)},\qquad\beta\in\{0,1\},
\end{equation*}
and $p_0+p_1=1$. The circuit computes $\sqrt{p_0}$ into a work register, applies to bit $t$ the rotation with first column $(\sqrt{p_0},\sqrt{1-p_0})$, and uncomputes the work register. After $q$ bits, the probability of $m$ is the sum of $e^{-(j-a)^2/u^2}/Z(u,a)$ over $j\equiv m\pmod{2^q}$, which is $P_{u,a}(m)$. The width $s=u/2^t$ and the center $c=(a-v)/2^t$ are exact dyadic numbers with $O(b+q)$ bits, and $p_\beta=Z(s/2,(c-\beta)/2)/Z(s,c)$. The circuit computes $p_0$ to precision $2^{-b'}$ without computing the values of $Z$, which can be as small as $e^{-1/(4s^2)}$, in one of two ways.

If $s\ge1$, both widths $s$ and $s/2$ are at least $\frac12$, and $p_\beta=F(s/2,(c-\beta)/2)/(2F(s,c))$ with the normalized Poisson sums $F(w,e)=Z(w,e)/(\sqrt\pi w)=1+2\sum_{k\ge1}e^{-\pi^2w^2k^2}\cos(2\pi ke)$. By \eqref{eq:Zbound}, both sums lie in $[0.74,1.26]$, and the terms with $k>\sqrt{b'}$ are smaller than $2^{-2b'}$, so $O(\sqrt{b'})$ terms give $p_0$ to precision $2^{-b'}$.

If $s<1$, write $c=n+d$, with $n$ an integer nearest to $c$ and $|d|\le\frac12$; both are exact. With $m=n+k$, we have $Z(s,c)=e^{-d^2/s^2}\sum_{k\in\Z}w_k$ with $w_k=e^{-(k^2-2kd)/s^2}$, and the numerator of $p_\beta$ is the same factor times the sum of the $w_k$ with $n+k\equiv\beta\pmod2$. The factor $e^{-d^2/s^2}$ cancels:
\begin{equation*}
p_\beta=\frac{\sum_{k:\,n+k\equiv\beta\ (\mathrm{mod}\ 2)}w_k}{\sum_{k\in\Z}w_k}.
\end{equation*}
Since $|d|\le\frac12$, $k^2-2kd\ge|k|(|k|-1)\ge0$, so $w_0=1$, every $w_k$ is at most $1$, the denominator is at least $1$, and the terms with $|k|>K$ sum to at most $3e^{-K(K+1)}$. The circuit keeps the terms with $|k|\le K=\lceil\sqrt{b'+8}\rceil$, which include both nearest terms when $d=\pm\frac12$, and it keeps the parity of $n$, which selects the terms of the numerator. It computes each exponent difference $\Delta_k=k^2-2kd$ exactly and compares it with $\lambda s^2$, where $\lambda=b'+\lceil\log_2(128(2K+1))\rceil+8$, before any division. It omits the terms with $\Delta_k\ge\lambda s^2$, whose total is at most $(2K+1)e^{-\lambda}$, and evaluates the other terms $e^{-\Delta_k/s^2}$, whose exponents lie in $[0,\lambda]$, with $b'+O(\log b')$ bits.

In both cases the denominator is bounded below by a positive constant, so the ratio $p_0$ is computed to precision $2^{-b'}$, and reversible fixed-point arithmetic~\cite{Ben73} evaluates these terms with $\operatorname{poly}(q,b,b')$ gates. Since $|\sqrt p-\sqrt{p'}|\le|p-p'|^{1/2}$, an error $2^{-b'}$ in $p_0$ changes the column of each rotation by at most $2^{1-b'/2}$. A rotation by an angle held in $b'$ bits is a product of $b'$ rotations by fixed angles, each controlled by one bit, and each is synthesized to precision $\eta/(4qb')$ with $O(\log(qb'/\eta))$ Clifford$+T$ gates by the algorithm of Ross and Selinger~\cite{RS16}. With $b'=2\lceil\log_2(16q/\eta)\rceil$, the errors of the $q$ steps add to at most $\eta$.
\end{proof}

\paragraph{Several coordinates.} Let $L$ be a real upper triangular $d\times d$ matrix with positive diagonal, let $c\in\R^d$, and let $0<\sigma\le1$. The packet
\begin{equation*}
b(x)=(\det L)^{1/2}\gamma_\sigma(L(x-c))
\end{equation*}
has norm one. Put $w_i=\sigma/L_{ii}$ and $\mu_i(x_{>i})=c_i-\sum_{j>i}(L_{ij}/L_{ii})(x_j-c_j)$, where $x_{>i}=(x_{i+1},\dots,x_d)$. Then $(L(x-c))_i=L_{ii}(x_i-\mu_i(x_{>i}))$, so
\begin{equation}\label{eq:product}
b(x)=\prod_{i=1}^d(\pi w_i^2)^{-1/4}e^{-(x_i-\mu_i(x_{>i}))^2/(2w_i^2)} .
\end{equation}
The circuit prepares the coordinates in the order $x_d,x_{d-1},\dots,x_1$. Controlled by $x_{>i}$, it computes $\mu_i$ and applies Lemma~\ref{lem:kw} to the $i$-th coordinate with $u_i=w_i/h_i$ and $a_i=(\mu_i-c^B_i)/h_i$, where $c^B$ is the corner of the box. The next lemma bounds the distance of the resulting state from the samples of $b$. It requires no condition on the position of $\mu_i$ relative to the box.

\begin{lemma}[Packet preparation]\label{lem:packet}
Let $X$ be a grid on a box $B$ with spacings $h_i$. Assume $u_i=\sigma/(L_{ii}h_i)\ge2$ for all $i$, put $\varepsilon=\varepsilon(\min_iu_i/2)$, and assume $\varepsilon\le1/(2d)$. Let $a\ge1$, and assume that $B$ contains every $x$ with $|L(x-c)|\le a\sigma$. Suppose the circuit computes each $\mu_i(x_{>i})$ and each $w_i$ with absolute error at most $\nu\le\min_iw_i/2$, for every $x_{>i}$, and that each application of Lemma~\ref{lem:kw} has error at most $\eta'$. Then the prepared state $\psi$ satisfies
\begin{equation*}
\|\psi-S_Xb\|\le C_d\big(\varepsilon+e^{-a^2/(2d)}+\nu/\min_iw_i\big)+d\eta' .
\end{equation*}
\end{lemma}
\begin{proof}
Let $\Lambda\supset X$ be the infinite grid $c^B+\sum_ik_ih_ie_i$, $k\in\Z^d$. For $(\mu,w)$ with $w/h_i\ge1/2$, let $\phi_{\mu,w}$ be the unit vector on the line $c^B_i+h_i\Z$ with amplitudes proportional to $e^{-(x_i-\mu)^2/(2w^2)}$, and let $s_{\mu,w}(x_i)=h_i^{1/2}(\pi w^2)^{-1/4}e^{-(x_i-\mu)^2/(2w^2)}$ be the samples of the normalized one-dimensional Gaussian. Write $\tilde\mu_i,\tilde w_i$ for the computed values. Let $\Phi$ be the probability distribution on $\Lambda$ with $\sqrt{\Phi(x)}=\prod_i\phi_{\tilde\mu_i(x_{>i}),\tilde w_i}(x_i)$, and let $\Phi^0$ be the same distribution with the exact values $\mu_i,w_i$. By \eqref{eq:product}, $S_\Lambda b=\prod_is_{\mu_i(x_{>i}),w_i}(x_i)$.

\emph{Folding.} Without arithmetic errors, the circuit prepares $\sqrt{\tilde P}$, where $\tilde P(x)=\prod_iF_i(x_i\mid x_{>i})$ for $x\in X$ and $F_i(\cdot\mid x_{>i})$ is the distribution $\phi^2_{\tilde\mu_i,\tilde w_i}$ folded onto the $n_i$ points of the $i$-th side of $X$. Each $F_i\ge\phi_{\tilde\mu_i,\tilde w_i}^2$ and each $F_i$ sums to one for every $x_{>i}$. Hence $\tilde P\ge\Phi$ on $X$ and $\sum_X\tilde P=1$, and since $(\sqrt p-\sqrt{p'})^2\le p-p'$ for $p\ge p'\ge0$,
\begin{equation*}
\big\|\sqrt{\tilde P}-\sqrt\Phi\,\big\|_{\ell^2(X)}^2\le\sum_{x\in X}(\tilde P-\Phi)(x)=\Phi(\Lambda\setminus X).
\end{equation*}

\emph{One coordinate.} By \eqref{eq:Zbound}, $\phi_{\mu,w}=s_{\mu,w}\cdot(\sqrt\pi u/Z)^{1/2}$ with $u=w/h_i$, so $\|\phi_{\mu,w}-s_{\mu,w}\|\le2\varepsilon$ when $u\ge1$. The derivatives of $s_{\mu,w}$ in $\mu$ and $w$ are $s_{\mu,w}$ times $(x_i-\mu)/w^2$ and $(x_i-\mu)^2/w^3-1/(2w)$. Their squared $\ell^2$ norms are lattice sums of functions of the form $w^{-3}P((x_i-\mu)/w)e^{-(x_i-\mu)^2/w^2}$ with $P$ a polynomial of degree at most four; such a function has at most six intervals of monotonicity, so its lattice sum times $h_i$ exceeds its integral by at most six times its maximum times $h_i$. Since $h_i\le2w$, both derivatives have norm at most $C/w$. Hence, for $|\tilde\mu-\mu|,|\tilde w-w|\le\nu\le w/2$,
\begin{equation*}
\|\phi_{\tilde\mu,\tilde w}-s_{\mu,w}\|\le\delta_1:=2\varepsilon+C\nu/w .
\end{equation*}

\emph{Products.} For $0\le k\le d$, let $T_k$ be the product over $i$ of $s_{\mu_i,w_i}$ for $i\le k$ and of $\phi_{\tilde\mu_i,\tilde w_i}$ for $i>k$, so that $T_0=\sqrt\Phi$ and $T_d=S_\Lambda b$. In $\|T_k-T_{k-1}\|^2$, sum first over $x_1,\dots,x_{k-1}$: for every value of the later coordinates, each factor $s_{\mu_i,w_i}$ has squared norm $Z(u_i,\cdot)/(\sqrt\pi u_i)\le1+\varepsilon$. Then sum over $x_k$, which gives at most $\delta_1^2$, and then over $x_{>k}$, where the factors $\phi$ are unit vectors. Hence $\|T_k-T_{k-1}\|\le(1+\varepsilon)^{d/2}\delta_1\le2\delta_1$ and $\|\sqrt\Phi-S_\Lambda b\|\le2d\delta_1$.

\emph{Tails.} The same argument with $\nu=0$ gives $\|\sqrt{\Phi^0}-S_\Lambda b\|\le4d\varepsilon$, and the ratio $S_\Lambda b/\sqrt{\Phi^0}=\prod_i(Z(u_i,\cdot)/(\sqrt\pi u_i))^{1/2}$ is at most $(1+\varepsilon)^{d/2}\le2$. Under $\Phi^0$, the coordinate $x_i$ given $x_{>i}$ has a lattice Gaussian distribution with center $\mu_i$ and width $w_i$. Comparing its tail with a geometric series and using $Z\ge u_i$ gives $\Phi^0\big(|x_i-\mu_i|>aw_i/\sqrt d\mid x_{>i}\big)\le6e^{-a^2/d}$. Outside the union of these $d$ events, $|L(x-c)|\le a\sigma$, so $x\in X$. Hence $\Phi^0(\Lambda\setminus X)\le6de^{-a^2/d}$, and
\begin{equation*}
\Phi(\Lambda\setminus X)^{1/2}\le\|\sqrt\Phi-S_\Lambda b\|+\|S_{\Lambda\setminus X}b\|\le2d\delta_1+2(6d)^{1/2}e^{-a^2/(2d)} .
\end{equation*}

\emph{Conclusion.} The state $\sqrt{\tilde P}$ differs from $\sqrt\Phi$ restricted to $X$ by at most $\Phi(\Lambda\setminus X)^{1/2}$, and $\sqrt\Phi$ restricted to $X$ differs from $S_Xb$ by at most $2d\delta_1$. The $d$ applications of Lemma~\ref{lem:kw} add at most $d\eta'$, because each is a controlled unitary acting on a new coordinate. Adding these bounds proves the lemma.
\end{proof}

\subsection{The joint functions in the continuum}\label{app:joint}
Fix an instance with bound $G$ and a unit vector $f\in V$, and define $F$ and $R$ on $\R^d\times\R^d$ by
\begin{equation*}
F(x,y)=f(x)\gamma_\sigma(y-g(x)),\qquad R(x,y)=f(x_0)\gamma_\sigma(J(x-x_0)),\qquad x_0=g^{-1}(y),\ J=Dg(x_0),
\end{equation*}
with $F=0$ for $x\notin K$ and $R=0$ for $y\notin\Omega'$. Both functions are $C^1$, because $f$ and $f\circ g^{-1}$ are $C^1$ with compact supports in $K$ and $g(K)$. Both have norm one: for $F$ by integrating first in $y$, and for $R$ by integrating first in $x$, which gives $\int_{\Omega'}|f(g^{-1}(y))|^2|\det J|^{-1}dy=\|f\|^2$. As in Section~\ref{sec:resampling}, $R(x,y)=(U_gf)(y)b_y(x)$ with the unit packet $b_y(x)=|\det J|^{1/2}\gamma_\sigma(J(x-x_0))$.

The next lemma states that $F$ and $R$ are close. It uses a single fixed radius $r$ for the Taylor expansion and no further parameter.

\begin{lemma}\label{lem:joint}
If $\sigma\le1$, then $\|F-R\|\le C_dG^{d/2+5}\sigma$.
\end{lemma}
\begin{proof}
Put $r=1/(2G^2)$, let $N$ be the set of pairs $(x,y)$ with $y\in\Omega'$ and $|x-x_0|<r$, and write $v=x-x_0$.

\emph{Outside $N$.} If $F(x,y)\ne0$ and $(x,y)\notin N$, then $x\in K$, and either $y\notin\Omega'$, so that $|y-g(x)|\ge1/G$ by (R2), or $|x-x_0|\ge r$ with $x,x_0\in\Omega$, so that $|y-g(x)|\ge r/G$ by (R1). Integrating first in $y$, \eqref{eq:tail} bounds the norm of $F$ outside $N$ by $2^{d/4}G\sigma/r=2^{d/4+1}G^3\sigma$. If $R(x,y)\ne0$ and $(x,y)\notin N$, then $|J(x-x_0)|\ge r/G$ because $\|J^{-1}\|\le G$, and integrating first in $x$ gives the same bound for $R$.

\emph{Inside $N$.} Let $(x,y)\in N$ with $F(x,y)\ne0$ or $R(x,y)\ne0$. Then $x\in K$ or $x_0\in K$, so the segment from $x_0$ to $x$ lies in $\Omega$ by (R2), because $r<1/G$. Taylor's theorem gives $g(x)-y=Jv+e$ with $|e|\le\frac12G|v|^2$, and we put $t=Jv/\sigma$ and $\epsilon=e/\sigma$. Since $|v|\le G\sigma|t|$, we have $|\epsilon|\le\frac12G^3\sigma|t|^2$, and since $|v|<r$, also $|\epsilon|\le\frac12G^2|v||t|\le|t|/4$. By evenness, $F(x,y)=f(x)\gamma_\sigma(\sigma(t+\epsilon))$, and we write
\begin{equation*}
F-R=f(x)\big(\gamma_\sigma(\sigma(t+\epsilon))-\gamma_\sigma(\sigma t)\big)+\big(f(x)-f(x_0)\big)\gamma_\sigma(\sigma t).
\end{equation*}
On the segment from $t$ to $t+\epsilon$ the norm is between $\frac34|t|$ and $\frac54|t|$, so the mean value theorem gives $|e^{-|t+\epsilon|^2/2}-e^{-|t|^2/2}|\le\frac54|t||\epsilon|e^{-9|t|^2/32}\le G^3\sigma|t|^3e^{-9|t|^2/32}$. With $|f|\le G$, $|f(x)-f(x_0)|\le G|v|\le G^2\sigma|t|$, $dx=\sigma^d|\det J|^{-1}dt$ for fixed $y$, $|\det J|^{-1}\le G^d$, and $\operatorname{vol}(\Omega')\le G$, the squared norms of the two terms on $N$ are at most
\begin{equation*}
G\cdot G^d\cdot G^2\,G^6\sigma^2\pi^{-d/2}\!\int|t|^6e^{-9|t|^2/16}dt\quad\text{and}\quad G\cdot G^d\cdot G^4\sigma^2\pi^{-d/2}\!\int|t|^2e^{-|t|^2}dt ,
\end{equation*}
which are at most $C_dG^{d+9}\sigma^2$. Adding the square roots of the bounds inside and outside $N$ proves the lemma.
\end{proof}

\subsection{Proof of Theorem~\ref{thm:resampling}}\label{app:proof}
The circuit is $\mathcal R_g=\widetilde Q^\dagger\widetilde P$, where $\widetilde P$ and $\widetilde Q$ are the following packet preparations. Controlled by $x\in X$, $\widetilde P$ computes the bit that indicates $x\in\Omega$ and, if it is set, computes $g(x)$ and applies Lemma~\ref{lem:packet} on $Y$ with $L=I$ and $c=g(x)$, and then uncomputes $g(x)$. Controlled by $y\in Y$, $\widetilde Q$ computes the bit that indicates $y\in\Omega'$ and, if it is set, computes $x_0=g^{-1}(y)$, $J=Dg(x_0)$, and the upper triangular $L$ with positive diagonal such that $L^TL=J^TJ$, applies Lemma~\ref{lem:packet} on $X$ with this $L$ and $c=x_0$, and then uncomputes. Since $|Lv|=|Jv|$ and $\det L=|\det J|$, the target of $\widetilde Q$ at $y$ is $S_Xb_y$, and the target of $\widetilde P$ at $x$ is $S_Ya_x$ with $a_x(y)=\gamma_\sigma(y-g(x))$. The error is split into five parts.

\emph{Encodings.} By Lemma~\ref{lem:cell} and (R3), (R4), $|\|S_Xf\|-\|f\||\le\beta_X\|f\|$ with $\beta_X=\sqrt dG^{3/2}h$, since $f$ vanishes outside $B_X$. Differentiating \eqref{eq:Ug}, with $\partial\log|\det J|=\operatorname{tr}(J^{-1}\partial J)$ and $\|\partial_yJ\|\le G^2$, gives $\sup|\nabla U_gf|\le C_dG^{d/2+4}\|f\|$, so the same holds on $Y$ with $\beta_Y=C_dG^{d/2+9/2}h$. Both are at most $\varepsilon_0\le\frac12$ after enlarging $C_d$, so Lemma~\ref{lem:polar} gives the encodings, with $\|E_X-S_X\|\le\beta_X$ and $\|E_Y-S_Y\|\le\beta_Y$, and $\|S_Xf\|,\|S_YU_gf\|\le\frac32$ for unit $f$.

\emph{Packets.} For $x\in X\cap K$, the box $B_Y$ contains every $y$ with $|y-g(x)|\le1/G$, so Lemma~\ref{lem:packet} applies with $a=1/(G\sigma)$. For $y\in Y\cap g(K)$, every $x$ with $|L(x-x_0)|\le1/G^2$ satisfies $|x-x_0|\le1/G$ and lies in $B_X$, so it applies with $a=1/(G^2\sigma)$. In both cases $L_{ii}\in[1/G,G]$, so $w_i\ge\sigma/G$ and $u_i\ge\sigma/(Gh)$. Since $e^{-z^2}\le1/z$, we have $e^{-a^2/(2d)}\le\sqrt{2d}\,G^2\sigma$ and $\varepsilon(u/2)\le6/(\pi u)\le2Gh/\sigma$, and the conditions $u_i\ge2$ and $\varepsilon\le1/(2d)$ hold because $\varepsilon_0\le\frac12$ after enlarging $C_d$. The values $\mu_i,w_i$ are rational functions of the computed $g(x)$ or $(x_0,J)$, of the grid point, and of the pivots $L_{ii}\ge1/G$, with all inputs bounded by $\operatorname{poly}(G)$. Hence $b$ bits give $\nu\le2^{-b}\operatorname{poly}_d(G)$, and the choice of $b$ in the theorem gives $C_d\nu G/\sigma\le\eta/8$. Choosing $\eta'=\eta/(8d)$ in Lemma~\ref{lem:kw}, the prepared packets $\psi$ satisfy
\begin{equation*}
\|\psi-S_Ya_x\|,\ \|\psi-S_Xb_y\|\le\alpha+\eta/4,\qquad\alpha=C_dG^2(\sigma+h/\sigma).
\end{equation*}

\emph{Joint samples.} Let $S=S_{X\times Y}$. Then $SF=\sum_{x}\sqrt{\Delta_X}f(x)|x\rangle\otimes S_Ya_x$ and $SR=\sum_y\sqrt{\Delta_Y}(U_gf)(y)\,S_Xb_y\otimes|y\rangle$. Differentiating, with $D_yx_0=J^{-1}$ and $|v|\le G\sigma|t|$, gives $\sup|\nabla F|+\sup|\nabla R|\le C G^4\sigma^{-d/2-1}$. The part of $F$ outside $B_X\times B_Y$ has $x\in K$ and $|y-g(x)|\ge1/G$, and the part of $R$ has $x_0\in K$ and $|J(x-x_0)|\ge1/G^2$, so by \eqref{eq:tail} their norms are at most $2^{d/4}G^2\sigma$. Lemma~\ref{lem:cell} in dimension $2d$, with box volume at most $G^2$, and Lemma~\ref{lem:joint} give
\begin{equation*}
\|SF-SR\|\le\|F-R\|+C_d\big(G^5h\sigma^{-d/2-1}+G^2\sigma\big)\le C_dG^{d/2+5}(\sigma+h\sigma^{-d/2-1}).
\end{equation*}

\emph{Assembly.} As noted after Lemma~\ref{lem:polar}, $E_Xf$ is supported on $X\cap K$ and $E_YU_gf$ on $Y\cap g(K)$. Since $\widetilde P$ is controlled by $x$ and the packets for different $x$ lie in orthogonal blocks, $\|\widetilde P(S_Xf\otimes|0\rangle)-SF\|\le\frac32(\alpha+\eta/4)$, and likewise $\|\widetilde Q(|0\rangle\otimes S_YU_gf)-SR\|\le\frac32(\alpha+\eta/4)$. Since $\widetilde Q$ is unitary,
\begin{equation*}
\big\|\mathcal R_g(E_Xf\otimes|0\rangle)-|0\rangle\otimes E_YU_gf\big\|=\big\|\widetilde P(E_Xf\otimes|0\rangle)-\widetilde Q(|0\rangle\otimes E_YU_gf)\big\| ,
\end{equation*}
and inserting $S_Xf$, $SF$, $SR$, and $S_YU_gf$ bounds the right side by
\begin{equation*}
\beta_X+\tfrac32(\alpha+\tfrac\eta4)+\|SF-SR\|+\tfrac32(\alpha+\tfrac\eta4)+\beta_Y\le\varepsilon_0+\eta ,
\end{equation*}
after enlarging $C_d$, since $h/\sigma\le h\sigma^{-d/2-1}$ and every power of $G$ above is at most $G^{d/2+5}$.

\emph{Gate count.} Each of $\widetilde P$ and $\widetilde Q$ calls the circuits for $g$ or for $(g^{-1},Dg\circ g^{-1})$ once to compute and once to uncompute. The triangular factor $L$ and the values $\mu_i,w_i$ require $\operatorname{poly}(d,b)$ gates of reversible arithmetic~\cite{Ben73}, and Lemma~\ref{lem:kw} requires $\operatorname{poly}(n,b,\log(1/\eta))$ gates for each coordinate. This proves Theorem~\ref{thm:resampling}.

\section{Uniform estimates for the finite circuits}\label{app:finite}
This appendix proves the estimates used in Sections~\ref{sec:finitefk} and~\ref{sec:finitetransforms}. Lemma~\ref{lem:dimbounds} bounds a function by the dimension of the space of harmonics or of number states that contains it, and Corollary~\ref{cor:onevar} applies these bounds to the Jacobi and Laguerre functions of one variable. Lemma~\ref{lem:stepbounds} gives the corresponding bounds for the functions of Step~1 of Algorithm~\ref{alg:fockks} and for the coordinate maps. Lemma~\ref{lem:bounds} collects the consequences that the finite circuits use: the hypotheses of Lemmas~\ref{lem:polar} and~\ref{lem:cutoff} and of Definition~\ref{def:instance} for the cutoffs and grids of Section~\ref{sec:finiteops}. Lemma~\ref{lem:finitefourier} implements the Fourier transforms on polar encodings. All bounds are homogeneous in the norm of the function, so they hold uniformly on superpositions and on states entangled with other registers. Throughout, $C$ denotes an absolute constant and $C_k$ a constant that depends only on $k$.

\begin{lemma}[Bounds from the dimension]\label{lem:dimbounds}
Let $L,N\ge0$ be integers.
\begin{enumerate}[(i)]
\item Let $f$ be a sum of spherical harmonics on $S^3$ of degree at most $L$. Then $\sup|f|\le(L+1)^{3/2}\|f\|$, and $\sup|L_{a_1b_1}\cdots L_{a_kb_k}f|\le(L+1)^{3/2+k}\|f\|$ for the rotation generators $L_{ab}=x_a\partial_b-x_b\partial_a$. A set of normalized measure $w$ carries at most $(L+1)^3w\|f\|^2$ of the norm squared of $f$.
\item Let $F$ be a sum of number states on $\R^d$, $d\in\{2,4\}$, with at most $N$ quanta in total. Then $\sup|\partial^\alpha F|\le C_{|\alpha|}(N+1)^{d+|\alpha|/2}\|F\|$. The regions $|X|^2>R$ and $|X|^2<r$ carry at most $(N+d/2)\|F\|^2/R$ and $C(N+1)^{2d}r^{d/2}\|F\|^2$, and a set of directions of normalized measure $w$ carries at most $(N+1)^3w\|F\|^2$ if $d=4$ and $(2N+1)w\|F\|^2$ if $d=2$.
\end{enumerate}
\end{lemma}

\begin{proof}
\emph{Proof of (i).} The span has dimension $\sum_{\ell\le L}(\ell+1)^2\le(L+1)^3$. If $(e_i)$ is an orthonormal basis of the span, then $|f(x)|^2\le\|f\|^2\sum_i|e_i(x)|^2$, and the sum is constant on $S^3$ by rotation invariance, so it equals the dimension. This gives the bound on $\sup|f|$ and, by integration, the bound on the mass of a set of measure $w$. Each $L_{ab}$ preserves the space $\mathcal H_\ell$ and satisfies $\sum_{a<b}\|L_{ab}f\|^2=\ell(\ell+2)\|f\|^2$ on it, so it has norm at most $L+1$ on the span; applying the bound on $\sup|f|$ to $L_{a_1b_1}\cdots L_{a_kb_k}f$ gives the bound on the derivatives.

\emph{Proof of (ii).} On the span of number states with at most $N$ quanta, $\partial_k=a_k-a_k^\dagger$ has norm at most $2\sqrt{N+1}$ and raises the number of quanta by at most one. Let $s=\lceil(d+1)/2\rceil$. Fourier inversion and the Cauchy--Schwarz inequality give $\sup|F|\le C\|(1-\Delta)^sF\|$, because $(1+|\xi|^2)^{-s}$ is square integrable on $\R^d$. Expanding $(1-\Delta)^s$ into at most $(d+1)^s$ products of at most $2s$ derivatives bounds the right side by $C(N+1)^s\|F\|$, and $s\le d$ for $d\in\{2,4\}$. A derivative of order $k$ of $F$ lies in the span with at most $N+k$ quanta and has norm at most $C_k(N+1)^{k/2}\|F\|$, so the same argument bounds it by $C_k(N+1)^{d+k/2}\|F\|$. Since $\frac12|X|^2\le K=\frac12(N_{\mathrm{tot}}+\frac d2)$ as quadratic forms, the expectation of $|X|^2$ is at most $N+d/2$, and Markov's inequality gives the tail. The ball bound is the bound on $\sup|F|^2$ times the volume of the ball. On each sphere $|X|=\rho$, $F$ is a polynomial of degree at most $N$ times a constant, so its restriction lies in the span of the harmonics of degree at most $N$ on that sphere, and part (i), or its analog on $S^1$ with dimension $2N+1$, bounds the mass in a set of directions; integrating over $\rho$ gives the bound.
\end{proof}

The Jacobi functions and the Laguerre functions behave like $t^{1/2}$ or $u^{1/2}$ near an endpoint for odd parameters, so Lemma~\ref{lem:cell} is applied to them with a modulus of continuity. The next corollary gives it.

\begin{corollary}\label{cor:onevar}
Let $\alpha,\beta\ge0$ be integers, and let $g$ lie in the span of the Jacobi functions $\chi_l^{(\alpha,\beta)}$ with $2l+\alpha+\beta\le L$. Then $\sup|g|\le(L+1)^{3/2}\|g\|$, each of the intervals $[0,w]$ and $[1-w,1]$ carries at most $(L+1)^3w\|g\|^2$, and $|g(t)-g(t')|\le C(L+1)^{5/2}|t-t'|^{1/2}\|g\|$. In the variable $\theta$, the function $\psi(\theta)=(\sin2\theta)^{1/2}g(\sin^2\theta)$ satisfies $|\psi(\theta)-\psi(\theta')|\le C(L+1)^{5/2}|\theta-\theta'|^{1/2}\|g\|$. The Laguerre functions satisfy $|\varphi_r^a(u)-\varphi_r^a(u')|\le C(2r+a+1)^{5/2}|u-u'|^{1/2}$.
\end{corollary}

\begin{proof}
The map $E_{\alpha,\beta}$ sends the span of the $\chi_l^{(\alpha,\beta)}$ isometrically into the span of the harmonics of degree at most $L$ (Lemma~\ref{lem:jacobi}), with $|E_{\alpha,\beta}g|=|g(t)|$ and with $\{t<w\}$ of normalized measure $w$, so Lemma~\ref{lem:dimbounds}(i) gives the first two bounds. Two points of $S^3$ with the same $\phi_1,\phi_2$ and the values $t,t'$ are at distance at most $2|t-t'|^{1/2}$, because $|\sqrt a-\sqrt b|\le|a-b|^{1/2}$, and the gradient of $E_{\alpha,\beta}g$ on $S^3$ is bounded by $C(L+1)^{5/2}\|g\|$. Since $|\sin2\theta-\sin2\theta'|\le2|\theta-\theta'|$, $|\sin^2\theta-\sin^2\theta'|\le|\theta-\theta'|$, and $|\sqrt a-\sqrt b|\le|a-b|^{1/2}$, the bounds on $\sup|g|$ and on the modulus of continuity of $g$ give the bound for $\psi$. By Corollary~\ref{lem:planar}, $\varphi_r^a(u)$ is $(\pi/2)^{1/2}$ times the value at $\xi=(u/2)^{1/2}$ of a number state of one plane with $2r+a$ quanta, and $|(u/2)^{1/2}-(u'/2)^{1/2}|\le|u-u'|^{1/2}$, so the bound on the first derivatives in Lemma~\ref{lem:dimbounds}(ii) for $d=2$ gives the last bound.
\end{proof}

The next lemma gives the bounds for the functions of Step~1 of Algorithm~\ref{alg:fockks}, with $a_f=2^{-1/2}(1,ip)\widehat{Tf}$ and $\check a_f=\mathcal F^{-1}(\zeta_pa_f)$ for the cutoffs $\zeta_p,\zeta_z,\zeta_\gamma$ of the proof of Theorem~\ref{thm:finitefk}, and for the coordinate maps $\mathcal P$, $\Psi$, \eqref{eq:hopf}, \eqref{eq:polar4}, the polar coordinates of a plane, and the change of variable $t=\sin^2\theta$.

\begin{lemma}[Step~1 and the coordinate maps]\label{lem:stepbounds}
\begin{enumerate}[(i)]
\item If $f$ has degree at most $D$, then $|\partial^\alpha a_f(p)|\le C_{|\alpha|}(D+1)^{3/2+|\alpha|}(1+|p|^2)^{-1}\|f\|$ and $\sup|\partial^\alpha\check a_f|\le C_{|\alpha|}(D+1)^{3/2}T^{|\alpha|}\log(2+T)\|f\|$, and each of the three cutoffs removes at most $C(D+1)^5\log^2(2+T)\,T^{-1}\|f\|^2$ of the norm squared.
\item On open sets that contain the supports of the cut functions, the map $\Psi$ satisfies (R1) and (R2) of Definition~\ref{def:instance} with $G=CT^{10}$. The map from $(t,\phi_1,\phi_2)$ of \eqref{eq:hopf} to the stereographic coordinates $p$, the map from $(s,t,\phi_1,\phi_2)$ of \eqref{eq:polar4} to $X\in\R^4$, the map from the polar coordinates $(u,\phi)$ to $\xi=(u/2)^{1/2}e^{i\phi}\in\C$, and the map $\theta\mapsto\sin^2\theta$ satisfy (R1) and (R2), together with their inverses, with $G=CT^{17/2}$.
\end{enumerate}
\end{lemma}

\begin{proof}
\emph{Proof of (i).} By \eqref{eq:T}, $|a_f|=|S^3|^{-1/2}\Omega^{3/2}|f\circ\mathcal P|\le C(D+1)^{3/2}(1+|p|^2)^{-3/2}\|f\|$ by Lemma~\ref{lem:dimbounds}(i). The map $\mathcal P$ has bounded derivatives of every order, and its first derivative is bounded by $\Omega$, so each derivative of $f\circ\mathcal P$ costs a factor $C(D+1)$ by Lemma~\ref{lem:dimbounds}(i), and the derivatives of $(1,ip)\Omega^2$ are bounded by $C(1+|p|^2)^{-1}$; this gives the bound on $\partial^\alpha a_f$. Hence $\sup|\partial^\alpha\check a_f|\le(2\pi)^{-3/2}\int_{[-T,T]^3}|p|^{|\alpha|}|a_f|\,dp\le C(D+1)^{3/2}T^{|\alpha|}\log(2+T)\|f\|$. The momentum cutoff removes at most $C(D+1)^3\int_{|p|>T/2}(1+|p|^2)^{-3}dp\,\|f\|^2\le C(D+1)^3T^{-3}\|f\|^2$. In position space, the ball $|z|<T^{-1}$ has volume $O(T^{-3})$ and the part of the tube of radius $T^{-1}$ about the excluded half-axis inside $|z|_\infty\le T^{1/2}$ has volume $O(T^{-3/2})$, so by the bound on $\sup|\check a_f|$ both carry at most $C(D+1)^3\log^2(2+T)T^{-3/2}\|f\|^2$. The region $|z|_\infty>T^{1/2}$ carries at most $\||z|\check a_f\|^2/T=\|\nabla_p(\zeta_pa_f)\|^2/T\le C(D+1)^5T^{-1}\|f\|^2$, by Plancherel's theorem and the bound on $\nabla a_f$. The strips about the seam of $\gamma$ carry the fraction $T^{-1}/\pi$ of the norm squared, because the angle register is in the uniform superposition.

\emph{Proof of (ii).} We first prove a general bound on the distance to the boundary, and then apply it to each map. Let $H:\Omega\to\Omega'$ be a $C^2$ diffeomorphism of open sets of $\R^d$ with $\|DH\|\le G_0$ and $\|D^2H\|\le G_0$ on $\Omega$, with $|H^{-1}(y)-H^{-1}(y')|\le\Lambda|y-y'|$ for $y,y'\in\Omega'$, and let $K\subset\Omega$ be compact, at distance at least $d_0$ from $\R^d\setminus\Omega$. Then the distance from $H(K)$ to $\R^d\setminus\Omega'$ is at least $d_0/(2\Lambda)$. Indeed, let $X=H(x)$ with $x\in K$, and let $|Y-X|<d_0/(2\Lambda)$. Suppose that the segment from $X$ to $Y$ leaves $\Omega'$, and let $Y^*$ be its first point outside $\Omega'$. The points of the segment before $Y^*$ are images $H(x_n)$ with $x_n\in\Omega$ and $|x_n-x|\le\Lambda|H(x_n)-X|<d_0/2$, so a subsequence converges to a point $x^*$ of the closed ball of radius $d_0/2$ about $x$, which lies in $\Omega$. Then $Y^*=H(x^*)\in\Omega'$, a contradiction.

Consequently, $H$ satisfies (R1) and (R2) with $K$ and with $G=\max(2,G_0,\Lambda,2\Lambda/d_0,\operatorname{vol}(\Omega'))$. If moreover $\Omega$ is convex, then $H$ is Lipschitz with constant $G_0$ on $\Omega$, while $D(H^{-1})=(DH)^{-1}\circ H^{-1}$ has norm at most $\Lambda$ and $D^2(H^{-1})=-(DH)^{-1}D^2H\big((DH)^{-1}\cdot,(DH)^{-1}\cdot\big)\circ H^{-1}$ has norm at most $\Lambda^3G_0$. Hence $H^{-1}$ satisfies (R1) and (R2) with the compact set $H(K)$ and with $G=\max(2,G_0,\Lambda^3G_0,2\Lambda/d_0,\operatorname{vol}(\Omega))$.

\emph{The map $\Psi$.} Let $A_-=\{(0,0,z_3):z_3\le0\}$ be the half-axis excluded from $\Omega_3$, and write $\rho=|z|$ and $\lambda=|z|+z_3$, so that the section of Section~\ref{sec:finiteops} is $s(z)=\big(\sqrt{\lambda/2},\ (z_1+iz_2)/\sqrt{2\lambda}\big)$. Since $|z|_\infty\le T^{1/2}$ gives $\rho\le2T^{1/2}$, the cut functions are supported in
\begin{equation*}
K=\{T^{-1}\le\rho\le2T^{1/2},\ \operatorname{dist}(z,A_-)\ge T^{-1},\ T^{-1}\le\gamma\le2\pi-T^{-1}\},
\end{equation*}
and we take $\Omega=\{(2T)^{-1}<\rho<4T^{1/2},\ \operatorname{dist}(z,A_-)>(2T)^{-1},\ (2T)^{-1}<\gamma<2\pi-(2T)^{-1}\}$, whose complement is at distance at least $(2T)^{-1}$ from $K$. If $z_3<0$, then $\operatorname{dist}(z,A_-)=(z_1^2+z_2^2)^{1/2}$ and $\lambda=(z_1^2+z_2^2)/(\rho-z_3)\ge(32T^{5/2})^{-1}$ on $\Omega$; if $z_3\ge0$, then $\lambda\ge\rho>(2T)^{-1}$. Hence $\lambda\ge cT^{-5/2}$ on $\Omega$. Since $|s(z)|=\rho^{1/2}\le2T^{1/4}$, $|D\lambda|\le2$, and $\|D^2\lambda\|\le CT$ on $\Omega$, differentiating $\sqrt\lambda$ and $(z_1+iz_2)\lambda^{-1/2}$ gives the conservative bounds $\|D\Psi\|\le CT^5$ and $\|D^2\Psi\|\le CT^7$. The first coordinate of $s(z)$ is positive, so the inverse is $\Psi^{-1}(X)=(\KS(X),\arg\xi_1)$, with $|\xi_1|=(\lambda/2)^{1/2}\ge cT^{-5/4}$ on $\Omega'=\Psi(\Omega)$. Hence $\|D\arg\xi_1\|\le CT^{5/4}$ and $\|D^2\arg\xi_1\|\le CT^{5/2}$, while the first two derivatives of $\KS$ are bounded by $CT^{1/4}$ and $C$ on the ball $|X|<2T^{1/4}$, which contains $\Omega'$.

The image $\Omega'$ is not convex, so the global lower bound $|\Psi(x)-\Psi(x')|\ge|x-x'|/G$ of (R1) requires one more argument. For nonzero $u,v\in\C$ with arguments $\theta,\theta'\in(a,2\pi-a)$, where $0<a\le\pi$,
\begin{equation*}
|\theta-\theta'|\le\frac{\pi^2\,|u-v|}{2a\min(|u|,|v|)} .
\end{equation*}
Indeed, $|u-v|\ge\min(|u|,|v|)\,|e^{i\theta}-e^{i\theta'}|$ and $|e^{i\theta}-e^{i\theta'}|=2\sin(|\theta-\theta'|/2)$. If $|\theta-\theta'|\le\pi$, this is at least $2|\theta-\theta'|/\pi$; otherwise it equals $2\sin((2\pi-|\theta-\theta'|)/2)\ge4a/\pi\ge2a|\theta-\theta'|/\pi^2$. With $a=(2T)^{-1}$ and $|\xi_1|\ge cT^{-5/4}$, and since $|\KS(X)-\KS(X')|\le CT^{1/4}|X-X'|$ on the ball $|X|<2T^{1/4}$, we obtain $|\Psi^{-1}(X)-\Psi^{-1}(X')|\le CT^{9/4}|X-X'|$ for all $X,X'\in\Omega'$. The image $\Omega'$ lies in the ball of radius $2T^{1/4}$, so $\operatorname{vol}(\Omega')\le CT$. By the general bound with $d_0=(2T)^{-1}$ and $\Lambda=CT^{9/4}$, the distance from $\Psi(K)$ to the complement of $\Omega'$ is at least $cT^{-13/4}$, and (R1) and (R2) hold with $G=CT^{10}$.

\emph{The other maps.} For each of the other four maps $H$, the cutoffs keep the radii, the variables $t$ and $1-t$, and the moduli of the complex coordinates whose arguments are used as angles above inverse powers of $T$, and they keep the angles at distance $T^{-1}$ from the seams. We give the compact set $K$ that contains the supports of the cut functions, the convex open set $\Omega$, which is a box or an interval at distance $d_0=(2T)^{-1}$ from $K$, and the constants $G_0$ and $\Lambda$ of the general bound. In every case, $G_0\le CT^4$, $\Lambda\le CT^2$, $\Lambda^3G_0\le CT^{17/2}$, and the volumes are at most $CT^2$, so the general bound gives (R1) and (R2) for $H$ and $H^{-1}$ with $G=CT^{17/2}$.

For \eqref{eq:hopf}, $H$ maps $(t,\phi_1,\phi_2)$ to the stereographic coordinates $p=x'/(1+x_0)$ of the point $x$ with $\zeta_1=x_0-ix_3=\sqrt{1-t}\,e^{i\phi_1}$ and $\zeta_2=x_2-ix_1=\sqrt t\,e^{i\phi_2}$. Take $K=[T^{-1},1-T^{-1}]\times[T^{-1},2\pi-T^{-1}]^2$ and $\Omega=((2T)^{-1},1-(2T)^{-1})\times((2T)^{-1},2\pi-(2T)^{-1})^2$. On $\Omega$, the first and second derivatives of $\sqrt t$ and $\sqrt{1-t}$ are at most $CT^{1/2}$ and $CT^{3/2}$, and $1+x_0\ge1-\sqrt{1-t}\ge t/2>(4T)^{-1}$, so differentiating the quotient gives $G_0=CT^4$, and $|p|^2=(1-x_0)/(1+x_0)<8T$ on $\Omega$. The inverse maps $p$ to $(|\zeta_2|^2,\arg\zeta_1,\arg\zeta_2)$ at $x=\mathcal P(p)$. By Lemma~\ref{lem:stereo}, $|\mathcal P(p)-\mathcal P(q)|\le2|p-q|$, and on $H(\Omega)$ the moduli $|\zeta_1|$ and $|\zeta_2|$ exceed $(2T)^{-1/2}$, so the chord inequality with $a=(2T)^{-1}$ gives $\Lambda=CT^{3/2}$.

For \eqref{eq:polar4}, take $K=[T^{-1},T]\times[T^{-1},1-T^{-1}]\times[T^{-1},2\pi-T^{-1}]^2$ and $\Omega=((2T)^{-1},2T)\times((2T)^{-1},1-(2T)^{-1})\times((2T)^{-1},2\pi-(2T)^{-1})^2$. The moduli $|\xi_1|=(s(1-t)/2)^{1/2}$ and $|\xi_2|=(st/2)^{1/2}$ have first derivatives at most $CT$ and second derivatives at most $CT^2$ on $\Omega$, and $|X|<T^{1/2}$, so $G_0=CT^2$. The inverse maps $X$ to $s=2|X|^2$, $t=|\xi_2|^2/|X|^2$, and the arguments of $\xi_1$ and $\xi_2$. On $H(\Omega)$, $(4T)^{-1}<|X|^2<T$, so $s$ and $t$ are Lipschitz with constants $CT^{1/2}$ and $CT^{3/2}$, and $|\xi_1|,|\xi_2|>(8T^2)^{-1/2}$, so the chord inequality gives $\Lambda=CT^2$.

For the polar coordinates of a plane, take $K=[T^{-1},T]\times[T^{-1},2\pi-T^{-1}]$ and $\Omega=((2T)^{-1},2T)\times((2T)^{-1},2\pi-(2T)^{-1})$. The derivatives of $(u/2)^{1/2}e^{i\phi}$ give $G_0=CT^{3/2}$. The inverse maps $\xi$ to $u=2|\xi|^2$, which is Lipschitz with constant $CT^{1/2}$, and to $\arg\xi$, with $|\xi|>(4T)^{-1/2}$, so the chord inequality gives $\Lambda=CT^{3/2}$.

For the change of variable $t=\sin^2\theta$, take $K=\{\theta\in(0,\frac\pi2):T^{-1}\le\sin^2\theta\le1-T^{-1}\}$ and $\Omega=\{\theta:(2T)^{-1}<\sin^2\theta<1-(2T)^{-1}\}$, which are intervals. The derivatives $\frac{d}{d\theta}\sin^2\theta=\sin2\theta=2\sqrt{t(1-t)}$ and $\frac{d^2}{d\theta^2}\sin^2\theta=2\cos2\theta$ give $G_0=2$, and $\sin2\theta\ge T^{-1/2}$ on $\Omega$ gives $\Lambda=T^{1/2}$, because $\Omega$ is an interval. Since $\sin2\theta\le1$, the distance in $\theta$ from $K$ to the complement of $\Omega$ is at least the distance $(2T)^{-1}$ in $t$.

For $\mathcal P$, the cutoff $|p|_\infty\le T$ keeps $1+x_0=\Omega(p)$ above $2/(1+3T^2)$.
\end{proof}

The proof of Lemma~\ref{lem:circle} also gives $(2\pi)^{-1/2}|\det D\Psi|^{-1/2}=\frac2{\sqrt\pi}|z|^{1/2}$, that is, $|\det D\Psi|=1/(8|z|)$.

The next lemma collects the consequences of these bounds for the finite circuits.

\begin{lemma}[Uniform bounds]\label{lem:bounds}
Let $T$ be chosen by \eqref{eq:Tparam} with $C_0$ and $c_0$ large enough, and let $c_1$ be large enough depending on the absolute constants $c_2$ and $c_3$ of part (iii). For every step of this paper with degree bound $L$ and error $\delta$, the following hold.
\begin{enumerate}[(i)]
\item Every cutoff of Section~\ref{sec:finiteops} satisfies the hypothesis of Lemma~\ref{lem:cutoff} with $\kappa\le\delta/100$.
\item Let $X$ be a grid with mesh at most $T^{-c_1}$ on a box $B$ with sides at most $T^{c_2}$, and suppose that each space of functions that the step encodes on $X$ either consists of functions that vanish outside $B$ or has a cutoff of part (i) that vanishes outside $B$. Then the hypothesis of Lemma~\ref{lem:polar} holds with $\beta\le\delta/100$ on each of these spaces, and $\kappa_X\le2\kappa+\delta/100$ in every application of Lemma~\ref{lem:cutoff} on $X$ with $\kappa\le1$. Moreover, $T^{-c_1}$ is at most the threshold $h_*$ of Theorem~\ref{thm:resampling}(ii) for every resampling instance of this paper.
\item There are absolute constants $c_2$ and $c_3$ such that every resampling instance of this paper has boxes with sides at most $T^{c_2}$ and a bound $G\le T^{c_3}$. These boxes and bounds do not depend on the spacings of the grids.
\item On the position grid $X_z$ of the proof of Theorem~\ref{thm:finitefk}, the hypothesis of Lemma~\ref{lem:polar} holds with $\beta\le\delta/100$ on the space of the functions $\check a_f$ and on the space of the functions $\zeta_z\check a_f$, and $\kappa_X\le2\kappa+\delta/100$ in the comparison of these two spaces by Lemma~\ref{lem:cutoff}(i).
\end{enumerate}
\end{lemma}

In part (ii), the cutoff condition holds in every step: for the momentum cutoff $\zeta_p$ and the box $[-T,T)^3$ of $G_p$, for the boxes of $Y_z\times\Gamma$, $G_X$, and $Y_H$, which contain the supports of the cut functions, and for the coordinate boxes of Section~\ref{sec:finitetransforms}, which contain the supports of the cutoffs of the coordinates or the whole range of a coordinate. Part (ii) fails without it: the normalized ground state $(2/\pi)e^{-|X|^2}$ has samples of norm less than $0.01$ on every grid of the box $[0,\frac1{10})^4$. Grids as in part (ii) exist on every box with sides $s_i\ge T^{-c_1}$: the grid with $2^{q_i}$ points and $q_i=\lceil\log_2(s_iT^{c_1})\rceil$ in coordinate $i$ has spacings between $T^{-c_1}/2$ and $T^{-c_1}$, and each coordinate is held in $q_i=O(\log T)$ qubits.

\begin{proof}
\emph{Proof of (i).} By Lemmas~\ref{lem:dimbounds} and~\ref{lem:stepbounds} and Corollary~\ref{cor:onevar}, every removed set carries at most $C(L+1)^{8}\log^2(2+T)\,T^{-1}$ of the norm squared, there is a bounded number of removed sets in each step, and the choice \eqref{eq:Tparam} makes the square root of the sum at most $\delta/200$ when $C_0$ and $c_0$ are large enough.

\emph{Proof of (iii).} The cut functions are products of smooth cutoffs, whose derivatives are bounded by powers of $T$, with functions whose derivatives are bounded by $\operatorname{poly}(T)$ on the support of the cutoffs, by Lemmas~\ref{lem:dimbounds} and~\ref{lem:stepbounds}(i), Corollary~\ref{cor:onevar}, and the chain rule. Together with Lemma~\ref{lem:stepbounds}(ii), this gives (R1) to (R3) with $G$ a fixed power of $T$. The boxes of (R4) are the box of $Y_z\times\Gamma$, with sides at most $\max(4(T^{1/2}+1),2\pi)$; the box of $G_X$, with sides at most $8(T^{1/4}+1)$; the box of $Y_H$, with sides at most $4(T+1)$; the box $[-T,T)^3$ of $G_p$, which is the target of (J2); and the coordinate boxes of \eqref{eq:hopf}, \eqref{eq:polar4}, the polar coordinates of a plane, and the variables $\theta$ and $t$ of the P\"oschl--Teller evolution, which we take with sides at most $4T$ so that they contain the supports of the cutoffs of these coordinates. None of them depends on the spacings, so $c_2=2$ suffices for $T\ge8$, the volumes are at most $T^{8}$, and (R1) to (R4) hold with $G\le T^{c_3}$ for an absolute constant $c_3$.

\emph{Proof of (ii).} Lemma~\ref{lem:cell} bounds $\beta$ by the volume of the box to the power $\frac12$ times the modulus of continuity at $\sqrt d$ times the mesh, plus the norm outside the box. By Lemmas~\ref{lem:dimbounds} and~\ref{lem:stepbounds} and Corollary~\ref{cor:onevar}, the moduli of continuity are at most $\operatorname{poly}(T)$ times the square root of the distance, and the boxes have volume at most $T^{4c_2}$. By hypothesis, the functions of each space either vanish outside the box or have norm outside it at most the norm removed by a cutoff of part (i), which is at most $(\delta/200)$ times their norm by the proof of (i). Hence a mesh $T^{-c_1}$ with $c_1$ large enough depending on $c_2$ gives $\beta\le\delta/100$ and $\operatorname{vol}(B)^{1/2}\omega_g(\sqrt dT^{-c_1})\le(\delta/800)\|g\|$ for every function $g$ of this paper. Since $\|Af\|\le2\|f\|$, \eqref{eq:kappaX} gives $\|S_X(f-Af)\|\le(2\kappa+3\delta/800)\|f\|$. By (iii), every resampling instance has $G\le T^{c_3}$ in a dimension $d\le4$, and $\delta\ge T^{-1/4}$ by \eqref{eq:Tparam}, so the threshold of Theorem~\ref{thm:resampling}(ii) satisfies $h_*\ge(4C_d)^{-d/2-2}\delta^{d/2+2}G^{-(d/2+5)(d/2+2)}\ge cT^{-1-28c_3}$. Since $c_2$ and $c_3$ do not depend on the spacings, $c_1$ can be chosen after them with $T^{-c_1}\le h_*$.

\emph{Proof of (iv).} The box of $X_z$ has sides $2\pi/h_p<4\pi T^{c_1}$, so its volume is at most $(4\pi)^3T^{3c_1}$, and the mesh of $X_z$ is $h_x\le T^{-4c_1}$. By Lemma~\ref{lem:stepbounds}(i), $|\nabla\check a_f|\le C(D+1)^{3/2}T\log(2+T)\|f\|$ on $\R^3$, and the derivatives of $\zeta_z$ are at most $CT$, so both $\check a_f$ and $\zeta_z\check a_f$ are Lipschitz with constant at most $T^{b}\|f\|$ for an absolute constant $b$, since $D+1\le T$. Hence the first term of Lemma~\ref{lem:cell} is at most $\sqrt3(4\pi)^{3/2}T^{3c_1/2+b-4c_1}\|f\|$.

The functions $\zeta_z\check a_f$ vanish outside the box. The box contains the cube $|z|_\infty<\pi/h_p$, and $\pi/h_p\ge\pi T^{c_1}$, so the norm of $\check a_f$ outside the box is at most $\||z|\check a_f\|\,T^{-c_1}\le C(D+1)^{5/2}T^{-c_1}\|f\|$, by the bound $\||z|\check a_f\|=\|\nabla_p(\zeta_pa_f)\|\le C(D+1)^{5/2}\|f\|$ of the proof of Lemma~\ref{lem:stepbounds}(i). Both functions have norm at least $(1-2\kappa)\|f\|$, so for $c_1$ large enough both constants $\beta$ are at most $\delta/100$, and \eqref{eq:kappaX} with the same bounds on the moduli of continuity gives $\kappa_X\le2\kappa+\delta/100$.
\end{proof}

The last estimate concerns the Hermite grid $X_H$ and its subgrid $Y_H$ of the proof of Theorem~\ref{thm:finitefk}, in $d\in\{2,4\}$ coordinates, with the error $\eps_H$ of Lemma~\ref{lem:QHT}. Let $\mathcal W_N$ be the span of the products of the functions $\psi_s(\sqrt2X_k)$ with $s<N$ in the coordinates $X_k$, and let $S_{X_H\setminus Y_H}$ keep the samples at the points of $X_H$ outside $Y_H$.

\begin{lemma}[Hermite grids]\label{lem:hermitegrid}
With $T$, $c_1$, $L$, and $\delta$ as in Lemma~\ref{lem:bounds}, let $\eps_H\le10^{-7}\delta^2$, and let $N\le C(L+1)+C\log(1/\delta)$ for an absolute constant $C$, which holds for the cutoff of the paragraph ``Hermite grid'' in the proof of Theorem~\ref{thm:finitefk}. On $X_H$, the hypothesis of Lemma~\ref{lem:polar} holds with $\beta\le\eps_H$ on the span of the $\psi_s$, $s<N$, in each coordinate and with $\beta\le5\eps_H$ on $\mathcal W_N$, and $\|S_{X_H\setminus Y_H}F\|\le(\delta/400)\|F\|$ for $F\in\mathcal W_N$. The bound of Lemma~\ref{lem:bounds}(ii) on $\kappa_X$ holds on $X_H$ when one of the compared functions lies in $\mathcal W_N$ and the other vanishes outside the box of $Y_H$.
\end{lemma}

\begin{proof}
In the coordinate $X_k'=\sqrt2X_k$, the vector $|\psi^{(L_H)}_s\rangle$ of Lemma~\ref{lem:QHT} is the sample vector of $\psi_s$. The circuit of Lemma~\ref{lem:QHT} is unitary and maps $\sum_s\alpha_s|s\rangle$ to within $\eps_H$ of $\sum_s\alpha_s(-1)^s|\psi^{(L_H)}_s\rangle$, so every function $F$ in the span of the $\psi_s$ with $s<N$ satisfies $|\|SF\|-\|F\||\le\eps_H\|F\|$, where $S$ is the sample map of one coordinate. This is the first claim, and Lemma~\ref{lem:product} gives the second. For the third, let $F\in\mathcal W_N$ with $\|F\|=1$. Lemma~\ref{lem:cell} on $Y_H$ gives $\|S_{Y_H}F\|\ge1-s_F$, where $s_F$ is the sum of $\operatorname{vol}(B_{Y_H})^{1/2}\omega_F(\sqrt d\,h_H)$ and of the norm of $F$ outside the box $B_{Y_H}$. The function $F$ has at most $dN$ quanta, and $B_{Y_H}$ contains the ball $|X|\le T+1$, so by Lemma~\ref{lem:dimbounds}(ii) the second term is at most $(dN+d/2)^{1/2}/(T+1)$, and the first is at most $C(4T+4)^{d/2}T^{-c_1}(dN+1)^{d+1/2}$. Since $N\le C(L+1)+C\log(1/\delta)$ and $T\ge C_0(L+1)^{c_0}\delta^{-4}$, both terms are at most $10^{-7}\delta^2$ when $C_0$, $c_0$, and $c_1$ are large enough depending on $C$. The points of $X_H$ outside $Y_H$ and the points of $Y_H$ partition $X_H$, so
\begin{equation*}
\|S_{X_H\setminus Y_H}F\|^2=\|S_{X_H}F\|^2-\|S_{Y_H}F\|^2\le(1+5\eps_H)^2-(1-s_F)^2\le11\eps_H+2s_F\le1.5\cdot10^{-6}\delta^2 ,
\end{equation*}
and $\|S_{X_H\setminus Y_H}F\|\le\delta/400$. For the last claim, let $u=f-Af$ and let $F\in\mathcal W_N$ be the one of the two functions that lies in $\mathcal W_N$, so that $\|F\|\le2\|f\|$ and $u=\pm F$ at the points of $X_H$ outside $Y_H$. By \eqref{eq:kappaX} on $Y_H$ and by Lemma~\ref{lem:bounds}(ii), $\|S_{Y_H}u\|\le(2\kappa+3\delta/800)\|f\|$, and the third claim bounds the samples outside $Y_H$ by $(\delta/400)\|F\|\le(\delta/200)\|f\|$. The sum is at most $(2\kappa+\delta/100)\|f\|$.
\end{proof}

The next lemma implements the Fourier transforms. Its proof compares the discrete Fourier transform of samples with the continuum Fourier transform by the Poisson summation formula.

\begin{lemma}[Fourier transform on polar encodings]\label{lem:finitefourier}
Let $L\ge2$ and $0<\delta<1/2$.
\begin{enumerate}[(i)]
\item Let $V\subset L^2(\R^k)$, $k\le3$, be a finite-dimensional space of smooth functions supported in $[-T,T]^k$, with $|\partial^\alpha a|\le T^{b}\|a\|$ for $|\alpha|\le8$ and $a\in V$, for a fixed $b$. Let $X_p$ be a grid on $[-T,T)^k$ with spacing $h_p\le T^{-c_1}$, padded with zeros to $M$ points in each coordinate, and let $X_x$ be the grid with spacing $h_x=2\pi/(Mh_p)$ on the box $[-\pi/h_p,\pi/h_p)^k$. Suppose that the hypothesis of Lemma~\ref{lem:polar} holds with $\beta\le\delta/100$ on $V$ on $X_p$ and on $\mathcal F^{-1}V$ on $X_x$. If $c_1$ is large enough depending on $b$, the centered quantum Fourier transform implements $\mathcal F^{-1}$ from the polar encoding of $V$ on $X_p$ to that of $\mathcal F^{-1}V$ on $X_x$ with error $\delta$. With the spacings of Section~\ref{sec:finitefk}, the grids have $O(\log((L+1)/\delta))$ qubits per coordinate.
\item Let $V$ be the span of the functions $e^{im\phi}/\sqrt{2\pi}$, $|m|\le L$, on the circle, and let $\zeta$ be a cutoff equal to $1$ except within distance $2/T$ of the seam. On $M>2L$ points, the quantum Fourier transform maps the samples of $e^{im\phi}/\sqrt{2\pi}$ to $|m\rangle$. If $T\ge288(2L+1)\delta^{-2}$ and $M\ge576(2L+1)\delta^{-2}$, then $\beta\le\delta/4$ on $\zeta V$, and $\kappa,\kappa_X\le\delta/12$ for multiplication by $\zeta$ in Lemma~\ref{lem:cutoff}.
\end{enumerate}
\end{lemma}

In both parts, the rotations of the quantum Fourier transform are synthesized from a finite gate set, which adds the error of the synthesis.

\begin{proof}
\emph{Circle.} Let $S_0f=\sqrt{2\pi/M}\sum_{j=0}^{M-1}f(2\pi j/M)|j\rangle$. For $M>2L$, the orthogonality of the discrete exponentials makes $S_0$ an isometry on $V$, and its composition with the quantum Fourier transform is the coefficient map, with signed frequencies stored modulo $M$. For a unit function $f\in V$, $|f(\phi)|^2\le(2L+1)/(2\pi)$. The set where $\zeta\ne1$ has length at most $4/T$, and the grid cells that meet it have total length at most $4/T+4\pi/M$. Hence $\|(1-\zeta)f\|\le\nu$ and $\|S_0(1-\zeta)f\|\le\nu$ with $\nu^2=(2L+1)(1/T+2/M)$. Thus $\|S_0\zeta f\|\in[1-\nu,1+\nu]$ and $\|\zeta f\|\in[1-\nu,1]$, so $|\|S_0\zeta f\|-\|\zeta f\||\le2\nu\le3\nu\|\zeta f\|$ when $\nu\le1/3$. The choices of $T$ and $M$ give $\nu\le\delta/12$, so $\beta=3\nu\le\delta/4$ and $\kappa,\kappa_X\le\nu\le\delta/12$.

\emph{Euclidean space.} In Theorem~\ref{thm:finitefk}, $V$ is the space of the functions $\zeta_pa_f$, and the bounds on the derivatives follow from Lemma~\ref{lem:stepbounds}(i) and the derivatives of $\zeta_p$, since $D+1\le T$. Integration by parts with $(1-\Delta_p)^4$ gives $|\check a(x)|\le A_0(1+|x|^2)^{-4}$ with $A_0\le CT^{b+k}\|a\|$ for $\check a=\mathcal F^{-1}a$. The padded register holds the samples of $a$ on a grid of the box $[-Mh_p/2,Mh_p/2)^k$, which vanish outside $X_p$, so by Lemma~\ref{lem:polar}(i) the polar encoding on the padded grid is the polar encoding on $X_p$, embedded.

By the Poisson summation formula, the centered discrete Fourier transform, with normalization $M^{-k/2}$, maps the samples of $a$ to the vector with entries $h_x^{k/2}\sum_{r\in\Z^k}\check a(x_j+2\pi r/h_p)$. The term $r=0$ is the sample of $\check a$. On the output box, $|x_j+2\pi r/h_p|\ge\pi|r|_\infty/h_p$ for $r\ne0$, so the other terms are bounded pointwise by $CA_0h_p^8$, and their weighted $\ell^2$ norm is at most $CA_0h_p^{8-k/2}$, since the box has volume $(2\pi/h_p)^k$. Since $h_p\le T^{-c_1}$ and $\delta\ge T^{-1/4}$, this is at most $(\delta/4)\|a\|$ when $c_1$ is large enough depending on $b$.

The quantum Fourier transform is unitary, so the difference between its output on $E_{X_p}a$ and $E_{X_x}\check a$ is at most $\|(E_{X_p}-S_{X_p})a\|+(\delta/4)\|a\|+\|(S_{X_x}-E_{X_x})\check a\|\le(\delta/100+\delta/4+\delta/100)\|a\|$ by Lemma~\ref{lem:polar}(i), and $\|\check a\|=\|a\|$. With the error of the synthesis of its rotations, the total error is at most $\delta$. With $h_p>T^{-c_1}/2$ and $M$ the smallest power of two with $M\ge2\pi T^{4c_1}/h_p$, as in Section~\ref{sec:finitefk}, both grids have $O(\log T)=O(\log((L+1)/\delta))$ qubits per coordinate.
\end{proof}

\end{document}